\documentclass[11pt,a4paper]{article}
\usepackage[T1]{fontenc}
\usepackage{lmodern,graphicx,geometry}
\usepackage[font=small,labelfont=bf]{caption}
\usepackage[super]{cite}
\usepackage{booktabs}
\usepackage{placeins}
\usepackage{amsmath,amssymb}
\usepackage[hypertexnames=false,hidelinks]{hyperref}
\hypersetup{pdftitle={Two-Photon Exchange in Elastic Electron--Deuteron Scattering and the Breakup Continuum},pdfauthor={Yaroslav D. Krivenko-Emetov}}
\newcommand{\gev}{\mathrm{GeV}}
\newcommand{\mev}{\mathrm{MeV}}
\newcommand{\dq}{\boldsymbol{q}}
\newcommand{\Tr}{\operatorname{Tr}}
\newcommand{\Mone}{\mathcal M_{M1}}
\newcommand{\appref}[1]{Appendix~\ref{#1}}
\newcommand{\refcite}[1]{\citen{#1}}
\newcommand{\tbl}[2]{\centering\caption{#1}\small #2}
\usepackage{xcolor,etoolbox}

\begin{document}
\title{Two-Photon Exchange in Elastic Electron--Deuteron Scattering and the Breakup Continuum}
\author{Yaroslav D. Krivenko-Emetov\\[4pt]
\small National Technical University of Ukraine ``Igor Sikorsky Kyiv Polytechnic Institute'',\\[-2pt]
\small Kyiv 03056, Ukraine\\[1pt]
\small Institute for Nuclear Research, National Academy of Sciences of Ukraine,\\[-2pt]
\small Kyiv 03680, Ukraine\\[2pt]
\small \href{mailto:y.kryvenko-emetov@kpi.ua}{y.kryvenko-emetov@kpi.ua}}
\date{}
\maketitle
\begin{abstract}
An electron can transfer a momentum of several GeV to the deuteron without breaking it up, although its two nucleons are bound by only \(2.2\,\mev\). Elastic scattering, breakup and two-photon exchange probe different matrix elements of the same electromagnetic current. Here the three elastic helicity amplitudes are described with quark-counting powers and logarithmic evolution and compared with relativistic nuclear calculations. For amplitudes with a magnetic curvature term, the logarithms reduce the sum of squared normalized residuals for seven cross sections withheld from the fit from 21.92 to 6.86, although other shapes reproduce part of this gain. Boosts and spin rotations act mainly through the magnetic form factor. Once they are included, two short-range helicity terms with a common momentum scale describe much of the elastic data between \(1\) and \(6\,\gev^2\). A two-sector pole Hamiltonian relates the missing isoscalar charge to triplet breakup. At \(Q^2=1.61\,\gev^2\) and \(2.13\,\mev\) above threshold, five elastic inputs give a normalized triplet charge response of 0.324--0.389 with no fit to breakup data. Two-photon exchange can be almost invisible in the cross section and yet large in the polarization. At \(3.5\,\gev^2\) and \(30^\circ\) it changes the cross section calculated with the Moscow wave function by \(+0.08\%\) but \(t_{20}\) by \(-23\%\), because the recoiling deuterons are redistributed among their spin projections; the size of the effect depends on the wave function. Two magnetic transitions that describe threshold breakup comparably well give different backward spin correlations. The unknown phases of direct pion production still limit the calculation of the absorptive part. The data constrain the helicity structure of the additional current more tightly than its microscopic origin.
\end{abstract}
\par\normalsize

\clearpage
\setcounter{tocdepth}{1}
{\small\linespread{0.82}\selectfont\makeatletter\patchcmd{\l@section}{1.0em}{0.7em}{}{}\makeatother\tableofcontents}
\clearpage
\section{Introduction}
In the deuteron a proton and a neutron are bound by only \(2.22\,\mev\). An electron can nevertheless transfer a momentum of several GeV to the nucleus and leave it intact. How do the two nucleons share this momentum? In an impulse calculation one nucleon takes the photon momentum and the deuteron wave function must supply the overlap with the recoiling bound state. A current that acts on the pair can share the momentum at the interaction vertex. Both mechanisms contribute to the same three elastic form factors. A small cross section can arise either from small amplitudes or from a cancellation within a form factor.

This ambiguity becomes particularly important near a zero of the magnetic form factor. A modest change in the current may move the zero and produce a large relative change in the backward cross section. A tensor polarization measurement supplies information on relative signs, but it still probes a bound state on both sides of the current. Breakup changes one of the two states. It can therefore distinguish currents with the same elastic matrix element, provided their transition elements are sufficiently different.

Let \(J^\mu(q)\) be the electromagnetic current, \(q\) the four-momentum transferred to the target, \(Q^2=-q^2>0\), and \(|d\rangle\) a deuteron state. The three hadronic matrix elements relevant here have the schematic form
\[
 \langle d'|J^\mu|d\rangle,\qquad
 \langle np|J^\mu|d\rangle,\qquad
 \langle d'|J^{\nu\dagger}(q_2)\,\mathcal G\,J^\mu(q_1)|d\rangle .
\]
The prime denotes recoil, \(np\) a scattering state, and \(\mathcal G\) propagation of the intermediate hadronic system. In the last expression both \(q_i\) point into an electroproduction vertex, so \(q=q_1-q_2\). The two virtualities \(Q_i^2=-q_i^2\) need not be equal. The full two-photon exchange (TPE) amplitude also involves the lepton line, the integration over intermediate momentum, the crossed ordering and, where required, contact terms.

The two-photon diagrams in which the photons couple to one nucleon or to different nucleons were studied with A.~P. Kobushkin and collaborators.\cite{tpe,spin} When the photons are absorbed by different nucleons, the pair can share the momentum without help from the high-momentum tail of the wave function. Polarization observables that vanish in the one-photon approximation are especially sensitive to the phase of the two-photon amplitude.\cite{shevchuk} The diagram calculation below describes corrections to the elastic data. For the absorptive part, unitarity expresses the contribution of an on-shell intermediate state through a product of production amplitudes. A diagram and its discontinuity describe the same dynamics, so adding both as independent contributions would count the discontinuity twice.

A different starting point is the large-\(Q\) behavior of the elastic helicity amplitudes. The analysis with Kobushkin connected a low-momentum parametrization to a quark-counting form.\cite{helicity} The joint work with I.~Myroshnykova supplied the elastic sample, the family of helicity parametrizations and the comparison of six-quark evolution factors.\cite{lf} Quantum chromodynamics (QCD) constrains the asymptotic powers and their logarithmic modification.\cite{brodsky,ji} How much these constraints help at measured momenta can be tested by fitting one range and predicting another.

\begin{figure}[htbp]
\centering\includegraphics[width=.98\textwidth]{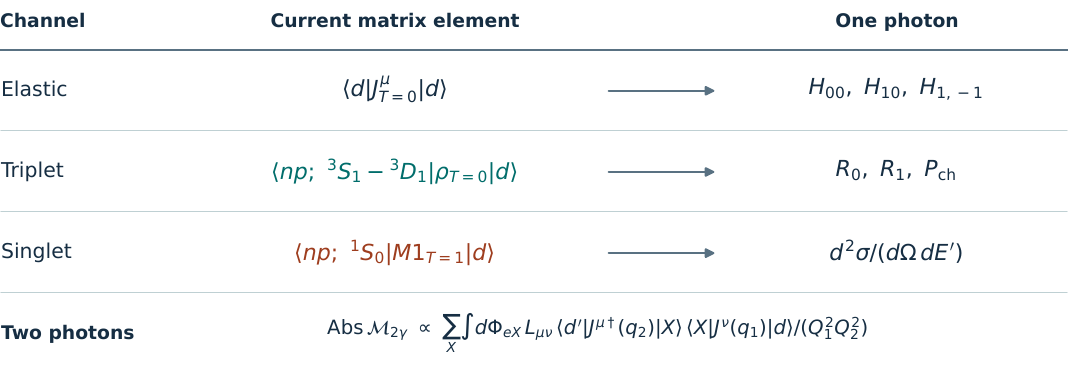}
\caption{The elastic and transition matrix elements of the current. The isoscalar charge connects the deuteron to the triplet continuum. The isovector magnetic dipole connects it to the singlet. Each allowed intermediate state contributes a product of two transition amplitudes to the absorptive part. Here \(T\) denotes the isospin rank, \(L_{\mu\nu}\) the lepton numerator and \(d\Phi_{eX}\) the phase space for the intermediate electron and hadrons \(X\).}\label{fig:chain}
\end{figure}

The present study compares that elastic reference with relativistic nuclear currents. The difference between them contains a sizable electric contribution to the double helicity flip. A pole Hamiltonian then gives a definite transition matrix element for each of two candidate charges, and the same matrix elements enter the triplet part of the two-photon cut. A separate isovector magnetic transition connects the deuteron to the singlet continuum; at the photon point it is constrained by thermal neutron capture. Figure~\ref{fig:chain} shows how the two channels differ and where each of them appears.

\subsection{Observables and comparisons}\label{sec:howto}
The elastic current of a spin-one particle has three independent form factors, \(G_C,G_M,G_Q\), describing its charge, magnetization and quadrupole distributions. In the helicity basis the same information is contained in \(H_{00},H_{10},H_{1,-1}\), with zero, one and two units of helicity change. Equation~\eqref{eq:forms} relates these descriptions. The unpolarized Born cross section involves squares of form factors. The recoil tensor moments \(t_{20},t_{21},t_{22}\) also probe their relative weights and, through interference, relative signs.

\begin{figure}[htbp]
\centering\includegraphics[width=.94\textwidth]{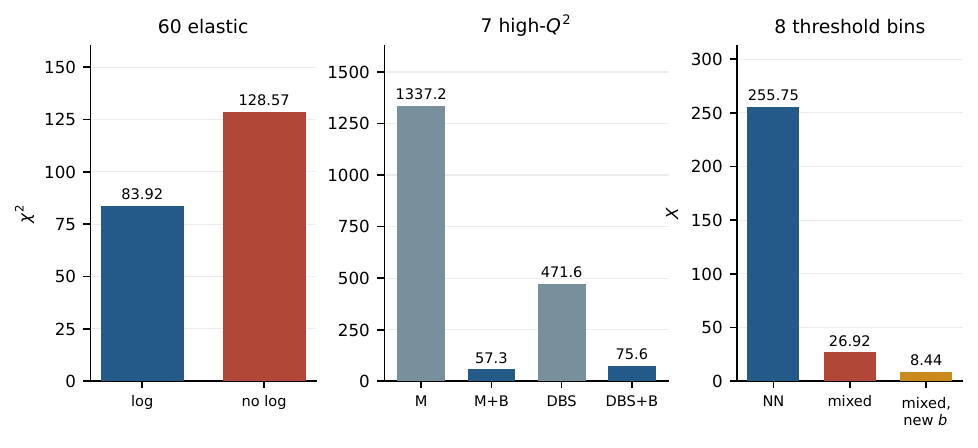}
\caption{Three distinct diagonal residual sums. Left: the 60-point elastic Born fit with and without both logarithms. Center: the seven high-transfer cross sections, with M denoting Moscow and B the momentum and spin boosts. Right: the eight threshold bins with the conventional DBS current, the mixed current of Eq.~\eqref{eq:joint} with fitted $c_M$, and the variant with equal couplings and fitted width $b=0.575$ fm. The three panels refer to different samples and cannot be combined.}\label{fig:scoresnew}
\end{figure}

The three comparisons in Fig.~\ref{fig:scoresnew} use different data. In each case the residual sum is the sum of squared differences between calculation and experiment in units of the assigned errors. For 60 independent Gaussian measurements and three fitted parameters one would expect a sum near 57. A decrease from 1054.6 to 94.7, found below for the Moscow potential with a short-range current, is therefore substantial, but it does not yet amount to a statistically satisfactory description. Experimental correlations are known only in part. Throughout, a withheld observable is excluded from the fit of the coefficients. The choice of functional forms was informed by existing data, so the comparisons are retrospective.

\begin{figure}[htbp]
\centering\includegraphics[width=.94\textwidth]{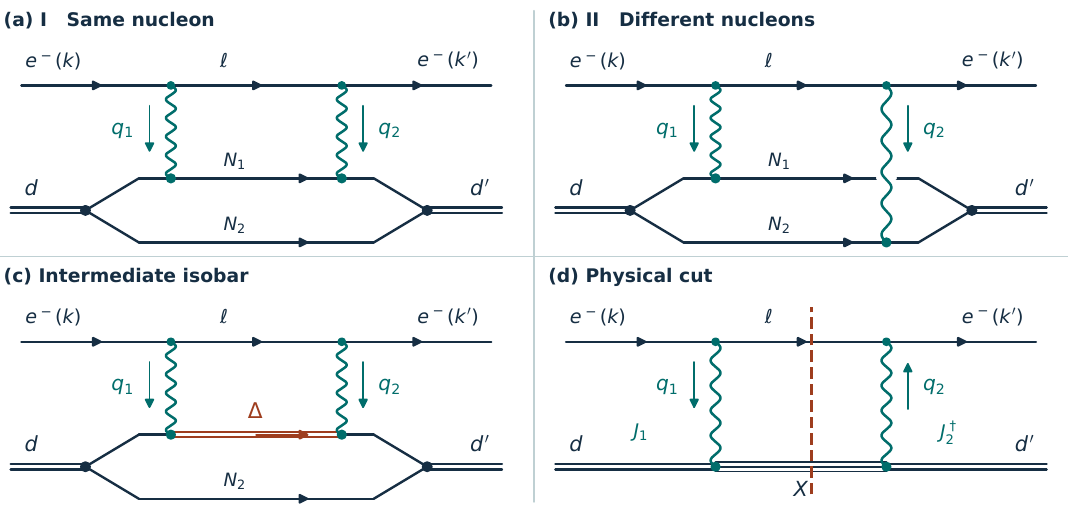}
\caption{Two-photon exchange in the deuteron. The first two panels distinguish the struck nucleons. A virtual \(\Delta\) can propagate between electromagnetic vertices. The cut places the intermediate lepton and the hadronic state \(X\) on shell. A resonance already included in a production amplitude must not be added a second time. In (a)--(c) both arrows show transfers to the target. In (d) \(q_2=k^\prime-\ell\) is the absorption momentum of the conjugate transition.}\label{fig:mapnew}
\end{figure}

The first-order correction from TPE is the interference of the one- and two-photon amplitudes. It is odd under reversal of the lepton charge. Its real and absorptive parts can be probed separately with unpolarized and spin-dependent observables. Figures~\ref{fig:mapnew} and~\ref{fig:scoresnew} distinguish the intermediate states from the data used to test them.

\emph{Notation.} Unless stated otherwise, $E_{np}$ is the invariant excitation energy above the neutron--proton threshold and $\theta$ the laboratory electron angle. IA, PW and FSI stand for the one-body impulse approximation, plane-wave continuum and final-state interaction. DBS denotes the dressed-bag-state model. The symbol $C^L_{22}$ is an elastic beam--target correlation, where $L$ refers to longitudinal lepton polarization, and $P_{\rm ch}$ is the normalized tensor coefficient of the charge response in breakup. The coefficient $c$ of the Born curvature and the coefficient $c_M$ of the mixed current are unrelated. Table~\ref{tab:notation} lists the symbols used most often.


\FloatBarrier
\begin{table}[htbp]
\centering\caption{Frequently used quantities. Definitions and the normalization of the currents are given in the text.}\label{tab:notation}
\small\begin{tabular}{@{}p{.29\linewidth}p{.65\linewidth}@{}}\toprule
Symbol & Meaning\\\midrule
$x=Q^2$, $x_0$ & Positive squared four-momentum transfer, reference $2\,\gev^2$.\\
$H_i$, $G_C,G_M,G_Q$ & Elastic helicity amplitudes, charge, magnetic and quadrupole form factors.\\
$D,E_i,f_i$ & Dipole, evolution and finite-transfer shape factors.\\
$c$, $c_M$ & Born curvature coefficient, Eq.~\eqref{eq:shapes}, and mixed magnetic amplitude coefficient, Eq.~\eqref{eq:joint}; unrelated.\\
$W,E_{np}$ & Invariant mass and excess energy above the $np$ threshold.\\
$R_{00,m},R_{T,m}$ & Charge and transverse responses for initial spin projection $m$.\\
$P_{\rm ch},P_{zz}$ & Tensor coefficient of the breakup charge response and target tensor polarization.\\
$C^L_{22}$ & Elastic correlation of electron helicity with target tensor polarization.\\
$\mathcal A_4,\mathcal A_5$ & Weighted charge asymmetries at four and five angles.\\\bottomrule
\end{tabular}
\end{table}

\section{Born Helicity Amplitudes and Nuclear Reference}
Two descriptions of the same three elastic form factors will be needed. The data fix the helicity amplitudes within a chosen functional form. A calculation with a specified nuclear interaction then identifies the matrix elements missing from the chosen current.

\subsection{Helicity amplitudes and elastic observables}

\begin{figure}[htbp]
\centering\includegraphics[width=.93\textwidth]{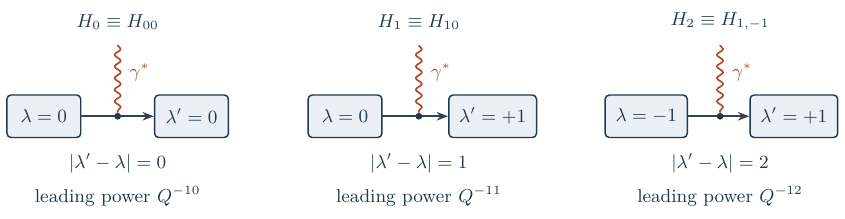}
\caption{Three independent light-front helicity amplitudes. The boxes give the incoming and outgoing helicities, not the spin orientation of a classical particle. Each unit of helicity change costs one additional power of $1/Q$ in the hard-scattering hierarchy; logarithms are not shown.}\label{fig:hel}
\end{figure}

Let \(p_d,p_d'\) be the initial and final deuteron four-momenta, \(M_d\) its mass and \(q=p_d'-p_d\) the four-momentum transfer. The notation is \(x=Q^2=-q^2>0\), \(Q=\sqrt{x}\) and \(\eta=x/(4M_d^2)\). Unless a unit conversion is written explicitly, \(\hbar=c_{\rm light}=1\) and the metric is \(\operatorname{diag}(1,-1,-1,-1)\). In a light-front frame with \(q^+=0\), the plus component is \(v^+=v^0+v^3\) for any four-vector \(v\). The dimensionless helicity matrix element is \(H_{\lambda'\lambda}=J^+_{\lambda'\lambda}/(2\bar P^+)\), where \(\bar P=(p_d+p_d')/2\) and \(J^+_{\lambda'\lambda}\) denotes the matrix element of the plus component of the electromagnetic current. The outgoing and incoming deuteron helicities are \(\lambda'\) and \(\lambda\), with values \(+1,0,-1\). \(H_{00},H_{10},H_{1,-1}\) are abbreviated by \(H_i\) for \(i=0,1,2\). The index \(i\) is the absolute change of the deuteron helicity: zero, one or two units, respectively (Fig.~\ref{fig:hel}).

\begin{figure}[htbp]
\centering\includegraphics[width=.93\textwidth]{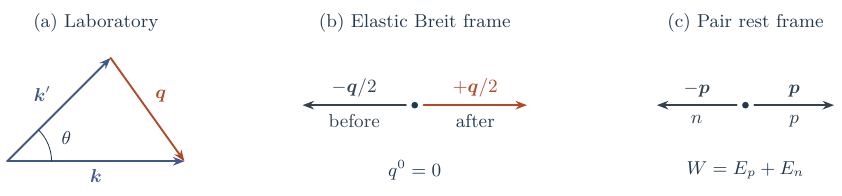}
\caption{Kinematics in three frames. The laboratory momentum triangle is $\boldsymbol k=\boldsymbol k\,{}\prime+\boldsymbol q$. In the elastic Breit frame the initial and final deuteron momenta are $\mp\boldsymbol q/2$. In the pair rest frame $W=E_p+E_n$, where $E_{p,n}=\sqrt{m_{p,n}^2+\boldsymbol p^2}$. The arrows describe momenta, not particle trajectories.}\label{fig:kin}
\end{figure}

The laboratory, Breit and pair rest frames serve different purposes (Fig.~\ref{fig:kin}). In the laboratory the target is initially at rest; if the incident and outgoing electron four-momenta are $k$ and $k'$ (energies $E,E'$) and $\theta$ is the laboratory electron angle, then $q=k-k'$ and $\omega=E-E'$ is the energy transfer. Neglecting the electron mass, $|\boldsymbol q|^2=Q^2+\omega^2$ and $Q^2=4EE'\sin^2(\theta/2)$. Squaring $p_d+q$ gives
\begin{equation}
 W^2=M_d^2+2M_d\omega-Q^2,
 \qquad \omega=\frac{W^2-M_d^2+Q^2}{2M_d}.
\end{equation}
For elastic scattering $W=M_d$ and $\omega=Q^2/(2M_d)$. For electrodisintegration $W=m_p+m_n+E_{np}$, with $m_p,m_n$ the nucleon masses. Thus a fixed $Q^2$ does not specify the energy transfer unless the final mass is also given. In the elastic Breit frame $q^0=0$ and the target momenta are opposite. The internal momentum $\boldsymbol p$ of the final pair is most conveniently defined in its rest frame, where the two nucleon momenta are opposite. The light-front helicities introduced above cannot be identified with the laboratory spin projections used below without a transformation of the spin states.

The three form factors express different aspects of a spin-one current: the charge distribution, the magnetic response and the quadrupole deformation. In an on-shell, parity- and time-reversal-invariant elastic vertex, current conservation and Lorentz covariance leave three independent scalar functions. Four light-front plus-current helicity matrix elements can be chosen before imposing the rotational angular condition; only three are independent for a covariant spin-one current. The choice in Fig.~\ref{fig:hel} is convenient because it classifies the amplitudes by the number of units of helicity transferred.

Let \(s_H=\sqrt{2\eta}\). In the helicity convention of Refs.~\refcite{helicity} and~\refcite{lf}, the charge, magnetic and quadrupole form factors \(G_C,G_M,G_Q\) are obtained from the three matrix elements by
\begin{equation}
 \frac{1+2\eta}{2}
 \begin{pmatrix}G_C\\G_M\\G_Q\end{pmatrix}
 =
 \begin{pmatrix}
 (3-2\eta)/6 & 4s_H/3 & (2\eta-1)/3\\
 1 & (2\eta-1)/s_H & -1\\
 -1/2 & 1/s_H & -(1+\eta)/(2\eta)
 \end{pmatrix}
 \begin{pmatrix}H_{00}\\H_{10}\\H_{1,-1}\end{pmatrix}.
 \label{eq:forms}
\end{equation}
Each row gives one real Born form factor. For instance, to obtain \(G_M\) one adds \(H_{00}\), \((2\eta-1)H_{10}/s_H\) and \(-H_{1,-1}\), then multiplies the sum by \(2/(1+2\eta)\). The form factors are dimensionless. At \(Q=0\) the normalization used for the elastic vertex is \((G_C,G_M,G_Q)=(1,1.714,25.83)\). The first entry is the charge in units of the proton charge. The second is the magnetic moment in units \(e/(2M_d)\), with \(e>0\) the magnitude of the electron charge. The third is \(M_d^2\) times the electric quadrupole moment in units of \(e\), expressed in natural units.

Equation~\eqref{eq:forms} is a change of basis in the three-dimensional space of independent elastic matrix elements: at nonzero $Q$ each helicity amplitude is a linear combination of the three form factors, and inverting this linear system gives Eq.~\eqref{eq:forms}. The factors $1/s_H$ and $1/\eta$ are kinematic. A regular static limit requires the helicity-flip amplitudes to have the corresponding zeros, so the formula is used at nonzero transfer rather than by setting $Q=0$ term by term.

The fourth light-front matrix element, $H_{11}$, is not an additional form factor. In the phases of Eq.~\eqref{eq:forms}, rotational covariance gives the angular condition
\[
 (1+2\eta)H_{11}+H_{1,-1}-2s_H H_{10}-H_{00}=0.
\]
Thus the three chosen helicity amplitudes form a complete set for a conserved covariant elastic current. A truncated microscopic light-front calculation, however, need not satisfy this condition automatically.

For a direct comparison with nuclear currents the inverse of Eq.~\eqref{eq:forms} is useful. Writing $\boldsymbol G=(G_C,G_M,G_Q)^{\mathsf T}$ and $\boldsymbol H=(H_{00},H_{10},H_{1,-1})^{\mathsf T}$, one obtains
\[
\boldsymbol H=\frac{1}{1+\eta}
 \begin{pmatrix}
 1-\eta & 2\eta & -2\eta(1+2\eta)/3\\
 s_H & s_H(\eta-1)/2 & s_H\eta/3\\
 \eta & -\eta & -\eta(3+2\eta)/3
 \end{pmatrix}\boldsymbol G.
\]
The determinant of the forward map is $2(s_H^2+2)/[s_H^3(s_H^2+1)]$, which is nonzero for $Q>0$. The inverse is regular at the origin: finite static form factors give $H_{00}\to G_C(0)$, $H_{10}=O(Q)$ and $H_{1,-1}=O(Q^2)$. These kinematic zeros are distinct from the suppression at large $Q$ used below. The angular condition and this inverse can also be obtained directly by contracting the covariant vertex of Eq.~\eqref{eq:elastic_extension} with light-front polarization vectors; Appendix~\ref{app:coefficients} gives a numerical example.

With the fine-structure constant \(\alpha=e^2/(4\pi)\) and the laboratory variables defined above, the two elastic Born structure functions are
\begin{align}
 A_{1\gamma}&=G_C^2+\frac{8}{9}\eta^2G_Q^2+\frac{2}{3}\eta G_M^2,\nonumber\\
 B_{1\gamma}&=\frac{4}{3}\eta(1+\eta)G_M^2 .
 \label{eq:rosen}
\end{align}
The one-photon differential cross section is \(\sigma_{\rm Mott} S\) per solid angle, with
\begin{equation}
 S=A_{1\gamma}+B_{1\gamma}\tan^2(\theta/2),\qquad
 \sigma_{\rm Mott}=\frac{\alpha^2\cos^2(\theta/2)}
 {4E^2\sin^4(\theta/2)}\frac{E'}{E}.
 \label{eq:mott}
\end{equation}
Here \(\sigma_{\rm Mott}\) is the recoil-corrected Mott cross section and \(S\) is the dimensionless reduced cross section. The second term in \(S\) makes backward measurements particularly sensitive to \(G_M\). The dimensionless recoil observables \(t_{2m}\) with \(m=0,1,2\) measure rank-two components of the outgoing deuteron polarization. Their expressions in terms of spin traces are given in Sec.~\ref{sec:diagram_main}. Together they constrain bilinear combinations of the same three form factors.

\subsection{Reference Born amplitude}\label{sec:refborn}
The elastic reference is meant to describe the measured amplitudes without committing to a deuteron wave function. The momentum transfer sets a resolution scale: in ordinary units the corresponding length is of order $\hbar c_{\rm light}/Q$, not a sharp boundary between nucleon and quark degrees of freedom. At sufficiently large $Q$, hard exclusive scattering suggests a six-valence-quark counting power and logarithmic QCD evolution. At the measured transfers the remaining shape must be determined phenomenologically. The three real Born amplitudes are therefore separated into a common nucleon-scale factor, a helicity-dependent evolution factor and a smooth finite-transfer factor:
\begin{align}
 H_i(x)&=D(x)E_i(x)f_i(x),\nonumber\\
 D(x)&=10^{-2}\left[\frac{G_D(x/4)}{G_D(x_0/4)}\right]^2,\qquad G_D(z)=\left(1+\frac{z}{d_D}\right)^{-2},\nonumber\\
 E_i(x)&=\left(\frac{Q_0}{Q}\right)^i
 \left(\frac{L}{L_0}\right)^{-\Gamma_i}
 \left(\frac{L_4L_0}{LL_{4,0}}\right)^{4+4\delta_N}.
 \label{eq:envelope}
\end{align}
Here $x_0=Q_0^2=2\,\gev^2$ is the reference transfer, $d_D=0.71\,\gev^2$, and $z$ is the squared transfer in a nucleon dipole. The common factor $D$ is a product of two identical reference dipoles, not a measured proton--neutron form-factor product. The argument $x/4$ corresponds to a momentum $Q/2$ for each nucleon, motivated by equal sharing in the reduced-form-factor picture. It is a reference scale in this phenomenological factorization, not a restriction on the loop momentum or on the physical breakup vertices. A dipole falls as $Q^{-4}$ and hence $D\propto Q^{-8}$. The hard counting rule for a six-valence-quark helicity-conserving amplitude gives $Q^{-10}$ up to logarithms: five hard gluon exchanges share momentum among six valence constituents in the leading hard-scattering picture.\cite{brodsky,ji} The factor $f_i$ supplies the remaining inverse power of $Q^2$. In the adopted helicity hierarchy, one and two units of helicity change cost one and two additional inverse powers of $Q$, motivated by transverse momentum or other helicity-changing effects relative to the leading collinear contribution. These are imposed asymptotic constraints, not a complete higher-twist derivation. The fixed factor $10^{-2}$ is only a normalization.

The counting powers reflect the sharing of a large momentum among valence constituents in the leading hard-scattering mechanism. They do not exclude softer configurations at finite $Q$. The logarithms have a different origin: the coupling runs with the momentum scale and the quark distribution amplitudes evolve.

The dimensionless factor $E_i$ accounts for helicity suppression and the running logarithms. Define $L=\ln(x/\Lambda^2)$, $L_4=\ln[x/(4\Lambda^2)]$, $L_0=L(x_0)$ and $L_{4,0}=L_4(x_0)$ with $\Lambda=0.2\,\gev$. The two scales arise because the six-quark amplitude is evaluated at $Q$, whereas the nucleon factors are evaluated at $Q/2$. The nucleon distribution-amplitude exponent is $\delta_N=2/27$ for three active flavors. The reduced one-loop exponents are
\[
 \boldsymbol\Gamma^{\rm JB}=(25/27,17/18,26/27),\qquad
 \boldsymbol\Gamma^{\rm loc}=(25/27,8/9,23/27).
\]
JB denotes the Young-projected Ji--Brodsky result; loc denotes the local no-derivative six-quark kernel. JB is adopted for the reference, and the local result serves as a control. The reduced powers combine the hard coupling powers with external-state evolution; they do not constitute the complete higher-twist evolution of helicity-flip operators. The derivation and the separate logarithm tests are given in Appendix~\ref{app:bornshapes}.

The logarithmic factors follow from one-loop renormalization-group (RG) evolution. The renormalization scale $\mu$ is auxiliary, unlike the measured $Q$: the physical amplitude does not depend on it when the hard coefficient and the renormalized matrix elements are combined consistently, whereas the separate factors evolve with anomalous dimensions, which in general form a mixing matrix. Consider eigencomponents $\Phi_a$ of the one-loop evolution kernel, which is of order $\alpha_s$, whereas the beta function starts at order $\alpha_s^2$:
\[
 \mu\frac{d\Phi_a}{d\mu}=-\frac{\alpha_s}{2\pi}\gamma_a^{(0)}\Phi_a,
 \qquad \mu\frac{d\alpha_s}{d\mu}=-\frac{\beta_0}{2\pi}\alpha_s^2,
 \qquad \frac{d\ln\Phi_a}{d\ln\alpha_s}=\frac{\gamma_a^{(0)}}{\beta_0}.
\]
Here $\mu$ is the renormalization scale, $\gamma_a^{(0)}$ the anomalous dimension of the eigencomponent in this convention and $\beta_0=11-2n_f/3$ with $n_f$ active quark flavors. At one loop, $\alpha_s(\mu)=4\pi/[\beta_0\ln(\mu^2/\Lambda^2)]$. Dividing the first differential equation by the second gives $d\Phi_a/\Phi_a=(\gamma_a^{(0)}/\beta_0)d\alpha_s/\alpha_s$. Integrating between $\mu_0$ and $\mu$ yields
\[
 \frac{\Phi_a(\mu)}{\Phi_a(\mu_0)}=
 \left[\frac{\alpha_s(\mu)}{\alpha_s(\mu_0)}\right]^{\gamma_a^{(0)}/\beta_0}
 =\left[\frac{\ln(\mu^2/\Lambda^2)}{\ln(\mu_0^2/\Lambda^2)}\right]^{-\gamma_a^{(0)}/\beta_0}.
\]
For the reduced deuteron amplitude, the adopted leading hard-scattering counting gives five hard coupling powers and two external distribution-amplitude factors, whereas two nucleon factors carry four hard powers and four nucleon distribution-amplitude factors in total. Thus, at a common scale the reduced exponent is $\Gamma_{\lambda'\lambda}=1+\delta^d_{|\lambda'|}+\delta^d_{|\lambda|}-4\delta_N$. With $\beta_0=9$ and the JB inputs $\delta^d_0=1/9$, $\delta^d_1=7/54$, this gives $1-8/27+2/9=25/27$, $1-8/27+1/9+7/54=17/18$ and $1-8/27+14/54=26/27$. Evaluating the nucleon factors at $Q/2$ rather than $Q$ changes their logarithms from $L$ to $L_4$; the ratio of the reduced factors at the two scales is $(L_4/L)^{4+4\delta_N}$, normalized at $x_0$. For the full six-quark amplitude the exponents add up to $\Gamma_{\lambda^\prime\lambda}+4+4\delta_N=5+\delta^d_{|\lambda^\prime|}+\delta^d_{|\lambda|}$. The factor $D$ has the powers of two nucleon form factors but not their asymptotic logarithms $L_4^{-(4+4\delta_N)}$. It is an empirical nucleon factor for the measured interval, and $E_i$ carries the logarithms of the reduced amplitude only. Appendix~\ref{app:bornshapes} gives the detailed conventions. This procedure motivates the logarithmic factors but does not establish the dominance of perturbative QCD throughout the fitted interval or determine the complete higher-twist evolution.

Once the counting and evolution factors are separated, a finite-transfer shape is still needed. A polynomial in $x$ itself would grow without bound and could spoil the desired asymptotic power. The dimensionless variable $w=(x-x_0)/(x+x_0)=\tanh[\ln(Q/Q_0)]$ is used instead. For positive $x$ it lies between $-1$ and $1$; the pivot $x_0$ maps to zero. Moreover,
\[
 1-w=\frac{2x_0}{x+x_0}\underset{x\to\infty}{\sim}\frac{2x_0}{x}.
\]
This normalized monopole supplies the missing $Q^{-2}$ in the reduced six-quark counting law. The specific monopole and the pivot are choices of interpolation, not a derivation of a physical pole or a radius.

The same distinction applies to the residual polynomial: its coefficients describe what is left after the known scale factors have been divided out. They are not separately identifiable nucleon or quark currents. After extracting $1-w$, a smooth residual function $g_i=H_i/[D E_i(1-w)]$ can be expanded locally about $w=0$. The bounded variable keeps a finite polynomial from introducing extra growing powers at large $Q$. Retaining values, slopes and one correlated curvature gives the reference $f_m$:
\begin{equation}
 f_{m,i}(x)=(1-w)(a_i+b_iw+cd_iw^2),\qquad K_i(x)=D(x)E_i(x)(1-w).
 \label{eq:shapes}
\end{equation}
The coefficients have the local interpretation $a_i=g_i(0)$, $b_i=g_i'(0)$ and $cd_i=g_i''(0)/2$, where primes here denote derivatives with respect to $w$ of the fitted shape. In particular $H_i(x_0)=10^{-2}a_i$, and $df_{m,i}/dw|_0=b_i-a_i$. The curvature is constrained rather than independently fitted in all three channels. Neither $a_i$ nor $b_i$ is a probability or a static radius. The seventh coefficient $c$ sets the curvature of the shape; it is distinct from the mixed magnetic coefficient $c_M$ introduced in Sec.~\ref{sec:thresholdmain}. All seven are dimensionless. The vector $\boldsymbol d$ is chosen so that the added term changes only the second $x$ derivative of $G_M$ at $x_0$, leaving the corresponding derivatives of $G_C$ and $G_Q$ unchanged. From Eq.~\eqref{eq:forms}, with $\eta_0=x_0/(4M_d^2)$,
\begin{equation}
 \boldsymbol n(\eta)=\bigl(2,(\eta-1)/s_H,-1\bigr)^{\mathsf T},\qquad
 \boldsymbol d=\frac{\boldsymbol n(\eta_0)}{\|\boldsymbol n(\eta_0)\|_2}.
 \label{eq:mag_direction}
\end{equation}
The superscript $\mathsf T$ denotes transpose and $\|\cdot\|_2$ Euclidean length. The linear map from helicities to form factors in Eq.~\eqref{eq:forms} will be denoted $\mathsf P(x)$. It maps $\boldsymbol n(\eta)$ to $(0,(1+\eta)/\eta,0)^{\mathsf T}$. At fixed $a_i,b_i$ the added helicity term is $\delta H_i=cK_i d_iw^2$. Since $w(x_0)=0$, $w'(x_0)=1/(2x_0)$ and $K_i(x_0)=10^{-2}$, both $\delta H_i$ and its first $x$ derivative vanish at $x_0$, while $\delta\boldsymbol H''(x_0)=cD(x_0)\boldsymbol d/(2x_0^2)$. Differentiating $\delta\boldsymbol G=\mathsf P(x)\delta\boldsymbol H$ twice therefore leaves only $\mathsf P(x_0)\delta\boldsymbol H''(x_0)$ at the pivot. This is why the additional curvature is purely magnetic there. The magnetic direction is motivated by the backward cross section near the magnetic minimum, which is particularly sensitive to spin and interaction currents; the fit tests this choice rather than assuming that all missing dynamics is magnetic. Away from this point the direction in form-factor space also depends on $E_i$ and $\eta$. At large $Q$ the parametrization behaves as $H_i\propto Q^{-10-i}$ up to logarithms, since $D\propto Q^{-8}$, $1-w\propto Q^{-2}$ and $E_i\propto Q^{-i}$; it is not intended for extrapolation to $Q=0$.

The magnetic direction follows from Eq.~\eqref{eq:forms} alone. Put $\delta\boldsymbol H=\boldsymbol n$, where $\boldsymbol H=(H_0,H_1,H_2)^{\mathsf T}$. For $\delta G_Q=0$ the last row gives $n_1/s_H=n_0/2+(1+\eta)n_2/(2\eta)$. Since $s_H^2=2\eta$, the middle term of the charge row is $\tfrac43 s_Hn_1=\tfrac43[\eta n_0+(1+\eta)n_2]$. The condition $\delta G_C=0$ then becomes $(1+2\eta)(n_0+2n_2)/2=0$, and with the overall scale $n_2=-1$ one recovers Eq.~\eqref{eq:mag_direction}. This fixes a direction in amplitude space, not a separate microscopic magnetic current. A worked example with numerical coefficients and the resulting form factors is given in Appendix~\ref{app:coefficients}.

\begin{figure}[htbp]
\centering\includegraphics[width=.94\textwidth]{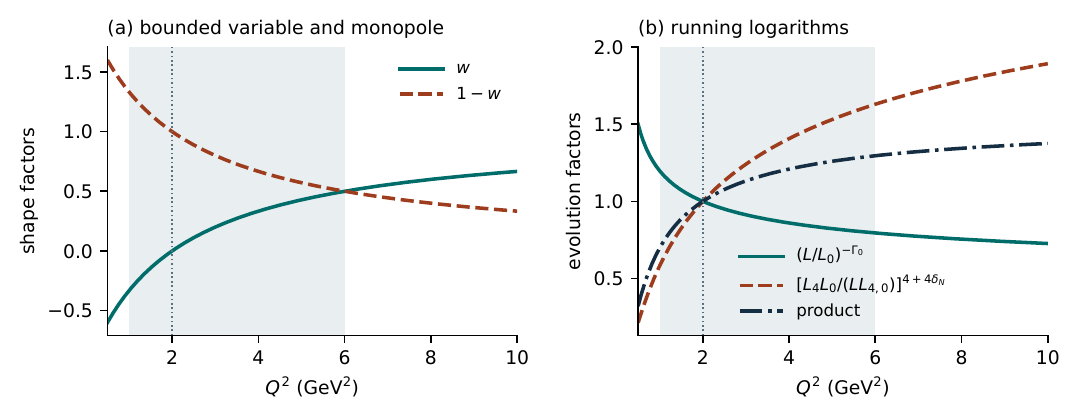}
\caption{Illustration of the reference Born factors, with $x_0=2\,\gev^2$, $\Lambda=0.2\,\gev$ and three active flavors. Left: bounded variable $w$ and normalized monopole $1-w$. Right: the first logarithmic factor $(L/L_0)^{-\Gamma_0}$, the two-scale factor $(L_4L_0/(LL_{4,0}))^{4+4\delta_N}$, and their product for $i=0$. The shaded interval is the fitted range, $1\le x\le6\,\gev^2$. All curves are evaluated from Eq.~\eqref{eq:envelope}.}\label{fig:bornfactors}
\end{figure}

The experimental sample contains 48 cross sections and 12 recoil tensor measurements at 52 distinct kinematics. Of these 60 observations, 34 come from Jefferson Lab (18 Hall A cross sections, and 4 cross sections and 12 recoil tensor moments from Hall C); the remaining ones are 9 NE4 cross sections from SLAC and 17 cross sections from the Saclay compilation.\cite{lf,abbott,alexa,suleiman,hallc,tensor,ne4,ne4note} A prediction $O_j^{\rm th}$ is compared with the measurement $O_j^{\rm exp}$ and assigned point error $\Delta O_j$ by
\begin{equation}
 \chi^2(\mathcal S)=\sum_{j\in\mathcal S}\left[\frac{O_j^{\rm th}-O_j^{\rm exp}}{\Delta O_j}\right]^2 .\label{eq:chi2_full}
\end{equation}
Here $\mathcal S$ is the selected sample. The sum is diagonal, that is, it contains no correlations between measurements. For the four Hall C cross sections the fractional errors of $A_{1\gamma}$ are used.\cite{hallc} With 53 nominal degrees of freedom the reference fit gives $\chi^2/\nu\simeq1.6$. Differences of a few units between shapes merit caution.

The effect of a common normalization was also tested. For cross section $j$ in group $g$ let $t_j$ and $y_j$ denote theory and measurement, and $s_j$ the point error after removal of the common component. Minimizing $\sum_j[(n_g t_j-y_j)/s_j]^2+(n_g-1)^2/\epsilon_g^2$ within that group gives
\[
 n_g-1=\frac{\sum_{j\in g}t_j(y_j-t_j)/s_j^2}
 {\epsilon_g^{-2}+\sum_{j\in g}t_j^2/s_j^2}.
\]
The target contributions $\epsilon_g=1.0\%$ for the 18 Hall A and $1.3\%$ for the four Hall C cross sections were taken as fully correlated within each experiment and independent between them.\cite{suleiman,hallc} The other choice is $s_j^2=(\Delta O_j)^2-(\epsilon_g y_j)^2$ there, with the other weights unchanged. Recoil ratios carry no cross-section scale. For $f_m$ the minimized sum including both penalties is 77.45 with the two logarithms and 123.60 without them. With the logarithms the fitted factors are $n_g=0.982$ for Hall A and $1.025$ for Hall C, so the two data sets favor shifts of opposite sign. In the diagonal fit the four Hall C cross sections contribute 24.3 of the total 83.9; three of them lie 2.6--2.8 assigned errors above the calculation. Fitting the scales and the shape to 53 measurements and freezing both gives 6.70 and 22.46 on the remaining seven. With the logarithms, the local exponents give 77.47 and $f_{mQ}$ gives 77.64. This partial treatment of correlations preserves the preference for the logarithms. The full experimental covariance is unavailable. Unless stated otherwise, the diagonal sums are used below.

There is a second solution without logarithms. On the full sample the two minima are 128.57 and 131.17 for diagonal errors, or 123.60 and 127.15 with the two normalization factors. The first gives the smaller total but the poorer tensor moments. The branch selected by the 53 measurements need not be the one selected by all 60. The seven omitted cross sections play no part in that choice.

The choice of the curvature and the test of the logarithms are two separate steps.

\emph{Step 1: the shape.} Both logarithmic factors are kept and only the shape is varied. The linear shape $f_\ell$ with six parameters, which tests whether curvature is needed at all, gives 91.28. One additional coefficient in the magnetic direction lowers the sum to $\chi^2_{60}=83.92$ for $f_m$ with JB (83.96 with the local exponents). The same coefficient in the charge direction gives 91.05, which is practically no improvement (Table~\ref{tab:profiless}). The magnetic form is therefore adopted. The forms $f_5$, $f_\ell$, $f_m$ and $f_{mQ}$ were compared in Ref.~\refcite{lf}. The charge direction is tested only here.

\emph{Step 2: the logarithms.} Both logarithms are omitted from the selected form and all seven coefficients are refitted. The sum increases to 128.57, and that for the seven withheld high-transfer points from 6.86 to 21.92. The logarithms are also preferred without curvature: for $f_\ell$ their omission raises the sum from 91.28 to 139.80.

\emph{How general is this result?} It holds for the linear and the magnetic-curvature forms, but not for an arbitrary curvature. If both logarithms are omitted, the charge curvature gives 81.64 on the 60 points and 7.27 on the seven withheld points (Table~\ref{tab:born_scores}), comparable with $f_m$. When data below 1 $\gev^2$ are added, this alternative becomes worse than $f_m$. A curvature in $H_{00}$ without logarithms, however, describes the samples extended to 0.8 and 0.7 $\gev^2$ at least as well as $f_m$ (Table~\ref{tab:lowq}). The logarithms are therefore not established independently of the shape. Nor are both logarithmic factors tested equally. If the exponents $\Gamma_i$ are set to zero and the two-scale factor is kept, the sum is 86.38; in the opposite case it is 134.16. Within this family the data thus favor mainly the change of scale from $Q$ to $Q/2$ between the six-quark amplitude and the nucleon factors. They do not resolve the individual exponents $25/27$, $17/18$ and $26/27$. The descriptions $f_m$ and $f_C$ also imply different form factors above 2.8 $\gev^2$, where the sample contains no backward or tensor data (Appendix~\ref{app:bornshapes}).

\emph{Other shapes.} A rational shape $f_5$ with nine nominal parameters and two scales close to their lower bounds gives 93.12. An exactly magnetic curvature $f_{mQ}$, whose direction follows $x$ so that the added term stays magnetic, gives 84.08. A helicity-conserving curvature $f_{00}$, which changes the three form factors together through the $H_{00}$ column of Eq.~\eqref{eq:forms}, gives 90.48. For $f_{00}$ the fit to the remaining 53 points has several local minima, which give 53.30, 40.90 and 6.40 on the seven withheld points in the order of increasing training sum (Appendix~\ref{sec:profiles}). The training data do not select among them reliably, so $f_{00}$ has no stable prediction at high transfer. An extra compact curvature changes 83.92 only to 83.90, worsens the high-transfer prediction to 10.93, and is not justified (Appendices~\ref{app:bornshapes} and~\ref{app:coefficients}).

The seven-parameter $f_m$ is retained as the elastic reference for the nuclear-current comparison. The overall sign of the fitted helicity amplitudes is fixed by continuity with the positive static charge. This convention must be kept when microscopic amplitudes are added.
\begin{table}[htbp]
\centering\caption{Composition of the common elastic reference sample ($1\le Q^2\le6\,\gev^2$). Each tensor component counts as a separate observation.}\label{tab:data}
\begin{tabular}{lrrr}\toprule
Source & Cross sections & Tensor moments & Total\\\midrule
Jefferson Lab, Hall A &18&0&18\\
Jefferson Lab, Hall C &4&12&16\\
SLAC NE4 &9&0&9\\
Saclay compilation &17&0&17\\\midrule
Total &48&12&60\\\bottomrule
\end{tabular}
\end{table}
The counts in Table~\ref{tab:data} refer only to the reference sample, not to the separate threshold-breakup measurements. The 12 tensor moments supply information on interference between form factors that is absent from a cross section alone.

\subsection{Nuclear impulse current}\label{sec:impulsemain}

The nuclear comparison uses charge-dependent Bonn (CD-Bonn), the reconstructed Moscow potential and the nucleon--nucleon (\(NN\)) sector of the dressed-bag-state model (DBS).\cite{bonn,moscow,dbs} Paris and the \(S,D\) projections of the covariant-spectator models WJC-1 and WJC-2 of Gross and Stadler are included for comparison.\cite{paris,wjc} (\(S\) and \(D\) denote orbital angular momenta 0 and 2.) The impulse approximation (IA) couples the electromagnetic current to one nucleon at a time. In the Breit frame the initial and final deuteron momenta are opposite and \(q^0=0\). The spectator nucleon has momentum \(-\boldsymbol p\), and the active nucleon has momenta \(\boldsymbol p\pm\boldsymbol q/2\), with \(\boldsymbol p\) integrated over. The boosted comparison uses on-shell nucleon energies, free-pair boosts, the momentum Jacobians and canonical Wigner spin rotations. Relativistic treatments of this type are discussed in Ref.~\refcite{relativistic}; the particular current and boost prescription used here is specified in Appendix~\ref{app:impulse}. The Dirac--Pauli charge and transverse currents are then projected onto the same three deuteron form factors, using the proton and neutron electromagnetic inputs of Refs.~\refcite{amt} and~\refcite{kelly}. In this calculation the norm of the DBS nucleon component is 0.95962.

The relativistic comparison changes the momenta at which the same rest-frame wave functions are sampled. The momentum Jacobian is necessary because the transformation changes the integration measure. Spin must also be transformed: two non-collinear rotationless boosts do not compose into a pure boost. Their residual rotation is the Wigner rotation, which acts on each nucleon spin before evaluating the Dirac--Pauli current. In particular the magnetic form factor involves spin and orbital matrix elements whose contributions may cancel near a minimum. Even a modest change of these matrix elements can then produce a large relative change in the backward cross section. The calculation compares the combined kinematic prescription with the static one; it does not isolate a unique numerical contribution from each boost factor.

The direction of the effect can be seen from the momenta alone. In the static formula the photon probes the wave function at relative momenta shifted by $Q/4$. In a moving deuteron the longitudinal part is divided by the Lorentz factor (Eq.~\eqref{eq:boostfull}), which is $\sqrt{1+\eta}\simeq1.2$ at $6\,\gev^2$. The wave function is therefore sampled at smaller relative momenta, where it is larger. This contraction alone makes the form factors fall more slowly and moves their zeros to larger transfer.

For a fixed transfer write $B=K_B G_M^2$, where $K_B=4\eta(1+\eta)/3$. The exact change is $\Delta B=K_B[2G_M\Delta G_M+(\Delta G_M)^2]$. For nonzero $G_M$, $\Delta B/B=2\Delta G_M/G_M+(\Delta G_M/G_M)^2$. The relative change can be large near the minimum, while the absolute linear derivative $2K_B G_M$ tends to zero. The quadratic term cannot be dropped there without checking the amplitude ratio. In the full reduced cross section the magnetic term is weighted by the scattering angle and added to the electric terms, so a large relative change in $B$ need not imply the same relative change in the cross section.

\begin{figure}[htbp]
\centering\includegraphics[width=.98\textwidth]{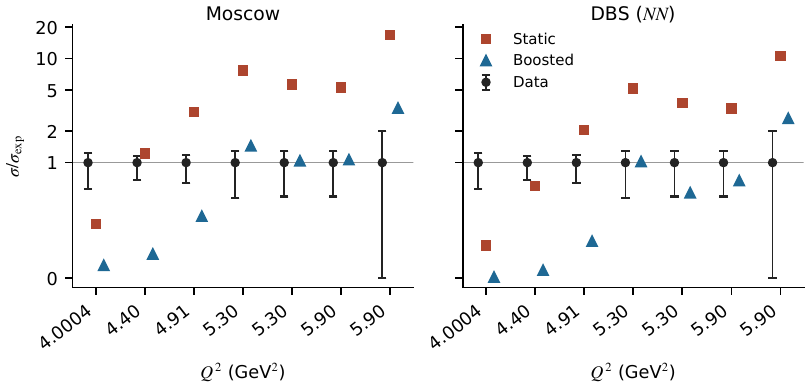}
\caption{Seven high-transfer elastic cross sections for Moscow and DBS. Results and errors are divided by the respective measured central values. Repeated \(Q^2\) values denote different laboratory angles.}
\label{fig:boost}
\end{figure}

Figure~\ref{fig:boost} shows the effect on the seven cross sections at the largest transfers. With the boosts the residual sums change from \(92.4\) to \(88.7\) for CD-Bonn, from \(1337.2\) to \(57.3\) for Moscow and from \(471.6\) to \(75.6\) for DBS. For Moscow and DBS, boosting \(G_M\) alone already gives 99.6 and 71.3, so the improvement is essentially magnetic.

This success does not extend to the full sample. On all 60 observations the boosted residual sums are 3339 for CD-Bonn, 2620 for Moscow and 3264 for DBS. The boost reduces the full-sample sum for Moscow (from 3334) but increases it for CD-Bonn (from 2828) and for the WJC-2 projection (from 706 to 1117; Table~\ref{tab:fullimpulse}). Agreement in the seven high-transfer cross sections thus does not establish a complete description of the elastic data, and interaction currents remain important. \appref{app:impulse} gives the current and checks for the six inputs. The full covariant spectator result also includes isoscalar currents and off-shell form factors.\cite{gross_isoscalar,gross_elastic}

\FloatBarrier
\section{Two-Photon Diagrams and Elastic Measurements}\label{sec:diagram_main}

The interference can be small in the spin sum and appreciable in a tensor moment. To trace this difference to the current, it is useful to separate diagrams according to which nucleon absorbs each photon.

Let \(\ell\) be the loop electron momentum; \(k\) and \(k'\) are the incident and outgoing electron momenta defined above. Bold symbols denote their three-vectors. In the Breit frame the photon three-momenta add to \(\boldsymbol q=\boldsymbol k-\boldsymbol k'\). The electron mass is neglected in the hard integrals.

The perturbative order of an amplitude should be distinguished from the nuclear mechanism used to calculate it. The Born term $T_{1\gamma}$ is of order $e^2$ and $T_{2\gamma}$ of order $e^4$. In the elastic reaction the interference $2\operatorname{Re}(T_{1\gamma}^*T_{2\gamma})$ is therefore of relative order $\alpha$. In type I both photons interact with the same nucleon; in type II they interact with different nucleons. These labels refer to photon attachments, not to exclusive intermediate hadronic states. In particular, the continuum cut discussed below is not a third diagram to be added to these two contributions.

In the diagrammatic convention both photon momenta are directed into the deuteron. In the unitarity product of Sec.~\ref{sec:cutmain} the second transition is conjugated, and its absorption momentum is minus the second transfer used here. The virtuality is the same in both conventions.
The type-II comparison starts with the equal-sharing approximation \(\boldsymbol q_1\simeq\boldsymbol q_2\simeq\boldsymbol q/2\) used for the hard photons in Ref.~\refcite{tpe}. In the full spatial equal-time kernel the photon energies are zero and the currents, nucleon form factors and overlap are evaluated with \(\boldsymbol q_1=\boldsymbol k-\boldsymbol\ell\) and \(\boldsymbol q_2=\boldsymbol\ell-\boldsymbol k'\). The three denominators give
\begin{align}
 \mathcal D={}&
 (|\boldsymbol k-\boldsymbol\ell|^2+\mu_\gamma^2)
 (|\boldsymbol\ell-\boldsymbol k'|^2+\mu_\gamma^2)
 \nonumber\\[-2pt]
 &{}\times(E_B^2-|\boldsymbol\ell|^2+i0),
 \label{eq:eprop}
\end{align}
where \(E_B\) is the Breit electron energy and \(\mu_\gamma=7.5\,\mev\) is an infrared regulator. The quoted diagram results use this value unless specified otherwise. The \(+i0\) specifies the pole prescription. The pole contribution is extracted analytically before the remaining integration, using
\[
 \frac{1}{z+i0}=\mathcal P\frac1z-i\pi\delta(z),\qquad z=E_B^2-|\boldsymbol\ell|^2,
\]
where $\mathcal P$ denotes the principal value and $\delta$ the Dirac delta distribution. This pole belongs to the equal-time spatial kernel and is not a substitute for the full covariant unitarity cut; likewise, $\mu_\gamma$ only regulates the spatial integral and is not a physical photon mass. Type I uses the nucleon two-photon input, and the separate \(\Delta\) estimate uses the magnetic \(N\Delta\) transition with finite width.\cite{tpe,nucleon,delta0,delta} The loop calculation and the soft-radiation matching are distinct parts of the cross-section correction.

With electron helicities \(h=\pm 1\), write
\begin{align}
 W_0&=\frac12\sum_h T_{1h}T_{1h}^\dagger,\nonumber\\
 W_1&=\frac12\sum_h(T_{2h}T_{1h}^\dagger+T_{1h}T_{2h}^\dagger),\qquad
 D_j=\Tr W_j .
 \label{eq:density}
\end{align}
The index \(h\) is twice the electron helicity in units of \(\hbar\). The \(3\times3\) matrices \(T_{1h}\) and \(T_{2h}\) are the one- and two-photon amplitudes, with final deuteron spin in the rows and initial spin in the columns. The dagger denotes Hermitian conjugation and \(\Tr\) is the spin trace. The matrix \(W_0\) is the unnormalized outgoing density at Born level, \(W_1\) its interference change, and \(j=0,1\) picks out those orders. In the right-handed Breit axes \(\hat{\boldsymbol z}\parallel\boldsymbol q\), \(\hat{\boldsymbol y}\parallel\boldsymbol k\times\boldsymbol k'\) and \(\hat{\boldsymbol x}=\hat{\boldsymbol y}\times\hat{\boldsymbol z}\), let \(S_{x,y,z}\) be the spin-one matrices, \(S_z=\operatorname{diag}(1,0,-1)\), and \(S_+=S_x+iS_y\). The normalized spin tensors used for recoil are
\begin{equation}
 \tau_{20}=(3S_z^2-2\mathbf{1})/\sqrt{2},\qquad
 \tau_{21}=-\tfrac{\sqrt3}{2}(S_+S_z+S_zS_+),\qquad
 \tau_{22}=\tfrac{\sqrt3}{2}S_+^2 .
 \label{eq:tensorops}
\end{equation}
Here \(\mathbf{1}\) is the spin identity. With \(N_j=\operatorname{Re}\Tr(W_j\tau_{2m})\) and \(D_j\) from Eq.~\eqref{eq:density}, expansion of the ratio gives
\begin{equation}
 t_{2m}^{(0)}=\frac{N_0}{D_0},\qquad
 \delta t_{2m}=\frac{N_1-t_{2m}^{(0)}D_1}{D_0},\qquad
 \frac{\delta(d\sigma/d\Omega)}{(d\sigma/d\Omega)_{1\gamma}}=\frac{D_1}{D_0}.
 \label{eq:interference}
\end{equation}
To see the origin of the subtraction in the second expression, write the recoil ratio as $(N_0+N_1)/(D_0+D_1)$ and expand the inverse denominator as $D_0^{-1}(1-D_1/D_0)$ through first order. The $N_1$ term changes the polarized numerator, and the $D_1$ term changes its normalization. The same approximation drops $T_{2h}T_{2h}^\dagger$ from the density. It must be used with care when the two-photon amplitude is not small compared with the Born amplitude. All three recoil moments use both terms, with the same two-photon matrix as the cross section. The sum labeled full below is \(I+II+\Delta\), with the full spatial term for II. The size of the amplitude is quantified by \(\rho=\|T_{2,\perp}\|/\|T_1\|\), where \(T_{2,\perp}\) is the correction after removing its projection along the unobservable phase \(iT_1\). The norm of a pair of helicity matrices \(U=(U_+,U_-)\) is \(\|U\|^2=\sum_h\Tr(U_h^\dagger U_h)\).

The photon mass was varied in the spatial integral alone, with the CD-Bonn $S,D$ waves, the full equal-time numerator and the fitted Born coefficients kept fixed. Four values, $\mu_\gamma=5,7.5,10,15\,\mev$, are compared for two backward cross sections at $Q^2=1.61$ and $1.74\,\gev^2$ ($175.15^\circ$), the $5.30\,\gev^2$ cross section at $37.18^\circ$ and three recoil moments at $1.009\,\gev^2$ and $29.8^\circ$, which makes four kinematic settings. For these six measurements the diagonal sums with Born and type II are 3.868, 3.856, 3.844 and 3.820, respectively. The Born value is 3.871.

The largest change occurs near the magnetic minimum at $1.74\,\gev^2$. From 5 to 15 MeV the real and imaginary parts of the type-II matrix have Frobenius norms, in units of the Born norm, falling from 0.1614 to 0.1581 and from 0.0581 to 0.0398, respectively. The latter is sensitive to soft momenta at the electron pole. After removal of the common phase, that is, of the part parallel to the Born matrix, the imaginary norm still falls from 0.0347 to 0.0227. Only the real interference contributes to the cross section at this order. Its relative correction falls from $25.11\%$ to $24.60\%$, a shift of $0.020$ times the experimental uncertainty. At the recoil setting $t_{21}$ changes most, by $-1.10\times10^{-4}$, or $0.0013$ of its experimental uncertainty. The integration error of these differences is negligible (Appendix~\ref{app:numacc}). These small changes in the measured projections do not imply infrared independence of the spatial amplitude. Matching to soft radiation is still required.

\begin{figure}[htbp]
\centering\includegraphics[width=.98\textwidth]{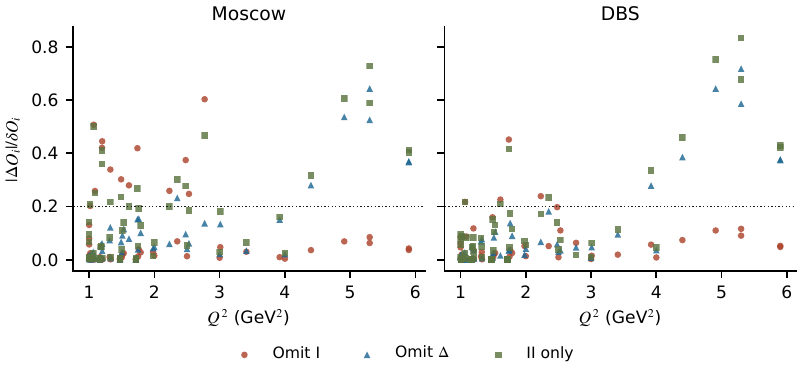}
\caption{Changes of individual cross sections and tensor observables relative to their experimental errors when a term of the diagram calculation is removed. The dotted line marks the 0.2-error comparison level used in the text.}
\label{fig:elastic_off}
\end{figure}

To quantify the effect of an omitted contribution, let \(d_i=(O_i^{\rm reduced}-O_i^{\rm full})/\delta O_i\), where \(\delta O_i\) is the error on the measured quantity. The weights and angle of each observation are kept in this test. With the full-sample Born-only parameters fixed, omitting \(I\) or \(\Delta\) changes individual predictions by up to \(0.60\) or \(0.72\) times their experimental errors across the three inputs (Table~\ref{tab:elastic_off}). For Moscow and DBS, using type II alone changes 18 and 11 points, respectively, by more than 0.2 of their errors (Fig.~\ref{fig:elastic_off}). For Moscow, freezing the type-II numerator changes predictions by up to 1.38 errors and gives \(\chi^2=97.82\), compared with 89.62 for full spatial integration.

\begin{table}[htbp]
\tbl{Diagonal residual sum for the 60 elastic observations at fixed $f_m$ coefficients. Parentheses give the largest $|d_i|$ relative to the full diagram set.\label{tab:elastic_off}}{\begin{tabular}{lrrrr}\toprule
Input & Full & $-I$ & $-\Delta$ & II only\\\midrule
CD-Bonn & 86.16 & 88.73 (0.56) & 86.10 (0.31) & 88.46 (0.55)\\
Moscow & 89.62 & 91.39 (0.60) & 85.15 (0.64) & 86.65 (0.73)\\
DBS & 91.39 & 89.49 (0.45) & 86.54 (0.72) & 85.15 (0.83)\\
\bottomrule\end{tabular}}
\end{table}

\emph{Refitted coefficients.} When the Born coefficients are refitted with type II alone, the lowest residual sums are 82.65 for DBS and 82.66 for Moscow. The corresponding sums for the withheld NE4 points are 24.40 and 23.95, and those for the high-transfer points 7.18 and 7.28, compared with 23.45 and 6.86 for Born. For Moscow, adding \(\Delta\) to \(I+II\) changes the refitted full sum from 83.29 to 84.67 and the NE4 sum from 22.34 to 17.64. A refit thus absorbs much of the correction into the Born coefficients. The comparison at fixed coefficients, in contrast, shows the actual size of the individual diagrams, and for this reason type I and \(\Delta\) are retained below.

\emph{Is the interference approximation sufficient?} With the refitted coefficients the phase-projected norm of the full diagram amplitude reaches 0.34 of the Born norm for Moscow, at $Q^2=5.90\,\gev^2$ and $45.7^\circ$. For DBS the maximum, 0.29, occurs near the magnetic minimum, at $1.98\,\gev^2$. To test Eq.~\eqref{eq:interference} the quadratic term $T_{2,\perp h}T_{2,\perp h}^\dagger$ of the same amplitude was added to the spin density, without expanding the ratios, and the Born coefficients were refitted. For Moscow the full, NE4 and high-transfer sums change from 84.67, 17.64 and 13.48 to 84.21, 18.41 and 11.96. For DBS they change from 84.78, 17.69 and 12.73 to 84.25, 18.39 and 11.75. If the coefficients are instead held at the reference $f_m$ values, the largest norm is 0.355, at the same Moscow point. The quadratic term then reaches $0.355^2=12.6\%$ of the Born cross section, but at most 0.37 of the experimental error. The approximation is thus adequate for the present comparison, although not for data of much higher precision. Other contributions of order $e^8$ in the squared amplitude, such as the interference of one- and three-photon exchange, are not included in this estimate.

\FloatBarrier
\section{Threshold Electrodisintegration}\label{sec:thresholdmain}

At backward angles near threshold the magnetic response is especially sensitive to destructive interference between the \(S\) and \(D\) components of the deuteron. A small impulse matrix element can make a normally weak transition important.

A small relative energy of the outgoing pair favors low orbital angular momenta because of the centrifugal barrier. In the isospin description, exchange of the two nucleons gives the orbital, spin and isospin factors $(-1)^L$, $(-1)^{S_{np}+1}$ and $(-1)^{T+1}$, respectively. The generalized Pauli principle requires $(-1)^{L+S_{np}+T}=-1$. Thus the positive-parity $J=1$, $T=0$ bound state has the allowed nucleonic $^3S_1$ and $^3D_1$ components. The continuum is not restricted to the bound-state quantum numbers: $^1S_0$ has $T=1$, while, for example, $^3P_0$ has $T=1$ and is allowed in the outgoing pair. The virtual photon transfers angular momentum and may change the parity and isospin of the final hadronic state according to its multipole.

Near \(\theta=180^\circ\) the leading threshold transition is the isovector magnetic dipole (\(M1\)) transition from the deuteron to \({}^1S_0\). In the notation \({}^{2S_{np}+1}L_J\), \(S_{np}\) is the total spin of the pair, \(L\) its orbital angular momentum (\(S,P,D,F\) for \(0,1,2,3\)) and \(J\) the total angular momentum. Thus the final \({}^1S_0\) has \(S_{np}=L=J=0\), whereas the deuteron is predominantly a spin-triplet \(S\) wave with an admixed \(D\) wave. The isovector magnetic current connects the isospin-zero deuteron to the isospin-one singlet pair. Let \(r\) be the internucleon distance, \(p\) the relative momentum in the final pair rest frame, and \(q=|\boldsymbol q|\) the photon three-momentum magnitude in the frame of the matrix element. The deuteron radial waves are \(u_d(r),w_d(r)\), the singlet continuum wave \(u_p(r)\) is normalized to \(\delta(p-p')\), and \(j_\ell\) is a spherical Bessel function of order \(\ell\). The moments \(\mu_p,\mu_n\) are in nuclear magnetons \(e/(2m_p)\). In the Pauli limit the reduced one-body magnetic matrix element is

\begin{equation}
 \Mone^{\rm IA}(p,q)=(\mu_p-\mu_n)\int_0^\infty dr\,u_p(r)
 \left[j_0(qr/2)u_d(r)-\frac{j_2(qr/2)}{\sqrt{2}}w_d(r)\right].
 \label{eq:birth}
\end{equation}
In Eq.~\eqref{eq:birth} the spherical Bessel functions describe the spatial phase of the photon at either nucleon. Their appearance can be understood by expanding the plane wave $\exp(i\boldsymbol q\cdot\boldsymbol r/2)$ in multipoles. The singlet and triplet spin wave functions select the difference of the proton and neutron magnetic moments, so the transition probes the isovector magnetic current. The two terms in the radial integral are amplitudes: their signs and relative size matter before squaring. The $S$- and $D$-wave terms have opposite signs. At small transfer the first dominates, but it falls faster, and at a certain transfer the two cancel. Near and above this point the one-body amplitude is small, and the exchange currents become decisive. For this reason backward breakup near threshold is a classical testing ground for exchange currents. At finite momentum the relativistic current is used rather than this Pauli-limit expression.

The calculation uses the transverse Dirac--Pauli current, a Breit contraction and canonical spin rotations. Two pion-exchange terms are added: the seagull (contact) term, in which the photon couples at a pion--nucleon vertex, and the pion-in-flight term, in which it couples to the exchanged charged pion. Both use a regulated static pion propagator with \(f_{\pi NN}^2/(4\pi)=0.075\) and \(\Lambda_\pi/m_\pi\simeq6.09\) (5.05 for DBS; exact values in Appendix~\ref{app:threshold}), where \(f_{\pi NN}\) is the pion--nucleon coupling, \(m_\pi\) the pion mass and \(\Lambda_\pi\) the cutoff. The \(N\Delta\) term, with \(\Delta\) the \(\Delta(1232)\) resonance, uses an energy-dependent free closed-channel propagator and the magnetic transition form factor of the 2007 Mainz unitary isobar model (MAID2007).\cite{schiavilla,dbs,maid} The extra final-state interactions are added to the free response by replacing the corresponding free partial waves, with the same continuum normalization. Most higher waves use the reconstructed Moscow interaction. In this threshold-bin calculation the pion and resonance transition operators are retained only in the singlet. A separate extension of the static pion exchange current to higher partial waves is given in Sec.~\ref{sec:pionhigher}.

\begin{figure}[htbp]
\centering\includegraphics[width=.93\textwidth]{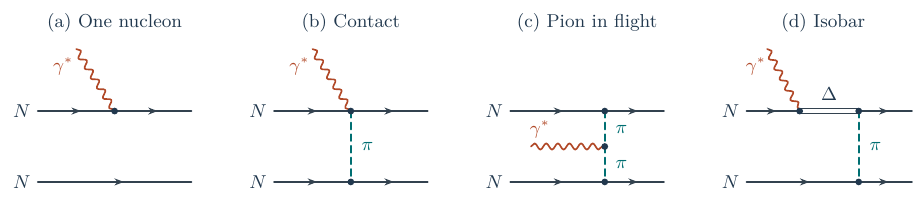}
\caption{Topologies of representative electromagnetic nuclear currents: one-nucleon coupling, pion contact coupling, coupling to the exchanged pion, and a resonance transition. Solid lines denote nucleons ($N$), dashed lines pions ($\pi$), wavy lines the virtual photon, and the double line the $\Delta$ resonance. Crossed and exchanged partners are implicit. The separate two-body charge operator is discussed in Sec.~\ref{sec:polmain}.}\label{fig:curr}
\end{figure}

With \(W=m_p+m_n+E_{np}\), the kinematic Jacobian is \(\left|dE'/dE_{np}\right|=W/[M_d+2E\sin^2(\theta/2)]\) for incident and final electron energies \(E,E'\). At \(180^\circ\) only the transverse contribution to the electron cross section survives in the massless-electron limit. With \(\omega=E-E'\) the transferred energy and \(q=|\boldsymbol q|\) now evaluated in the laboratory, the bin-averaged cross section in terms of the transverse response \(R_T\) is
\begin{equation}
 \overline{\sigma}=\frac{1}{10\,\mev}
     \int_{0}^{10\,\mev} dE_{np}\,
     \frac{\alpha^2}{4E^2}\frac{W}{M_d+2E}\,R_T(q,\omega).
 \label{eq:slacavg}
\end{equation}
The response \(R_T(q,\omega)\) is the spin-averaged sum over photon polarizations perpendicular to \(\boldsymbol q\), folded with the final-state phase space. Its normalization is given in \appref{app:threshold}. The bin average \(\overline{\sigma}\) is a cross section per unit solid angle and per unit \(E_{np}\). The comparison uses the eight digitized SLAC rates of Refs.~\refcite{slac} and~\refcite{slacnote} in \(\mathrm{fb}/(\mathrm{sr}\,\mev)\). Each beam energy and laboratory angle also defines an elastic reference transfer \(Q_{\rm el}^2\) computed with a final deuteron of mass \(M_d\). The actual breakup transfer inside a bin depends on \(W\).

The diagonal residual sum is \(X=\sum_{j=1}^{8}[(\overline{\sigma}_j-\overline{\sigma}^{\rm exp}_j)/s_j]^2\). Here \(j\) labels the bin, \(\overline{\sigma}^{\rm exp}_j\) is its measured average and \(s_j\) is the digitized upper error for a prediction above the measured central value, or the lower error for a prediction below it.\cite{slacnote} This choice makes \(X\) a piecewise function of the model parameters; with digitized errors and eight bins it is a figure of merit rather than a \(\chi^2\) with a known distribution. The current terms are added as amplitudes before the transverse strength is taken.

Exchange currents arise because the electromagnetic field can couple to the interaction as well as to an individual nucleon. For a charged exchanged pion the pion-in-flight and contact vertices represent distinct couplings of the same pion dynamics; the $N\Delta$ term represents an intermediate baryon excitation. Their contributions must be combined coherently. For example, for two currents $M_a,M_b$ the response contains $|M_a|^2+|M_b|^2+2\operatorname{Re}(M_a^*M_b)$; a small net correction does not imply that the individual terms are small. In DBS a compact dressed dibaryon sector is coupled to the nucleon pair, so the current may also connect the two sectors rather than act only within the nucleon subspace.

In DBS, the mixed terms connect the nucleon sector \(P\) with the dressed dibaryon sector \(Q\). The two independent magnetic matrix elements are the transitions \(P_s\leftarrow Q_t\) and \(Q_s\leftarrow P_t\), where \(s,t\) mark singlet and triplet. Each is normalized on the constructive branch of thermal capture, raising the conventional result 301.08 mb to \(334.2\) mb at zero energy.\cite{capture} Part of this difference is the 4\% norm of the compact sector that is missing in the nucleon component (Appendix~\ref{app:threshold}), so the calibration may assign too much strength to the mixed transitions. At finite momentum each vertex includes its radial overlap and the common compact orbital factor. With the capture-normalized amplitudes \(M_1,M_2\) the singlet current is
\begin{equation}
 M=M_{\rm IA}+M_\pi+M_\Delta+c_M M_1+(1-c_M)M_2.
 \label{eq:joint}
\end{equation}
The conventional current consists of \(M_{\rm IA}\) (one body), \(M_\pi\) (pion exchange) and \(M_\Delta\) (the resonance). The real, dimensionless coefficient \(c_M\) distributes the extra magnetic amplitude between the two normalized transitions; since these are equal at the thermal point, the weights \(c_M\) and \(1-c_M\) preserve the thermal calibration. These are signed amplitude coefficients, not probabilities; in particular, the fit is not restricted to \(0\leq c_M\leq1\). The fit to the eight SLAC rates gives \(c_M\simeq3.25\) and lowers \(X\) from 255.75 to 26.92. The leave-one-out sum, in which each bin is predicted with \(c_M\) calibrated on the other seven, is 70.20, of which 47.02 comes from the lowest bin, and no single value of \(c_M\) fits all eight individual error intervals.

This improvement has to be read together with the size of the coefficient. With \(c_M\simeq3.25\) the weights of the two mixed transitions are \(+3.25\) and \(-2.25\), so the fit relies on strong destructive interference of two large amplitudes. The sum of their norms exceeds the norm of their sum by factors of 8.9 to 58 in seven bins, and by 152 at \(Q^2_{\rm el}=2.53\,\gev^2\), where the mixed sum is close to a zero (Appendix~\ref{app:threshold}).

The improvement itself does not require a finely adjusted \(c_M\): a change by \(\pm10\%\) raises \(X\) from 26.9 to 33 and 34, and \(X\) stays below the conventional 255.75 for \(1.51<c_M<4.76\). The calibration, however, is not stable. The lower and upper four bins prefer \(c_M=3.95\) and 2.63, and each subset predicts the other with \(X\simeq59\) and 49 (Table~\ref{tab:transfer}). Imposing equal reduced couplings of the same sign before the fit gives \(X=883\), and equal couplings of opposite sign give \(X\simeq1.3\times10^6\).

The reduction of \(X\) is therefore a statement about a strongly interfering coherent sum and is not evidence for a dibaryon component. The thermal constraint fixes one linear combination of the two mixed transitions. The breakup data do not determine the other, and independent electromagnetic information is required to fix their relative strength.

The origin of the large coefficient becomes visible if the mixed current is written as
\begin{equation}
 c_MM_1+(1-c_M)M_2=M_++\left(c_M-\tfrac12\right)M_-,\qquad M_+=\tfrac12(M_1+M_2),\quad M_-=M_1-M_2.
 \label{eq:mixpm}
\end{equation}
The thermal normalization fixes $M_+$, and $M_-$ vanishes at the thermal point by construction. In the SLAC bins $M_1$ and $M_2$ are nearly parallel, and $M_+$ is opposite in sign to the conventional amplitude and, up to $Q^2_{\rm el}=2.23\,\gev^2$, larger in magnitude (Table~\ref{tab:mixdecomp}). It must therefore be reduced, and at a fixed compact width only the small difference $M_-$ can do so, with a large weight.

This suggests testing the width $b$ of the common compact factor $F_b$ in Eq.~\eqref{eq:mixfull} instead of $c_M$. The reduced couplings are taken equal and of the same sign ($c_M=0.512$), the thermal normalization is kept, and only $b$ is fitted. With the adopted $b=0.467$ fm this choice gives $X=883$; the fit gives $b=0.575$ fm and $X=8.44$, compared with 26.92 for the one-parameter fit of $c_M$. The leave-one-out sum is 11.0 instead of 70.2, and no cancellation between the two mixed transitions is needed, although the interference with the conventional amplitude remains destructive. This variant has limitations. The width was varied after the comparison with the data, it differs from the value used for the other compact terms in this paper, and it may absorb other missing contributions. It is not evidence for a dibaryon component. The reference calculation uses $b=0.467$ fm and $c_M\simeq3.25$. The low-mass singlet cut for the wider Gaussian and for a quark form factor is reevaluated in Appendix~\ref{app:joint}, with common high-mass contributions.

Published work on the electromagnetic current of the DBS model contains two other momentum dependences.\cite{dbs06} With $z=5b^2q_B^2/[24(\hbar c_{\rm light})^2]$, the diagonal six-quark term has the factor $F_q e^{-z}$, where $F_q=1/(1+Q^2/\Lambda_q^2)$ is a constituent-quark form factor with a suggested scale of about 1 GeV. The isoscalar nucleon--dibaryon transition has the factor $z e^{-z}$, which vanishes at zero momentum. Both are used only as trial shapes. With $b=0.467$ fm, $c_M=0.512$ and $\Lambda_q=1$ GeV held fixed, $F_q e^{-z}$ gives $X=8.10$. The factor $z e^{-z}$ with one free strength gives $X=2.97$ and a leave-one-out sum of 3.7 if the radial overlaps of Eq.~\eqref{eq:mixfull} are kept, but 16.9 and 31.2 with the overlap of Ref.~\refcite{dbs06}. In both cases the thermal normalization is lost. These shapes were chosen after comparison with the same eight bins. A quark-model estimate of the isovector transition (Appendix~\ref{app:threshold}) gives amplitudes with the sign required by the data, but their sum does not describe the rates. The value of $X$ is very sensitive to the oscillator widths; with the widths of the strong model used here and $\Lambda_q=1$ GeV it is 245--338, no better than the conventional current. The calculation with $X=26.92$ is therefore kept as the reference, and the other shapes are treated as hypotheses.

\begin{figure}[htbp]
\centering\includegraphics[width=.93\textwidth]{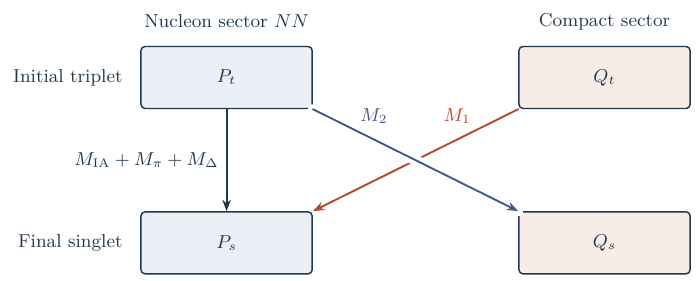}
\caption{Two-sector representation of the mixed magnetic current. The subscripts $t,s$ denote the initial triplet and final singlet sectors. $M_1$ and $M_2$ connect different sectors, whereas the conventional current connects nucleon sectors. The diagram denotes matrix elements, not measured probabilities.}\label{fig:dbs}
\end{figure}
At the thermal point, where $M_1=M_2=M_{\rm th}$, the mixed contribution is $c_M M_{\rm th}+(1-c_M)M_{\rm th}=M_{\rm th}$. At finite momentum the two overlaps need not be equal, so the same contribution is $M_2+c_M(M_1-M_2)$. The observed strength depends on interference with the conventional current. In particular, the fit constrains a squared coherent sum, not a probability of the dibaryon sector. Figure~\ref{fig:thr_off} shows the absolute cross sections rather than only the residual sums.

The tests in Appendix~\ref{app:thresholdswitch}, in which individual currents are omitted, are made at fixed mixed-current coefficients. Removing both pion and isobar terms changes the mixed-model residual sum from 26.92 to 27.00, but changes one bin by 4.37 assigned errors. The small change in the summed residuals is therefore not a reason to neglect those terms in the transition amplitude.

\begin{figure}[htbp]
\centering\includegraphics[width=.98\textwidth]{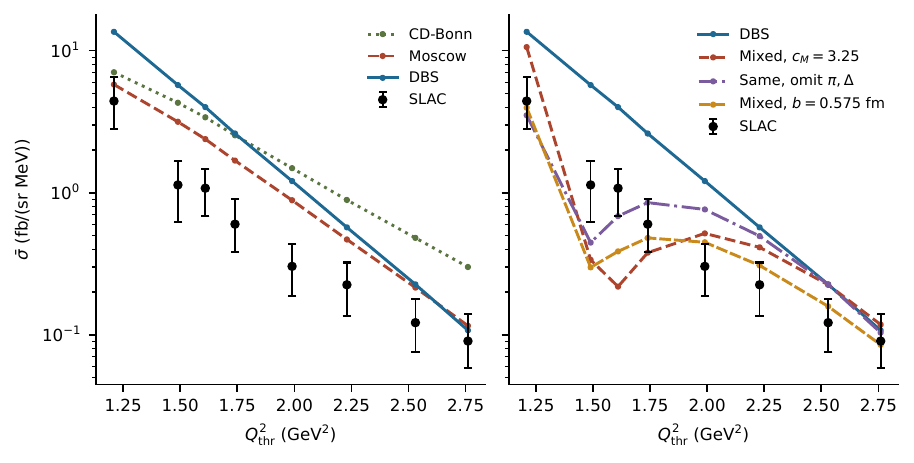}
\caption{Absolute SLAC bin rates with digitized errors. Left, the three conventional currents. Right, DBS with the two mixed transitions and with both pion and resonance terms removed at fixed mixed-current coefficients. The fourth curve is the variant with equal reduced couplings and $b=0.575$ fm; it was obtained by rescaling the bin-integrated amplitudes; direct integration gives the same rates within the line width.}
\label{fig:thr_off}
\end{figure}

\FloatBarrier
\section{Physical Cuts and the Absorptive Spin Amplitude}\label{sec:cutmain}

Opening a physical intermediate state adds an absorptive part to the elastic amplitude. Unitarity expresses it through one-photon transitions into real intermediate states.

No off-shell continuation of the elastic form factors to a breakup state is needed. To make the distinction explicit, write $P=p_d$, $P'=p_d'$ and let $X$ denote a physical hadronic state of four-momentum $P_X$. For external spin projections $m,m'$, define
\[
 J^\mu_{Xm}(P,q_1)=\langle X|\hat J^\mu(0)|d(P,m)\rangle,
 \qquad P_X=P+q_1=P'+q_2,
\]
where $\hat J^\mu$ is the electromagnetic current operator with the elementary charge factored out. For an elastic intermediate deuteron $X=d$ this is the bound-to-bound matrix element determined by three elastic form factors; for $X=np$ it is a bound-to-continuum matrix element and depends on additional variables of the pair. Hermiticity of the current relates the reverse transition to the complex conjugate of the forward matrix element. It does not relate the numerical breakup matrix element to an elastic form factor.

Unitarity expresses conservation of the total probability, not of the probability within the elastic channel alone. Let the scattering operator be $\mathsf S=1+i\mathsf T$, with momentum-conserving delta functions understood. The condition $\mathsf S^\dagger\mathsf S=1$ gives $(1-i\mathsf T^\dagger)(1+i\mathsf T)=1+i(\mathsf T-\mathsf T^\dagger)+\mathsf T^\dagger\mathsf T=1$. Hence $\mathsf T-\mathsf T^\dagger=i\mathsf T^\dagger\mathsf T$. Inserting a complete set of intermediate states in the product on the right and keeping two factors of order $e^2$, one obtains between external states $i,f$ at order $e^4$
\begin{equation*}
 \operatorname{Abs}T_{2\gamma;fi}\equiv
 \frac{T_{2\gamma;fi}-T_{2\gamma;if}^*}{2i}
 =\frac12\sum_X\int d\Phi_{eX}\,
 T_{1\gamma;Xf}^* T_{1\gamma;Xi}.
\end{equation*}
In the amplitude subscripts $X$ stands for the complete intermediate electron--hadron state. The sum includes all its spin labels, and $d\Phi_{eX}$ is its invariant phase-space measure. The absorptive part of an off-diagonal matrix is defined by this relation (or the corresponding discontinuity); it need not be its elementwise imaginary part.

For $f=i$, the left-hand side is the usual imaginary part and the right-hand side contains squared amplitudes. For different external states it contains $T_{if}^*$ rather than $T_{fi}^*$, and the product is an interference between different transitions. This distinction is essential for spin correlations and for the two photon virtualities.

For the intermediate electron of four-momentum $\ell$, choose $q_1=k-\ell$, $q_2=k'-\ell$, with $Q_i^2=-q_i^2$ ($i=1,2$). Thus $q=k-k'=q_1-q_2$. Both photon momenta point toward the intermediate hadronic state, so $q_2$ is opposite to the orientation of the second photon in the loop of Eq.~\eqref{eq:eprop}. At total invariant energy $\sqrt{s}$, where $s=(k+P)^2$, the intermediate electron momentum has magnitude $\ell_*=(s-W^2)/(2\sqrt{s})$ in the electron--hadron center of momentum, with $W^2=P_X^2$. In the massless-electron approximation the two-body measure is $d\Phi_2(e,X_W)=\ell_*d\Omega_* /(16\pi^2\sqrt{s})$, where $d\Omega_*$ is the electron solid angle in that frame.

The factor $16\pi^2$ follows from the invariant measure $d^3p/[(2\pi)^3 2E]$ for each intermediate particle. The momentum delta function removes one three-momentum. With $E_X=\sqrt{W^2+\ell_*^2}$, the remaining energy delta function is $\delta(\sqrt{s}-\ell_*-E_X)$ and contributes the inverse derivative $(1+\ell_*/E_X)^{-1}$. Hence the radial factor is $\ell_*^2/[\ell_* E_X(1+\ell_*/E_X)]=\ell_*/\sqrt{s}$. No additional factor of two is associated with the two photon orders in this unitarity expression.

For the singlet continuum define the hadronic tensor at fixed external spins by
\begin{equation*}
 \mathcal H^{\nu\mu}_{m'm}(W;q_2,q_1)=
 \sum_{X\in{}^1S_0}\int d\Phi_{np}\,
 J^{\nu *}_{Xm'}(P',q_2) J^\mu_{Xm}(P,q_1).
\end{equation*}
Here the sum is over discrete states at fixed $W$, and $d\Phi_{np}$ denotes the internal two-body measure (including integration over the relative direction). In terms of partial waves the same tensor is constructed from reduced transition currents $\mathcal J^\mu$ whose product already contains the internal phase-space weight once (not its square). For the magnetic singlet the current has the covariant structure $\epsilon^{\mu\nu\alpha\beta}\epsilon_\nu(P)P_\alpha q_{i\beta}/M_d$ times a scalar transition factor; $\epsilon^{0123}=+1$ and $\epsilon_\nu(P)$ is the spin-one polarization vector. In this normalization the spin-averaged transverse strength is $H_T=4\pi M_d R_T$.

Inserting the one-photon amplitudes and summing the intermediate electron spin gives the low-mass singlet cut (external spin labels are suppressed):
\begin{align}
 \operatorname{Abs} T_{2\gamma}^{np}={}&\frac{e^4}{2}
    \int_{m_p+m_n}^{m_p+m_n+10\,\mev}\frac{2W\,dW}{2\pi}
    \int d\Phi_2(e,X_W) \nonumber\\
 &\times\frac{\bar u(k')\gamma_\nu\not{\ell}\gamma_\mu u(k)
       \mathcal H^{\nu\mu}(W;q_2,q_1)}{Q_1^2 Q_2^2} .
 \label{eq:singletcut}
\end{align}
The factor $e^4$ comes from the two electromagnetic exchanges and the factor $1/2$ from unitarity. Repeated Lorentz indices are summed. Here $u(k),u(k')$ are electron spinors, $\bar u=u^\dagger\gamma^0$, $\not{\ell}=\gamma_\alpha\ell^\alpha$ is the massless intermediate spin sum, and $\gamma_\mu$ are Dirac matrices. The upper limit in Eq.~\eqref{eq:singletcut} defines the restricted low-mass calculation; it is not the kinematic endpoint of the continuum.

\begin{figure}[htbp]
\centering\includegraphics[width=.94\textwidth]{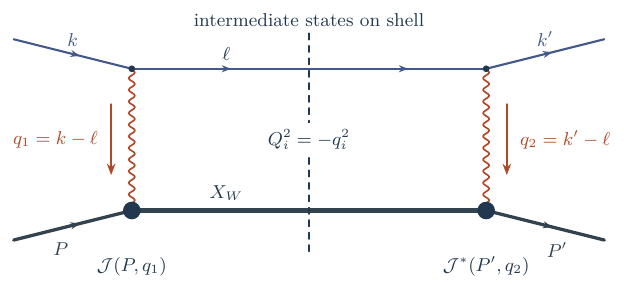}
\caption{Momentum flow in the unitarity integral. The dashed vertical line passes through the on-shell intermediate electron of momentum $\ell$ and the hadronic state $X_W$. Both photon momenta are defined toward the intermediate hadronic state; the second vertex is conjugated. The second photon's arrow consequently differs from its orientation in the loop representation.}\label{fig:cut}
\end{figure}

The factorization of the three-body phase space follows by introducing the invariant mass $W$ of the hadronic subsystem: $d\Phi_3=(dW^2/2\pi)d\Phi_2(e,X_W)d\Phi_2(n,p)$, with $d\Phi_3$ the full final-state measure and $d\Phi_2(n,p)$ the internal pair measure. In Eq.~\eqref{eq:singletcut} the latter is already included in $\mathcal H^{\nu\mu}$. The on-shell intermediate electron obeys $\ell_*\ge0$, hence $W\le\sqrt{s}$ and
\[
 E_{np}^{\rm max}=\sqrt{s}-m_p-m_n
\]
when the electron mass is neglected. The two current factors in $\mathcal H^{\nu\mu}$ are evaluated at different $Q_i^2$, although the intermediate invariant mass is common to both. A one-photon response determines a diagonal sum of squared transition matrix elements at one virtuality. It does not determine the off-diagonal product, including its relative phase and spin dependence. For example, even if $|a_1|$ and $|a_2|$ were known, $a_2^*a_1=|a_1||a_2|e^{i(\phi_1-\phi_2)}$ would still require the relative phase of the two complex amplitudes $a_i=|a_i|e^{i\phi_i}$.

With the mixed current, the same $c_M$ determined from SLAC enters both vertices; the momentum-dependent matrix elements are evaluated separately. In an elastic single-channel singlet with a common final-state phase at fixed $W$, that phase cancels in the product of the two vertices. This cancellation does not remove relative signs of the reduced matrix elements or general production phases in coupled inelastic channels.

For the elastic intermediate state \(W=M_d\), the three spin projections are summed, and the vertex is the conserved on-shell spin-one vertex built from \(G_C,G_M,G_Q\). The explicit elastic vertex is given in Eq.~\eqref{eq:elastic_extension}. Its conservation follows from $q_i\cdot(P_X+P)=P_X^2-P^2=0$ for equal on-shell masses and cancellation of the two magnetic terms on contraction with $q_i$. For the continuum, the charge and transverse matrix elements are instead obtained from the transition operator; the longitudinal completion in Eq.~\eqref{eq:long_extension} makes the chosen matrix element conserved. This neither fixes independent transverse two-body currents nor guarantees full consistency with the interacting Hamiltonian. The common soft phase is parallel to the external Born matrix $B$. The real projection of the numerator on \(B\) is subtracted before integrating the cut. The Abbott II vertex, with unit charge and the measured magnetic and quadrupole moments at the origin, is joined to \(f_m\) between 0.8 and \(1.2\,\gev^2\).\cite{abbott,abbottpars} The impulse comparison uses each static or boosted set of form factors at the two photon vertices and in its own external Born matrix. Division by its \(G_C(0)\), required for the unit-charge elastic pole, is applied only in this comparison.

In the reference calculation the \({}^1S_0\) state and the transverse contribution of the coupled \({}^3S_1\)--\({}^3D_1\) continuum extend to 10 MeV. Four \(P\) channels extend to 130 MeV at all 52 settings. The three additional \(D\) channels cover 80--130 MeV throughout the sample and include the lower intervals at the four selected backward settings. Each partial wave is retained once. The two-photon contractions include transverse--transverse (\(TT\)), the sum of both transverse--longitudinal orders (\(TL\)) and longitudinal--longitudinal (\(LL\)) terms where a charge vertex is included. This low-mass set serves only to identify the important channels (Appendices~\ref{app:lowcut}--\ref{sec:sd}); the prediction of Sec.~\ref{sec:spinmain} extends all channels to the kinematic endpoint.

The initial target polarization and the final recoil polarization are measured on different sides of the scattering matrix. A target measurement weights the incoming density matrix before scattering, whereas a recoil measurement selects outgoing spin states. Consequently the appropriate matrices are $T_h^\dagger T_h$ and $T_hT_h^\dagger$, respectively. Their traces agree but their polarized components need not. The rank-two operators describe alignment and coherences of a spin-one target rather than its mean spin alone.

Write \(B=(B_h)\) for the external Born matrix and \(A=(A_h)\) for the retained absorptive part, so the amplitude used for the interference spin traces is \(B_h+iA_h\). The Breit axes and \(\tau_{2m}\) are those of Eq.~\eqref{eq:tensorops}. The rank-one operator needed here is \(\tau_{11}=-\sqrt3 S_+/2\).\cite{spin} The target vector analyzing power \(T_{11}\) and the beam-helicity--target-tensor correlations \(C^L_{2m}\) use the incoming spin density. This places the target spin on the initial-state side of the amplitude, unlike the recoil moments. The superscript \(L\) denotes longitudinal lepton polarization, represented by the helicity weight \(h\). At interference order,

\begin{align}
 \mathcal I_h&=B_h^\dagger iA_h+(iA_h)^\dagger B_h,\qquad D_B=\sum_h\Tr(B_h^\dagger B_h),\nonumber\\
 T_{11}&=D_B^{-1}\sum_h\operatorname{Im}\Tr(\mathcal I_h\tau_{11}),\nonumber\\
 C^L_{2m}&=D_B^{-1}\sum_h h\,\operatorname{Im}\Tr(\mathcal I_h\tau_{2m}),\qquad m=1,2,
 \label{eq:todd}
\end{align}
where \(D_B\) is the unpolarized Born spin sum and \(\mathcal I_h\) the interference change of the incoming spin density. The imaginary part selects the spin component in the convention of Ref.~\refcite{spin}.

The imaginary spherical components in Eq.~\eqref{eq:todd} select the antisymmetric spin combinations. $T_{11}$ is the target vector analyzing power, sensitive to spin normal to the scattering plane; $C^L_{2m}$ instead correlates electron helicity with target tensor alignment. They are odd under reversal of spins and momenta without interchange of initial and final states. For the real spacelike Born form factors and the specified phase convention these selected traces vanish. Absorptive interference provides a relative phase and hence a nonzero value without implying microscopic time-reversal violation.

The Born density in the denominator suffices at this order because the Born numerator is zero. A common absorptive phase, $A_h=\zeta B_h$ with real $\zeta$, gives $\mathcal I_h=i\zeta B_h^\dagger B_h-i\zeta B_h^\dagger B_h=0$. Thus these observables test a relative spin-dependent phase, not the overall phase of the amplitude. For fixed $B$ the spin traces are linear in $A$, so omitting a particular intermediate-state amplitude changes them by precisely its interference trace. This linearity does not apply to squared transition currents within a given channel, where the currents must first be added coherently.

The channel dependence of the low-mass calculation is given in Appendix~\ref{app:lowcut}. It shows which channels require an accurate treatment; the signs obtained in a restricted mass range are not predictions.

\FloatBarrier
\section{The Backward Two-Photon Spin Test}\label{sec:spinmain}

The backward observable \(C^L_{22}\) correlates electron helicity with the tensor polarization of the deuteron. A nonzero value requires a relative phase. It therefore distinguishes currents that can give much the same threshold rate.

At fixed elastic kinematics the unitarity integral contains a product of two electromagnetic transitions at different photon virtualities. A threshold cross section constrains their size but determines neither their complete off-diagonal product nor its phase. The conventional and mixed currents are therefore compared over successive mass intervals, with the strong and electromagnetic inputs kept explicit.

The kinematic point is $Q^2=1.61\,\gev^2$ and $\theta=175.15^\circ$, for which the $np$ continuum extends to $E_{np}=737$ MeV. The free-pair projection converges through total angular momentum $J=54$; the interacting partial-wave set is smaller. The continuum above 130 MeV changes $C^L_{22}$ by several tenths of a percentage point and reverses the sign of the conventional result, so a threshold calculation cannot be used as the elastic spin prediction. The projected isoscalar current of Appendix~\ref{sec:npfull} changes the correlation by less than $10^{-3}$ percentage points. Details are given in Appendices~\ref{app:contchecks} and~\ref{sec:openchannels}.

\begin{figure}[htbp]
\centering\includegraphics[width=.93\textwidth]{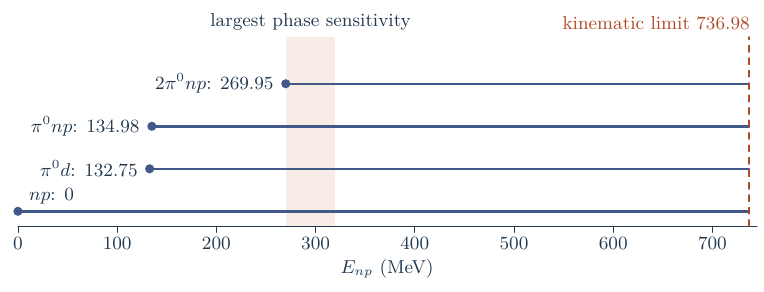}
\caption{Excitation-energy thresholds for neutral-pion channels at the selected backward elastic kinematics. The horizontal segments indicate kinematic accessibility, not calculated production strengths. Charged and other multipion thresholds differ. The shaded interval marks the region of greatest sensitivity to the relative pion-production phase.}\label{fig:thresholds}
\end{figure}

The relevant thresholds (using the particle masses in Ref.~\refcite{pdg}) and the endpoint are displayed in Fig.~\ref{fig:thresholds}. Above the one-pion threshold the neutron--proton partial-wave scattering matrix need not be unitary within the elastic pair alone. Its loss of flux constrains the sum of strong inelastic channels but does not determine their electromagnetic production amplitudes. This distinction matters when phase-shift analyses are used in the cut.

The upper continuum uses complex nucleon--nucleon scattering amplitudes from SAID\cite{sm,sp} and the coherent source uses the complex $P_{33}$ pion-electroproduction multipoles from MAID2007.\cite{maid,cg} The elementary multipoles describe production on a nucleon; the coherent nuclear source also requires the deuteron matrix element and final-state dynamics. Here $P_{33}$ denotes a pion--nucleon $P$ wave with total isospin and angular momentum $3/2$; $M_{1+}$, $E_{1+}$ and $S_{1+}$ are its magnetic, electric and scalar multipoles. The direct coherent pion source is included only within the range of the $\pi^+d\to pp$ input (up to $E_{np}=560$ MeV), not in every inelastic channel. With the nucleon-pair source alone, propagated with these complex amplitudes to the kinematic endpoint, the correlation is $-0.172\%$ (conventional) and $-0.861\%$ (mixed). The direct pion source and its interference with the induced source add $-0.046$ and $-0.085$ percentage points, giving the central predictions
\begin{equation}
 C^L_{22}=-0.30\%\ \text{(conventional)},\qquad C^L_{22}=-0.99\%\ \text{(mixed)}
 \label{eq:centralC22}
\end{equation}
at the reference production phases. All contributions above 130 MeV are common to both hypotheses, so their difference, $-0.689$ percentage points, is fixed entirely by the low-mass singlet transition; it does not test the common high-mass part. The two currents bracket the measured threshold strength at this transfer. In the SLAC bin at $Q^2_{\rm el}=1.61\,\gev^2$ the conventional current exceeds the central value by a factor of 3.7 (7.4 assigned errors), whereas the mixed current lies below it by a factor of 4.9 (2.2 assigned errors; Table~\ref{tab:extended_slac}). The difference in $C^L_{22}$ therefore compares two model currents, neither of which reproduces the central rate in this bin. Nor are $-0.30\%$ and $-0.99\%$ bounds for a current that does. The rate is quadratic in $c_M$ and equals the central value at $c_M=1.79$ and 4.18. With all other contributions unchanged these give $C^L_{22}=-1.26\%$ and $-0.84\%$, whereas a conventional singlet amplitude rescaled to the same rate gives $-0.33\%$ (Appendix~\ref{app:singlet_mass}). The first two trials describe the other bins poorly ($X=175$ and 96). A rate at one transfer thus does not determine the correlation.

The strong inputs are not mutually consistent everywhere. In the singlet, the exclusive $\pi d$ probability of the D-1 analysis exceeds the total inelasticity of the Nagata--Yoshino--Matsuda solution by factors of about 143 at $T_p=530$ MeV and 134 at 580 MeV. The SAID solutions SM16 and C500 are compatible in the singlet, but in the coupled $^3P_2$--$^3F_2$ block at 580 MeV the C500 exclusive amplitudes and the SM16 loss matrix cannot be reconciled by any phase choice: the remaining loss matrix acquires a negative eigenvalue (Appendix~\ref{sec:openchannels}). In these blocks the inclusive loss is kept and is not divided among exclusive channels. The central values therefore depend on the choice among analyses that are not fitted jointly; this choice is part of the model spread below, but no joint covariance is available.
\begin{figure}[htbp]
\centering\includegraphics[width=.94\textwidth]{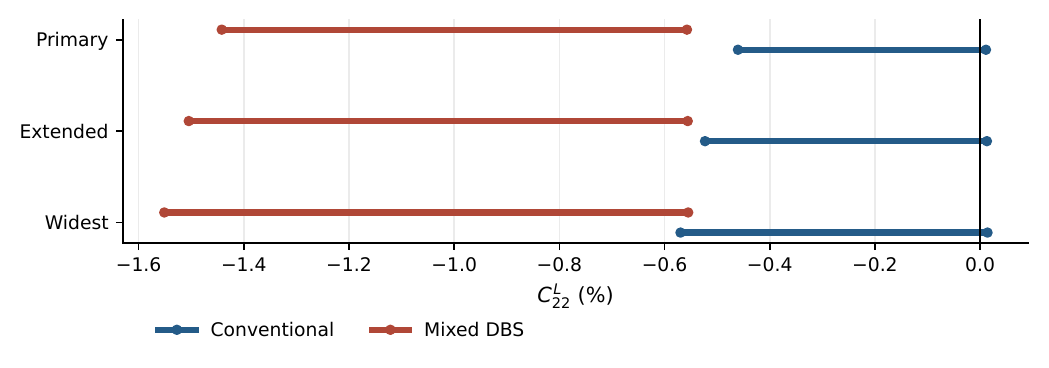}
\caption{Model intervals for the backward correlation. Endpoints are obtained by varying the specified sources and current inputs separately for each hypothesis, not from a statistical confidence construction. The widest set admits overlap.}\label{fig:intervalsnew}
\end{figure}
Figure~\ref{fig:intervalsnew} shows the primary, extended and widest model sets. Define the separation $g_C$ as the lower conventional endpoint minus the upper mixed endpoint, in percentage points; $g_C>0$ means disjoint intervals. The three values are $+0.097$, $+0.033$ and $-0.015$; the widest set overlaps. These intervals are envelopes of model variations, not confidence intervals. The largest phase sensitivity lies between 270 and 320 MeV above the breakup threshold. For an assumed experimental half-width of 0.020 percentage points and an additional combined theory half-width of 0.040 percentage points, a phase offset common to 270--380 MeV would have to be known to about $\pm12^\circ$; no available strong-interaction data supply such an electromagnetic phase constraint. Direct $\pi NN$ electroproduction and independent high-mass transition currents also remain unconstrained. A physical separation of the two current hypotheses has therefore not been established. These gaps and the phase requirement apply to the original split calibration. The effect of changing the transition form factor is given separately in Table~\ref{tab:gaps}. If the triplet charge matched to the elastic data is admitted as a further variation (Sec.~\ref{sec:pole}), the three gaps become $+0.095$, $+0.030$ and $-0.017$, and the tolerable phase offset decreases from $11.9^\circ$ to $5.8^\circ$.

The experimental requirement is also severe. Both predictions are below 1\% in magnitude, and the assumed half-width corresponds to an absolute precision of $2\times10^{-4}$ on a beam--target tensor correlation at backward angles, where the elastic cross section is very small. For orientation, Eqs.~\eqref{eq:forms}--\eqref{eq:shapes} and the rounded full-sample coefficients of Appendix~\ref{app:coefficients} give $E\simeq0.885\,\gev$, $E'\simeq0.456\,\gev$ and $d\sigma_{1\gamma}/d\Omega\simeq0.39\,\mathrm{fb/sr}$ at this setting. If the effective polarization factor is $p_{\rm eff}=0.8\times0.3=0.24$ (unit geometry factor and no dilution), the ideal statistical requirement $\delta C\simeq1/(p_{\rm eff}\sqrt{N})$ gives $N\simeq4.3\times10^8$ accepted events for $\delta C=2\times10^{-4}$. Even assuming an optimistic deuteron luminosity $10^{38}\,\mathrm{cm}^{-2}\mathrm{s}^{-1}$ and acceptance $10^{-2}\,\mathrm{sr}$, the Born rate is only $3.9\times10^{-4}\,\mathrm{s}^{-1}$, implying roughly $3.5\times10^4$ years of ideal continuous running. This is an illustrative counting bound, not an approved Jefferson Lab configuration; the Hall C tensor program addresses different kinematics.\cite{hallprogram} The proposed backward precision is consequently impractical on these assumptions, even before dilution, efficiency and systematic errors. Appendix~\ref{sec:openchannels} gives the numerical tests of complex amplitudes, inelastic loss and phase freedom.

\subsection{What can the spin correlation add to the threshold rate?}
The two softer forms of Sec.~\ref{sec:thresholdmain} were inserted at both photon vertices. The Gaussian of width $0.575$ fm gives $C^L_{22}=-0.95231\%$, while the original Gaussian multiplied by the quark monopole gives $-0.86805\%$. The shifts refer to the same conventional current and production phases as Eq.~\eqref{eq:centralC22}. They describe the threshold bins best, but give only about one third of the measured rate in the bin at $1.61\,\gev^2$; the current that agrees with this bin has a larger total $X$ and $C^L_{22}=-0.729\%$ (Table~\ref{tab:joint}). Of the difference between the two forms, $86.5\%$ comes from $10<E_{np}<130$ MeV. The most useful additional information would therefore be a measurement of the magnetic strength beyond the first 10 MeV with control of the higher partial waves.

Why is a signal produced by magnetic transitions controlled by the elastic charge? The correlation $C^L_{22}$ measures the interference of target states with $m=+1$ and $m=-1$. Two magnetic transitions through the singlet pair connect these states, since only $m=\pm1$ can reach a final state with $J=0$. Their amplitude is observed through its interference with one-photon scattering, in which the diagonal element for $m=\pm1$ is the elastic charge. The elastic factor in the dominant interference term is therefore $G_C-2\eta G_Q/3=H_{11}+H_{1,-1}$. The angular condition expresses it in terms of the three fitted amplitudes. The magnetic transition and the elastic charge enter different vertices. Appendix~\ref{app:joint} gives the projection and a combination of $C^L_{21}$ and $C^L_{22}$ which reduces the effect of varying $c_M$. The comparison concerns changes relative to a common calculation. The full correlations also depend on the high-mass current.

\FloatBarrier
\section{Two-Body Charge and Polarized Electrodisintegration}\label{sec:polmain}

The magnetic singlet transition leaves open the origin of the elastic double flip. The electric part can be tested in the triplet continuum by selecting the spin projection of the initial deuteron.

\subsection{Elastic tensor structure}
The deuteron is an isoscalar spin-one system. Its elastic charge and quadrupole matrix elements probe a different isospin sector from the leading isovector magnetic breakup current. The residual helicity amplitude is defined by $\Delta H_i=H_i^{\rm fit}-H_i^{\rm IA}-H_i^{\rm int}$, where IA denotes the boosted one-body current and int the retained interaction current. The isoscalar pion exchange charge\cite{ph} with the retained kinematic spin corrections\cite{boost} supplies 0.802 of the required correction 1.142 to the dimensionless $G_Q(0)$, i.e.\ 70\% of the static quadrupole deficit. At $x=1.61\,\gev^2$ the Euclidean norm of the three-component residual decreases by 36\%. The largest remaining component, $\Delta H_{1,-1}\simeq-1.09\times10^{-3}$, corresponds to two units of helicity change. The residual in this comparison uses the physical DBS nucleon projection, $G_i^{\rm IA}=P_N\bar G_i$, where $P_N=0.9596$ and $\bar G_i$ is the boosted nucleon result divided by its zero-transfer charge. This is distinct from the unit-charge reference $\bar G_i$ in the directional bounds of Appendix~\ref{app:dirtests}. Restoring the nucleon-sector probability changes all three form factors; the two sets of scores need not coincide. The interaction-dependent boost and higher-order current corrections are not controlled at this transfer, and neither the residual nor the explained fraction of the deficit is a probability of a six-quark component.

The amplitude $H_{1,-1}$ should not be equated with $G_Q$ alone. For example, at fixed $H_0,H_1$, a change $\delta H_2$ produces
\[
 (\delta G_C,\delta G_M,\delta G_Q)=
 \frac{2\delta H_2}{1+2\eta}
 \left(\frac{2\eta-1}{3},-1,-\frac{1+\eta}{2\eta}\right).
\]
At the selected transfer, the quoted double-flip residual alone would give approximately $(0.00046,0.00177,0.00864)$ for the three changes. This illustrates the correlated direction in form-factor space; it is not the total missing current. A microscopic tensor-current explanation must reproduce all three matrix elements, including their interference in the measured recoil observables.

The simultaneous residual gives a different constraint. At $1.61\,\gev^2$ the quadrupole term supplies $84\%$ of the missing $H_{1,-1}$. Even allowing arbitrary corrections to $G_C$ and $G_M$, at least $72.7\%$ of the norm of the three residuals remains if $G_Q$ is unchanged. An explicit test using the DBS triplet radial projector improves the double flip away from the matching point but worsens the full three-amplitude comparison (Table~\ref{tab:iso}).

The two-unit change is a projection of a rank-two spin structure: a scalar spin operator cannot connect spin projections $-1$ and $+1$ along a common axis. In the light-front helicity basis the orbital and kinematic spin transformations also enter, so this statement must not be interpreted as a direct measurement of the rest-frame D-state probability. The S--D interference and D--D matrix elements of the impulse charge, Wigner rotations, and two-nucleon tensor charge and current operators can all contribute. The retained pion charge has already been subtracted from the quoted residual; interaction-dependent boosts and other isoscalar operators still have to be constrained. A compact quark configuration could carry a different tensor current, but its identification requires a current operator with independently constrained normalization and momentum dependence.

The directional tests of Appendix~\ref{app:dirtests} compare one common correction at each transfer, including all recoil tensor moments. Their double-flip bounds are 23.52, 33.06, 17.25 and 22.01 for CD-Bonn, Moscow, WJC-2 and DBS, respectively, whereas the corresponding no-flip bounds are 28.61, 35.58, 24.20 and 22.69. These are lower bounds on the residual sum, not uncertainty-weighted evidence for a unique double-flip current. In particular DBS allows a still smaller single-flip bound. The $t_{20}$ charge--quadrupole interference and the $t_{21}$ magnetic--quadrupole interference test different combinations of the same amplitudes. The $t_{22}$ numerator probes the magnetic square. A short-distance current must describe those combinations at common $Q^2$ rather than fitting each angle separately. A separated longitudinal breakup measurement tests a different radial matrix element of the same isoscalar sector.

\begin{figure}[htbp]
\centering\includegraphics[width=.94\textwidth]{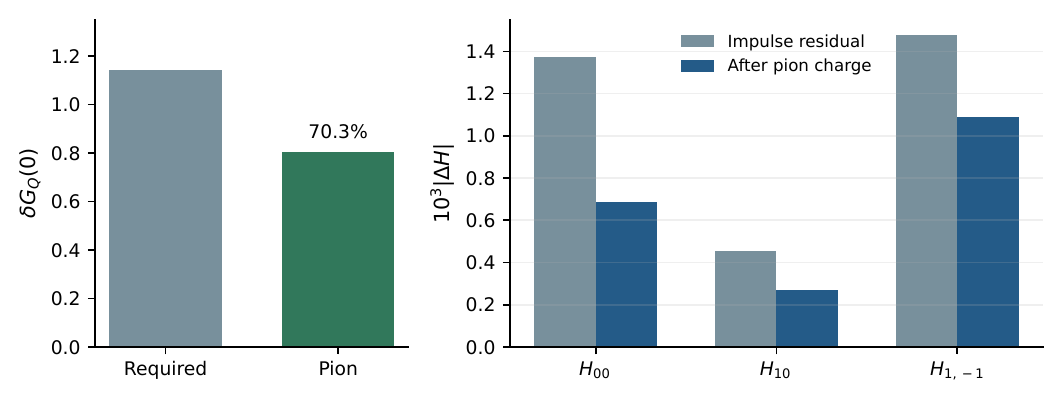}
\caption{Static quadrupole correction (left) and magnitudes of the elastic helicity residuals at $Q^2=1.61\,\gev^2$ (right). The comparison uses the same charge-normalized nuclear reference.}\label{fig:residualnew}
\end{figure}
\subsection{Why a tensor-polarized target is useful}
Let $m=+1,0,-1$ be the initial spin projection along the transferred three-momentum. Write $R_{00,m}$ for the laboratory longitudinal response in the charge convention and $R_{T,m}$ for the laboratory transverse response summed over photon helicities; both include the final-state phase space and have units $\mev^{-1}$ in the normalization used here. For an azimuthally integrated final state and an unpolarized electron beam the electron-weighted response, apart from a common cross-section factor, is
\begin{equation}
 S_m=v_LR_{00,m}+v_TR_{T,m},\qquad
 v_L=\left(\frac{Q^2}{|\boldsymbol q|^2}\right)^2,\quad
 v_T=\frac{Q^2}{2|\boldsymbol q|^2}+\tan^2\frac\theta2 .
\end{equation}
Here $\boldsymbol q$ is the laboratory three-momentum transfer, $v_L,v_T$ are dimensionless kinematic factors, and $S_1$ denotes the common response for $m=\pm1$. These $S_m$ are not the reduced elastic cross section of Eq.~\eqref{eq:mott}. For the pure longitudinal coupled $^3S_1$--$^3D_1$ contribution, define
\[
 P_{\rm ch}=\frac{R_{00,1}-R_{00,0}}{2R_{00,1}+R_{00,0}}.
\]
At $E_{np}=2.13\,\mev$ and $Q^2=1.61\,\gev^2$, the rank-two strength of the internal response for a unit longitudinal photon increases from 1.228 to 1.728 in units of $10^{-7}\,\mev^{-1}$, or by 41\%, when the pion charge is added. These strengths exclude the external-state laboratory conversion; the common conversion factor cancels in $P_{\rm ch}$ at fixed kinematics. The interference of the pion and impulse charges accounts for 91\% of the increase. The ratio $P_{\rm ch}$ increases from 0.356 to 0.424, i.e.\ by 19\%. In the separated coupled triplet ($SD$), the Cartesian tensor analyzing power of the charge response is $A_{zz}^{{\rm ch},SD}=2P_{\rm ch}$ and its spherical counterpart is $T_{20}^{{\rm ch},SD}=\sqrt{2}P_{\rm ch}$. The absolute rank-two strength and the ratio should not be confused with the fraction of the spin-averaged strength carried by the rank-two square, which decreases because the scalar strength grows faster.

The rank-two strength is a quadratic contribution in the multipole decomposition of the response. It is not identical to the spin difference in the numerator of $P_{\rm ch}$, which also contains scalar--tensor interference. The two percentage changes therefore refer to different quantities. For an ensemble with $n_++n_0+n_-=1$ and equal responses for $m=\pm1$, the pure longitudinal response is $(1-n_0)R_{00,1}+n_0R_{00,0}$. The unpolarized response is $\overline R_{00}=(2R_{00,1}+R_{00,0})/3$. Writing $n_0=(1-P_{zz})/3$ gives $R_{00}(P_{zz})=\overline R_{00}(1+P_{zz}P_{\rm ch})$. This explains the experimental meaning of $P_{\rm ch}$ and why an overall laboratory normalization cancels in it. The numerator is a spin difference, whereas the denominator is a spin sum.

\begin{figure}[htbp]
\centering\includegraphics[width=.94\textwidth]{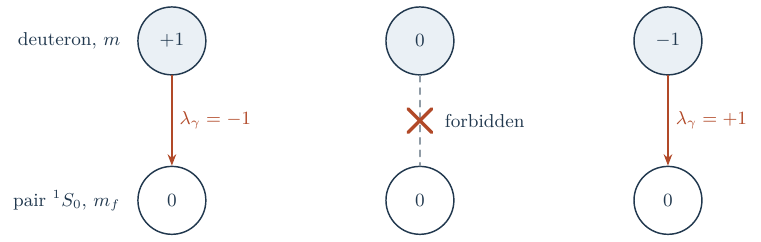}
\caption{Selection rule for the transverse transition to the final $J=0$ singlet. For $m=0$ neither transverse photon helicity is allowed. Transitions to other final states remain possible.}\label{fig:selectionnew}
\end{figure}

In the dominant magnetic transition to the $^1S_0$ final state, $J=0$ requires $m+\lambda_\gamma=0$ with transverse-photon helicity $\lambda_\gamma=\pm1$. Thus the singlet cannot contribute to $R_{T,0}$, regardless of the strength of the mixed singlet currents (Fig.~\ref{fig:selectionnew}). Final states with $J\ne0$ can still contribute. This is what makes a tensor-polarized target more informative than an unpolarized rate.
\subsection{The calculated effect and its limitations}
When seven free higher-wave projections are replaced by interacting waves, almost the entire increase of the $m=0$ transverse background comes from the coupled $^3P_2$--$^3F_2$ channel. In units of $10^{-9}\,\mev^{-1}$ its response increases from 4.476 to 12.075; the other six blocks combined are small. The static pion contact and pion-in-flight currents interfere destructively with each other in this channel. Their two squares are 0.420 and 0.230 in the same units, and their mutual interference is $-0.622$. Including their interference with the impulse current reduces the channel response to 10.93. The whole $m=0$ transverse background decreases by $1.05\times10^{-9}\,\mev^{-1}$ compared with the higher-wave rescattering result.
\begin{figure}[htbp]
\centering\includegraphics[width=.94\textwidth]{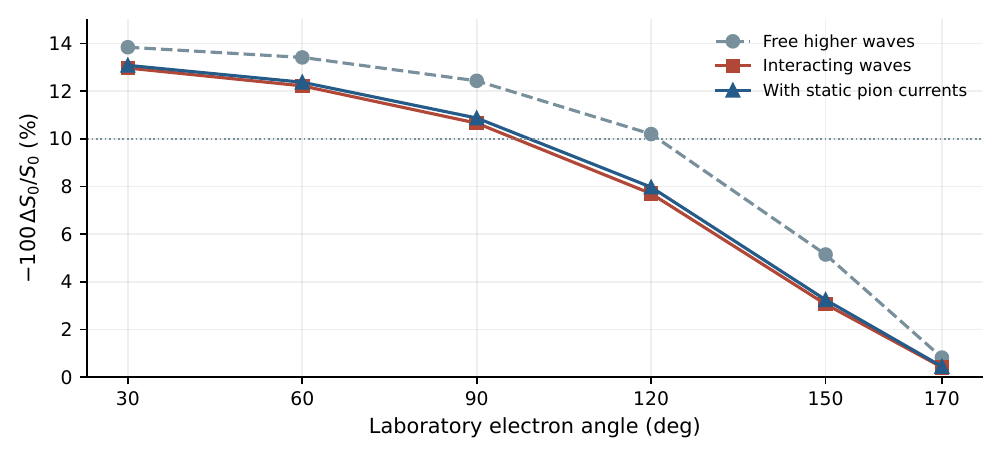}
\caption{Magnitude of the decrease of the combined electron-weighted response for $m=0$ upon adding the pion charge. The three curves compare free higher waves, interacting higher waves and the retained static pion exchange currents, all at $Q^2=1.61\,\gev^2$, $E_{np}=2.13\,\mev$. Points are calculated at the stated angles; lines guide the eye.}\label{fig:anglesnew}
\end{figure}
Figure~\ref{fig:anglesnew} gives the model prediction at different electron angles. At $90^\circ$, the charge-induced decrease changes from 12.4\% with free higher waves to 10.7\% with interacting waves and to 10.9\% after the static pion currents are included. At $30^\circ$ and $60^\circ$ the final values are 13.1\% and 12.4\%. A second pion regulator changes these numbers by less than 0.05 percentage points. This stability refers only to the specified model, in which the DBS bound state is combined with reconstructed Moscow continuum dynamics in the higher waves. Independent higher-wave isobar and isoscalar transverse currents, retardation and a fully interaction-dependent relativistic boost are not included, so the result is neither a complete cross section nor a controlled uncertainty estimate.

For a diagonal target ensemble with equal populations of $m=+1,-1$, let $n_0$ be the population of $m=0$. The tensor polarization is $P_{zz}=1-3n_0$, and the response of the ensemble is $S(n_0)=(1-n_0)S_1+n_0S_0$. Thus two measurements at populations $n_a\ne n_b$, with identical kinematics and acceptance, give
\[
 S_0=\frac{(1-n_a)S(n_b)-(1-n_b)S(n_a)}{n_b-n_a}.
\]
The computed charge correction becomes negative only for $n_0>0.958$. In the conventional current model, a decrease of at least 5\% (10\%) at $90^\circ$ requires $n_0\geq0.987$ (0.9987). Alternatively, for $n_a=1/3$ and $n_b=0.9$, a three-standard-deviation distinction of the two fixed predictions requires yield errors of about 0.48\% or population errors of about $8\times10^{-4}$, each assumed to be the only error source.

These requirements must be compared with existing targets. The condition $n_0\geq0.987$ corresponds to $P_{zz}\leq-1.96$, i.e.\ an almost pure $m=0$ state, and the alignment axis must coincide with $\boldsymbol q$ to within about $6^\circ$ ($2^\circ$ for a 10\% effect; Sec.~\ref{sec:higherbreak}). Tensor polarizations achieved with present solid and internal gas targets are far from this limit. The pure-$m=0$ selection rule is therefore at present a conceptual test rather than a measurement that can be planned directly; a longitudinal--transverse separation at fixed transfer and final mass, or an extrapolation from two known polarizations, is a more realistic route. For comparison, the HERMES internal deuterium gas target reached $P_{zz}=-1.65\pm0.05$ with negligible vector polarization.\cite{b1} This corresponds to $n_0=0.883$: the remaining population of $m=\pm1$ is 11.7\%, about nine times the 1.3\% allowed by $n_0\geq0.987$. It is, however, close to the value $n_b=0.9$ ($P_{zz}=-1.7$) used in the extrapolation example above. In laboratory tests for the Hall C solid target, nuclear magnetic resonance gave $P_{zz}=0.365\pm0.035$.\cite{hallreview,keller} Neither result demonstrates the required negative polarization in beam at this kinematics. Hall C provides a relevant development program for moderate tensor polarization, but the required acceptance, energy and rates of the present near-backward breakup test would need a separate feasibility study. Detailed spin sums, error propagation and pion current operators appear in Appendix~\ref{sec:openchannels}.

\begin{figure}[htbp]
\centering\includegraphics[width=.93\textwidth]{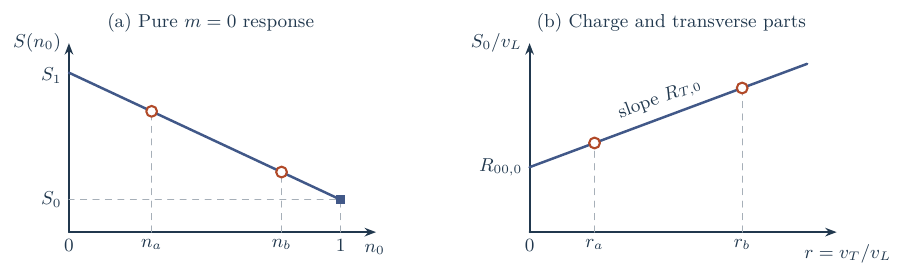}
\caption{Linear reconstruction of the pure $m=0$ response from two target populations (a), followed by separation of charge and transverse responses from two electronic kinematics (b). Open symbols indicate the two measurements in each operation. The lines are schematic and are not experimental data.}\label{fig:separation}
\end{figure}

For two electronic settings at the same $Q^2,W$, put $r_a=v_{T,a}/v_{L,a}$ and $r_b=v_{T,b}/v_{L,b}$, and define $Y_a=S_{0,a}/v_{L,a}$ and $Y_b=S_{0,b}/v_{L,b}$. Subtraction of the two linear equations $Y_j=R_{00,0}+r_jR_{T,0}$ gives
\begin{equation}
 R_{T,0}=\frac{Y_b-Y_a}{r_b-r_a},\qquad R_{00,0}=\frac{r_bY_a-r_aY_b}{r_b-r_a}.
\end{equation}
The spin-population extrapolation and the longitudinal--transverse separation are two different linear operations (Fig.~\ref{fig:separation}). Both require matched normalization and kinematics. Close values of $n_a,n_b$ or of $r_a,r_b$ amplify experimental errors. The formulas do not remove physical contributions to the charge response itself.

\subsection{What the elastic charge fixes in breakup}
Consider a deuteron \(d\) or a triplet scattering state \(E\). Let \(P\) project on the nucleon pair and \(Q=1-P\) on the compact sector. Here \(Q\) is a projector, distinct from the momentum transfer. For either state \(a\), write \(\psi_a=P|a\rangle\), \(b_a=Q|a\rangle\) and \(H_{ij}=iHj\) for \(i,j=P,Q\). For a pole at energy \(E_0\) the second row of the Schr\"odinger equation gives \((E_a-E_0)b_a=H_{QP}\psi_a\). Substitution in the first row gives
\begin{equation}
 \left[H_{PP}+\frac{H_{PQ}H_{QP}}{E_a-E_0}\right]\psi_a=E_a\psi_a .
 \label{eq:project}
\end{equation}
The same coupling thus determines both the energy dependence of the interaction and the compact admixture. This leaves a choice of charge operator. The photon may act inside the compact sector or connect it with the nucleon pair. To compare them, normalize both finite-range operators to unit elastic expectation, as in Eq.~\eqref{eq:two}. Put \(P_Q=b_d^\dagger b_d\) and \(Z_Q=b_E^\dagger b_d\). The diagonal matrix element for breakup is \(Z_Q/P_Q\). In the transition operator \(O_X\), the two directions of the transition give
\begin{equation}
 2(E_d-E_0)P_Q\,\langle E|O_X|d\rangle
  = (E-E_0)Z_Q+(E_d-E_0)Z_Q .
 \label{eq:bridge-b}
\end{equation}
In the first term the pole equation acts to the left on the continuum bra, in the second to the right on the deuteron. The fractional difference is \((E-E_d)/[2(E_d-E_0)]\). The energy change of the pair is small compared with the distance to the pole. At \(E_{np}=2.13\,\mev\) the ratio is 0.99688. It applies only to the finite-range pieces just compared. The constant term that restores the total charge stays diagonal. An operator with vanishing elastic expectation would evade this argument altogether.

\begin{figure}[htbp]\centering
\includegraphics[width=.98\linewidth]{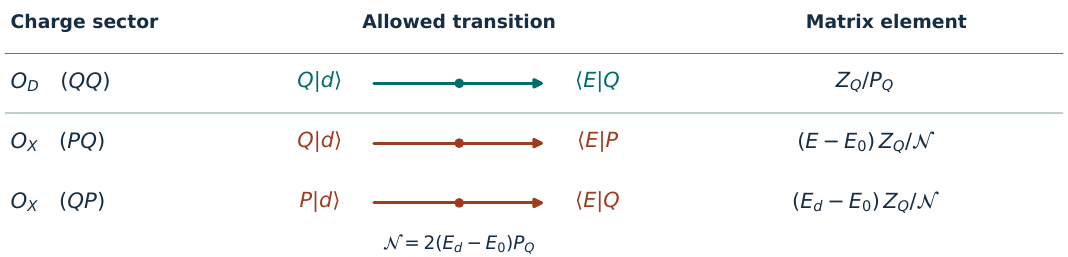}
\caption{Sector structure of the two finite-range charges. The indices give the final and initial sectors in that order. Hermiticity links the two terms of \(O_X\). The factors multiplying \(Z_Q\) follow from the pole equation.}\label{fig:sector}
\end{figure}

For the coupled triplet, let \(R_m\) be the internal charge response with the deuteron spin projection \(m\) along the photon momentum, with \(R_{+1}=R_{-1}=R_1\). The ratio \(P_{\rm ch}=(R_1-R_0)/(2R_1+R_0)\) cancels a common normalization. At \(1.61\,\gev^2\) it changes from 0.35570 in impulse approximation to 0.42445 with the pion charge. Matching the missing electric strength to \(f_m\) brings it to 0.35249 or 0.35098. This near return to the impulse value conceals two sizable contributions of opposite effect. Varying the elastic input gives the wider interval 0.324--0.389. Extracting a laboratory response requires longitudinal separation and the kinematic factors of Eq.~\eqref{eq:test}. The complete breakup cross section contains transverse currents as well.

\begin{figure}[htbp]\centering
\includegraphics[width=.98\linewidth]{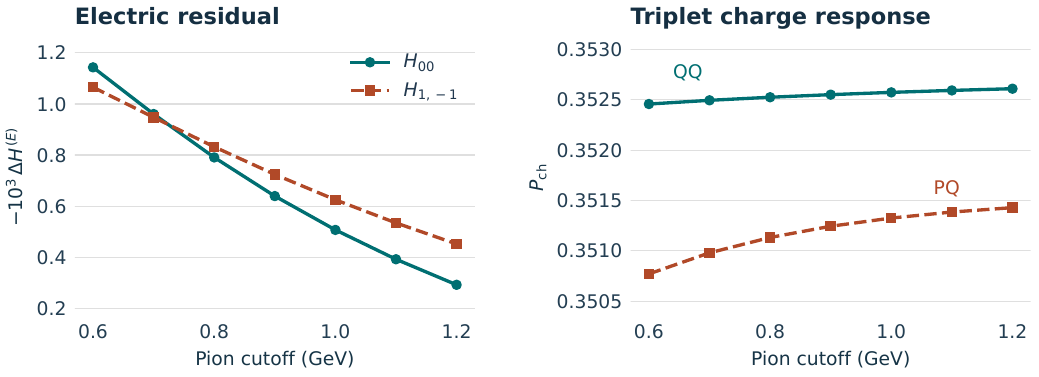}
\caption{Changing the pion cutoff at \(1.61\,\gev^2\) with the total elastic charge held fixed. The short-range contribution to \(H_{00}\) changes almost fourfold. The normalized triplet response on the right hardly varies. The vertical scale there spans less than 0.003.}\label{fig:cutoff}
\end{figure}

\FloatBarrier
\section{Charge Reversal and the Real Two-Photon Amplitude}\label{sec:realmain}

Changing the sign of the incident lepton charge changes the sign of the one-photon amplitude but not the two-photon amplitude. In the squared total amplitude, the Born square is therefore charge even and the leading interference is charge odd. The difference of matched electron and positron measurements tests the real interference, while their sum constrains the common Born response to this order. Real photon radiation must be treated with the same acceptance because its interference also has a charge-odd component.

The absorptive spin test and the charge asymmetry probe different parts of the two-photon amplitude. Define $\sigma_-$ and $\sigma_+$ as the elastic electron and positron cross sections for the same kinematics and photon acceptance. If $\sigma_{\rm even}$ is their charge-even part and $\delta_{\rm odd}$ the relative electron charge-odd correction, then $\sigma_\mp=\sigma_{\rm even}(1\pm\delta_{\rm odd})$ to first order and $\sigma_+/\sigma_-=1-2\delta_{\rm odd}+O(\alpha^2)$. The latter correction includes charge-odd bremsstrahlung as well as the virtual interference. A phenomenological fit to electrons alone cannot separate the real interference from changes in the Born coefficients. In the local comparison 54--91\% of the squared weighted observable shifts from the fixed microscopic diagrams can be reproduced by variations of the Born coefficients (Appendix~\ref{app:absorb}).

Analyticity relates the real and absorptive parts of invariant amplitudes through dispersion integrals. Subtractions improve high-energy convergence but introduce real terms that are not fixed by the discontinuity. At fixed momentum transfer these terms have restricted energy dependence in the assumed invariant basis. Their values are not assigned from the electron data. Instead, combinations of angles are constructed that annihilate the corresponding polynomials.

At fixed $Q^2$ define $\nu=(s-u)/(4M_d)$, where $s=(k+p_d)^2$ and $u=(k-p_d')^2$ are the direct and crossed Mandelstam invariants. In the specified massless-lepton six-covariant convention the once-subtracted real amplitudes contain subtraction constants. A linear combination $\mathcal A_4$ of four charge-odd corrections at distinct angles cancels those constants. A five-angle combination $\mathcal A_5$ also cancels terms linear in $\nu^2$ in a twice-subtracted representation. The weights and derivation are given in Appendix~\ref{app:realcalc}; the cancellation is algebraic under those assumptions. For the interior quartet the retained elastic and singlet cuts give partial sums of approximately 0.30\% and 0.13\% for the conventional and mixed currents. They are not a prediction of the positron-to-electron cross-section ratio, which also requires the spectral integral beyond the calculated interval and the finite radiation terms.

The algebraic cancellation can be seen by setting $t_j=\nu_j^2$ at distinct angles $\theta_j$. In the once-subtracted convention the unwanted part of the $j$th asymmetry has the form $\nu_j p_2(t_j)/\mathcal B_j$, where $p_2$ is a polynomial of degree at most two. In the amplitude convention of Appendix~\ref{app:realcalc}, $\mathcal B_j=(4E_BE_d^B)^2\|B_j\|_F^2$, with $E_d^B$ the Breit deuteron energy, and $\|\cdot\|_F$ the spin-matrix norm. The identity
\[
 \sum_{j=1}^{N}\frac{t_j^k}{\prod_{l\ne j}(t_j-t_l)}=0,
 \qquad 0\le k\le N-2,
\]
follows by comparing the coefficient of $t^{N-1}$ in the Lagrange interpolation formula for $t^k$. Hence weights proportional to $\mathcal B_j/[\nu_j\prod_{l\ne j}(t_j-t_l)]$ remove the polynomial when $N=4$. In the specified twice-subtracted representation the polynomial has degree at most three, so five angles suffice. This construction eliminates the specified subtraction terms; it does not remove finite charge-odd radiation or unknown spectral contributions.

\FloatBarrier
\section{Physical Interpretation}
The comparisons identify different matrix elements of the nuclear current. The elastic form factors and the longitudinal triplet transition probe the isoscalar current, whereas the leading threshold magnetic transition is isovector. In the isospin-symmetric limit write $\hat J^\mu=\hat J^\mu_{(0)}+\hat J^\mu_{(1),0}$, with isoscalar and neutral isovector parts, respectively. The Wigner--Eckart selection rule gives an isoscalar elastic matrix element between $T=0$ states and an isovector transition from $T=0$ to $T=1$. The same isoscalar operator can connect the deuteron to a $T=0$ continuum state, but the radial overlap differs from the bound-state matrix element. Two isovector vertices in the cut can return the $T=1$ intermediate state to the $T=0$ deuteron; the contribution is allowed even though a single isovector elastic matrix element vanishes. Thus neither the magnetic breakup enhancement nor the longitudinal breakup strength can be used as a numerical multiplier of the elastic double-flip residual. The constraints from the two reactions are complementary, not interchangeable.

The quark counting powers and the QCD logarithms provide a useful organizing principle for the elastic current. The comparison with and without running factors tests that principle for a given shape at fixed parameter count; it does not measure the individual anomalous dimensions or a probability of a compact six-quark state. Compact valence correlations may contribute to both isospin sectors. However, an interaction current that is already generated by eliminating a compact sector from the Hamiltonian cannot be counted again as a separate compact current. A decisive test must determine the charge, quadrupole and magnetic matrix elements of such a current within a common dynamics and compare them with the absolute transition strengths, the elastic residual $H_{1,-1}$, the polarization test of Sec.~\ref{sec:polmain}, and the two-photon observables. The detailed constraints, including the roles of the sea and explicit gluon operators, are discussed in Appendix~\ref{app:interpretation}. The present exclusive measurements do not separately identify those partonic contributions.

Five limitations have to be kept in mind.
\begin{enumerate}\itemsep0pt
\item \emph{Experimental errors.} Apart from the normalization test in Sec.~\ref{sec:refborn}, the residual sums use diagonal errors. The threshold uncertainties were digitized. According to Ref.~\refcite{slacnote} they are dominated by a momentum-shift variation of about 20\%, so they may be correlated between bins.
\item \emph{Hybrid nuclear dynamics.} The DBS bound state is combined with reconstructed Moscow continuum waves in the higher partial waves, and the exchange operators are static. Interaction-dependent boosts and retardation are omitted, although the nonrelativistic expansion is not controlled at $Q/(2M_N)\approx0.68$.
\item \emph{Mixed current.} At the adopted compact width the calibration relies on a strong cancellation. The softer forms remove it and change $C^L_{22}$ by up to 0.26 percentage points relative to the original mixed current. A common microscopic derivation of the two isospin sectors remains open (Appendix~\ref{app:joint}).
\item \emph{Strong-interaction input.} Above the pion threshold it comes from partial-wave analyses that are not mutually consistent in all blocks (Sec.~\ref{sec:spinmain}).
\item \emph{Feasibility.} Several of the proposed polarization observables require precisions or target polarizations beyond present practice.
\end{enumerate}
The model intervals and tolerances quoted in this paper are therefore conditional on the specified models and are not statistical uncertainties.

For the elastic current the same caution applies at high transfer. A residual that is common to all tested nuclear currents shows that these currents are insufficient. It does not show that the missing part must be an explicit quark operator, because the exchange current, the off-shell nucleon form factors and the choice of the Hamiltonian can redistribute strength between the one-body and two-body parts.

\FloatBarrier
\begin{table}[htbp]
\centering\caption{Physical information obtained from complementary current tests. The last column identifies the principal unresolved input.}\label{tab:scope}
\small\begin{tabular}{@{}p{.23\linewidth}p{.34\linewidth}p{.37\linewidth}@{}}\toprule
Observable & Constrained mechanism & Limitation\\\midrule
Elastic $H_2$ & Isoscalar tensor current & Interaction-dependent relativistic charge and current\\
Recoil $t_{21}$ near $1.55\,\gev^2$ & Sign of $G_M$ below its possible zero & Determines only the product $G_MG_Q$, not the origin of the current\\
Backward cross section at $1.98\,\gev^2$, $t_{21}$ at 2.5--3 $\gev^2$ & Existence of a zero of $G_M$ & Small rates; two-photon correction at backward angles\\
Threshold $R_T$ & Isovector magnetic transitions & Independent relative mixed-current strength\\
Separated $R_{00,0}$ & Two-body charge without the transverse singlet & Other charge operators and higher-wave currents\\
Elastic $C^L_{22}$ & Products of transition currents at two virtualities & Direct $\pi NN$ production and phases\\
Charge asymmetry & Real interference with the Born current & Complete spectral input and radiation acceptance\\\bottomrule
\end{tabular}
\end{table}
\FloatBarrier

\subsection{Why the spin sum can hide a two-photon effect}
At \(3.5\,\gev^2\) and \(30^\circ\) the Moscow current with the \(0.70\,\gev\) pion cutoff and three fitted parameters gives a Born cross section of 6.31819~fb/sr. Two-photon exchange raises it to 6.32318~fb/sr, a change of only \(+0.079\%\). The same amplitude lowers \(t_{20}\) from 0.20917 to 0.16080 and the magnitude of \(t_{21}\) from 0.03460 to 0.02974, that is, by 23.13\% and 14.04\%. How can one correction be invisible in one observable and conspicuous in another?

The answer lies in the spin structure. The two-photon matrix itself is of moderate size. The ratio of the spin-matrix norms \(\|\mathcal M_{2\gamma}\|_F/\|\mathcal M_{1\gamma}\|_F\) is 0.06764, where \(\|M\|_F^2\) is the sum of the squared moduli of the matrix elements over spins. The unpolarized cross section contains only one number formed from this matrix, its real projection on the Born matrix summed over all spins. Terms of opposite sign may cancel in that sum. The tensor moments weight the same terms differently.

\begin{figure}[htbp]\centering
\includegraphics[width=.98\linewidth]{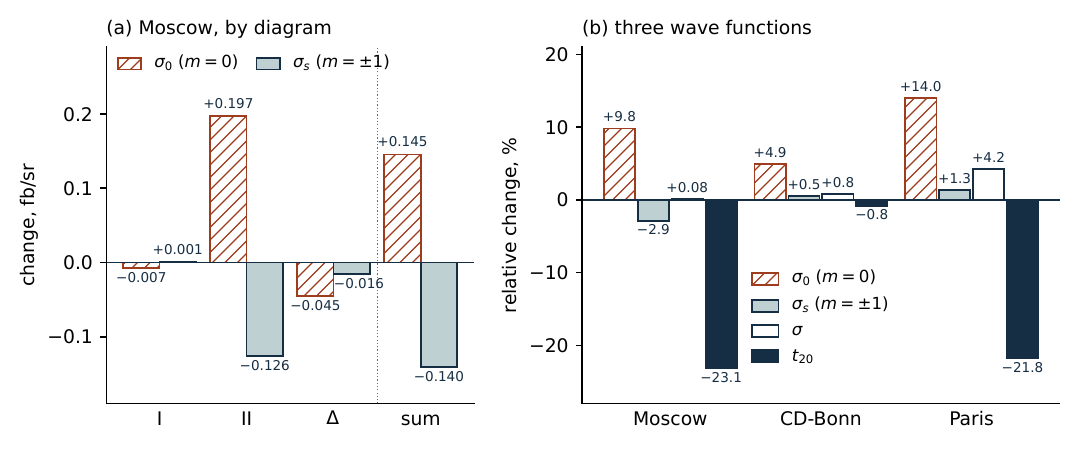}
\caption{Effect of two-photon exchange on the recoil spin at \(3.5\,\gev^2\) and \(30^\circ\) for an electron beam. (a) Changes of the cross section for the projection \(m=0\) and for the sum of \(m=\pm1\), separated by diagram, for the Moscow wave function. The sum of the two bars is the change of the unpolarized cross section. (b) Relative changes of the same two contributions, of the cross section and of \(t_{20}\) for three wave functions.}\label{fig:spin}
\end{figure}

Consider the recoiling deuteron with its spin quantized along \(\boldsymbol q\) in the Breit frame, as in Eq.~\eqref{eq:tensorops}. Let \(\sigma_0\) and \(\sigma_s=\sigma_{+1}+\sigma_{-1}\) be the contributions of its spin projections to \(\sigma=d\sigma/d\Omega\), with the initial spins averaged. The diagonal elements of \(\tau_{20}\) are \((1,-2,1)/\sqrt2\). With the population \(p_0=\sigma_0/\sigma\) of the state \(m=0\) this gives
\begin{equation}
 t_{20}=\frac{\sigma_s-2\sigma_0}{\sqrt2\,\sigma}=\frac{1-3p_0}{\sqrt2},
 \qquad p_0=\frac{1-\sqrt2\,t_{20}}{3}.
 \label{eq:population-b}
\end{equation}
The change of \(t_{20}\) thus measures directly how many recoiling deuterons are moved between \(m=\pm1\) and \(m=0\). To first order,

\begin{equation}
 \delta t_{20}
 =\frac{1}{\sigma_{\rm B}}\left[
 \frac{\delta\sigma_s-2\delta\sigma_0}{\sqrt{2}}
       - t_{20}^{\rm B}(\delta\sigma_s+\delta\sigma_0)\right]
 =-\frac{3}{\sqrt2}\,\delta p_0 .
 \label{eq:recoil-b}
\end{equation}
The subscript or superscript B denotes the Born value. In the example \(\sigma_0^{\rm B}=1.48306\) and \(\sigma_s^{\rm B}=4.83513\)~fb/sr, so 23.5\% of the recoiling deuterons have \(m=0\). The interference gives \(\delta\sigma_0=+0.14525\) and \(\delta\sigma_s=-0.14025\)~fb/sr. The first contribution grows by 9.8\%, the second decreases by 2.9\%, and their sum almost vanishes. In \(\sigma_s-2\sigma_0\) the two changes add instead of cancelling: this combination falls from 1.869 to 1.438~fb/sr. The population \(p_0\) rises from 23.5\% to 25.8\%. A change of 2.3 percentage points in the fraction of deuterons with $m=0$ is therefore enough to change \(t_{20}\) by 23\%, because at this point \(t_{20}\) is itself a rather small difference of large terms (Fig.~\ref{fig:spin}). The percentage should not be read as the size of the two-photon amplitude.

Type II gives the largest contribution to this redistribution. Alone it gives \(+0.19720\) and \(-0.12551\)~fb/sr for the two contributions. When different nucleons take the two momenta, both can recoil without requiring the full momentum transfer in the relative wave function, and the overlap is less suppressed than in the one-nucleon mechanism. The virtual \(\Delta\) cancels much of type II in the spin sum but only part of it in \(t_{20}\). The moment \(t_{21}\) contains products of amplitudes for neighboring spin projections, that is, spin coherences rather than populations, and has to be calculated separately.

The strong cancellation is specific to the wave function. With CD-Bonn the cross section changes by \(+0.78\%\) and \(t_{20}\) by only \(-0.81\%\), since its Born value is much larger (0.591) and type II contributes little to it. With the Paris potential and the \(0.59\,\gev\) cutoff the changes are \(+4.23\%\) and \(-21.8\%\). A small correction to the cross section therefore neither implies nor excludes a large one in the polarization. The latter has to be calculated with the same current that describes the elastic data.

\begin{table}[htbp]\centering\small
\caption{Two-photon effects. In (a) the absolute shifts are for electrons, \(\sigma\) is in fb/sr and the last column gives \(100\,\delta O/O_{\rm B}\). In (b) shifts are in percentage points relative to the conventional current. In (c) and (d) entries are percentages. A relative correction to a vanishing Born observable is undefined.}\label{tab:interference}
\setlength{\tabcolsep}{4.1pt}
\begin{tabular}{@{}lrrrrrr@{}}\toprule
\multicolumn{7}{@{}l}{(a) Moscow, \(3.5\,\gev^2,\ 30^\circ\)}\\
\(O\)&\(O_{\rm B}\)&\(\delta_{\rm I}\)&\(\delta_{\rm II}\)&\(\delta_\Delta\)&\(\delta O\)&\(\%\)\\\midrule
\(\sigma\)&6.318185&$-0.006219$&$+0.071683$&$-0.060468$&$+0.004995$&$+0.079$\\
\(t_{20}\)&0.209173&$+0.001921$&$-0.060559$&$+0.010264$&$-0.048374$&$-23.13$\\
\(t_{21}\)&$-0.034596$&$-0.001189$&$+0.007784$&$-0.001737$&$+0.004858$&$-14.04$\\\midrule
\multicolumn{7}{@{}l}{(b) Magnetic transitions, \(1.61\,\gev^2,\ 175.15^\circ\)}\\
Form&\multicolumn{2}{c}{\(\Delta T_{11}\)}&\multicolumn{2}{c}{\(\Delta C^L_{21}\)}&\multicolumn{2}{c}{\(\Delta C^L_{22}\)}\\
\(G\)&\multicolumn{2}{c}{$+1.67229$}&\multicolumn{2}{c}{$+1.51532$}&\multicolumn{2}{c}{$-0.64978$}\\
\(F\)&\multicolumn{2}{c}{$+1.48145$}&\multicolumn{2}{c}{$+1.37769$}&\multicolumn{2}{c}{$-0.56552$}\\\midrule
\multicolumn{7}{@{}l}{(c) \(C^L_{22}\), \(f_m\), \(1.61\,\gev^2,\ 175.15^\circ\), reference phases}\\
Charge & Conv. & Original & \(G\)&\(F\)&\(TS\)&\(TSF\)\\
Scalar&$-0.30253$&$-0.99161$&$-0.95231$&$-0.86805$&$-1.23077$&$-0.72864$\\
$QQ$&$-0.30630$&$-0.99538$&$-0.95608$&$-0.87182$&$-1.23454$&$-0.73241$\\
$PQ$&$-0.30621$&$-0.99529$&$-0.95599$&$-0.87173$&$-1.23445$&$-0.73232$\\
\midrule
\multicolumn{7}{@{}l}{(d) Elastic and magnetic singlet cuts only, \(1.61\,\gev^2\)}\\
 & Conv. & Mixed & \multicolumn{4}{l}{Laboratory angles}\\
\(\mathcal A_4\)&0.29556&0.12724&\multicolumn{4}{l}{\(150^\circ,130^\circ,100^\circ,70^\circ\)}\\
\(\mathcal A_5\)&0.07131&0.03379&\multicolumn{4}{l}{\(150^\circ,130^\circ,100^\circ,90^\circ,70^\circ\)}\\\bottomrule
\end{tabular}
\end{table}
The decomposition in (a) uses the individual diagram matrices. The real Born amplitudes follow from the three Born observables up to a discrete choice, which is fixed by the known total interference. In (b) the entries are changes on replacing the singlet transition in Table~\ref{tab:joint}. In (c) the columns retain its six prescriptions, while the rows change the triplet charge. Replacing the scalar charge by \(QQ\) shifts \(C^L_{22}\) by \(-0.0038\) percentage points in every column. The labels \(TS\) and \(TSF\) denote the two sector-dependent widths without and with the quark monopole, respectively. The original mixed transition and the spectral interval starting at \(40^\circ\) are used in (d). These partial sums cannot be read as a cross-section ratio.

How the matched charge enters the cut deserves a comment. Write \(J_i\) for the initial triplet vertex and \(D_i\) for its change at the photon virtuality \(Q_i^2\). In the cut the change is
\begin{equation}
 \delta(J_2^\dagger J_1)=J_2^\dagger D_1+D_2^\dagger J_1+D_2^\dagger D_1 .
 \label{eq:vertex}
\end{equation}
The last product supplies 90.2\% of a shift of only \(-0.003768\) percentage points in \(C^L_{22}\). This percentage includes the changes due to the pion charge and to the compact charge; the compact part times itself gives \(-0.002059\) percentage points. The term \(D_2^\dagger D_1\) is quadratic in the added current but still linear in the two-photon amplitude: it is one contribution to \(T_{2\gamma}\), of order \(e^4\), and enters the observable through interference with the Born amplitude, at order \(e^6\). The square \(|T_{2\gamma}|^2\) is of order \(e^8\) and is a different quantity. Varying the low-virtuality matching separately gives a spread up to 0.001285 percentage points within the prescriptions tested.

The relative phase matters whenever a direct amplitude \(D_\pi\) and an induced amplitude \(I_\pi\) lead to the same state. For a common offset \(\chi\) their interference contains \(2\operatorname{Re}(e^{i\chi}D_\pi I_\pi^*)\) in the diagonal case; in the cut the two matrix elements have different photon momenta. Different asymptotic final states are summed incoherently. Suppose that one unknown offset, the same for all energies between 270 and 380~MeV, is allowed to vary about an arbitrary central value, and that the model intervals of the conventional and mixed currents are required to stay apart by more than 0.080 percentage points. The offset must then be known to \(\pm2.99^\circ\) for the original magnetic range and to \(\pm50.24^\circ\) for the fixed form \(G\). For \(F\) no accuracy is sufficient at the least favorable central value. The tolerance for \(G\) is wider because fixing the magnetic form removes a large part of the model spread. These numbers hold for a single common phase and for the specified pion source. They are not bounds on the unknown complex amplitudes, in particular those of direct \(\pi NN\) production.
\FloatBarrier

\section{Conclusions}

Elastic scattering, breakup and two-photon exchange contain the same electromagnetic current in different matrix elements. The comparison shows which properties of this current are already fixed by elastic data and which require a reaction that opens the deuteron.

For the seven cross sections above \(4\,\gev^2\), relativistic boosts and spin rotations reduce the residual sum from 1337.2 to 57.3 for the Moscow potential and from 471.6 to 75.6 for the nucleon sector of the dressed-bag model. Most of the change comes through \(G_M\). Over the whole range, however, every nuclear calculation examined here needs additional strength in the helicity amplitudes. Quark counting supplies a way of continuing these amplitudes to higher \(Q^2\) while keeping the hierarchy of helicity flips. In the magnetic form \(f_m\) the logarithms lower the sum for all 60 measurements from 128.57 to 83.92 and that for the seven withheld cross sections from 21.92 to 6.86. Most of the gain comes from evaluating the coupling at two different scales, \(Q\) and \(Q/2\). Other choices of curvature can imitate part of this effect, and the individual six-quark anomalous dimensions are not determined by the data.

The missing strength follows a common pattern. With the pion charge, the component shared by five nuclear residuals exceeds their spread at \(2.3\)--\(2.7\,\gev^2\) and reaches half the fitted amplitude at \(3.2\)--\(3.5\,\gev^2\). Omitting that charge moves the latter interval to \(3.5\)--\(4.2\,\gev^2\). This is close to the matching point of \(3.50\,\gev^2\) found with Kobushkin,\cite{helicity} although the definitions differ. Neither scale marks a boundary between nucleons and quarks.

Two strengths in \(H_{00}\) and \(H_{10}\) with a common momentum scale remove most of the discrepancy between 1 and \(6\,\gev^2\). For Moscow the sum for 60 measurements falls from 1054.6 to 94.7; for CD-Bonn it reaches 113.8 and for Paris, with a softer pion cutoff of \(0.59\,\gev\), 101.3. If the coefficients are fixed by the 48 cross sections alone, the sum for the twelve tensor moments falls from 24.6 to 6.4 for Moscow and from 68.1 to 11.0 for CD-Bonn. For Paris it changes from 9.1 to 6.5. This test is retrospective, since the moments were known when the form of the current was chosen, and the remaining deviations are still significant. The same current does not describe the lower transfers with comparable accuracy: in the best joint fit from \(0.3\,\gev^2\) both the pion cutoff and \(Q_0^2\) reach the limits of the allowed range.

The elastic data constrain the total isoscalar current more tightly than its individual contributions. In the dressed-bag model the pion charge accounts for 70\% of the missing static quadrupole moment and reduces the norm of the helicity residual at \(1.61\,\gev^2\) by 36\%. The double flip that remains is predominantly electric. A pole Hamiltonian then shows what this charge implies for breakup. The bound state and the low-lying triplet continuum are close in energy compared with their distance from the pole, so a charge inside the compact sector and a charge that connects it with the nucleon pair give nearly the same transition; their ratio is 0.997. Five elastic inputs lead to \(P_{\rm ch}=0.324\)--0.389. A separated longitudinal measurement would test this continuation. Even a precise value of \(P_{\rm ch}\) would, however, leave considerable freedom to exchange pion strength for short-range strength.

The magnetic transition to the singlet is a separate question. Thermal capture fixes its matrix element at very low momentum, and the eight backward bins favor a transition that decreases rapidly with momentum. The residual sum falls from 255.75 for the conventional current to 26.92 for the mixed current with a fitted share, and to 8.44 and 8.10 for a softer Gaussian and for a form with a quark monopole. The last two are of almost equal quality. In the bin at \(1.61\,\gev^2\) the calculation at the limiting magnetic share still lies about 1.6 quoted errors from the measurement. Reaching the edge of the error bar would require a change of at least 25\% in the full amplitude, or 39\% if only the singlet magnetic term were changed.

The two photons generally sample this transition at different virtualities. For this reason magnetic forms with similar threshold rates can still differ in \(C^L_{22}\): with the matched charge the correlation is \(-0.306\%\) for the conventional current, \(-0.956\%\) for \(G\) and \(-0.872\%\) for \(F\). The relative phase of direct and induced pion production is a second source of uncertainty. Until the complex pion amplitudes are known, the two currents cannot be separated in a model-independent way. The matched charge itself changes this correlation by less than 0.004 percentage points. It is much more visible in a selected longitudinal breakup response.

In the unpolarized cross section the two-photon correction can be hidden by a cancellation between recoil spin projections. In the example at \(3.5\,\gev^2\) and \(30^\circ\) it changes the Moscow cross section by \(+0.08\%\) and \(t_{20}\) by \(-23\%\). With CD-Bonn neither change exceeds 1\%. A small correction to a cross section is thus a poor guide to the correction of a tensor moment.

Some tests of the elastic current are within easier reach. At \(1.98\,\gev^2\) and \(175.15^\circ\) the cross sections with and without a zero of \(G_M\) differ by a factor of 2.5. At \(1.55\,\gev^2\) and \(20^\circ\) the sign of \(t_{21}\) distinguishes the fit from the current of the dressed-bag model. Farther out, simultaneous measurements of \(t_{20}\) and \(t_{21}\) at \(3.5\,\gev^2\) and \(30^\circ\) would be particularly informative, although the required statistics are demanding.

The three reactions constrain the spin and isospin structure of the electromagnetic current in complementary ways. A microscopic operator that would describe all of them has not been derived. Compact valence correlations are a possible source of the residual, but its helicity content alone cannot distinguish them from unresolved nuclear currents or identify separate sea-quark or gluon contributions. For the charge asymmetry the combinations \(\mathcal A_4\) and \(\mathcal A_5\) remove specified subtraction terms under the stated assumptions. A complete prediction of the positron-to-electron ratio still requires the remaining dispersive amplitudes and a common treatment of soft radiation and experimental cuts.

\section*{Acknowledgment}
The helicity parametrizations and the study of the freedom in the Born fit grew out of joint work with I. Myroshnykova.\cite{lf} The data set, helicity parametrizations, local six-quark evolution and elastic fit results shared with that work are used here with attribution. The present work adds the comparison with nuclear currents, the mixed transitions, the calculation of physical intermediate states, and the tests in polarized breakup and in dispersion relations.

\section*{Data Availability}
The measurements are taken from the cited publications. The appendices give the selection of data, normalization conventions, current operators and numerical results.

\section*{Use of AI Tools}
ChatGPT (OpenAI) was used as an aid in derivations, programming, numerical calculations, the preparation of figures, the interpretation of results, and the writing, editing and translation of the text. Claude (Anthropic) was used for editing, cross-checks, supplementary calculations, test fits and figures. These tools are not authors. The author takes full responsibility for the entire content of the paper, including the results and the references.

\FloatBarrier

\appendix

\numberwithin{equation}{section}
\clearpage
\section{Born Parametrizations and Tests of the Logarithms}\label{app:bornshapes}

\noindent Throughout the appendices $c$ denotes the Born curvature of Eq.~\eqref{eq:shapes} and $c_M$ the mixed-current coefficient of Eq.~\eqref{eq:joint}; the two are independent. The symbols $P$ and $Q$ used as sector labels in the derivation of the transition current are neither four-momenta nor momentum transfers. This appendix completes Sec.~\ref{sec:refborn} with the color factors behind the evolution exponents, the alternative shapes and the fits to reduced samples.
\subsection{Evolution factors}
The one-loop evolution equations of Sec.~\ref{sec:refborn} give for an eigencomponent \(\Phi_a\) of a distribution amplitude
\begin{equation}
 \frac{\Phi_a(\mu)}{\Phi_a(\mu_0)}=
 \left[\frac{\alpha_s(\mu)}{\alpha_s(\mu_0)}\right]^{\delta_a},
 \qquad \delta_a=\frac{\gamma^{(0)}_a}{\beta_0}.
 \label{eq:running}
\end{equation}
For \(n_f=3\) active quark flavors, \(\beta_0=11-2 n_f/3=9\). The nucleon exponent \(\delta_N=(C_F/2)/\beta_0=2/27\) is used, with the fundamental color factor \(C_F=4/3\). In the adopted hard-scattering counting the six-quark amplitude carries five powers of \(\alpha_s\). Each nucleon factor removes two hard powers and two distribution-amplitude powers \(\delta_N\). At a common scale the reduced exponent is therefore
\[
 \Gamma_{\lambda'\lambda}=1+\delta^d_{|\lambda'|}
                   +\delta^d_{|\lambda|}-4\delta_N .
\]
The \(\delta^d_j\) are the deuteron external-state exponents for helicity magnitude \(j=0,1\). Using the Young-projected eigenvalues \(1,7/6\) of Ji and Brodsky (JB) gives \((\delta^d_0,\delta^d_1)=(1/9,7/54)\). For the three amplitudes the formula adds, respectively, \(2\delta^d_0\), \(\delta^d_0+\delta^d_1\), and \(2\delta^d_1\) to \(1-8/27\). This yields \((25/27,17/18,26/27)\). Using the lowest eigenvalues \(1,2/3\) of the local no-derivative color-singlet kernel instead gives \((\delta^d_0,\delta^d_1)=(1/9,2/27)\) and \((\Gamma_0,\Gamma_1,\Gamma_2)=(25/27,8/9,23/27)\).\cite{ji,brodsky,lf} At one loop the coupling is proportional to \(1/L\) at \(\mu=Q\) and \(1/L_4\) at \(\mu=Q/2\). Evaluating the two nucleon factors at \(Q/2\) therefore gives the extra factor \((L_4/L)^{4+4\delta_N}\) before normalization at \(x_0\). The powers are motivated by quantum chromodynamics (QCD). They specify the asymptotic behavior imposed on the parametrization; they are not extracted independently from the finite-transfer data. A complete higher-twist prediction for helicity-flip amplitudes also requires operator matching and evolution.

To distinguish the two logarithmic factors, set \(\mathcal L=L/L_0\) and \(\mathcal L_4=(L_4/L)/(L_{4,0}/L_0)\). All shapes below use JB unless another choice is specified. To test the logarithms, the shape \(f_i\) of \(f_m\) is fitted anew with the following choices.
\begin{center}
\small
\begin{tabular}{lcc}
\toprule
Choice & $(\Gamma_0,\Gamma_1,\Gamma_2)$ & Logarithmic multiplier in $E_i$\\
\midrule
JB & $(25/27,17/18,26/27)$ & $\mathcal L^{-\Gamma_i}\mathcal L_4^{4+4\delta_N}$\\
Common & $(25/27,25/27,25/27)$ & $\mathcal L^{-\Gamma_i}\mathcal L_4^{4+4\delta_N}$\\
Local & $(25/27,8/9,23/27)$ & $\mathcal L^{-\Gamma_i}\mathcal L_4^{4+4\delta_N}$\\
$\Gamma_i=0$ & $(0,0,0)$ & $\mathcal L_4^{4+4\delta_N}$\\
Single logarithm & $(25/27,17/18,26/27)$ & $\mathcal L^{-\Gamma_i}$\\
No logarithms & \textemdash & $1$\\
\bottomrule
\end{tabular}
\end{center}
The last three choices isolate different logarithmic effects. Setting \(\Gamma_i=0\) keeps the logarithm associated with the two momentum scales \(x\) and \(x/4\). The single-logarithm choice keeps only the evolution with the reduced exponents at the common scale \(x\). Removing both factors gives \(E_i=(x_0/x)^{i/2}\). Every choice uses the same dipole, inverse powers of \(Q\) and number of fitted coefficients.

\subsection{Parametrizations of the helicity amplitudes}

The linear shape and the two magnetic-curvature prescriptions below are taken from the joint analysis in Ref.~\refcite{lf}. Their definitions are repeated because the nuclear-current comparison relies on them. The finite-radius and fixed-impulse tests are new.

The positive variable \(x\) is mapped to \(w(x)=(x-x_0)/(x+x_0)\). The form is
\begin{equation}
 f_i=(1-w)(a_i+b_iw+c d_i w^2),\qquad
 K_i(x)=D(x)E_i(x)(1-w).
\end{equation}
Put \(\boldsymbol H=(H_{00},H_{10},H_{1,-1})^{\mathsf T}\), with \({}^{\mathsf T}\) denoting transpose. The six real coefficients \(a_i,b_i\) give the value and first \(w\)-derivative of \(H_i/K_i\) at \(w=0\). Since \(K_i(x_0)=10^{-2}\), \(a_i\) is \(100 H_i(x_0)\). The derivative of \(f_i\) itself there is \(b_i-a_i\). The coefficient \(c\) gives the magnitude and sign of an additional quadratic term along a specified unit vector \(\boldsymbol d\); \(d_i\) are its components and are fixed by the choice of shape. All these coefficients are dimensionless. The six-parameter reference without curvature is
\[
 \boldsymbol H^{(\ell)}=
 \begin{pmatrix}
 K_0(a_0+b_0w)\\ K_1(a_1+b_1w)\\ K_2(a_2+b_2w)
 \end{pmatrix}.
\]
The following three directions test where the elastic data require curvature.

The linear shape corresponds to a residual with a constant slope in $w$. A curvature in the magnetic direction exploits the particular sensitivity of the backward cross section, while a curvature restricted to $H_{00}$ changes the leading helicity-conserving channel. Both have the same number of coefficients. A magnetic direction that follows the momentum shows whether the improvement relies on leakage into the electric form factors away from the pivot.

The purely magnetic direction was derived in Sec.~\ref{sec:refborn} from the conditions \(\delta G_C=\delta G_Q=0\). The magnetic row of Eq.~\eqref{eq:forms}, including the common factor \(2/(1+2\eta)\), gives the corresponding change of the form factors,
\begin{equation}
 \boldsymbol n(\eta)=\bigl(2,(\eta-1)/s_H,-1\bigr)^{\mathsf T},\qquad
 (\delta G_C,\delta G_M,\delta G_Q)=\bigl(0,(1+\eta)/\eta,0\bigr)
 \quad\text{for }\delta\boldsymbol H=\boldsymbol n .
\end{equation}

The parametrization \(f_m\) uses \(\boldsymbol d=\boldsymbol n(\eta_0)/\|\boldsymbol n(\eta_0)\|_2\), where \(\eta_0=\eta(x_0)\) and \(\|\cdot\|_2\) is the Euclidean length. Numerically \(\boldsymbol d=(0.7260,-0.5841,-0.3630)^{\mathsf T}\) to four decimals. Its three amplitudes are
\[
 \boldsymbol H^{(m)}=\boldsymbol H^{(\ell)}+
 c w^2
 \begin{pmatrix}K_0 d_0\\K_1 d_1\\K_2 d_2\end{pmatrix}.
\]
At fixed \(a_i,b_i\), the extra term and its first \(x\)-derivative vanish at \(x_0\). Since \(w'(x_0)=1/(2x_0)\), its second derivative there is \(c D(x_0)\boldsymbol d/(2x_0^2)\). Hence at the pivot the extra curvature is magnetic. Away from the pivot, both the helicity-to-form-factor map and the relative factors \(E_i\) vary with \(x\).

The shape \(f_{mQ}\) makes the addition magnetic at every \(x\). In Eq.~\eqref{eq:shapes} take \(d_i=n_i/(\mathcal N E_i)\), where \(\mathcal N(x)=[\sum_{i=0}^2(n_i/E_i)^2]^{1/2}\). The amplitudes are equivalently
\[
 \boldsymbol H^{(mQ)}=\boldsymbol H^{(\ell)}+
 \frac{c D(x)(1-w) w^2}{\mathcal N(x)}
 \begin{pmatrix}2\\(\eta-1)/s_H\\-1\end{pmatrix}.
\]
The prefactor is common to the three components, so Eq.~\eqref{eq:mag_direction} applies at each transfer. The shape \(f_{00}\) instead puts the extra curvature in the helicity-conserving matrix element,
\[
 \boldsymbol H^{(00)}=\boldsymbol H^{(\ell)}+
 \begin{pmatrix}c K_0w^2\\0\\0\end{pmatrix}.
\]
Each of \(f_m,f_{mQ},f_{00}\) uses the six coefficients of \(f_\ell\) and one curvature \(c\). In these equations \(\boldsymbol H^{(\ell)}\) denotes the polynomial part evaluated with the coefficients of the model being fitted. The coefficients \(a_i,b_i\) are determined separately in each fit. The cancellation in \(f_{mQ}\) concerns its added term at fixed \(a_i,b_i\).

For comparison with an earlier non-polynomial form \(f_5\), define \(z_-=x_0/x-1\) and \(z_+=x/x_0-1\). Its three amplitudes are
\begin{equation}
 \boldsymbol H^{(5)}=D(x)
 \begin{pmatrix}
 E_0(a_0+b_0z_-)/(1+r_0z_+)\\
 E_1(a_1+b_1z_-)/(1+r_1z_+)\\
 E_2(a_2+b_2z_-)/(1+r_2z_+)
 \end{pmatrix}.
 \label{eq:fpole}
\end{equation}
Thus \(f_i^{(5)}=(a_i+b_i z_-)/(1+r_i z_+)\). Its pivot value is \(a_i\) and the pivot derivative with respect to \(x\) is \(-(b_i+r_i a_i)/x_0\). The three dimensionless \(r_i\) control the denominators and give nine coefficients in all. The fitted range \(0.005\leq r_i\leq1\) makes each denominator proportional to the positive quantity \(x+x_0(1/r_i-1)\) for \(x>0\). The pole scale parametrizes the finite-transfer shape. In Table~\ref{tab:parameters_pole}, $r_0=0.005$ in all three fits, and $r_1$ is at the same lower bound in the first two. Without NE4 the lowest minimum has $r_1=0.947$. In the first two samples the fit has nine nominal parameters but only seven directions that are clearly away from active bounds. An effective number of degrees of freedom cannot be assigned to it without a separate analysis of the constrained fit.

The extra compact-curvature test, denoted \(f_m^{\,v}\), adds one coefficient \(\kappa_v\) to \(f_m\):
\[
 \boldsymbol H^{(m,v)}=\boldsymbol H^{(m)}
    +\begin{pmatrix}\kappa_v K_0w^2/(1+\xi_v w)\\0\\0\end{pmatrix},
 \qquad
 \xi_v=\frac{x_0-M_c^2}{x_0+M_c^2},\quad
 M_c^2=\frac{72(\hbar c_{\rm light})^2}{5b_{\rm osc}^2}.
\]
The label \(v\) indicates this trial of a compact valence contribution. The fixed oscillator length is \(b_{\rm osc}=0.467\,\mathrm{fm}\), so \(M_c^2=2.571\,\gev^2\) and \(\xi_v=-0.1249\) to the precision shown. To see the origin of the scale, put \(z=5b_{\rm osc}^2 x/[24(\hbar c_{\rm light})^2]\). Both the Gaussian \(e^{-z}\) and the tripole \((1+z/3)^{-3}\) start with \(1-z\). The tripole supplies the scale \(M_c\); in the fit only the bounded factor \(1/(1+\xi_v w)\) multiplies the curvature. The added term vanishes for the two flip amplitudes at fixed other coefficients. Its fitted strength tests the need for a particular extra helicity-conserving shape.

The fitted data have \(1\leq Q^2\leq6\,\gev^2\), where \(L_4>0\). At large \(Q\), \(D\propto Q^{-8}\), \(1-w=2x_0/(x+x_0)\propto Q^{-2}\), and \(E_i\propto Q^{-i}\) up to logarithms. The brackets of the polynomial shapes stay bounded, including the compact trial. The pole form supplies the last \(Q^{-2}\) through \(1/(1+r_i z_+)\). Thus the generic leading behavior is \(H_{00}\sim Q^{-10}\), \(H_{10}\sim Q^{-11}\), and \(H_{1,-1}\sim Q^{-12}\) up to logarithms, provided the corresponding leading coefficient is nonzero. These asymptotic powers are input to the parametrization. The elastic vertex at low \(Q^2\) is specified separately in the cut calculation.

\subsection{Fits and predictions for excluded data}

The sample is that of Table~\ref{tab:data}. The recoil data contain four observations of each \(t_{20},t_{21},t_{22}\). The elastic angles, central values and uncertainties are used for each individual observation. For the Hall C cross sections the relative uncertainty is estimated from that of the structure function \(A_{1\gamma}\).

The sum of Eq.~\eqref{eq:chi2_full} is minimized from several starting points inside bounded parameter ranges. The overall sign is chosen to agree with the elastic charge convention when the high-transfer fit is joined to the low-transfer vertex. In that sign convention \(a_0\in[-5,0]\), \(a_1,a_2\in[-5,5]\) and the slopes and curvature coefficients lie in \([-3,3]\).

The coefficients are refitted on the complement of each test sample, and Eq.~\eqref{eq:chi2_full} is evaluated on the omitted observations. The high-transfer check fits 53 observations and predicts the seven cross sections at \(Q^2>4\,\gev^2\). The NE4 check fits 51 observations and predicts the nine backward cross sections. In Table~\ref{tab:born_scores} \(n\) is the number of fitted coefficients and \(\chi^2_{60}\) uses all 60 observations. The coefficient sets for all three selections are tabulated in \appref{app:coefficients}.

\begin{table}[htbp]
\tbl{Comparison of the Born parametrizations. In the two prediction columns the indicated group is omitted from the fit. JB specifies the Ji--Brodsky powers, and both logarithmic factors are used unless indicated. Each entry refers to the lowest minimum found for the fitted sample; other local minima are discussed below. In $f_C$ the curvature is in the charge direction at $x_0$, $\boldsymbol d\propto\mathsf P(x_0)^{-1}(1,0,0)^{\mathsf T}$. \label{tab:born_scores}}{\begin{tabular}{llrrrr}\toprule
Shape & Change being tested & $n$ & $\chi^2_{60}$ & High (7) & NE4 (9)\\\midrule
$f_m$ & JB & 7 & 83.92 & 6.86 & 23.45 \\
$f_m$ & Common exponent & 7 & 83.93 & 6.90 & 23.60 \\
$f_m$ & Local exponents & 7 & 83.96 & 6.99 & 23.93 \\
$f_m$ & $\Gamma_i=0$ & 7 & 86.38 & 12.99 & 1171.83 \\
$f_m$ & Single logarithm & 7 & 134.16 & 21.43 & 379.17 \\
$f_m$ & No logarithms & 7 & 128.57 & 21.92 & 368.27 \\
$f_\ell$ & No curvature, no logarithms & 6 & 139.80 & 33.36 & 497.22 \\
$f_C$ & Charge curvature, no logarithms & 7 & 81.64 & 7.27 & 50.44 \\
$f_\ell$ & No curvature & 6 & 91.28 & 7.28 & 23.36 \\
$f_{mQ}$ & Magnetic at each transfer & 7 & 84.08 & 7.36 & 23.75 \\
$f_{00}$ & Curvature in $H_{00}$ & 7 & 90.48 & 53.30 & 23.43 \\
$f_5$ & Pole form & 9 & 93.12 & 7.10 & 46.96 \\
$f_m^{\,v}$ & Extra compact curvature & 8 & 83.90 & 10.93 & 23.48 \\
\bottomrule\end{tabular}}
\end{table}

The reference JB value 83.92 agrees with the result reported in Ref.~\refcite{lf}, Sec.~6.5. The common and local exponents give almost the same full residual sum and high-transfer prediction. For this form the data thus favor the running logarithms, and the improvement comes from the two-scale factor \(\mathcal L_4^{4+4\delta_N}\), which describes the evolution of the nucleon factors at \(Q/2\). The fit tests the change of scale from \(Q\) to \(Q/2\) rather than the six-quark exponents. It also depends on the fixed value of \(\Lambda\). Refits of \(f_m\) give 97.28, 84.92, 83.92, 84.83, 86.92 and 200.76 at \(\Lambda=0.15,0.19,0.20,0.21,0.225\) and \(0.30\,\gev\). The last value is large because \(L_4\) becomes small at the lower end of the data.

The two factors are not determined separately. Let \(s_1\) multiply all \(\Gamma_i\) and \(s_2\) multiply the exponent \(4+4\delta_N\). For \(f_m\) the pairs \((s_1,s_2)=(0,0.70)\), \((1,1)\) and \((2,1.33)\) give full sums of 83.73, 83.92 and 84.13 and withheld high-transfer sums of 7.03, 6.86 and 6.99. The fit thus constrains only a combination, approximately \(s_2=0.70+0.30\,s_1\). The larger sums at \(\Gamma_i=0\) in Table~\ref{tab:born_scores} arise because \(s_2=1\) is kept there, and they do not measure the individual exponents. For the charge curvature with \(s_1=0\) the minimum lies at \(s_2\simeq0\). The strength of the logarithms and the direction of the curvature are therefore correlated in these data.

The pairs with \(s_2=0.70\) and 1.33 use an exponent adjusted to the data, whereas \((1,1)\) contains no adjusted exponent. If the theoretical \(\Gamma_i\) are kept (\(s_1=1\)) and \(s_2\) is fitted for \(f_m\), the result is \(s_2=1.00\), with \(\Delta\chi^2=1\) between 0.93 and 1.08, in agreement with the theoretical value. With \(D\) replaced by \(G_{Mp}G_{Mn}\) the fit gives 0.95 \([0.88,1.04]\), and with \(d_D=0.80\,\gev^2\) it gives 0.91 \([0.84,0.98]\). This agreement is again specific to the magnetic form: for the charge curvature the same procedure gives \(s_2=0.32\) \([0.11,0.52]\) with the sum 82.33. Asymptotically the two factors differ, since \(L_4/L\to1\) whereas \(L^{-\Gamma_i}\to0\). Between 1 and \(6\,\gev^2\), however, their logarithms are almost linearly related, with a correlation coefficient of \(-0.996\), which is why the data do not separate them.

These intervals are obtained by refitting all seven coefficients at each \(s_2\) from 60 starting points and taking the lowest minimum. They are not rescaled. Multiplying \(\Delta\chi^2\) by \(\chi^2/\nu=1.61\) gives \([0.91,1.10]\) for the 68\% interval and \([0.82,1.54]\) for the 95\% interval of the dipole result. The fitted \(s_2\) depends on the fixed scale: it is 1.46, 1.08, 1.00, 0.94, 0.84 and 0.71 at \(\Lambda=0.15,0.19,0.20,0.21,0.225\) and \(0.25\,\gev\), and the minimum sums stay between 83.67 and 84.32. The joint surface \(\chi^2(s_2,\Lambda)\) is therefore a valley along which \(s_2\Lambda\) remains within 0.18--0.22 GeV. A common factor on all three \(\Gamma_i\) and on \(4+4\delta_N\) shows the same valley, from 1.74 at \(0.15\,\gev\) to 0.63 at \(0.25\,\gev\). The agreement with the theoretical exponent is thus a consistency check at \(\Lambda=0.2\,\gev\), not a measurement of the exponent. The preference of \(f_m\) for the logarithms does not depend on this choice: without them the sum is 128.57, which is at least 44 above the valley for every scale in this range.

The exponents of the full amplitude follow from Eq.~\eqref{eq:envelope} if the nucleon factors are also given their asymptotic form:
\[
 \Gamma_{\lambda^\prime\lambda}+(4+4\delta_N)=5+\delta^d_{|\lambda^\prime|}+\delta^d_{|\lambda|}=\left(\tfrac{47}{9},\tfrac{283}{54},\tfrac{142}{27}\right)
\]
for \((H_{00},H_{10},H_{1,-1})\). The dipoles in \(D\) reproduce the powers but not these additional logarithms. To test the role of this choice, \(D\) was replaced by other factors normalized at \(x_0\) and all coefficients were refitted (Table~\ref{tab:dfactor}). The logarithms lower the sum of \(f_m\) in every case, by 18 to 74. The form \(f_C\) without logarithms remains between 81.6 and 86.9 except in the last row, so a different nucleon factor does not remove this alternative. The last row corresponds to the full set of asymptotic logarithms. For \(f_m\) it is worse than the reference by 9.7, which supports \(D\) as an empirical factor but shows that the interval is not described by the asymptotic form alone.

\begin{table}[htbp]
\tbl{Residual sums for 60 points after replacing the common factor \(D\), with both logarithmic factors in \(E_i\) and without them. The argument of all nucleon form factors is \(x/4\). The magnetic form factors and \(F_1\) use the parametrization of Ref.~\refcite{kelly}. In the last row \(D\) is multiplied by \((L_4/L_{4,0})^{-(4+4\delta_N)}\). \label{tab:dfactor}}{\setlength{\tabcolsep}{5pt}\begin{tabular}{lrrrrrr}\toprule
&\multicolumn{2}{c}{\(f_m\)}&\multicolumn{2}{c}{\(f_C\)}&\multicolumn{2}{c}{\(f_{00}\)}\\
\cmidrule(lr){2-3}\cmidrule(lr){4-5}\cmidrule(lr){6-7}
Common factor&Log.&None&Log.&None&Log.&None\\\midrule
Dipole, \(d_D=0.71\,\gev^2\)&83.92&128.57&91.05&81.64&90.48&88.87\\
Dipole, \(d_D=0.60\,\gev^2\)&87.66&125.90&86.72&83.17&90.37&91.30\\
Dipole, \(d_D=0.80\,\gev^2\)&85.19&119.83&89.83&82.08&89.98&91.92\\
Dipole, \(d_D=1.00\,\gev^2\)&87.85&105.50&95.78&86.86&88.24&102.43\\
\(G_{Mp}^2\)&83.90&130.76&90.60&81.83&90.69&93.79\\
\(G_{Mp}G_{Mn}\)&84.19&123.83&89.51&82.30&90.84&93.23\\
Isoscalar \(G_M^2\)&99.45&173.57&86.43&83.10&94.53&99.19\\
Isoscalar \(F_1^2\)&87.80&111.04&89.45&82.63&87.99&89.03\\
Dipole with \(L_4^{-(4+4\delta_N)}\)&93.64&113.91&132.53&151.68&114.64&172.50\\
\bottomrule\end{tabular}}
\end{table}

The lowest minimum found for each fitted sample is quoted. The withheld points play no part in this choice. For \(f_m\) without logarithms the 60-point sum has two close minima. The lower one, 128.57, has a contribution of 31.2 from the 12 recoil tensor moments, and its \(G_Q\) changes sign near \(1.9\,\gev^2\). The other, 131.17, has a tensor contribution of 11.7 and the coefficients, in the order of Table~\ref{tab:parameters_full},
\[
 (-0.209351,\,-0.018622,\,-0.201637,\,0.236218,\,0.015723,\,-0.206601,\,0.145283).
\]
The tensor data are already part of the sum, so their poorer description alone is no reason to discard the lower minimum. Leaving out one observation at a time and refitting from each solution gives summed squared prediction errors of 198.7 and 177.7. The difference, \(21\pm26\), does not decide between them. When the high-transfer or the NE4 points are omitted, the lowest minimum belongs to the second branch. With the common normalizations the two values are 123.60 and 127.15. For either solution the omission of the logarithms raises the sum by at least 44.

The sums for the omitted groups use the central coefficients of the reduced fit and do not include their uncertainty. This matters for NE4. Including the nine NE4 points in the fit raises the minimum from 106.14 to 128.57 without logarithms, i.e.\ by 22.4, and from 69.56 to 83.92, i.e.\ by 14.4, with them. The large value 368.27 thus reflects mainly the unconstrained extrapolation of the magnetic amplitude and should not be read as a statistical measure of the preference. For the pole form without NE4 a second minimum, only slightly higher (78.36 instead of 78.22 on the 51 points), gives an NE4 sum of 31.01 instead of 46.96.

The form \(f_C\) without logarithms has \(c=0.407\), whereas with them \(c=0.021\) and the sum is 91.05. A large charge curvature can thus compensate for the omitted factors over the fitted range. Its sum is 2.3 below that of \(f_m\) with the logarithms, a difference too small to select one of the two forms. The NE4 sum is larger, 50.44 against 23.45, but the caveat above applies to it: including the nine points raises the minimum by 11.8 for \(f_C\) and by 14.4 for \(f_m\).

The two solutions imply different form factors. Between 1 and \(6\,\gev^2\) the reference \(f_m\) has one zero of \(G_M\), at \(2.005\,\gev^2\), and no zero of \(G_C\) or \(G_Q\). The form \(f_C\) without logarithms has zeros of \(G_M\) at 1.972 and \(5.159\,\gev^2\) and of \(G_C\) at \(5.303\,\gev^2\). A second zero of \(G_M\) is not specific to the omission of the logarithms: with both factors kept, it occurs at \(5.21\,\gev^2\) for \(f_\ell\) and at \(5.11\,\gev^2\) for \(f_C\). The form \(f_C\) without logarithms was refitted with the position of one zero prescribed. Moving the second zero of \(G_M\) to \(8\,\gev^2\) raises the sum by 10.2, and moving the zero of \(G_C\) there raises it by 3.8. Within this form the first is therefore well determined and the second only weakly.

The present sample can neither confirm nor exclude these zeros. Its tensor moments end at \(1.72\,\gev^2\), its backward cross sections at \(2.77\,\gev^2\), and above that only forward cross sections remain, which mainly fix the sum of the charge and quadrupole terms. Table~\ref{tab:observables} gives the predictions of three descriptions for \(t_{20}\), \(t_{21}\) and \(B(Q^2)\) at \(\theta=30^\circ\). The central values of \(t_{20}\) for \(f_m\) and for \(f_C\) without logarithms have opposite signs at \(5\,\gev^2\), but the intervals overlap. For \(f_C\) the central \(B\) lies near a zero of \(G_M\) and is therefore unstable.

No single observable is sufficient. As a sensitivity test one hypothetical point at \(5\,\gev^2\) with the central value of one form was added and another form was refitted. If \(f_m\) is assumed to be true, a \(t_{20}\) value with an error of 0.1 raises the minimum of \(f_C\) without logarithms by only 4.4 and that of \(f_{00}\) without logarithms by 1.1. A \(t_{21}\) value with the same error raises them by 3.5 and 21.3, and a 20\% measurement of \(B\) by 12.2 and 6.4. If instead \(f_{00}\) without logarithms is true, all three together raise the minimum of \(f_m\) by only about 5. A useful measurement should thus combine \(t_{20}\) and \(t_{21}\) with \(B\). At fixed \(Q^2\) the two tensor moments change little between \(20^\circ\) and \(70^\circ\), while the cross section for \(f_m\) at \(5\,\gev^2\) is 13 times larger at \(30^\circ\) and 37 times larger at \(20^\circ\) than at \(70^\circ\). Smaller angles therefore help statistically, at beam energies of 5.0 and 7.1 GeV instead of 2.7 GeV. The running time has not been estimated. It also requires the analyzing power of a polarimeter for deuterons of 1.1 to 1.3 GeV kinetic energy.

\begin{table}[htbp]
\tbl{Predictions at \(\theta=30^\circ\): central value and central 68\% interval, obtained by sampling the coefficients with the errors scaled by \((\chi^2/\nu)^{1/2}\). \(Q^2\) in \(\gev^2\). \label{tab:observables}}{\setlength{\tabcolsep}{4pt}\begin{tabular}{lcrlrlrl}\toprule
&\(Q^2\)&\multicolumn{2}{c}{\(f_m\), logarithms}&\multicolumn{2}{c}{\(f_C\), none}&\multicolumn{2}{c}{\(f_{00}\), none}\\\midrule
\(t_{20}\)&\(4\)&\(0.56\)&\([0.21,0.65]\)&\(0.04\)&\([-0.15,0.46]\)&\(0.47\)&\([0.27,0.63]\)\\
\(t_{20}\)&\(5\)&\(0.45\)&\([-0.07,0.62]\)&\(-0.53\)&\([-0.80,0.19]\)&\(0.22\)&\([0.00,0.45]\)\\
\(t_{21}\)&\(4\)&\(-0.22\)&\([-0.24,0.01]\)&\(-0.16\)&\([-0.19,-0.11]\)&\(0.30\)&\([0.14,0.34]\)\\
\(t_{21}\)&\(5\)&\(-0.30\)&\([-0.32,0.10]\)&\(-0.03\)&\([-0.16,0.06]\)&\(0.54\)&\([0.28,0.58]\)\\
\(10^{10}B\)&\(4\)&\(42.4\)&\([9.2,59]\)&\(12.6\)&\([6.1,24]\)&\(67.9\)&\([24,89]\)\\
\(10^{10}B\)&\(5\)&\(11.0\)&\([1.4,21]\)&\(0.08\)&\([0.06,2.6]\)&\(48.7\)&\([21,63]\)\\
\bottomrule\end{tabular}}
\end{table}

Additional zeros are not unphysical in themselves, and they are not used as an argument against \(f_C\).

The measurements below \(1\,\gev^2\) in the same data compilation provide a further check. They enter neither the 60-point fit nor the withheld groups. The limit of the fit was lowered in steps and all coefficients were refitted. The samples from 0.9, 0.8 and \(0.7\,\gev^2\) contain 69, 83 and 101 observations. The 41 added observations are 35 cross sections and 6 tensor moments; 33 of them come from the Saclay compilation. Table~\ref{tab:lowq} gives the lowest minimum for every curvature direction at \(r_c=0\), with and without both logarithms.

\begin{table}[htbp]
\tbl{Residual sums after refitting with a lower limit of the fitted range of 1.0, 0.9, 0.8 and \(0.7\,\gev^2\) (60, 69, 83 and 101 observations). Curvature directions as in Table~\ref{tab:profiless} at \(r_c=0\). The linear form has six coefficients, all others seven. \label{tab:lowq}}{\setlength{\tabcolsep}{4pt}\begin{tabular}{lrrrrrrrr}\toprule
&\multicolumn{4}{c}{Both logarithms}&\multicolumn{4}{c}{No logarithms}\\
\cmidrule(lr){2-5}\cmidrule(lr){6-9}
Curvature&1.0&0.9&0.8&0.7&1.0&0.9&0.8&0.7\\\midrule
None (\(f_\ell\))&91.28&100.20&135.89&189.06&139.80&157.55&230.37&303.87\\
\(G_C\) (\(f_C\))&91.05&100.14&135.82&188.98&81.64&100.86&156.31&226.01\\
\(G_M\) (\(f_m\))&83.92&97.71&134.60&179.27&128.57&145.35&217.11&283.35\\
\(G_Q\)&88.58&99.17&135.87&186.23&86.72&103.27&162.44&232.90\\
\(H_{00}\) (\(f_{00}\))&90.48&99.67&135.46&181.27&88.87&99.35&130.67&163.46\\
\(H_{10}\)&84.47&98.28&135.88&185.96&101.15&119.29&187.92&257.73\\
\(H_{1,-1}\)&84.24&98.25&135.62&178.97&110.19&129.69&202.00&280.28\\
\bottomrule\end{tabular}}
\end{table}

The charge curvature without logarithms loses its advantage. Its sum is lower than that of \(f_m\) with the logarithms by 2.3 on the 60 points, but higher by 21.7 from \(0.8\,\gev^2\) and by 46.7 from \(0.7\,\gev^2\). Without the Saclay compilation these differences are smaller, 7.2 and 5.2. When the full extended samples are fitted, \(f_C\) keeps the zero of \(G_C\), at 5.4--5.6 \(\gev^2\).

The logarithms are nevertheless not required for every shape. The curvature in \(H_{00}\) without logarithms, with the 60-point coefficients
\[
 (-0.230819,\,-0.041432,\,-0.189941,\,0.257328,\,-0.037166,\,-0.159350,\,0.514544),
\]
gives 88.87 on the 60 points. From 0.8 and from \(0.7\,\gev^2\) it gives 130.67 and 163.46, the lowest sums in the table; for \(f_m\) with the logarithms they are 134.60 and 179.27. None of its three form factors changes sign between 1 and \(6\,\gev^2\) in these fits. Its predictions for the withheld groups in the original range are 13.26 for the high-transfer points and 20.11 for NE4, against 6.86 and 23.45 for \(f_m\). Without the Saclay compilation it gives 70.49 against 71.57 from \(0.8\,\gev^2\) and 75.54 against 82.52 from \(0.7\,\gev^2\). The data below \(1\,\gev^2\) thus disfavor \(f_C\) without logarithms, but they do not establish the logarithms independently of the shape. The omission of the logarithms remains unfavorable in every range for the linear form and for the \(G_M\), \(H_{10}\) and \(H_{1,-1}\) directions.

With both logarithms kept, the shapes are no longer distinguished from \(0.8\,\gev^2\): all seven sums lie between 134.60 and 135.89, including the linear form. The preference for the magnetic direction therefore rests on the range above \(1\,\gev^2\). Not too much should be read into this check. The parametrization is based on quark counting and is not intended for low transfers, and \(\chi^2/\nu\) for \(f_m\) grows from 1.58 to 1.77 and 1.91 when the limit is lowered to 0.8 and \(0.7\,\gev^2\). The residual sums are diagonal and do not include common normalizations. Therefore \(1\,\gev^2\) is kept as the lower limit of the reference fit.

The precision of the data gives little leverage on the small differences among the three individual exponents, and the extra compact curvature is not required by them. The seven-parameter \(f_m\) is used as the reference. The forms \(f_{00}\) and \(f_{mQ}\) are kept because they respond differently to helicity-conserving and magnetic curvature.

\subsection{Finite-range curvature in the helicity amplitudes}
\label{sec:profiles}
A compact current could modify the spin dependence, the momentum scale,
or both. These effects are separated by comparing forms with the same
number of adjustable coefficients. Write \(\mathsf P(x)\) for the full
linear map in Eq.~\eqref{eq:forms} and \(\boldsymbol e_j\) for a
Cartesian unit vector in the indicated three-dimensional space.
For each trial choose a fixed unit direction \(\boldsymbol d\) and a
length \(r_c\). The test amplitudes are
\begin{align}
 H_i(x)&=K_i(x)\left[a_i+b_iw+c d_i w^2 R_c(x)\right],\nonumber\\
 R_c(x)&=\exp[-r_c^2(x-x_0)/(6(\hbar c_{\rm light})^2)] .
 \label{eq:profiletest}
\end{align}
Here \(\hbar c_{\rm light}=0.19732698\,\gev\,\mathrm{fm}\). At \(x_0\) all three
profiles have unit value. The curvature of the added term is therefore
unchanged at fixed \(c\). For a charge, magnetic or quadrupole
curvature the vector \(\mathsf P(x_0)^{-1}\boldsymbol e_j\) is normalized.
For a single helicity the corresponding unit vector is taken directly.
The magnetic choice with \(r_c=0\) recovers \(f_m\). The length is a
prescribed shape parameter of the additional term. It is not a measured
radius of a six-quark state.

\begin{table}[htbp]
\tbl{Seven-parameter Born fits with JB evolution. Each triplet of columns
gives the full diagonal residual sum and the residual sums for the omitted NE4 and
\(x>4\,\gev^2\) sets after refitting their complements. All entries
within a column have the same data and errors.
\label{tab:profiless}}{\setlength{\tabcolsep}{3.6pt}\begin{tabular}{lrrrrrrrrr}\toprule
&\multicolumn{3}{c}{\(r_c=0\)}&\multicolumn{3}{c}{\(0.30\) fm}&\multicolumn{3}{c}{\(0.50\) fm}\\
\cmidrule(lr){2-4}\cmidrule(lr){5-7}\cmidrule(lr){8-10}
Direction&Full&NE4&High&Full&NE4&High&Full&NE4&High\\\midrule
\(G_C\)&91.05&23.04&14.99&89.62&23.33&10.13&89.64&23.51&8.93\\
\(G_M\)&83.92&23.45&6.86&83.80&19.63&8.25&83.57&20.11&8.38\\
\(G_Q\)&88.58&23.24&10.47&89.00&23.15&7.20&90.03&23.56&7.39\\
\(H_{00}\)&90.48&23.43&53.30&89.40&22.08&17.60&88.08&22.16&12.61\\
\(H_{10}\)&84.47&23.47&19.29&84.21&21.89&11.50&84.69&22.13&10.24\\
\(H_{1,-1}\)&84.24&22.83&7.09&84.41&20.23&7.07&85.49&22.79&7.00\\
\bottomrule\end{tabular}}
\end{table}

The radial fits used eleven starting points, including the magnetic solution and a zero-curvature start, with $|c|\leq1$. The overall sign is fixed as in Appendix~\ref{app:coefficients} for interference. At $r_c=0$ the $H_{00}$ trial coincides with $f_{00}$. All the minima are interior to the tighter bounds and have positive definite numerical Hessians.

Several minima with similar training sums occur for $f_{00}$. The three lowest have training sums 80.320, 84.046 and 84.125 and give 53.30, 40.90 and 6.40 on the withheld points. The first is listed in Table~\ref{tab:parameters_high}. The coefficients of the third are
\[
 (-0.235185,\,-0.037320,\,-0.182371,\,0.379349,\,0.017833,\,0.033123,\,-0.048334).
\]
This solution is connected with the full-sample minimum 90.48: its coefficients change by less than 0.005 when the seven points are restored, and in both cases $G_M$ changes sign at $1.94\,\gev^2$. The full sample, however, contains the seven withheld points, so this connection cannot be used to select the solution, and 6.40 is not an independent prediction. Leaving out one of the 53 training observations at a time gives summed squared prediction errors of 127.7, 123.6 and 115.4. The third solution has the lowest value, but its difference from the first, $12\pm18$, is not significant. For $f_m$ the two lowest training sums, 77.25 and 79.10, correspond to 6.86 and 14.35 on the withheld points, with leave-one-out sums of 113.4 and 111.9. If the predictions of all minima within 9 units of the lowest are averaged with weights $\exp(-\Delta\chi^2/2)$, the withheld sum is 6.87 for $f_m$ and 42.1 for $f_{00}$. The high-transfer prediction of $f_m$ is stable in this sense, whereas that of $f_{00}$ is not. At $Q^2=5.30\,\gev^2$ the values of $|G_M|$ in the three $f_{00}$ solutions are $1.17\times10^{-4}$, $1.03\times10^{-4}$ and $5.80\times10^{-6}$.

At $r_c=0.30$ and $0.50$ fm the lowest training sums for the $H_{00}$ direction are 80.07 and 81.35 and give 17.60 and 12.61. The branch that continues the third solution has training sums of 83.10 and 81.75 and gives 6.41 and 6.43. For the $H_{10}$ direction at $r_c=0$ the training sums 76.86 and 77.12 correspond to 19.29 and 12.39. The seven withheld points cannot select a radius and independently validate it.

The smallest full residual sum occurs for magnetic curvature
at 0.50 fm, only 0.35 below the reference. Changing the magnetic profile
to 0.30 fm improves the NE4 residual sum from 23.45 to 19.63 and worsens the
high-transfer residual sum from 6.86 to 8.25. These comparisons support retaining \(f_m\) as a reference and using
a finite-range \(H_{00}\) term and a double-flip curvature as independent
tests. With 18 choices compared on the same data, small differences should not be overinterpreted. In particular, writing $\kappa=r_c^2x_0/[3(\hbar c_{\rm light})^2]$, one has $R_c=\exp[-\kappa w/(1-w)]$ and $w^2R_c=w^2-\kappa w^3+O(w^4)$. Thus the radius does not change the value, slope or curvature of the added reduced amplitude at the pivot. Its first local effect is a cubic term proportional to the curvature coefficient; an independent higher-order shape may mimic this effect. If the curvature coefficient vanishes, the radius is unidentifiable in this ansatz. The full-sample sums for the helicity-conserving direction differ by only 1.08 between zero and 0.30 fm and by 2.40 between zero and 0.50 fm. These differences do not define a confidence interval for the radius. To constrain it, one would need a test set that was not used to select it.

These shapes cannot be assigned to constituents, for a simple algebraic reason.
If three proposed mechanisms change \(\boldsymbol H\) by the same
vector function \(\boldsymbol v(x)\) times strengths \(c_1,c_2,c_3\),
then the elastic amplitudes depend only on \(c_1+c_2+c_3\). Every elastic
observable has three identical derivative columns, even with arbitrarily
precise tensor data. Distinct current operators, their normalization
in a common scheme, or a reaction with different weights are needed to
lift this degeneracy. Adding a coefficient called a sea or gluon fraction
to Eq.~\eqref{eq:profiletest} would not do so.
\FloatBarrier

\section{Directional Tests of the Nuclear Elastic Current}\label{app:dirtests}
\subsection{Constraints on a magnetic correction}

The backward cross sections are sensitive to \(G_M\), but a magnetic change must also describe the tensor data. To test the magnetic direction alone, the boosted impulse values of \(G_C,G_Q\) are fixed and an independent real \(g=G_M\) is allowed for every measurement. Each cross section then ranges from its value at \(g=0\) to infinity. Each tensor ratio is of the form \(\boldsymbol z^{\mathsf T}N\boldsymbol z/(\boldsymbol z^{\mathsf T}D\boldsymbol z)\), where \(\boldsymbol z=(1,g)^{\mathsf T}\). The real symmetric matrices \(N,D\) are obtained from the corresponding spin numerator and unpolarized denominator. The two generalized eigenvalues give the endpoints of the allowed interval. The sum of squared distances between the measurements and their nearest allowed values, in units of the measured errors, is a lower bound on \(\chi^2\) for any magnetic-only Born correction with these fixed electric form factors.

The bound exceeds the residual sum of \(f_m\) for CD-Bonn, Moscow and the WJC-2 projection (Table~\ref{tab:magbound}). Almost all of it comes from the tensor measurements. DBS leaves a wider range for a magnetic explanation. The test uses one smooth form, with \(x_D=2.84\,\gev^2\), \(z=x/(x+x_D)\), and the measured magnetic normalization \(\mu_d=1.714\) in deuteron magnetons,
\begin{equation}
 G_M=G_M^{\mathrm{IA}}+
 \frac{\mu_d-G_M^{\mathrm{IA}}(0)+d_1 z+d_2 z^2}{(1+x/x_D)^6}.
 \label{eq:gmtrial}
\end{equation}
Here \(x_D\) is the scale already used in \(G_D^2(x/4)\). The two coefficients \(d_1,d_2\) are fitted. This smooth correction still leaves a large discrepancy for DBS. The bound tests the fixed electric input in the Born approximation. An isoscalar current that also changes \(G_C\) or \(G_Q\) can give a different result.

\begin{table}[htbp]
\tbl{Corrections to \(G_M\) alone compared with the 60-point elastic sample. The impulse form factors used here are divided by $G_C^{\mathrm{IA}}(0)$. The last column fits Eq.~\eqref{eq:gmtrial}.\label{tab:magbound}}{\begin{tabular}{lrrr}\toprule
Input & Impulse $\chi^2$ & Lower bound & Smooth correction \\\midrule
CD-Bonn & 3339.01 & 199.01 & 3042.64\\
Moscow & 2620.31 & 188.37 & 2213.78\\
WJC-2 ($S,D$) & 1117.19 & 156.89 & 1051.45\\
DBS ($NN$ sector) & 3036.30 & 12.21 & 2264.79\\
\bottomrule\end{tabular}}
\end{table}

\subsection{Constraints on corrections to the Born current}

The magnetic test can be repeated along a charge, quadrupole, or helicity direction. Each test starts from the same charge-normalized boosted impulse current and varies the stated form factor freely at each observation. The other two retain their impulse values. In the helicity test only \(H_{00}\) is varied, with \(H_{10},H_{1,-1}\) fixed. Equation~\eqref{eq:forms} then gives a correlated change of the three form factors proportional to
\begin{equation}
 \left(\delta G_C,\delta G_M,\delta G_Q\right)
 =\frac{2\,\delta H_{00}}{1+2\eta}\left(\frac{3-2\eta}{6},1,-\frac12\right).
 \label{eq:h00direction}
\end{equation}
This is the form-factor direction tested by the additional curvature in \(f_{00}\). Here the freedom at each point is much larger than in a smooth fit. \appref{app:bounds} gives the construction for both single and paired directions.

\begin{table}[htbp]
\tbl{Lower bounds on diagonal Born $\chi^2$ with independent real changes at each of the 60 observations. The starting form factors are the boosted inputs in Table~\ref{tab:magbound}. Only the specified direction is freed.\label{tab:born_directions}}{\begin{tabular}{lrrrr}\toprule
Input & $G_M$ & $G_C$ & $G_Q$ & $H_{00}$ \\\midrule
CD-Bonn & 199.01 & 7.15 & 88.57 & 0.19 \\
Moscow & 188.37 & 4.03 & 29.54 & 0.29 \\
WJC-2 ($S,D$) & 156.89 & 10.75 & 24.54 & 0.86 \\
DBS ($NN$ sector) & 12.21 & 185.15 & 184.83 & 0.19 \\
\bottomrule\end{tabular}}
\end{table}

For CD-Bonn, Moscow and WJC-2, the \(t_{20}\) data alone contribute 198.83, 187.78 and 156.10 to the magnetic bound. Along the charge direction the irreducible \(t_{20}\) contributions vanish. DBS behaves differently. Either electric direction alone leaves more than 176 units of the residual sum in the cross sections. The helicity-conserving direction can remove most of the discrepancy in all four cases if every point is corrected independently. Small bounds indicate only that the corresponding direction in amplitude space is not excluded by independent, pointwise variations. A single smooth correction must still be tested against all observables and the static moments. In particular, the \(f_{00}\) fit in Table~\ref{tab:born_scores} still has a larger full-sample residual sum than \(f_m\). The directional test identifies a way to probe the residual current once the conventional charge and quadrupole terms are constrained.

\subsection{Common corrections at fixed momentum transfer}

The large magnetic-only residual in \(t_{20}\) can be understood directly. Let \(S=A_{1\gamma}+B_{1\gamma}\tan^2(\theta/2)\) and split it into its electric and magnetic terms,
\begin{equation}
 S_E=G_C^2+\frac{8}{9}\eta^2G_Q^2,\qquad
 S_M=\frac23\eta G_M^2\bigl[1+2(1+\eta)\tan^2(\theta/2)\bigr].
 \label{eq:se_sm}
\end{equation}
At Born level the tensor in the momentum-transfer convention of the data is
\begin{equation}
 t_{20}=-\frac{\tfrac83\eta G_CG_Q+\tfrac89\eta^2G_Q^2+S_M/2}
                 {\sqrt{2}(S_E+S_M)} .
 \label{eq:t20_interp}
\end{equation}
At fixed electric form factors this is a weighted average of the electric-only value and \(-1/(2\sqrt2)\). Varying \(G_M\) can only move the prediction between these endpoints. In particular, it leaves the charge--quadrupole interference in the numerator unchanged. Changing \(H_{00}\) varies that interference by changing \(G_C\) and \(G_Q\) together as in Eq.~\eqref{eq:h00direction}.

In the same momentum-transfer axes the other two recoil tensors are
\begin{equation}
 t_{21}=\frac{2\eta^{3/2}G_MG_Q}{\sqrt{3}\,c_B S},\qquad
 t_{22}=-\frac{\eta G_M^2}{2\sqrt{3}\,S},\qquad
 c_B=\cos(\theta_B/2)=\frac{\cos(\theta/2)}
 {\sqrt{1+\eta\sin^2(\theta/2)}} .
 \label{eq:t21t22}
\end{equation}
Here \(\theta_B\) is the Breit electron scattering angle. The moment \(t_{21}\) measures quadrupole--magnetic interference and is sensitive to the relative sign of \(G_M\) and \(G_Q\). The numerator of \(t_{22}\) depends only on \(G_M\).

The bounds in Table~\ref{tab:born_directions} let each measurement choose its own correction. A physical Born form factor depends on \(x=Q^2\) alone, so all angles and observables at the same \(x\) must use the same amplitude. The residual sum is therefore minimized with one real correction per distinct transfer in a specified direction. The sample has 47 distinct tabulated values. Seven groups have multiple measurements, including the four triples of recoil tensors. Corrections at different transfers are still independent. The polynomial or rational function for each group is minimized as described in \appref{app:shared_method}.

\begin{table}[htbp]
\tbl{Lower bounds on the diagonal Born residual sum when every measurement at a given $Q^2$ shares one real correction. Each column varies only the indicated direction of the boosted, charge-normalized nuclear input.\label{tab:shared_bounds}}{\begin{tabular}{lrrrrrr}\toprule
Input & $G_M$ & $G_C$ & $G_Q$ & $H_{00}$ & $H_{10}$ & $H_{1,-1}$ \\\midrule
CD-Bonn & 365.42 & 15.92 & 237.46 & 28.61 & 62.71 & 23.52 \\
Moscow & 287.56 & 12.98 & 83.69 & 35.58 & 39.66 & 33.06 \\
WJC-2 ($S,D$) & 238.33 & 19.18 & 81.77 & 24.20 & 41.37 & 17.25 \\
DBS ($NN$) & 45.04 & 194.98 & 195.26 & 22.69 & 19.07 & 22.01 \\
\bottomrule\end{tabular}}
\end{table}

For \(H_{00}\) the bounds rise from below one in the pointwise test to 22.69--35.58 when the angles and observables are tied (Table~\ref{tab:shared_bounds}). The largest part of this bound comes from \(t_{21}\), which contributes 16.39, 22.11, 10.85 and 11.07 for CD-Bonn, Moscow, WJC-2 and DBS. A correction that improves \(t_{20}\) must also reproduce the electric--magnetic interference probed by \(t_{21}\). The double-flip direction gives a smaller bound than \(H_{00}\) for all four inputs, and the single-flip direction gives the smallest helicity bound for DBS. The ranking of the pointwise bounds therefore depends on how much physical sharing is required. The bounds with a common correction at fixed transfer still permit unrelated values at neighboring transfers; they are therefore lower bounds rather than predictions of a smooth physical current.

\subsection{Smooth corrections to the impulse amplitudes}

For a more restrictive test, let \(K_i(x)=D(x)E_i(x)(1-w)\) in the notation of Eqs.~\eqref{eq:envelope} and \eqref{eq:shapes}. Add
\begin{equation}
 \delta H_i(x)=K_i(x)\,[p_{i0}+p_{i1}w(x)]
 \label{eq:smooth_helicity}
\end{equation}
to one or more of the boosted impulse helicity amplitudes, keeping the other amplitudes fixed. The coefficients \(p_{i0},p_{i1}\) are dimensionless. The power and logarithmic factors are those of the reference Born fit. At large \(x\), the factor \(1-w\) supplies the additional \(1/x\) relative to the dipole product. The factors \((x_0/x)^{i/2}\) then suppress the one- and two-unit flips by \(1/Q\) and \(1/Q^2\). The test is on the measured transfer range. It does not extrapolate the logarithms to the origin or assume that the impulse current has reached its asymptotic form. A cubic polynomial in \(w\) multiplying \(K_0\) was also fitted. This gives the \(H_{00}\)-only hypothesis the same number of coefficients as a linear shape in two helicities.

\begin{table}[htbp]
\tbl{Smooth additions to the boosted impulse Born amplitudes. The two right columns predict the seven withheld high-transfer cross sections after a fit to the remaining 53 measurements. The lowest minima found are given.\label{tab:shared_smooth}}{\begin{tabular}{lrrrrrr}\toprule
& \multicolumn{4}{c}{Full 60 measurements} & \multicolumn{2}{c}{High-transfer test} \\
\cmidrule(lr){2-5}\cmidrule(lr){6-7}
Input & $H_{00}$ & $H_{00}$ cubic & $H_{00},H_{10}$ & All three & $H_{00}$ cubic & All three \\\midrule
CD-Bonn & 2183.04 & 1307.29 & 206.67 & 92.74 & 2942.37 & 9.62 \\
Moscow & 2096.85 & 1097.29 & 191.87 & 99.66 & 3641.02 & 35.18 \\
WJC-2 ($S,D$) & 708.62 & 383.71 & 114.35 & 96.58 & 1233.33 & 14.96 \\
DBS ($NN$) & 2820.15 & 1621.96 & 208.96 & 87.51 & 6369.61 & 19.33 \\
\bottomrule\end{tabular}}
\end{table}

\begin{figure}[htbp]
\centering\includegraphics[width=.83\textwidth]{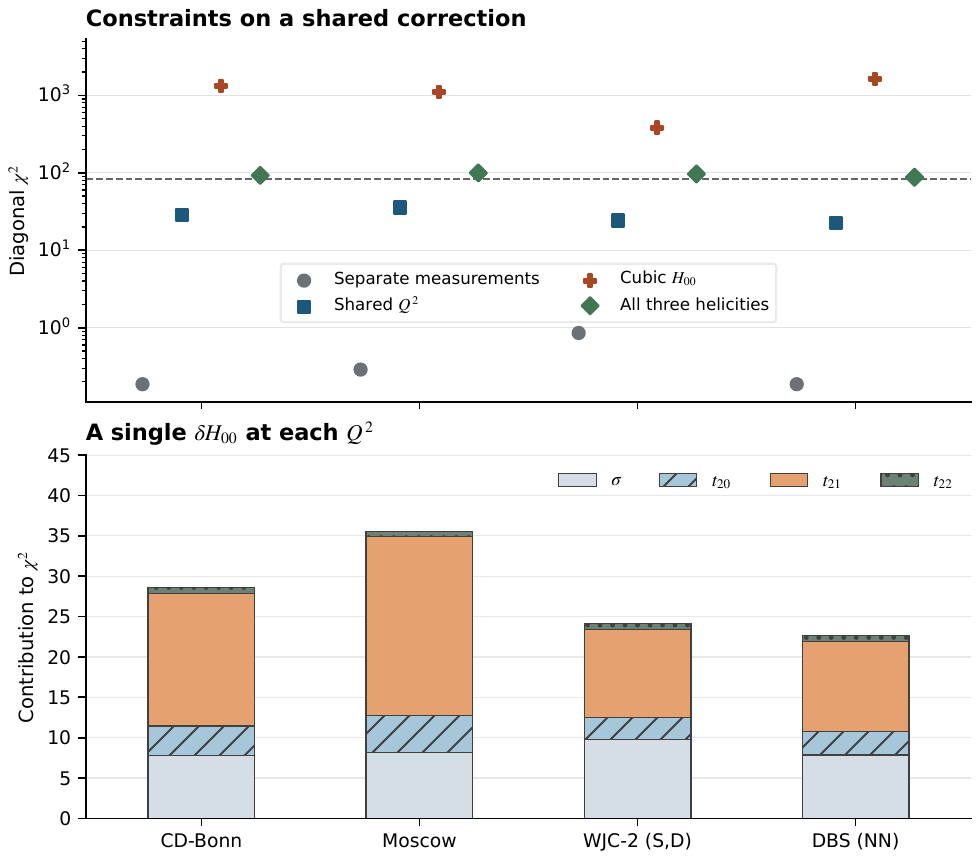}
\caption{Upper panel, separate-measurement and shared-transfer bounds for $H_{00}$, the smooth cubic $H_{00}$ fit and the simultaneous fit in all three helicities. The dashed line is the full-sample residual sum of $f_m$. Lower panel, observable contributions to the shared $H_{00}$ bound. The bounds allow jumps between transfers.}
\label{fig:shared_born}
\end{figure}

Figure~\ref{fig:shared_born} shows the cost of combining measurements and then imposing a smooth shape. With four coefficients all the \(H_{00}\)-only sums remain substantially larger than the reference 83.92. Allowing changes in the other helicities improves the fit to the fixed impulse inputs. Even the six-coefficient versions in Table~\ref{tab:shared_smooth} have larger full-sample and high-transfer residual sums than \(f_m\). Removing the two logarithmic factors from the two-coefficient \(H_{00}\) correction lowers the residual sum for each nuclear input, but the fit remains poor. This result concerns an addition to a fixed impulse current, whereas the logarithms in Table~\ref{tab:born_scores} are tested on parametrizations of the total amplitudes.

The smooth \(H_{00}\) trial and \(f_{00}\) answer different questions. The first keeps the impulse flip amplitudes fixed. In \(f_{00}\) the extra curvature is in \(H_{00}\), while the values and slopes of all three amplitudes may be readjusted. The smooth trial supports using \(f_m\) as the elastic reference and comparing residuals in all three helicities after a matched isoscalar current has been evaluated. It does not exclude an \(H_{00}\) correction on a different nuclear baseline.

\subsection{Common radial dependence of the helicity corrections}

The simultaneous correction in Table~\ref{tab:shared_smooth} allows a different slope for each helicity. A single short-range matrix element might instead have one radial dependence, with different spin factors in the three channels. To test this possibility, keep the same counting and evolution factors and take
\begin{equation}
 \delta H_i(x)=K_i(x)\,a_i^{\rm res}
 \bigl[\cos\varphi+w(x)\sin\varphi\bigr] .
 \label{eq:shared_radial}
\end{equation}
The real numbers \(a_i^{\rm res}\) set the three spin weights of the correction, and \(\varphi\) sets its common slope. After the kinematic and logarithmic factors have been divided out, the ratios of the corrections are independent of \(x\). The two coefficients of \(1,w\) in each channel are proportional to the same unit vector. The angle is restricted to \(-\pi/2\leq\varphi\leq\pi/2\), which also covers a profile that vanishes at the pivot. A nodeless variant requires the bracket to have the same sign throughout the transfer interval. This is a restricted test of a common spatial mechanism. A full interaction current can have distinct radial factors for its electric and magnetic multipoles.

\begin{table}[htbp]
\tbl{One radial profile for three residual helicity amplitudes. The profile is nodeless on the interior of the measured transfer interval. The last two columns are separate predictions after refitting on the complement of each group. The full residual sum with separate functions in the three channels is shown for comparison. \label{tab:radial_rank}}{\begin{tabular}{lrrrr}\toprule
 & \multicolumn{2}{c}{All 60 measurements} & \multicolumn{2}{c}{Common profile, withheld}\\
 \cmidrule(lr){2-3}\cmidrule(lr){4-5}
Input & Common (4) & Separate (6) & $Q^2>4\,\gev^2$ & NE4 \\\midrule
CD-Bonn & 391.68 & 92.74 & 23.79 & 3331.27 \\
Moscow & 270.07 & 99.66 & 68.73 & 1189.70 \\
WJC-2 ($S,D$) & 207.68 & 96.58 & 42.98 & 373.25 \\
DBS ($NN$) & 134.00 & 87.51 & 11.65 & 351.23 \\
\bottomrule\end{tabular}}
\end{table}

The full-sample residual sum of the common profile ranges from 134.00 for DBS to 391.68 for CD-Bonn. Allowing the common bracket to have a node leaves the full-sample minima unchanged. On the seven high-transfer cross sections the common DBS profile does better than the separate six-coefficient additions, 11.65 compared with 19.33, while \(f_m\) gives 6.86. The common-profile prediction for the nine withheld NE4 measurements remains poor. A good fit to the full sample therefore does not guarantee a good prediction for an omitted subset. The gain from separate slopes indicates that a microscopic current must have different radial dependences in its electric and magnetic matrix elements. A compact mechanism with this property is not excluded.

\subsection{Position of the magnetic zero}\label{app:magzero}

The impulse currents differ most in \(G_M\). To find out which part of the wave function is responsible, the \(S\) and \(D\) waves are inserted separately on the two sides of the boosted current of Appendix~\ref{app:impulse}. Table~\ref{tab:zero} gives the result for five potentials at \(Q^2=1.61\,\gev^2\), and the left panel of Fig.~\ref{fig:zero} shows the momentum dependence.

\begin{table}[htbp]
\tbl{Boosted impulse \(G_M\) at \(1.61\,\gev^2\) split into partial waves, its first zero \(x_M\) in \(\gev^2\), and the corrections that the elastic fit requires. The last three columns use \(f_m\) fitted with the linear TPE of the same potential, minus the impulse current with the pion charge. For all potentials the pion charge has the regulator and the kinematic factors of the DBS calculation. The error of the fit is about 0.06 for \(\Delta G_M\) and 0.06--0.14 for \(\Delta H_{1,-1}\). \label{tab:zero}}{\setlength{\tabcolsep}{4.5pt}\begin{tabular}{lrrrrrrrr}\toprule
&\multicolumn{4}{c}{\(10^3G_M\)}&&\multicolumn{3}{c}{\(10^3\times\)}\\
\cmidrule(lr){2-5}\cmidrule(lr){7-9}
Potential&\(SS\)&\(SD+DS\)&\(DD\)&Sum&\(x_M\)&\(\Delta G_M\)&\(\Delta H_{1,-1}\)&\(\|\Delta H\|\)\\\midrule
DBS ($NN$)&$-2.27$&$1.05$&$0.57$&$-0.64$&$1.245$&$1.30$&$-1.27$&$1.44$\\
Paris&$-1.91$&$1.39$&$0.87$&$0.35$&$1.814$&$0.30$&$-0.27$&$0.34$\\
WJC-2 ($S,D$)&$-1.94$&$1.63$&$1.19$&$0.88$&$2.188$&$-0.23$&$0.13$&$0.51$\\
CD-Bonn&$-0.84$&$1.14$&$0.56$&$0.87$&$2.244$&$-0.21$&$-0.14$&$0.45$\\
WJC-1 ($S,D$)&$-2.32$&$2.03$&$1.72$&$1.43$&$2.592$&$-0.77$&$0.60$&$1.23$\\
\bottomrule\end{tabular}}
\end{table}

In its lowest minimum the fit of \(f_m\) without TPE has a zero at \(2.005\pm0.043\,\gev^2\), and the six fits with explicit TPE have it at 1.93--1.98~\(\gev^2\) with similar errors. A second minimum without a zero is discussed in Appendix~\ref{app:sign-b}. The values of this subsection refer to \(1.61\,\gev^2\), where the two solutions agree. The DBS nucleon sector is far below this value. The other four potentials lie on both sides of it. Between DBS and CD-Bonn the \(SS\) term accounts for 95\% of the difference in \(G_M\) at \(1.61\,\gev^2\). In the static integral this is related to the node of the DBS \(S\) wave at 0.59 fm, which removes density from the region \(0.5<r<0.98\) fm, where \(j_0(Qr/2)\) is positive. This explanation is specific to the pair. Between DBS and Paris the three terms contribute about equally, and between DBS and WJC-1 the difference comes from the \(SD\) and \(DD\) terms, although the WJC-1 \(S\) wave also has a node (at 0.30 fm). The position of the zero is therefore a property of the complete wave function and current, not of one node. For DBS and CD-Bonn the static current has its zero at 1.373 and 2.008~\(\gev^2\), and the current with boosted momenta but without spin rotations at 1.236 and 2.226~\(\gev^2\). The Wigner rotations thus shift the zeros by only 0.009 and 0.019~\(\gev^2\); the main relativistic effect comes from the momenta and the vertex.

The required corrections change with the potential as well. \(\Delta G_M\) is positive for DBS and Paris and negative for the other three, and the norm of the helicity residual varies by a factor of four. Inclusion of the TPE amplitudes in the fit changes this norm by at most 10\%, except for Paris, where it grows from 0.25 to 0.34. For CD-Bonn the kinematic factors of the pion charge calculated with its own wave function give \(\Delta H_{1,-1}=-0.21\) instead of \(-0.14\) and a norm of 0.59 instead of 0.45. The pion vertex matters even more. With a monopole cutoff of 1.7 GeV in place of 0.70 GeV the pion contribution to \(10^3G_Q\) of CD-Bonn at \(1.61\,\gev^2\) grows from about 9 to 21--23, and \(10^3\Delta H_{1,-1}\) changes sign, from \(-0.2\) to \(+1.3\). A residual found with one potential and one exchange current is thus not a measure of a universal short-range current.

The isoscalar \(\rho\pi\gamma\) current also acts on \(G_M\). Two estimates of Ref.~\refcite{sp-b} were evaluated: the leading nonrelativistic form and a form with Dirac spinors at zero average nucleon momentum. With the couplings of the CD-Bonn potential they change \(10^3G_M\) of CD-Bonn at \(1.61\,\gev^2\) by \(+0.79\) and \(-0.14\); for DBS with the soft pion vertex the changes are \(+0.06\) and \(+0.45\). The change of sign shows that this current is not under control at these momenta. It is used here only to show the sensitivity of the result.

\subsection{Prediction for recoil polarization}\label{app:recoilpred}

With \(c_B=[1+(1+\eta)\tan^2(\theta/2)]^{-1/2}\), \(y_B=(1-c_B^2)^{1/2}\) and
\(S=G_C^2+\tfrac89\eta^2G_Q^2+\tfrac23\eta(1+2y_B^2/c_B^2)G_M^2\), the Born matrices of Sec.~\ref{sec:refborn} give
\begin{equation}
 t_{21}=\frac{2\eta^{3/2}}{\sqrt3\,c_BS}\,G_MG_Q,\qquad
 P_x=-\frac{4\sqrt\eta\,y_B}{3c_BS}\,G_M\left(G_C+\frac{\eta}{3}G_Q\right).
 \label{eq:recoil}
\end{equation}
\(P_x\) is the recoil vector polarization per unit beam helicity, transverse to the momentum transfer in the scattering plane, with the axis along \((\boldsymbol k\times\boldsymbol k^\prime)\times\boldsymbol q\).\cite{acg} Both observables are linear in \(G_M\), whereas the cross section contains \(G_M^2\). In the region of interest \(G_Q\) is positive in all descriptions, so \(t_{21}\) has the sign of \(G_M\). The factor \(G_C+\eta G_Q/3\) in \(P_x\) is a difference of two comparable terms: the CD-Bonn impulse current without the pion charge has \(G_M>0\) but \(P_x\simeq0\).

The longitudinal polarization and a combination of the two moments isolate the electric factor of the external vertex,
\begin{equation}
 P_z=\frac{2\eta y_B}{3c_B^2S}G_M^2,\qquad
 \mathcal V=P_x+\frac{2y_B}{\sqrt3}t_{21}=-\frac{4\sqrt\eta\,y_B}{3c_BS}G_ME_\perp,\qquad
 \frac{E_\perp}{G_M}=-\frac{\sqrt\eta}{2c_B}\frac{\mathcal V}{P_z}.
 \label{eq:vv}
\end{equation}
The electric factor \(E_\perp\) is the one in Eq.~\eqref{eq:perp}. If all moments are measured at the same \(Q^2\), Eq.~\eqref{eq:bridge} then gives the shift of \(C^L_{22}\) without the separate elastic form factors, apart from the normalization \(G_M/S\). At \(1.55\,\gev^2\) and \(60^\circ\) the reference fit gives \(\mathcal V=0.0667\pm0.0057\) and \(P_z=0.0024\). The smallness of \(P_z\) limits this route in practice.

\begin{table}[htbp]
\tbl{Predicted recoil moment \(t_{21}\) at \(\theta=20^\circ\); \(Q^2\) in \(\gev^2\). The second column uses \(f_m\) fitted with the CD-Bonn TPE amplitudes; the number in parentheses is the parametric error of the last digit. The interval covers the 95\% ranges of the six TPE inputs and of the fit without TPE. The last two columns are impulse currents with the pion charge. \label{tab:pred}}{\begin{tabular}{rrrrr}\toprule
\(Q^2\)&\(t_{21}\)&Interval&DBS&CD-Bonn\\\midrule
$1.30$&$0.124(6)$&$[0.112,\,0.139]$&$-0.012$&$0.147$\\
$1.40$&$0.102(6)$&$[0.091,\,0.118]$&$-0.032$&$0.127$\\
$1.55$&$0.072(6)$&$[0.060,\,0.088]$&$-0.059$&$0.100$\\
$1.70$&$0.044(6)$&$[0.031,\,0.061]$&$-0.086$&$0.076$\\
$1.85$&$0.017(6)$&$[0.003,\,0.036]$&$-0.114$&$0.054$\\
$2.00$&$-0.008(7)$&$[-0.024,\,0.013]$&$-0.142$&$0.033$\\
$2.20$&$-0.039(8)$&$[-0.060,\,-0.013]$&$-0.186$&$0.006$\\
\bottomrule\end{tabular}}
\end{table}

\begin{figure}[htbp]
\centering\includegraphics[width=\textwidth]{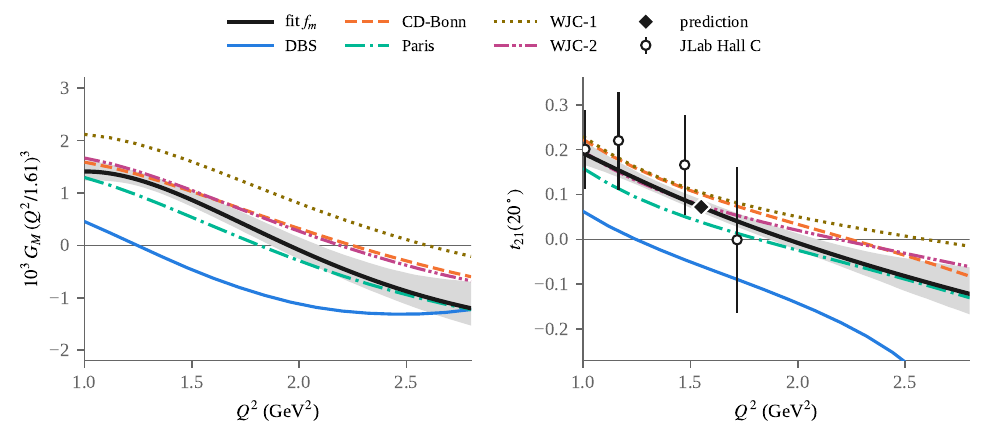}
\caption{Left: magnetic form factor multiplied by \(10^3(Q^2/1.61)^3\) for the fit \(f_m\) with the CD-Bonn TPE amplitudes and for five impulse currents. Right: recoil moment \(t_{21}\) at \(20^\circ\); the nuclear curves include the pion charge, with the kinematic factors computed at \(1.61\,\gev^2\). The bands cover the 95\% parametric ranges of the fits with six TPE inputs and without TPE. The measured points\cite{tensor} were taken at 20--30\(^\circ\), where the angular dependence of \(t_{21}\) is below 3\%.}\label{fig:zero}
\end{figure}

Table~\ref{tab:pred} and the right panel of Fig.~\ref{fig:zero} give the predictions. At \(1.55\,\gev^2\) and \(20^\circ\) the fit gives \(t_{21}=0.072\pm0.006\), while the DBS current gives \(-0.059\). This value was tested in four ways. (i) A fit without the four measured \(t_{21}\) gives \(0.072\pm0.006\), a fit without all 12 tensor moments \(0.074\pm0.007\), if the minimum adjacent to the reference one is followed. (ii) The six TPE inputs give 0.072--0.077. (iii) The form \(f_m\) was replaced by each of the five impulse currents of Table~\ref{tab:zero} with the pion charge, and smooth corrections, quadratic in \(w\), with nine coefficients were added to \(G_C,G_M,G_Q\). The residual sums are 82.6--85.1, and \(t_{21}\) is 0.069--0.072 with an error of 0.007. (iv) Forcing \(t_{21}=0\) at this point raises the residual sum of \(f_m\) by 40, and the DBS value raises it by 46.

Three limitations follow from the same tests. First, the sign is already determined by the existing data within these smooth parametrizations, mainly by the NE4 cross sections: without them the error grows to 0.026. A measurement would test the one-photon description and its smoothness, not discover the sign. Second, any current fitted to the 60 points gives the same number, so the prediction does not favor the quark-based form over a corrected nuclear current. Third, cross sections alone do not predict the tensor moments uniquely. A fit of \(f_m\) to the 48 cross sections has three minima within 3 units of the lowest, 77.64, 79.40 and 80.27. The second describes the 12 tensor moments with a sum of 4.6, the other two with 92 and 196. The moment \(t_{20}\) is needed to select it.

For \(P_x\) at \(1.55\,\gev^2\) and \(60^\circ\) the reference fit gives \(0.0171\pm0.0039\), the six TPE inputs 0.0133--0.0171 and the five corrected nuclear currents 0.0157--0.0167. DBS with the pion charge gives \(-0.022\), the other four potentials \(+0.013\) to \(+0.035\). The relative error is three times larger than for \(t_{21}\). For a perfect polarimeter a separation of the fit from DBS by three standard deviations requires about 530 analyzed events with \(t_{21}\) at \(20^\circ\) and 6200 with \(P_x\) at \(60^\circ\) and 80\% beam polarization. Since the cross section is 16 times larger in the first case, \(t_{21}\) needs about 190 times less time, apart from the different polarimeters. An error of 0.043 on \(t_{21}\) is sufficient. The published errors of the Hall C experiment are 0.11 at 1.47 and 0.16 at 1.72~\(\gev^2\).\cite{tensor} The interference of the Born and TPE amplitudes for an electron beam shifts \(t_{21}\) at these two points by \(+0.007\) in all six models. This is comparable with the parametric error, so an electron measurement does not have to be combined with a positron one. The shift is not included in Table~\ref{tab:pred}. Radiative corrections other than the calculated TPE have to be applied to the data.

\subsection{Is the zero of the magnetic form factor established?}\label{app:sign-b}

The cross section contains \(G_M^2\), so data near a minimum do not tell whether \(G_M\) changes sign. All local minima of the fits were therefore examined. The sample allows two solutions. In the first \(G_M\) crosses zero near \(2\,\gev^2\); in the second it stays positive and only decreases. For \(f_m\) the residual sums are 83.92 and 88.54. With the TPE amplitudes included at linear order they become 83.6--84.8 and 85.6--87.5, and the difference, 0.8--3.9, depends on the potential used for TPE. The other shapes show the same ambiguity (Table~\ref{tab:sign}). For \(f_{00}\) without logarithms the lowest minimum itself has no zero. With the scale factor \((\chi^2/\nu)^{1/2}\simeq1.25\) the preference for a zero is below two standard deviations. The position 1.93--2.01~\(\gev^2\) is therefore conditional on its existence.

\begin{table}[htbp]
\tbl{Solutions with and without a zero of \(G_M\) near \(2\,\gev^2\). The upper part gives the lowest residual sum of each type (none: no such minimum within 14 units). The lower part gives ranges for \(f_m\) with six TPE inputs: \(t_{21}\) at \(20^\circ\) without the TPE shift, and the electron cross section at \(175.15^\circ\) in 0.1 fb/sr with TPE.\label{tab:sign}}{\begin{tabular}{lccc}\toprule
&Zero&No zero&Data\\\midrule
\(f_m\), logarithms&83.92&88.54&\\
\(f_m\) with TPE, six inputs&83.6--84.8&85.6--87.5&\\
\(f_C\), logarithms&91.05&92.54&\\
\(f_{00}\), logarithms&90.48&91.25&\\
\(G_Q\) curvature, logarithms&88.58&91.96&\\
\(f_C\), no logarithms&81.64&none&\\
\(G_Q\) curvature, no logarithms&86.72&none&\\
\(f_{00}\), no logarithms&none&88.87&\\\midrule
\(t_{21}\), \(1.55\,\gev^2\)&0.072--0.077&0.065--0.068&\\
\(t_{21}\), \(2.5\,\gev^2\)&\(-0.091\) to \(-0.078\)&0.040--0.055&\\
\(t_{21}\), \(3.0\,\gev^2\)&\(-0.163\) to \(-0.141\)&0.087--0.111&\\
\(d\sigma/d\Omega\), \(1.98\,\gev^2\)&0.20--0.22&0.52--0.54&\(0.38\pm0.17\)\\
\(d\sigma/d\Omega\), \(2.48\,\gev^2\)&0.21--0.22&0.12--0.14&\(0.31\pm0.11\)\\
\bottomrule\end{tabular}}
\end{table}

Two measurements can decide (Fig.~\ref{fig:high}). The first is the backward cross section near the minimum. At \(1.98\,\gev^2\) and \(175.15^\circ\) the two solutions differ by a factor of 2.5, and this factor is stable for all six TPE inputs. The NE4 point\cite{ne4} lies halfway between them. An error of 0.10 in the same units, 1.7 times smaller than the published one, would separate them by three standard deviations. TPE cannot be omitted here: it changes the cross section by \(+8\) to \(+33\%\) at \(1.98\,\gev^2\), and at 2.2--2.5~\(\gev^2\) by up to \(-34\%\) in the first solution and up to \(+46\%\) in the second. The second measurement is \(t_{21}\) at 2.5--3~\(\gev^2\), whose sign differs. The electron TPE shift is only 0.003--0.016 at the three settings of the sample at 2.5 and 3.0~\(\gev^2\) (\(8^\circ\) and \(28^\circ\)). A separation by three standard deviations requires an error of 0.04 at 2.5 and 0.08 at 3.0~\(\gev^2\). Scaling the Hall C result, whose error on \(t_{21}\) is 0.16 at \(1.72\,\gev^2\), with the cross sections at \(20^\circ\) gives about 180--210 times its statistics, against about eight times for the separation of DBS from the fit at \(1.55\,\gev^2\). The backward cross section is therefore the more realistic test of the zero, and \(t_{21}\) at \(1.55\,\gev^2\) of the nuclear currents.

At higher transfer the discrimination between Born shapes grows, but the rate falls faster. For \(t_{21}\) at \(20^\circ\) the product of the cross section and the squared difference between the two solutions is largest at 2.2--3~\(\gev^2\) and seven to eight times smaller at \(5\,\gev^2\). There the 95\% range of \(f_m\) at \(30^\circ\), obtained by profiling the residual sum over both solutions with the same scale factor, is \([-0.48,0.54]\). A Gaussian propagation around the lowest minimum gives a much narrower range and is misleading. The TPE shift of \(t_{20}\) near \(5\,\gev^2\) reaches 0.1 and changes sign between the potentials.

\section{Correlation between the Elastic Fit and Diagram Corrections}\label{app:absorb}
\subsection{Absorption of two-photon corrections into the Born fit}
\label{sec:projection}

The omission test keeps the Born parameters fixed. To see what happens when they are allowed to move, let \(O_i^B\) be the prediction at the seven-parameter \(f_m\) minimum. For this test each diagram shift is measured from Born, with
\begin{equation}
 d_i=\frac{O_i^{B+2\gamma}-O_i^B}{\delta O_i},\qquad
 J_{ij}=\frac{1}{\delta O_i}\frac{\partial O_i^B}{\partial p_j},\qquad
 P_\parallel=\frac{\|\Pi_J d\|^2}{\|d\|^2}.
 \label{eq:proj}
\end{equation}
Here \(p_j\) are the Born coefficients, \(\delta O_i\) are the experimental errors and \(\Pi_J\) projects onto the columns of \(J\). All 48 cross sections and 12 tensor measurements are used. The columns have rank seven. The least-squares residual of the linearized Born adjustment is \(d_\perp=(1-\Pi_J)d\). The projection gives the fraction of the squared change in the observables that a local Born adjustment can reproduce in error units. Its interpretation is local to the chosen fit.

\begin{table}[htbp]
\tbl{Fractions \(100P_\parallel\) in percent for the fixed diagrams. The last two columns give the residual norm for the sum \(I+II+\Delta\) in the linear and nonlinear Born calculations.\label{tab:proj}}{\begin{tabular}{lrrrrr}\toprule
Input & \(I+II+\Delta\) & \(II\) & \(\Delta\) & \(\|d_\perp\|\) & Nonlinear\\\midrule
CD-Bonn & 90.8 & 95.4 & 88.0 & 0.538 & 0.518\\
Moscow  & 54.0 & 93.3 & 49.1 & 1.702 & 1.716\\
DBS     & 67.8 & 91.5 & 49.4 & 1.629 & 1.630\\
\bottomrule\end{tabular}}
\end{table}

In the nonlinear check a pure Born curve is fitted to \(O_i^B+\delta O_i\,d_i\) at the same kinematics. This keeps the diagram correction fixed while testing the curvature of the Born fit. The type-II term alone closely follows a change of Born parameters for all three inputs. The resonance term has a larger orthogonal component for Moscow and DBS than for CD-Bonn. The three fractions refer to different vectors of observable shifts and cannot be added. In particular, they are not fractions of the two-photon amplitude; the projected shifts themselves interfere. With matched electron and positron measurements of equal precision, the common Born derivative is \((J,J)\) and a charge-odd shift is \((d,-d)\). Their scalar product vanishes.

\begin{figure}[htbp]
\centering
\includegraphics[width=.88\textwidth]{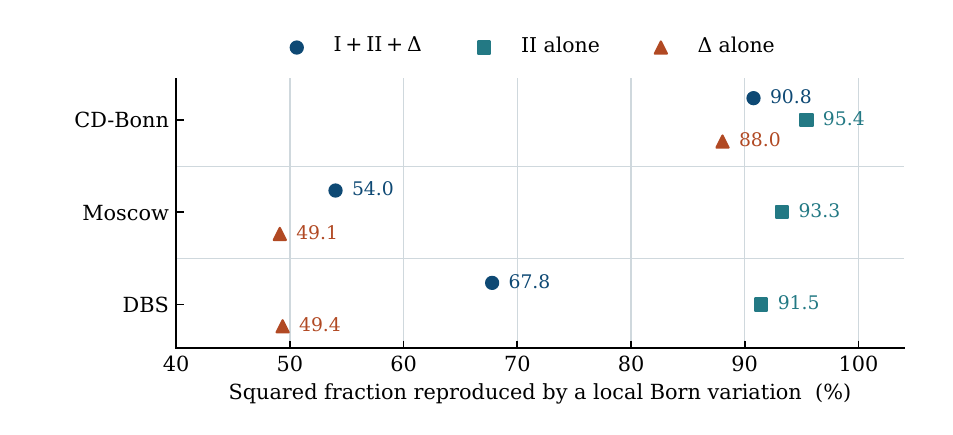}
\caption{Fraction of each squared diagram shift that a variation of the seven Born coefficients reproduces to first order. Each marker uses the same error weights and the same reference minimum.}
\label{fig:proj}
\end{figure}

The distinction between a change of shape and a change of the overall response can be tested with a scalar multiplier. Let \(y=\sqrt{1+\eta}\sin(\theta/2)/\sqrt{1+\eta\sin^2(\theta/2)}\) and \(x=Q^2\). Multiply the Born amplitude by \(1+\epsilon y F_M^2 u\), where \(F_M=3/[2(1+y^2)]\) and \(u=\ln(1+x/x_s)/\ln(1+x_0/x_s)\), with \(x_s=1.75\,\gev^2\). This \(F_M\) is an angular weight. The cross section changes by \(2\epsilon y F_M^2 u\) in relative units and the recoil ratios are unchanged to first order. The normalization \(\epsilon\) cancels in Eq.~\eqref{eq:proj}. At the JB minimum \(P_\parallel=0.9402\) for this multiplier. Evaluating the same fixed microscopic shifts with the derivatives of the local-exponent fit gives \(0.906,0.540,0.677\) for CD-Bonn, Moscow and DBS. The dependence on the current is much larger than the change of tangent space induced by the two logarithmic prescriptions. The scalar multiplier is used only for this comparison and for varying the external elastic input below.

\section{Dependence on Individual Threshold Currents}\label{app:thresholdswitch}
The current-omission test uses the bin-integrated matrix \(G_{ab}=\int d\mu\,\operatorname{Re}(M_a^*M_b)\) of the five currents in Eq.~\eqref{eq:joint}. Here \(d\mu\) contains the kinematic weight in Eq.~\eqref{eq:slacavg}, the phase space and the spin average. A dropped current has its amplitude coefficient set to zero. Removing an amplitude also removes its interference with every retained term. \(c_M\) and the capture normalization of \(M_{1,2}\) are kept fixed during each test. In the mixed-current model, removing both \(\pi\) and \(\Delta\) changes \(X\) only from 26.92 to 27.00, yet changes one bin by 4.37 of its errors (Table~\ref{tab:thr_off} and Fig.~\ref{fig:thr_off}). The resonance term alone changes a bin by 0.63 errors in that model and by up to 1.68 in the conventional models. The pion and resonance currents must therefore be tested at the level of individual bins.

\begin{table}[htbp]
\tbl{Diagonal residual sum $X$ on the eight SLAC bins at fixed current coefficients. The last column omits the higher final waves.\label{tab:thr_off}}{\begin{tabular}{lrrrrr}\toprule
Current & Full & $-\pi$ & $-\Delta$ & $-\pi-\Delta$ & No higher\\\midrule
CD-Bonn & 297.05 & 4328.67 & 200.84 & 3582.71 & 261.89\\
Moscow & 67.22 & 765.18 & 36.22 & 578.16 & 52.44\\
DBS & 255.75 & 904.16 & 197.47 & 757.56 & 225.17\\
DBS, mixed & 26.92 & 36.14 & 27.91 & 27.00 & 26.77\\
\bottomrule\end{tabular}}
\end{table}

\section{Low-Mass Spin Correlation and Dependence on the Retained Channels}\label{app:lowcut}
\noindent\emph{Scope of Appendices~\ref{app:lowcut}--\ref{sec:sd}.} These appendices use intermediate states restricted to low excitation energies (10--135 MeV). They identify the channels, current terms and elastic inputs that control the spin correlation. Their signs are not predictions: the continuum above 130 MeV changes $C^L_{22}$ by several tenths of a percentage point and reverses the sign of the conventional result (Sec.~\ref{sec:spinmain} and Appendix~\ref{sec:openchannels}).

The first test uses the two settings at \(Q^2=1.49\) and \(1.61\,\gev^2\), \(\theta=175.15^\circ\). Without mixed currents the joined-vertex result for \(C^L_{22}\) is \(+0.0325\%\) and \(+0.0878\%\). The mixed current gives \(-0.0584\%\) and \(-0.0425\%\). In this restricted window the opposite signs persist for the four nuclear inputs with static and boosted vertices. Replacing \(f_m\) by \(f_{mQ},f_{00},f_\ell\), or the nine-parameter pole form \(f_5\), with a consistent new elastic cut, does not change this. Across these five fitted inputs the mixed-current values run from \(-0.0740\%\) to \(-0.0561\%\) at the first setting and from \(-0.0596\%\) to \(-0.0402\%\) at the second. Near \(1.74\,\gev^2\) the mixed-current value is close to zero and its sign depends on the nuclear elastic vertex.

Table~\ref{tab:spin_off} reports the changes on removing selected blocks. Deleting all higher waves can preserve both signs through cancellation between omitted \(P\) and \(D\) contributions. Removing \(P\) or \(D\) alone reverses one of the signs for some vertices at both settings. The two singlet LL terms from \({}^1P_1\) and \({}^1D_2\) are individually small in these observables. Removing them together with the calculated low-energy \({}^3S_1\)--\({}^3D_1\) continuum changes \(C^L_{22}\) at the two settings by at most 0.00088 percentage points across the nuclear vertices and preserves both signs. Over the 52 settings with the joined vertex the respective maximum changes in \(T_{11},C^L_{21},C^L_{22}\) are 0.0055, 0.0114 and 0.0029 percentage points. This reduction leaves the deuteron bound-state \(D\) wave, the singlet \({}^1S_0\), the elastic cut and the important TT, TL and LL terms in the other channels.

\begin{table}[htbp]
\tbl{Largest $|\Delta C^L_{22}|$ in percentage points. $\Delta_{52}$ uses the joined vertex on all 52 settings. $\Delta_{\rm back}$ covers the tested vertices at 1.49 and $1.61\,\gev^2$. The last column gives sign survival at the two settings.\label{tab:spin_off}}{\begin{tabular}{lrrc}\toprule
Change of input & $\Delta_{52}$ & $\Delta_{\rm back}$ & Signs\\\midrule
Elastic cut & 0.0348 & 0.0221 & yes, yes\\
\({}^1S_0\) cut & 0.59 & 0.458 & no, no\\
All higher waves & 1.28 & 0.101 & yes, yes\\
$P$ waves & 1.28 & 0.434 & no, no\\
$D$ waves & 0.346 & 0.487 & no, no\\
All TL and LL & 0.325 & 0.254 & yes, no\\
All LL & 0.119 & 0.152 & yes, yes\\
LL in \({}^1P_1,{}^1D_2\) & 0.000269 & 0.000358 & yes, yes\\
Low triplet and singlet LL & 0.00288 & 0.000878 & yes, yes\\
Five channels to plane waves & 0.147 & 0.00399 & yes, yes\\
\bottomrule\end{tabular}}
\end{table}

\begin{figure}[htbp]
\centering\includegraphics[width=.98\textwidth]{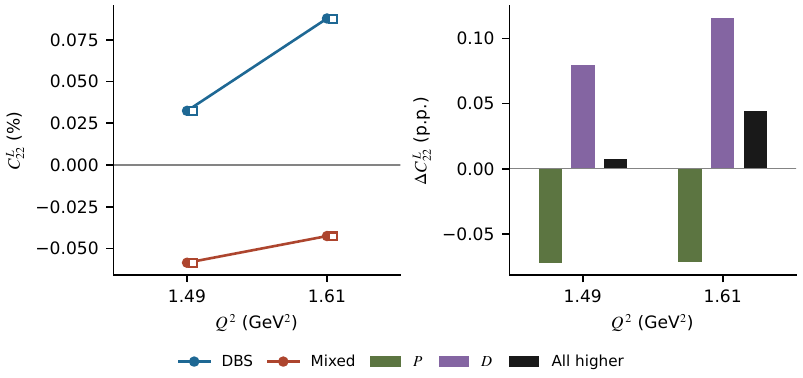}
\caption{Two backward settings with the joined elastic vertex. Left, the conventional and mixed currents. Circles show the full result and offset open squares the reduced calculation. Right, the change accounted for by the indicated higher-wave group.}
\label{fig:spin_off}
\end{figure}

As a separate test, interacting amplitudes are replaced by free ones in the same channels and intervals. Keeping interacting \({}^3P_0\), \({}^3P_2\)--\({}^3F_2\) and \({}^1D_2\) among the eight higher channels, while using free amplitudes for the other five, changes the two backward results by at most 0.0040 percentage points and preserves both signs. The same choice changes \(C^L_{22}\) by up to 0.147 percentage points on the full joined-vertex sample. It is a local comparison. A fully angle-integrated free continuum with channel-by-channel interaction replacements would need a two-virtuality calculation of the free matrix.

The retained, phase-projected absorptive norm reaches 0.47 of the Born norm for some nuclear inputs near the magnetic minimum. A squared-norm contribution on that scale is about 0.22 of the Born rate in the phase-projected model. This is a measure of the limitation of the interference expansion. At the two selected settings the ratio with the joined vertex is at most 0.069. Even there the changes in \(C^L_{22}\) under a change of Born input mostly arise from the interference of \(B\) with the fixed \(np\) cut. A quantitative test requires constraining \(B\) and the continuum together.

\FloatBarrier
\section{Constraints from Breakup on the Elastic Spin Correlation}\label{app:contchecks}

Thermal capture fixes the common threshold matrix element in Eq.~\eqref{eq:joint}. The relative coefficient \(c_M\) is determined by the shapes of the two form factors at finite transfer. The eight SLAC bins are divided at the midpoint, with the experimental elastic-reference transfer \(Q^2_{\mathrm{el}}\) used to order them. For each training set the bin rates are quadratic in \(c_M\). The residual sum is a piecewise quartic because of the asymmetric errors. Its minimum is found by checking the stationary points and the boundaries at which the sign of a residual changes. The optimum moves from \(3.946\) on the lower bins to \(2.630\) on the upper bins. The latter fit improves the description of the lower bins substantially, whereas the fit to the lower bins improves the upper-bin sum only from 63.09 to 59.06 (Table~\ref{tab:transfer}). These transfers within one experiment leave an uncertainty in the relative current strength.

\begin{table}[htbp]
\tbl{Calibration of the mixed DBS current at fixed thermal capture. Each four-bin fit is evaluated on its complement. $X_{\rm conv.}$ uses the conventional current on those same withheld bins.\label{tab:transfer}}{\begin{tabular}{lrrrr}\toprule
Bins used in fit & $c_M$ & $X_{\rm fit}$ & $X_{\rm withheld}$ & $X_{\rm conv.}$ \\\midrule
All eight & 3.245 & 26.92 & -- & --\\
Lower four ($Q_{\mathrm{el}}^2\leq1.74\,\gev^2$) & 3.946 & 4.48 & 59.06 & 63.09\\
Upper four ($Q_{\mathrm{el}}^2\geq1.99\,\gev^2$) & 2.630 & 0.67 & 48.60 & 192.66\\
\bottomrule\end{tabular}}
\end{table}

\begin{figure}[htbp]
\centering\includegraphics[width=.98\textwidth]{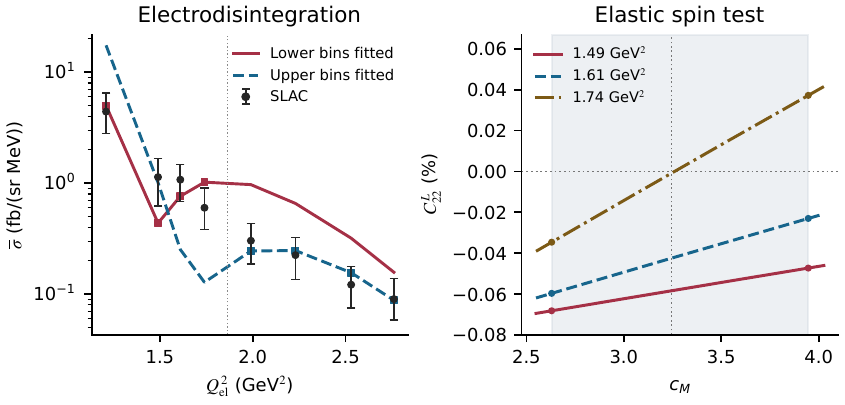}
\caption{Left, the two calibrations of the mixed current to SLAC electrodisintegration. Squares mark the bins used in each fit. Right, the resulting $C^L_{22}$ at $175.15^\circ$ with the joined elastic vertex. The shaded interval spans the split-fit values of $c_M$. The dotted vertical line marks the all-bin fit.}
\label{fig:transfer}
\end{figure}

At the two vertices in Eq.~\eqref{eq:singletcut} the current is linear in \(c_M\). The singlet cut is therefore \(A_0+c_MA_1+c_M^2 A_2\). The three matrices at each elastic setting are evaluated by integrating at three values of \(c_M\). Their sum agrees with a separate integration at the all-bin coefficient. The elastic cut and other continuum channels are kept fixed. With the joined vertex, varying \(c_M\) between the two split-fit values gives \([-0.0683,-0.0473]\%\) and \([-0.0597,-0.0231]\%\) at 1.49 and \(1.61\,\gev^2\), respectively. The signs remain opposite to the conventional ones for every value in that interval in all 28 combinations of vertices and grids tested at each setting. At \(1.74\,\gev^2\) the same variation takes the result through zero (Fig.~\ref{fig:transfer}). At \(1.98\,\gev^2\) both current choices give positive values for the joined vertex.

The small size of the asymmetry also makes omitted amplitudes important. Let \(Y=(\tau_{22}-\tau_{22}^{\dagger})/(2i)\) and let \(N_1=\sum_h h\Tr(\mathcal I_hY)\) be the numerator from Eq.~\eqref{eq:todd}. The norm is \(\|U\|^2=\sum_h\Tr(U_h^\dagger U_h)\). At interference order the smallest unrestricted absorptive change that can bring the numerator to zero has relative norm
\begin{equation}
 r_A=\frac{|N_1|}{2\|B\|\,\|BY\|} .
 \label{eq:rtol_a}
\end{equation}
This follows by maximizing the change of the spin trace at fixed norm. A real dispersive matrix contributes to this observable through interference with the absorptive matrix. To assess that sensitivity, consider the truncated matrix \(B+R+iA\) in the phase convention with real Born and dispersive covariants, with the common absorptive phase along \(B\) removed. Write \(N_{AA}=\sum_h h\Tr(A_h^\dagger A_hY)\). The smallest real perturbation in the six-covariant subspace \(\mathcal R\) that brings the numerator to zero has relative norm
\begin{equation}
 r_R=\frac{|N_1+N_{AA}|}{\|B\|\,\|\Pi_{\mathcal R}\operatorname{Re}(2hi A_hY)\|} ,
 \label{eq:rtol_r}
\end{equation}
where \(\Pi_{\mathcal R}\) is the real orthogonal projection and its argument denotes the pair of helicity matrices. Because the real part of the amplitude gives zero trace on its own, the numerator is affine in \(R\). The factor in the denominator of the observable is positive and cannot change the sign. The ratio \(r_R\) measures the sensitivity to the real part within the truncated amplitude, where terms beyond two-photon exchange are unspecified.

\begin{table}[htbp]
\tbl{Distance to a zero of $C^L_{22}$ with the joined vertex at $175.15^\circ$. $C^L_{22}$ is in percent. The last two columns are perturbation norms in percent of the Born norm, each varied separately. The mixed rows use the all-bin calibration.\label{tab:signbudget}}{\begin{tabular}{lrrrr}\toprule
Current & $Q^2$ ($\gev^2$) & $C^L_{22}$ & $100r_A$ & $100r_R$ \\\midrule
Conventional & 1.49 & $+0.0325$ & 0.0252 & 0.438\\
Mixed & 1.49 & $-0.0584$ & 0.0453 & 0.858\\
Conventional & 1.61 & $+0.0878$ & 0.0661 & 0.820\\
Mixed & 1.61 & $-0.0425$ & 0.0320 & 0.427\\
\bottomrule\end{tabular}}
\end{table}

Among the calibrations tested at \(1.61\,\gev^2\), the lower-bin fit is the most sensitive to an omitted contribution. In that case an absorptive change of \(0.0173\%\) of the Born norm, or a real change of \(0.225\%\) in the truncated model, can bring the result to zero in the most effective direction. These are tolerance scales. Estimating whether the actual omitted currents fall below them requires an extension of the amplitude calculation.

\subsection{Real and absorptive changes within six covariants}

The absorptive distance in Eq.~\eqref{eq:rtol_a} allows any complex spin matrix at interference order. For a physical elastic amplitude only six covariants are available. This restriction applies to both the real and the absorptive changes, and the sign is evaluated in the truncated amplitude \(B+iA\). This also shows how two omitted terms might act together. \appref{app:sign} gives the projection and a sufficient bound for simultaneous changes. Both distances are evaluated over the continuous interval between the two SLAC calibrations, including all interior extrema.

\begin{table}[htbp]
\tbl{Smallest individual covariant perturbations that can erase the $C^L_{22}$ sign for the mixed current. Entries are percentages of the Born norm and are minimized over $2.630\leq c_M\leq3.946$. The last two columns also minimize over all elastic vertices.\label{tab:covsign}}{\begin{tabular}{lrrrr}\toprule
 & \multicolumn{2}{c}{Joined vertex} & \multicolumn{2}{c}{All tested inputs} \\
 \cmidrule(lr){2-3}\cmidrule(lr){4-5}
 $Q^2$ ($\gev^2$) & Absorptive & Real & Absorptive & Real \\\midrule
 1.49 & 0.04705 & 0.678 & 0.02431 & 0.674 \\
 1.61 & 0.02126 & 0.225 & 0.00980 & 0.193 \\
 1.74 & 0 & 0 & 0 & 0 \\
 \bottomrule\end{tabular}}
\end{table}

The mixed-current sign at \(1.74\,\gev^2\) already passes through zero as \(c_M\) varies. At the first two settings it survives calibration, but the most sensitive nuclear input at \(1.61\,\gev^2\) admits a zero with an absorptive change of order \(10^{-4}\) of the Born norm. Including the conventional current in the comparison makes \(1.49\,\gev^2\) the less sensitive setting. Its smallest absorptive and real distances are 0.01356\% and 0.390\%, respectively. The thresholds describe the spin directions in which a missing amplitude would be most effective. A quantitative prediction requires the physical omitted amplitudes or bounds on them, combined with the correlated Born and current uncertainties.

\subsection{Combined uncertainty of the backward spin test}

The operator \(Y\) is the Hermitian imaginary part of \(\tau_{22}\). Its operator norm \(\|Y\|_{\rm op}\) is its largest singular value. The symbols \(a\) and \(r\) below are the relative norms of the two perturbations.

The two perturbation distances in Table~\ref{tab:covsign} refer to changes made one at a time. For a test in which both parts can change, take the phase-projected, Born-normalized amplitude \(T\) and the exact expansion of its truncated spin numerator in Eq.~\eqref{eq:joint_spin}. For each vertex, over the whole range of mixed-current calibrations, the minimum absolute numerator \(m_N\) and the maxima \(M_A,M_R\) of the absorptive and real gradient norms are determined. For the conventional current these extrema reduce to its single reference point. The polynomial extrema can be obtained from the same singlet interpolation in \(c_M\) used for Fig.~\ref{fig:transfer}. A sufficient simultaneous condition is
\begin{equation}
 M_A a+M_R r+2\|Y\|_{\rm op}ar<m_N, \qquad
 a=\frac{\|\delta A\|}{\|B\|},\qquad r=\frac{\|\delta R\|}{\|B\|}.
 \label{eq:sign_uniform_rect}
\end{equation}
This inequality is tested separately for each current and vertex. The numerator and both gradients are evaluated for the same input. At a given setting, let \(a_0,r_0\) be the smallest one-at-a-time distances anywhere in the test set. The last pair of columns in Table~\ref{tab:jointtol} uses \(a=\lambda a_0,r=\lambda r_0\), where \(\lambda\) is limited by the most stringent inequality and the numbers are rounded downward.

\begin{table}[htbp]
\tbl{Norm tolerances in percent of the Born norm for $C^L_{22}$ at $\theta=175.15^\circ$. Both conventional and mixed currents, the continuous mixed calibration range and all tested vertices and meshes are included. The last two entries on each row apply together within the six-covariant truncated model.\label{tab:jointtol}}{\begin{tabular}{rrrrr}\toprule
 & \multicolumn{2}{c}{One at a time} & \multicolumn{2}{c}{Simultaneous} \\
\cmidrule(lr){2-3}\cmidrule(lr){4-5}
 $Q^2$ ($\gev^2$) & $100a_0$ & $100r_0$ & $100a$ & $100r$ \\\midrule
 1.49 & 0.01356 & 0.38954 & 0.00676 & 0.194 \\
 1.61 & 0.00980 & 0.19283 & 0.00561 & 0.110 \\
\bottomrule\end{tabular}}
\end{table}

For the 10-MeV singlet window the joint tolerance is larger at \(1.49\,\gev^2\). The ordering must be checked when the mass interval is enlarged. The numbers specify how strongly the sign can depend on missing amplitudes. Their physical magnitudes must still be determined. At first order in TPE only the absorptive correction enters this numerator. The real tolerance in Table~\ref{tab:jointtol} concerns the product of the real and absorptive terms retained in the truncated amplitude. Independent higher-order amplitudes, a change in the external Born current and uncertainties in the underlying transition operators are not covered by these tolerances.

\section{Extension of the Singlet Continuum at Fixed Triplet Contribution}
\label{sec:mass_extension}

Appendices~\ref{app:lowcut} and~\ref{app:contchecks} use a singlet interval of only 10 MeV. Here the same on-shell \({}^1S_0\) channel is integrated over further intervals in \(E_{np}=W-m_p-m_n\), up to 135 MeV, at the two backward settings. Both photon virtualities are evaluated at each integration point. The relativistic one-body, pion and \(N\Delta\) transition currents and the two finite-radius mixed terms are continued with the same parameters used at threshold. The \(np\) scattering state is solved at each mass. The added singlet matrices begin at 10 MeV. They are used with the original \(ed\) and other \(enp\) matrices, so the low-mass singlet and the higher partial waves are counted once. The SLAC calibration of \(c_M\) is kept fixed throughout the test.

\begin{table}[htbp]
\tbl{Interference values of \(C^L_{22}\), in percent, with the joined elastic vertex at \(\theta=175.15^\circ\). Only the upper mass of the \({}^1S_0\) integral is varied. Mixed rows use the all-bin coefficient. The last two columns count the cases with opposite signs throughout the split-fit interval of \(c_M\), among 56 combinations at each setting. At 10 MeV both extension grids give zero added cut. \label{tab:mass_scan}}{\begin{tabular}{rrrrrrr}\toprule
 & \multicolumn{2}{c}{\(1.49\,\gev^2\)} & \multicolumn{2}{c}{\(1.61\,\gev^2\)} & \multicolumn{2}{c}{Opposite signs} \\
 \cmidrule(lr){2-3}\cmidrule(lr){4-5}\cmidrule(lr){6-7}
\(E_{\max}\) (MeV) & Conv. & Mixed & Conv. & Mixed & 1.49 & 1.61 \\\midrule
10 & $+0.0325$ & $-0.0584$ & $+0.0878$ & $-0.0425$ & 56 & 56 \\
20 & $+0.0420$ & $-0.0981$ & $+0.1051$ & $-0.0967$ & 56 & 56 \\
40 & $+0.0534$ & $-0.1658$ & $+0.1279$ & $-0.1911$ & 56 & 56 \\
80 & $+0.0536$ & $-0.2911$ & $+0.1416$ & $-0.3698$ & 56 & 56 \\
120 & $+0.0193$ & $-0.4171$ & $+0.1055$ & $-0.5540$ & 56 & 56 \\
135 & $-0.0009$ & $-0.4628$ & $+0.0777$ & $-0.6250$ & 0 & 56 \\
\bottomrule\end{tabular}}
\end{table}

In Table~\ref{tab:mass_scan} the variable \(E_{\max}\) is the upper limit in \(E_{np}\), so the corresponding invariant mass is \(m_p+m_n+E_{\max}\). The calculation is repeated with ten elastic vertices: the five fitted Born shapes, the Abbott II and joined vertices, and the static and boosted versions of the four impulse inputs.

\begin{figure}[htbp]
\centering\includegraphics[width=.95\textwidth]{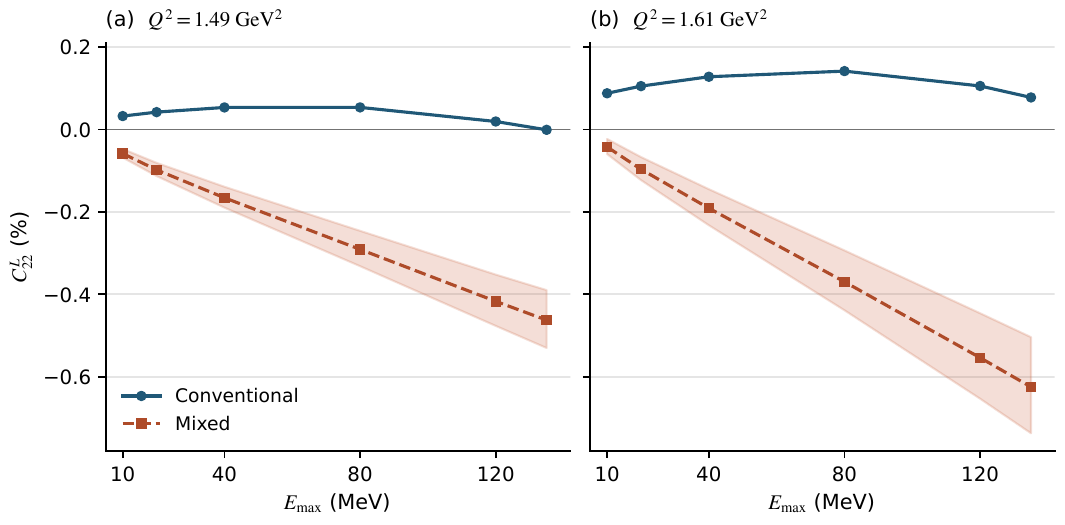}
\caption{Change in \(C^L_{22}\) as the upper mass of the singlet \(np\) integration is increased, at fixed electron angle and momentum transfer. The mixed band spans the calibrations to the lower and upper four SLAC bins and all intermediate \(c_M\). Curves use the joined vertex and the finer integration.}
\label{fig:singlet_mass}
\end{figure}

The cumulative result is shown in Fig.~\ref{fig:singlet_mass}. At \(1.49\,\gev^2\) the contribution from above 80 MeV brings the conventional value back toward zero. With the joined vertex it goes from \(+0.0325\%\) at 10 MeV to \(-0.0009\%\) at 135 MeV. The mixed value changes from \(-0.0584\%\) to \(-0.4628\%\). At \(1.61\,\gev^2\), the corresponding values at 135 MeV are \(+0.0777\%\) and \(-0.6250\%\), and opposite signs persist in all 56 combinations. The extension changes the relative suitability of the two settings. The norm tolerances in Table~\ref{tab:jointtol} apply to the 10-MeV singlet input. They put no upper bound on the computed tail. The separate behavior of \(T_{11}\) and \(C^L_{21}\) on the same inputs is given in \appref{app:singlet_mass}.

With the triplet still restricted to its low-energy transverse part, the late change at \(1.49\,\gev^2\) occurs after integrating the extrapolated singlet current beyond the measured breakup window. The physical \(enp\) cut extends to \(E_{np}\simeq705\) and \(737\,\mev\) at the two settings. The last panel ends near the opening of pion production. Contributions from new inelastic channels, the remaining mass intervals and changes in the higher partial waves have to be assessed before a physical sign can be assigned. The calculation therefore tests the mass dependence of the present nuclear and mixed currents and shows that a near-threshold sign comparison is not stable under extension of the mass interval.

\section{Coupled Triplet Continuum and the Two-Photon Vertices}
\label{sec:sd}

At \(Q^2=1.49\,\gev^2\), extending the singlet integration alone to 135 MeV leaves a conventional \(C^L_{22}\) within \(0.001\) percentage points of zero for the joined vertex. A contribution omitted in the short-window test therefore becomes important. The coupled \({}^3S_1\)--\({}^3D_1\) continuum carries isospin zero and admits a charge transition. The singlet has isospin one and is reached by the isovector magnetic current. The \(\Delta\) in that current is a virtual intermediate baryon; its isospin should not be confused with that of the outgoing pair.

With \(E_{np}=W-m_p-m_n\), both channels are integrated to 130 MeV at the two backward settings. The retained \(P\) and \(D\) channels at these settings cover the same interval. The original transverse triplet matrix below 10 MeV is subtracted before inserting its replacement,
\begin{equation}
 A_{\rm new}=A_{\rm ref}-A^{SD}_{TT}(0,10)
               +\sum_{X=TT,TL,LL} A^{SD}_{X}(0,130).
 \label{eq:replace}
\end{equation}
The limits are in MeV. The reference contains the desired singlet interval. The label \(SD\) denotes a single coupled channel and \(TL\) includes both photon orders. The DBS scattering solutions and the boosted one-body source are the same as for the other partial waves. The elastic and breakup cuts are kept separate from the fixed spatial diagrams.

The DBS nucleon sector alone gives a nonzero overlap of the deuteron and a scattering state at zero three-momentum transfer. The eliminated sector contributes a charge matrix element. For an energy-dependent interaction \(V(E)\), its static value is
\begin{equation}
 Z_Q=-\left\langle\psi_{P,E}\left|
          \frac{V(E)-V(E_d)}{E-E_d}
          \right|\psi_{P,d}\right\rangle .
 \label{eq:charge}
\end{equation}
Here \(E_d\) and \(E\) are the bound and continuum energies in the radial Hamiltonian. Subtracting the two projected eigenvalue equations gives \(\langle\psi_{P,E}|\psi_{P,d}\rangle+Z_Q=0\) in the infinite-volume limit. In a finite radial box a surface term must be removed first. The explicit compact components give the same \(Z_Q\).

The identity fixes only the value at zero momentum. At finite Breit three-momentum \(q_B\) two continuations of this spin-diagonal charge are tested,
\begin{equation}
 F_G=\exp(-5b^2q_B^2/24),\qquad
 F_D=(1+q_B^2/\Lambda_D^2)^{-2},
 \label{eq:shape}
\end{equation}
with \(b=0.467\,\mathrm{fm}\), \(\Lambda_D^2=0.71\,\gev^2\) and \(\hbar=c_{\rm light}=1\). The term \(Z_Q F\) is added at each charge vertex, and current conservation is imposed on the longitudinal component. The two shapes illustrate the remaining freedom in a finite-momentum interaction current. Neither follows uniquely from the static identity.

\begin{table}[htbp]
\tbl{Backward \(C^L_{22}\) in percent at \(\theta=175.15^\circ\) with the joined \(f_m\) vertex. Both channels extend to 130 MeV. The triplet entries give its contribution alone. The last two columns include all retained cuts. \(G,D\) refer to Eq.~\eqref{eq:shape}. The mixed current uses \(c_M=3.2452\).\label{tab:sd}}{\begin{tabular}{ccrrrrr}\toprule
\(Q^2\) (\(\gev^2\)) & \(F\) & \(TT\) & \(TL\) & \(LL\) & Conv. & Mixed\\\midrule
1.49 & \(G\) & 0.00338 & 0.00371 & 0.00208 & $+0.01494$ & $-0.43904$\\
     & \(D\) & 0.00338 & 0.00376 & 0.00148 & $+0.01438$ & $-0.43960$\\
1.61 & \(G\) & 0.00435 & 0.00460 & 0.00166 & $+0.09811$ & $-0.59096$\\
     & \(D\) & 0.00435 & 0.00467 & 0.00080 & $+0.09733$ & $-0.59175$\\
\bottomrule\end{tabular}}
\end{table}

The triplet changes the two current choices by the same amount at interference order. In the difference of the mixed and conventional predictions it cancels along with every other common cut. This difference is \(-0.4540\) and \(-0.6891\) percentage points at the two transfers. The individual signs depend on the common background. With \(F_G\) the net change from the triplet is \(+0.0090\) and \(+0.0104\) percentage points. For the mixed current, switching from \(F_G\) to \(F_D\) changes \(T_{11}\) from \(+0.391\%\) to \(-0.063\%\) at \(1.49\,\gev^2\) and from \(-0.117\%\) to \(-0.684\%\) at \(1.61\,\gev^2\). A measurement of \(T_{11}\) would therefore constrain a different part of the current.

\begin{figure}[htbp]
\centering\includegraphics[width=.99\textwidth]{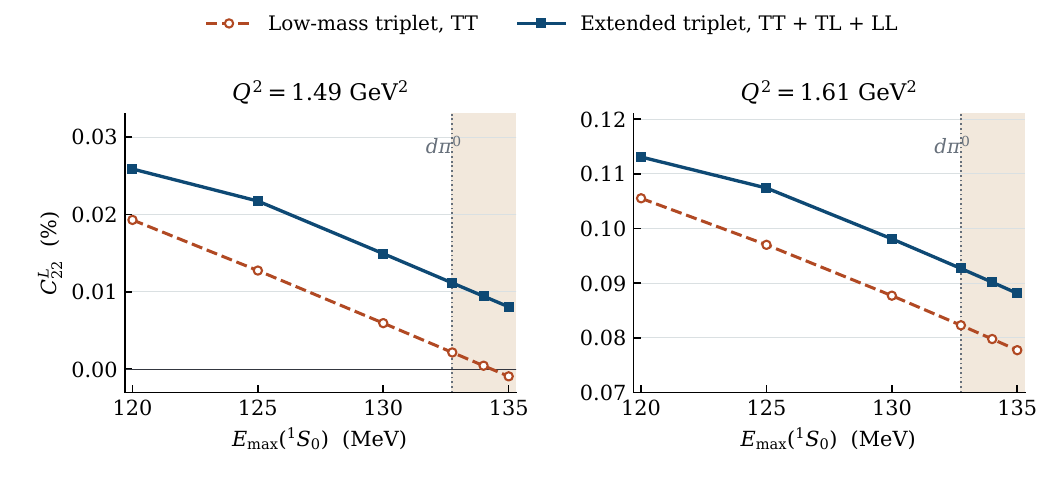}
\caption{The conventional \(C^L_{22}\) near the end of the singlet integration. Open circles retain only the triplet \(TT\) term below 10 MeV. Squares include the triplet to 130 MeV with \(F_G\). The shaded region begins at the \(d\pi^0\) threshold. The curves there continue the \(np\) model alone.}
\label{fig:triplet}
\end{figure}

The neutral-pion channel with a bound deuteron opens at \(E_{np}=M_d+m_{\pi^0}-m_p-m_n\simeq132.75\,\mev\).\cite{pdg} The comparison therefore uses 130 MeV. In Fig.~\ref{fig:triplet} only the singlet upper limit is raised further. At 135 MeV the conventional values are \(+0.0081\%\) and \(+0.0881\%\). The change back to a positive sign at the lower transfer is a measure of the sensitivity to channel content. The physical \(enp\) endpoints lie near 705 and 737 MeV. The sign of the full observable still depends on the excluded channels and masses.

\subsection{Pion and isobar currents in the singlet}
\label{sec:pairs}

For each photon the five terms in Eq.~\eqref{eq:joint} are resolved. If \(K_{ij}\) is the cut with current \(i\) at the first vertex and \(j\) at the second, the singlet contribution is
\begin{equation}
 A_s=\sum_{i,j}w_iw_j K_{ij},\qquad
 {\boldsymbol w}=(1,1,1,c_M,1-c_M).
 \label{eq:pair}
\end{equation}
For the conventional current the last two weights vanish. The two orders of an interference term are computed before they are combined. This is important because the virtualities generally differ. A term is removed by setting its weight to zero at both vertices, without refitting the others.

\begin{table}[htbp]
\tbl{Effect on \(C^L_{22}\) in percent at 130 MeV for \(F_G\). The last column replaces the kinetic energy in the \(N\Delta\) propagator at both vertices. All columns include the extended triplet.\label{tab:pair}}{\begin{tabular}{lrrrrr}\toprule
Current & \(Q^2\) (\(\gev^2\)) & All & No \(\pi\) & No \(\Delta\) & Relativistic\\\midrule
Conv. & 1.49 & $+0.01494$ & $+0.06094$ & $+0.01079$ & $+0.01489$\\
Mixed & 1.49 & $-0.43904$ & $-0.32792$ & $-0.44407$ & $-0.43919$\\
Conv. & 1.61 & $+0.09811$ & $+0.16753$ & $+0.09045$ & $+0.09808$\\
Mixed & 1.61 & $-0.59096$ & $-0.41163$ & $-0.60119$ & $-0.59115$\\
\bottomrule\end{tabular}}
\end{table}

At \(1.49\,\gev^2\) the one-body pair contributes \(+0.03672\) percentage points and its interference with the pion current contributes \(-0.04029\). At \(1.61\,\gev^2\) the corresponding terms are \(+0.09917\) and \(-0.05981\). The cancellation is much closer at the first setting. For the conventional current the total \(\Delta\) effect is \(+0.00415\) and \(+0.00766\) percentage points. The terms with a \(\Delta\) at both vertices contribute only \(+0.000029\) and \(+0.000047\). The sensitivity in this model comes mainly from interference with the other currents.

The last column of Table~\ref{tab:pair} uses the positive energy gap \(\sqrt{M_N^2+k^2}+\sqrt{m_\Delta^2+k^2}-W\) in place of its nonrelativistic expansion, with the overall sign of Eq.~\eqref{eq:delta_full} unchanged. The two magnetic matrix elements are normalized to agree at thermal capture. The change in the four central entries is below \(0.0002\) percentage points. This tests the kinetic denominator only. It leaves the pion source, transition form factor and contact currents to be checked independently.

\subsection{Dependence on the elastic input}
\label{sec:variations}

For each new elastic input both the external Born matrix and the elastic intermediate-state cut are recomputed, with matching to Abbott II at low transfer as before. The breakup matrices are held fixed. Ten fits are used alongside the reference, with the local powers \((25/27,8/9,23/27)\). Four are the pure Born forms \(f_m,f_{mQ},f_\ell,f_5\). Two more fit \(f_m\) after excluding NE4 or the seven highest-transfer points. In four fits a trial interference correction is allowed, and only the fitted Born part is kept for the spin calculation. These fits vary the elastic reference without adding a phenomenological two-photon amplitude to the cuts.

The four auxiliary fits use real multipliers \(1+\epsilon y f u\) on the three form factors for \(f=1\) or \(F_M^2\), on \(G_M\) alone for \(f=F_M^2\), and on all three with \(f=F_M^2\) after excluding NE4. The weights are defined in Sec.~\ref{sec:projection}. The norm of the trial correction is limited to \(7.5\%\) of Born over the 52 settings. The mixed coefficients and the two-body kernels are unchanged.

The eleven inputs are combined with the two charge forms. For each of these choices \(c_M\) is varied between the two split calibrations, and \(M_\Delta\) at both vertices is replaced by \((1-\lambda)M_\Delta^{\rm nr}+\lambda M_\Delta^{\rm rel}\), \(0\leq\lambda\leq1\). The interference spin trace is quadratic in \((c_M,\lambda)\). Its extrema are evaluated on the edges and at any interior stationary point. Table~\ref{tab:range} gives the resulting ranges. They describe the tested models and carry no statistical confidence level.

\begin{table}[htbp]
\tbl{Ranges of \(C^L_{22}\) in percent at 130 MeV. The last two columns are jointly sufficient bounds on the norms of additional absorptive and real matrices, in percent of the Born norm, for the nonrelativistic denominator and all elastic inputs.\label{tab:range}}{\begin{tabular}{crrrr}\toprule
\(Q^2\) (\(\gev^2\)) & Conventional & Mixed & \(100a\) & \(100r\)\\\midrule
1.49 & $[0.0115,0.0193]$ & $[-0.6367,-0.3180]$ & 0.00583 & 0.0915\\
1.61 & $[0.0815,0.1384]$ & $[-0.9855,-0.4138]$ & 0.03826 & 0.4124\\
\bottomrule\end{tabular}}
\end{table}

The last two columns follow from Eq.~\eqref{eq:joint_sign_bound} applied to the six-covariant numerator over the entire interval of \(c_M\) for each input and each current. These are conservative sufficient bounds on hypothetical changes. The actual size of the omitted physical amplitudes is unknown. The second transfer tolerates a substantially larger perturbation, making it the more demanding test of whether the added states can reverse the low-mass sign.

\section{Isoscalar Current and the Open Neutron--Proton Continuum}
\label{sec:npfull}
The low-energy calculation leaves two open questions. How strongly does the
triplet result depend on the transverse current associated with the interaction?
Can the other on-shell states move the small conventional numerator through zero?
In this section \(Q^2=1.61\,\gev^2\), \(\theta=175.15^\circ\), and all spin
increments refer to first order in TPE. The external elastic vertex is kept fixed when channels are added, so that their contributions add linearly.

\subsection{A finite-momentum current in the coupled subspace}
Let \(d\) and \(X\) denote the nucleonic radial components of the deuteron and
of one of the two coupled scattering solutions. Use \(E_i=E_d\), \(E_f=E\),
\(\omega_{\rm int}=E_f-E_i\). The DBS separable interaction in this space has
the form \(U F(E)U^\dagger\), where \(U\) contains the two radial form factors,
\(F(E)=L_0(E_0-a_0 E)/(E_0-E)\), \(L_0\) is the strength matrix at zero
energy, \(E_0=693\,\mev\) and \(a_0=-0.05\). Here \(a_0\) labels the strong
kernel only. The forbidden normalized radial state is \(g\). In evaluating the
action of the interaction on an allowed solution \(\psi\) the
constraint force is retained,
\begin{equation}
 V_E\psi=U F(E)U^\dagger\psi+
 gg^\dagger[E-H_{\rm loc}-U F(E)U^\dagger]\psi .
 \label{eq:constraint}
\end{equation}
Here \(H_{\rm loc}\) contains the relative kinetic energy and the local
potential. Projecting the wave equation onto \(g\) determines the last term
even though \(g^\dagger\psi=0\). In a bra the adjoint of this action is used.

Let \(\boldsymbol k\) be the momentum supplied to the intrinsic charge and
\(\boldsymbol r\) the relative coordinate. For equal constituent masses the
unit isoscalar one-body charge is
\(\rho_P(\boldsymbol k)=\cos(\boldsymbol k\cdot\boldsymbol r/2)\).
With spin-one generators \(\boldsymbol S\), set
\(T(\widehat{\boldsymbol k})=3(\boldsymbol S\cdot\widehat{\boldsymbol k})^2-2I\).
Its projection on the coupled \(S,D\) subspace gives
\begin{equation}
 [\rho_P]_{SD}=j_0(z)I-5j_2(z)\,\mathsf R\,T,\quad
 \mathsf R=\frac1{10}\begin{pmatrix}0&\sqrt2\\\sqrt2&-1\end{pmatrix},
 \qquad z=kr/2 .
\end{equation}
The \(j_\ell\) are spherical Bessel functions, \(k=|\boldsymbol k|\), and
\(I\) is the identity in the space in which it acts. The factor \(-5\)
comes from the quadrupole of the plane wave. Angular momentum forbids higher
multipoles between these two \(J=1\) states.

In the point-charge convention define the matrix
\begin{align}
 K(\boldsymbol k)&=\langle V_{E_f}X|\rho_P(\boldsymbol k)|d\rangle
            -\langle X|\rho_P(\boldsymbol k)|V_{E_i}d\rangle
            =K_0(k)I+K_2(k)T,\nonumber\\
 D_{\rm int}(\boldsymbol k)&=K(\boldsymbol k)+\omega_{\rm int} Z_Q F(k)I .
\end{align}
Here \(F\) is a compact charge profile from Eq.~\eqref{eq:shape}, distinct
from the matrix \(F(E)\), and \(Z_Q\) is given by Eq.~\eqref{eq:charge}.
At the origin \(K(0)=-\omega_{\rm int} Z_Q I\) and \(F(0)=1\). A regular
solution of the intrinsic continuity equation follows by integrating on the
straight path from zero to the local photon momentum \(\boldsymbol q_B\),
\begin{align}
 \boldsymbol J_{\rm path}&=\int_0^1 d\lambda\,
   \left.\boldsymbol\nabla_{\!k}D_{\rm int}(\boldsymbol k)
   \right|_{\boldsymbol k=\lambda\boldsymbol q_B},\nonumber\\
 \boldsymbol q_B\cdot\boldsymbol J_{\rm path}
  &= D_{\rm int}(\boldsymbol q_B)-D_{\rm int}(0)
   =D_{\rm int}(\boldsymbol q_B).
 \label{eq:path}
\end{align}
For \(\boldsymbol q_B\) along \(z\) the angular derivative of \(T\) generates
the transverse part. With \(\{A,B\}=AB+BA\), the retained dressed term is
\begin{equation}
 J_{{\rm add},j}=G_E^{s}(Q_i^2)\,\frac{3\{S_z,S_j\}}{q_B}
       \int_0^{q_B}\frac{dk}{k}\,K_2(k),\qquad j=x,y .
 \label{eq:pathT}
\end{equation}
The electric isoscalar nucleon factor is \(G_E^s=G_E^p+G_E^n\).
The radial integral uses
\(\int_0^z j_2(t)\,dt/t=1/3-j_1(z)/z\), which follows by differentiating
\(j_1(z)/z\). The integrand is regular at the origin. The spherical
components use the same spin axes, boost factor and normalization as the
one-body vertex.

Two steps in this prescription matter. Equation~\eqref{eq:path} is an identity
for the projected intrinsic Hamiltonian. The intrinsic energy difference
need not equal the energy transfer \(\omega_B\) in a moving pair.
The physical vertex contains the actual charge with Eq.~\eqref{eq:long},
and only Eq.~\eqref{eq:pathT} is added to the transverse source. The replacement
avoids adding a second longitudinal current. This prescription leaves room
for a separately conserved transverse operator. It does not gauge the
boost, the full pion dynamics or a two-photon contact vertex.

Multiplying Eq.~\eqref{eq:pathT} at each vertex by a real parameter
\(\xi\) gives, for \(F_G\), the change in percentage points
\begin{equation}
 \Delta C^L_{22}(\xi)\simeq 0.000889\,\xi+0.000022\,\xi^2 .
\end{equation}
The path corresponds to \(\xi=1\). The opposite transverse sign is a
sensitivity test. At \(\xi=1\), the triplet \(TT,TL,LL\) terms are
\(0.00428,0.00558,0.00166\) percentage points. Relative to the charge-only
extension, the total changes by \(0.00091\) for \(F_G\) and \(0.00077\)
for \(F_D\). Both shifts are small on the scale of the continuum effect
below. These numbers pertain to one transverse prescription.

\subsection{Elastic constraints on a common radial charge profile}
For two identical real bound states the diagonal commutator in the radial
construction vanishes. The static compact charge remains. An instructive
test is to match all three static moments without fitting their slopes.
Let \(\overline{\boldsymbol G}_{NN}\) be the boosted DBS impulse vector
divided by its charge at the origin, and let \(P_N=1-P_Q\), where
\(P_Q\) is the compact norm. Define
\begin{equation}
 \boldsymbol G_{\rm tr}(x)=P_N\overline{\boldsymbol G}_{NN}(x)+
 [\boldsymbol G_{\rm stat}-P_N\overline{\boldsymbol G}_{NN}(0)]F(\sqrt{x}),
 \quad \boldsymbol G_{\rm stat}=(1,1.714,25.83)^{\mathsf T}.
 \label{eq:statictrial}
\end{equation}
Using the same profile for a magnetic moment and a quadrupole moment is
an additional hypothesis. Each trial is used in \(B\) and at both elastic
vertices. All three moments are exact by construction.

\begin{table}[htbp]
\tbl{Elastic check at \(1.61\,\gev^2\). The residual sum uses the 60 measurements
without a refit. The last column is the elastic cut alone, in percentage
points of \(C^L_{22}\). The two joins differ only at low transfer.
\label{tab:trial}}{\begin{tabular}{lrrrrr}\toprule
Input & \(10^3G_C\)&\(10^3G_M\)&\(10^3G_Q\)&\(\chi^2_{60}\)& Elastic\\\midrule
Unit-charge \(NN\)&$-1.427$&$-0.664$&16.48&3036&$+0.00376$\\
Static match, \(F_G\)&4.803&16.545&190.24&$6.07\times10^7$&$-0.00013$\\
Static match, \(F_D\)&2.414&9.895&122.73&$4.65\times10^9$&$-0.00009$\\
Join to 1.2&$-2.257$&$+0.728$&27.09&100.00&$+0.00661$\\
Join to 1.0&$-2.257$&$+0.728$&27.09&83.92&$+0.00670$\\
\bottomrule\end{tabular}}
\end{table}

The very large residual sums in Table~\ref{tab:trial} rule out transferring a
single static profile to all three elastic multipoles with these inputs.
For instance, the Gaussian trial overshoots the reference magnetic form
factor by a factor of about 23 at the selected transfer. This failure
cannot be used to exclude a compact component. Its current can have
different multipole radii, nodes and transition terms.

There is also a small practical distinction between the fitted curve and
the vertex used inside the elastic integral. For a join ending at \(x_b\)
the weight on the high-transfer curve is \(3u^2-2u^3\), with
\(u=(x-0.8\,\gev^2)/(x_b-0.8\,\gev^2)\) restricted to \([0,1]\).
The reference \(x_b=1.2\,\gev^2\) overlaps 21 measurements. Ending the join
at \(1.0\,\gev^2\) preserves the fitted curve over the full sample. The first join is retained
for direct comparisons with the preceding sections.
Switching to the shorter join changes the spin result here by only
\(0.000086\) percentage points. The shorter join is preferable in fits.
Table~\ref{tab:trial} gives 100.00 for the longer join and 83.92 for the shorter one. Thus the 1.0-GeV$^2$ join is preferred for the elastic fit, while the cut tables in this paper use the 1.2-GeV$^2$ join. At the backward settings with $Q^2\geq1.49\,\gev^2$ the external Born matrix is the same for both joins, and the nucleon-pair cuts contain transition currents rather than the elastic vertex. Apart from the projected isoscalar current, whose whole contribution is below $10^{-3}$ percentage points, the join therefore enters the central values only through the elastic cut. A recalculation with the shorter join is needed only for the low-mass results at external transfers between 1.0 and $1.2\,\gev^2$.

\subsection{Continuum contribution up to the kinematic endpoint}
For a massless lepton the allowed upper excitation is
\(E_{\rm end}=\sqrt{s}-m_p-m_n=736.985\,\mev\).
The interacting low-mass calculation is supplemented in two disjoint
domains. Let \(\mathcal L\) contain all waves with orbital angular
momentum \(L\leq2\) and the coupled partners \({}^3F_2,{}^3G_3\).
For a set of waves \(\mathcal X\), write \(A_{\rm pw}(\mathcal X;l,u)\)
for its cut with outgoing plane waves between excitations \(l,u\) in MeV.
The incident deuteron retains both bound-state partial waves. With
\(\mathcal U\) the full set through \(J_{\max}\), form
\begin{align}
 A_{\rm test}={}&A_{\rm low}
     +A_{\rm pw}(\mathcal U\setminus\mathcal L;0,130)\nonumber\\
     &+A_{\rm pw}(\mathcal U;130,E_{\rm end}).
 \label{eq:pwadd}
\end{align}
Here \(A_{\rm low}\) includes the elastic state and the interacting waves
of Sec.~\ref{sec:sd} with Eq.~\eqref{eq:pathT}. Both added terms use
the boosted Dirac--Pauli one-body current, including spin rotations,
charge and its conserved completion. The two virtualities are retained
separately. The high-mass pair is free. Rescattering, meson currents,
coupling to pion channels and mixed currents above 130 MeV are omitted.
Joining two descriptions of the final state at 130 MeV is a matter of convenience.

For total spin \(S\), orbital momentum \(L\) and total angular momentum
\(J\), antisymmetry fixes the pair isospin \(T\) by
\((-1)^{L+S+T}=-1\). A local matrix element \(v_{LSJ}(\lambda,m)\)
has final projection \(m+\lambda\), where \(m\) is the deuteron spin
projection and \(\lambda=0,\pm1\) is the photon projection. With the
axes rotated by \(R_1,R_2\), the final spin sum contains
\[
 v_{LSJ}^{*}(\lambda_2,m_2)\,
 D^J_{m_2+\lambda_2,m_1+\lambda_1}(R_2^{-1}R_1)
 v_{LSJ}(\lambda_1,m_1).
\]
Here \(D^J\) is the spin-\(J\) rotation matrix. Only five projections per
axis can occur even for large \(J\). Different outgoing partial waves
are summed incoherently. The proton and neutron terms in each vertex
are added coherently.

\begin{table}[htbp]
\tbl{Additional contributions in percentage points for the DBS source.
\(n_W,n_x,n_\mu,n_\ell\) are the mass order per panel, number of virtualities,
source polar order and lepton angular order. The first panel uses two
extra mass nodes. \(L_{\rm add}\) and \(U_{\rm add}\) are the second
and third terms of Eq.~\eqref{eq:pwadd} after spin projection.
\label{tab:pwconv}}{\begin{tabular}{rrrrrrr}\toprule
\(J_{\max}\)&\(n_W\)&\(n_x\)&\(n_\mu\)&\(n_\ell\)&\(L_{\rm add}\)&\(U_{\rm add}\)\\\midrule
12&5&53&32&12&$+0.027612$&$-0.268915$\\
16&7&75&48&18&$+0.026557$&$-0.264491$\\
28&9&107&84&24&$+0.026527$&$-0.252861$\\
42&11&137&112&32&$+0.026528$&$-0.253322$\\
54&10&160&128&36&$+0.026525$&$-0.253285$\\
\bottomrule\end{tabular}}
\end{table}

The upper integral converges slowly in angular momentum. It equals \(-0.39780,\allowbreak -0.26441,\allowbreak
-0.25282,\allowbreak -0.25327,\allowbreak -0.25329\) percentage points at \(J_{\max}=6,16,28,42,54\).
The backward cross section thus receives sizable contributions of opposite sign from high partial waves.

\begin{table}[htbp]
\tbl{Isospin content of the two added terms at \(J_{\max}=28\), in
percentage points. Only the initial radial functions in the added terms
are changed. All projections use the same empirical Born matrix.
\label{tab:isotest}}{\begin{tabular}{lrrrrr}\toprule
&\multicolumn{2}{c}{Below 130 MeV}&\multicolumn{3}{c}{Above 130 MeV}\\
Source&\(T=0\)&\(T=1\)&\(T=0\)&\(T=1\)&Sum above\\\midrule
CD-Bonn&$+0.00357$&$+0.02509$&$+0.02021$&$-0.48263$&$-0.46242$\\
Moscow&$+0.00358$&$+0.02612$&$+0.01070$&$-0.32060$&$-0.30990$\\
DBS&$+0.00357$&$+0.02296$&$-0.00138$&$-0.25148$&$-0.25286$\\
\bottomrule\end{tabular}}
\end{table}

\begin{figure}[htbp]
\centering\includegraphics[width=.99\linewidth]{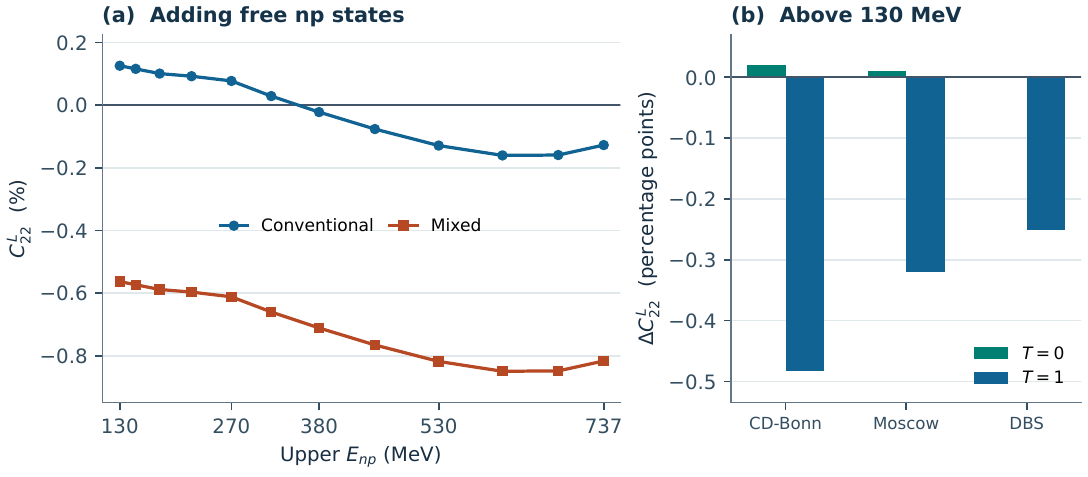}
\caption{Free-pair continuation of the low-mass calculation. In (a) the
point at 130 MeV already includes the extra low partial waves. Only the
upper limit of the free contribution is then varied. The lines guide the
eye between integrated panels. Panel (b) resolves the upper term with
three radial sources at \(J_{\max}=28\).}
\label{fig:open}
\end{figure}

For the DBS source the two values after the path correction are
\(+0.09902\%\) and \(-0.59005\%\). The extra low waves bring them to
\(+0.12555\%\) and \(-0.56353\%\). Including the free upper interval gives
\(-0.12774\%\) and \(-0.81681\%\). The conventional numerator changes
sign between the 320 and 380 MeV endpoints in Fig.~\ref{fig:open}.
The dominant shift in all three radial tests runs through \(T=1\).
A virtual \(\Delta\) in a magnetic vertex and a real pion-containing
intermediate state represent different parts of the dynamics. This
isospin decomposition by itself cannot measure an isobar fraction.

Resolving \(T=1\) by total angular momentum explains why a low-\(J\)
truncation can be misleading. At \(J_{\max}=28\) the
DBS contribution between 320 and 380 MeV is \(-0.05359\) percentage
points. The \(J=0\) and \(J=2\) sums give \(-0.04013\) and \(-0.02764\),
with \(+0.01418\) from the other \(J\)'s together. These two sums each
contain more than one partial wave. At 130--270 MeV the pattern is
different. The \(J=4\) and \(J=6\) terms alone are \(+0.79319\) and
\(-0.50155\), yet the entire \(T=1\) sum is only \(-0.04616\).
The sum of absolute values over \(J\) in that interval is 2.37655
percentage points. An interacting calculation should check this
cancellation as well as the low-\(J\) strength around the zero.

\subsection{Model dependence of the spin correlation}
Write \(C_{\rm c},C_{\rm m}\) for the two results in percent after adding
the extra low waves. For an omitted common contribution \(u\) in
percentage points the original ordering of signs survives precisely when
\[
       -0.12555 < u < 0.56353 .
\]
For a tail equal to a fraction \(f\) of the computed DBS upper term, the
conventional zero occurs at \(f\simeq0.496\). This is a threshold on a
spin projection, not an estimate of absorption. The mixed-minus-conventional
difference is \(-0.68908\) percentage points for any common \(u\) at this
order. A current-dependent upper term changes the difference by
\(u_{\rm m}-u_{\rm c}\). A single measurement gives the physical correlation
and cannot directly measure a difference between two models.

A useful sufficient bound can be expressed through inclusive strengths.
For omitted channels collect the two one-photon amplitudes at external
helicity \(h\) into maps \(L_{1h},L_{2h}\) from deuteron spin to common
on-shell states. Absorb the square root of the cut measure and all
normalization factors into each map so that
\(A_h^{\rm miss}=L_{2h}^{\dagger}L_{1h}\).
Put \(S_i=\sum_h\|L_{ih}\|_F^2\), with \(\|\cdot\|_F\) the Frobenius norm
including phase-space integration. Cauchy--Schwarz and the operator norm
\(\|Y\|_{\rm op}=\sqrt3/2\) for the imaginary \(22\) tensor imply
\begin{equation}
 \|A^{\rm miss}\|_F\leq\sqrt{S_1 S_2},\qquad
 |\Delta C^L_{22}|\leq\frac{\sqrt{3S_1 S_2}}{\|B\|_F}.
 \label{eq:positive}
\end{equation}
The last quantity is a fraction. For example,
\(\sqrt{S_1S_2}/\|B\|_F<7.24\times10^{-4}\) would protect the smaller
low-energy sign. The strengths must use a common finite
lepton-mass or collinear prescription. A bound from separate diagonal
integrals can be weak or divergent in the massless limit. The eight
threshold bins do not supply these strengths for pion production. No
numerical upper bound on the physical pion contribution follows from this
test.
\FloatBarrier

\section{Real Amplitude and Four-Angle Charge-Asymmetry Combination}\label{app:realcalc}
\label{sec:four}
The spin correlation measures an absorptive projection, whereas a positron comparison probes a different part of the amplitude. This appendix shows how to remove the constants of a once-subtracted representation at fixed \(Q^2\) and then examines which spectral information the measurement would still require.

\subsection{The magnetic singlet at fixed transfer}
Use the six coefficients \(\mathcal G_a\) of Eq.~\eqref{eq:cov_ext} and
write \(\mathcal G_a=p_a\mathcal S_a\), where \(p_a=\nu\) for \(a=1,\ldots,4\)
and \(p_a=1\) for \(a=5,6\). The energy is \(\nu=(s-u)/(4M_d)\). In the
crossing convention of \appref{app:twophoton} each \(\mathcal S_a\) is even.
Separate a real subtraction constant \(s_a(Q^2)\), the integral on a
computed interval \(I\), and all remaining contributions \(r_a\),
\begin{equation}
 \operatorname{Re}\mathcal S_a(\nu)
  =s_a(Q^2)+\Delta\mathcal S_a^I(\nu,\nu_0)+r_a(\nu,\nu_0).
 \label{eq:subsplit}
\end{equation}
The difference is given by Eq.~\eqref{eq:extended_dispersion}. Both
\(\nu\) and \(\nu_0\) are on the physical interval in the example. The
principal value is taken at both poles. The negative-energy image of
the computed interval is already included through the even kernel.

The \({}^1S_0\) discontinuity is recomputed from threshold to 130 MeV at
58 laboratory angles from \(179.9^\circ\) to \(40^\circ\), with
\(Q^2=1.61\,\gev^2\). The same five magnetic terms enter both vertices.
This gives \(I=[a,b]=[0.6697402,1.867318]\,\gev\). The backward test
energy is \(0.6702797\,\gev\), only \(0.54\,\mev\) above the lower
endpoint. In the massless approximation the physical angular boundary is
\(\nu_{\rm ph}=\frac12\sqrt{Q^2(1+\eta)}\). The \(np\) threshold in the
direct channel is instead
\(\nu_{np}=[(m_p+m_n)^2-M_d^2]/(2M_d)-Q^2/(4M_d)\simeq-0.212\,\gev\).
The physical angular boundary is consequently not a branch point of the
same origin. A continuation of the invariant discontinuities is required
in the intervening region. The two cuts may overlap there.

To evaluate the integral put \(f(z)=\operatorname{Im}\mathcal S_a(z)\)
for a single coefficient. A finite expression for the unsubtracted
piece on \(I\) is
\begin{align}
 \pi\,{\cal H}_I[f](v)
  ={}&\int_a^b dz\,\left[\frac{f(z)-f(v)}{z-v}+
                                  \frac{f(z)}{z+v}\right]
       +f(v)\ln\frac{b-v}{v-a} .
 \label{eq:finitePV}
\end{align}
Then \(\Delta\mathcal S_a^I={\cal H}_I[f](\nu)-{\cal H}_I[f](\nu_0)\).
This displays the logarithm introduced by cutting off a nonzero spectral
function close to the evaluation point. It is a property of the truncated interval, not of the integration method.

Each complex spin matrix is decomposed into the six contracted covariants after
scaling the columns to unit length. Near the backward edge the covariants become nearly dependent (the condition number reaches
\(1.4\times10^6\), against 601 at the test angle), so the decomposition requires accurate matrices there (Appendix~\ref{app:numacc}).

Define the charge asymmetry for identical acceptance as
\begin{equation}
 {\cal A}(\theta)=\frac{\sigma_--\sigma_+}{\sigma_-+\sigma_+},
 \qquad \frac{\sigma_+}{\sigma_-}
    =\frac{1-{\cal A}}{1+{\cal A}} .
 \label{eq:Acharge}
\end{equation}
The signs \(-,+\) denote the electron and positron. To interference
order the hard TPE part is
\(\delta=2\operatorname{Re}\langle B,R\rangle/\|B\|_F^2\), where \(R\)
is the real TPE matrix in the electron convention and
\(\langle U,V\rangle=\sum_h\Tr(U_h^\dagger V_h)\).
The measured \(\mathcal A\) also contains charge-odd real radiation.
With \(s_a=r_a=0\) in Eq.~\eqref{eq:subsplit}, the singlet alone gives
\(\delta=-9.58\%,+26.52\%\) for conventional and mixed currents at
the backward point if \(\theta_0=90^\circ\). At \(150^\circ\) as the
subtraction angle these become \(-6.24\%,+15.26\%\). These large,
convention-dependent terms are unsuitable for estimating a physical
cross-section ratio. For example, adding \(c_s(\nu/\nu_t)B\), with
\(\nu_t\) the test energy and \(c_s\) real, has zero absorptive part
and shifts the interference at \(\nu_t\) by \(2c_s\). The single-angle
ratio is undetermined even for an exactly known singlet discontinuity.

\subsection{Eliminating six subtraction constants}
Let \(b_a(\theta)\) be the spin matrix obtained by contracting
\(V_a^\mu\) with the lepton current in the same normalization as \(B\).
At a fixed transfer the contribution of the six constants to the
asymmetry at angle \(\theta_i\) is \(\sum_a D_{ia}s_a\), where
\begin{equation}
 D_{ia}=\frac{2p_a(\nu_i)\operatorname{Re}
            \langle B_i,b_a(\theta_i)\rangle}{\|B_i\|_F^2}.
 \label{eq:design}
\end{equation}
Although there are six constants, their unpolarized interference has at
most three independent angular dependences. To see this, remove the
common amplitude normalization \(1/(4E_B E_d^B)\), where \(E_B\)
and \(E_d^B\) are the Breit electron and deuteron energies. Put
\(\mathcal B_i=(4E_B E_d^B)^2\|B_i\|_F^2\). In the spin sum the lepton
tensor is quadratic in \(K_\Sigma=k+k'\), the polarization sums are
independent of \(K_\Sigma\), and no covariant of Eq.~\eqref{eq:cov_ext}
contains more than two extra powers of \(K_\Sigma\).
At fixed transfer \(K_\Sigma^2=Q^2\), \(K_\Sigma\cdot q=0\) and
\(K_\Sigma\cdot P_\Sigma=4M_d\nu\).
Including \(p_a\), the resulting scalar is odd and at most of degree
five in \(\nu\). Thus
\begin{equation}
 \mathcal B_iD_{ia}=\nu_i\left(d_{0a}+d_{1a}\nu_i^2+d_{2a}\nu_i^4\right).
 \label{eq:rankthree}
\end{equation}
The coefficients \(d_{na}\) depend on the transfer and Born form
factors. This degree count requires negligible lepton mass and the stated
six-amplitude convention.

Choose four distinct \(t_i=\nu_i^2\). The coefficient of \(t^3\) in
the cubic interpolant of any polynomial of degree at most two vanishes.
Applying this identity to Eq.~\eqref{eq:rankthree} yields
\begin{equation}
 \widetilde w_i=\frac{\mathcal B_i}{\nu_i\prod_{j\ne i}(t_i-t_j)},
 \quad w_i=\frac{\operatorname{sgn}(\widetilde w_1)\widetilde w_i}
                    {\sum_j|\widetilde w_j|},\qquad
 \mathcal A_4=\sum_{i=1}^4 w_i\mathcal A(\theta_i).
 \label{eq:four}
\end{equation}
It follows that \(\sum_i w_iD_{ia}=0\) for every \(a\). The weights
depend on the charge-even response, which may also be obtained from the
charge sum after removal of known kinematic factors. Changes of relative
order \(\alpha\) in these weights enter the asymmetry at second order.
The weighted ratio change \(\sum_iw_i(\sigma_{+,i}/\sigma_{-,i}-1)\)
is \(-2\mathcal A_4\) to first order. This combination still requires
the charge-odd radiation correction. Additional independent energy
polynomials, if required by further subtractions, would change the
degree count.

\begin{table}[htbp]
\tbl{Two choices of angles at \(Q^2=1.61\,\gev^2\). The laboratory
incident energy is \(E_i=\nu_i+Q^2/(4M_d)\). The weights have unit
absolute sum and are given for the joined \(f_m\) form factors.
\label{tab:weights4}}{\begin{tabular}{rrr@{\qquad}rrr}\toprule
\multicolumn{3}{c}{Backward quartet}&\multicolumn{3}{c}{Interior quartet}\\
\(\theta_i\)&\(E_i\) (GeV)&\(w_i\)&\(\theta_i\)&\(E_i\) (GeV)&\(w_i\)\\\midrule
$175.14556^\circ$&0.88488&$+0.27482207$&$150^\circ$&0.90557&$+0.11602424$\\
$170^\circ$&0.88663&$-0.47237716$&$130^\circ$&0.94677&$-0.43907936$\\
$110^\circ$&1.01827&$+0.21657870$&$100^\circ$&1.07014&$+0.37461499$\\
$70^\circ$&1.34131&$-0.03622207$&$70^\circ$&1.34131&$-0.07028141$\\
\bottomrule\end{tabular}}
\end{table}

For the distinct angular settings used here the numerical matrices have rank three. Their left null vectors agree
with Eq.~\eqref{eq:four}, and the singlet combination does not depend on the
subtraction angle. For experimental data with
covariance matrix \(\Sigma\) of the four asymmetries, the variance of
the combination is \(\boldsymbol w^{\mathsf T}\Sigma\boldsymbol w\)
at fixed weights. A common additive offset need not cancel because
\(\sum_iw_i\) need not vanish.

\subsection{Sensitivity to the finite physical integration interval}
Cancellation of constants leaves the unknown energy dependence in
\(r_a\). One local sensitivity is quantified by extending \(f\) a distance
\(h\) below \(a\). A constant extension adds
\[
 \Delta_h{\cal H}(v)=\frac{f(a)}{\pi}
      \ln\left|\frac{a^2-v^2}{(a-h)^2-v^2}\right|.
\]
A second test uses the tangent \(f(a)+(z-a)f'(a)\) on the same strip.
Neither prescription determines the discontinuity in the unphysical
region. The strip width is in the crossing variable, not in \(E_{np}\).

\begin{table}[htbp]
\tbl{Magnetic singlet contribution to \(\mathcal A_4\) in percent.
The physical interval is held fixed and the indicated strip is added.
The upper mass limit is 130 MeV throughout.
\label{tab:strip}}{\begin{tabular}{lrrrr}\toprule
&\multicolumn{2}{c}{Backward}&\multicolumn{2}{c}{Interior}\\
Strip & Conv.& Mixed & Conv.& Mixed\\\midrule
None&$-0.53238$&$+0.76913$&$+0.00247$&$-0.16585$\\
2 MeV, constant&$-0.14455$&$-0.12189$&$+0.00345$&$-0.16805$\\
20 MeV, constant&$+0.00690$&$-0.29365$&$+0.00735$&$-0.16805$\\
20 MeV, linear&$+0.00627$&$-0.29634$&$+0.00701$&$-0.16812$\\
\bottomrule\end{tabular}}
\end{table}

\begin{figure}[htbp]
\centering\includegraphics[width=.99\linewidth]{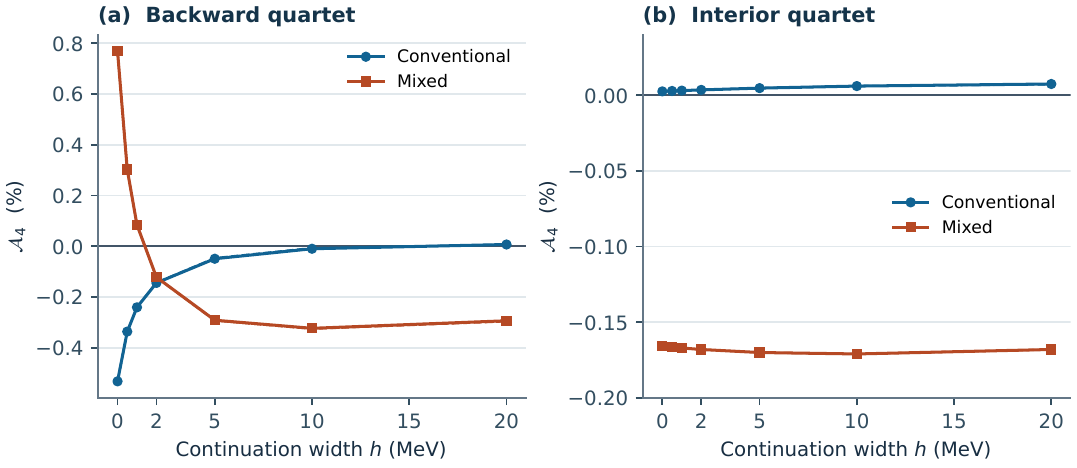}
\caption{Effect of extending the singlet spectral interval below its
physical angular endpoint. Solid curves connect the constant-extension
tests. Dashed curves use the tangent. The vertical scales differ.
All points concern a partial dispersion integral.}
\label{fig:angles}
\end{figure}

In the backward quartet even the first 2 MeV reverse the sign for the
mixed current. In the interior quartet the sensitivity to this strip is
much smaller. Moving the upper energy boundary from the angle \(40^\circ\)
to \(55^\circ\) changes the interior mixed result from \(-0.16585\%\) to \(-0.15725\%\), and moving it to \(67^\circ\)
gives \(-0.08904\%\). The two endpoints probe different uncertainties.
On the high-energy side the interval can be extended up to
\(3.65983\,\gev\), which corresponds to \(20^\circ\). Extending successively to \(40^\circ,30^\circ,26^\circ,20^\circ\)
gives \(-0.16584,-0.16674,-0.16686,-0.16693\) percent for the
interior quartet. At the last endpoint, with no strip added, the result
as a function of the transition coefficient is
\begin{equation}
 100\mathcal A^{I,\,{}^1S_0}_4(c_M)
   =-0.308980+0.048719\,c_M-0.0015241\,c_M^2 .
 \label{eq:fourpoly}
\end{equation}
Here \(\mathcal A_4\) is a fraction. This polynomial follows from the
product of two vertices linear in \(c_M\). It is computed at both split
calibrations and at the all-bin solution. It increases monotonically
from \(-0.19141\%\) to \(-0.14045\%\) over
\(2.62953\leq c_M\leq3.94645\). Adding the 20-MeV constant strip changes
the interval to \([-0.19603,-0.14009]\%\). The mixed contribution
has a definite sign within these singlet tests. The split between the
calibrations matters more here than changing the upper limit from
\(30^\circ\) to \(20^\circ\). This does not bound the contribution of
other intermediate states.

A complete prediction would combine the elastic, breakup and pion cuts
in the same invariant convention, continue them at fixed transfer, and
match the hard elastic term to real photon emission for the specified
acceptance. The four-angle combination removes one obstruction to that
calculation. The physical spectral functions are still required.

At fixed \(Q^2\) the real amplitude also needs the crossed contribution, the analytic continuation outside the physical angular window, higher intermediate masses and subtraction functions. The singlet dispersion check integrates the available positive physical interval with a once-subtracted even kernel after factoring out the crossing-odd power of energy. With conditional zero subtractions at \(90^\circ\) and \(70^\circ\), the elastic residual sums for the mixed current are 121.11 and 122.50, respectively. These are checks of the finite interval and the chosen subtractions, as detailed in \appref{app:twophoton}. Appendix~\ref{sec:openchannels} gives the additional elastic physical cut. The higher inelastic discontinuities still require an energy scan. A charge-odd cross-section comparison also requires matching the virtual amplitude to real bremsstrahlung.\cite{ratio,chargeodd}
\FloatBarrier

\section{Rescattering, Pion Production and Polarized Breakup}\label{sec:openchannels}
This appendix derives the prediction of Sec.~\ref{sec:spinmain}. It starts with rescattering of the nucleon source, with real continuations above the empirical interval (two of which initially retain only the pion tail). Section~\ref{sec:direct} restores their short-range terms and introduces the direct coherent pion source. The complex amplitudes and multipoles of Secs.~\ref{sec:hi}--\ref{sec:longsd} give the final central values and model intervals. Intermediate intervals are quoted only to show the effect of each physical ingredient; they are not alternative uncertainty estimates.

At \(Q^2=1.61\,\gev^2\) and \(\theta=175.15^\circ\), the free pair reverses the sign of the smaller correlation. The interacting-pair calculation contains two substantial corrections that nearly cancel. In the reference calculation the isovector waves through \(J=8\) shift \(C^L_{22}\) by \(-0.185\) percentage points between 130 and 235.11 MeV and by \(+0.155\) percentage points between 235.11 and 482.61 MeV, relative to the free pair. The small net shift over the whole continuum would conceal this redistribution. The separation of the two predicted intervals, rather than the small net change alone, is relevant to an experimental discrimination between the currents.

The first subsections treat the replacement of free partial waves by interacting ones and the constraints on exclusive channels. Sections~\ref{sec:direct}--\ref{sec:hi} and the following subsections introduce the direct and induced pion sources with their complex phases. The two-body charge then leads to the longitudinal response (Sec.~\ref{sec:longsd}), its tensor analyzing power (Sec.~\ref{sec:PLsd}) and the transverse background of polarized breakup (Sec.~\ref{sec:targetbreak}).

\subsection{Two-photon vertices and the outgoing channels}
The result below 130 MeV, including the projected isoscalar current, is retained. In the upper integral each selected free partial wave is replaced by its interacting counterpart, and only their difference is added. All other waves keep their plane-wave values through \(J=54\). At both vertices the source above 130 MeV is the boosted nucleon Dirac--Pauli current of the DBS bound state. It is common to both current hypotheses. This assumption makes the separation depend on the low-mass transition and on the Born amplitude. An independent high-mass mixed transition is not included in this common source. The invariance of the central difference under a common additive correction must therefore not be interpreted as an independent test of the separation.

Write \(W=m_p+m_n+E_{np}\) for the hadronic mass and \(p\) for the relative momentum in its rest frame. At the same \(p\) the equivalent proton laboratory kinetic energy is \(T_p=2p^2/m_p\). Under charge independence the strong \(pp\) solution of Nagata, Yoshino and Matsuda\cite{nym} is used for \(T=1\) and \(J\leq4\), strictly over \(500\leq T_p\leq1090\) MeV. This corresponds to \(235.110\leq E_{np}\leq482.609\) MeV. The interval 320--380 MeV lies inside it. In a block of fixed spin, parity and angular momentum let \(S_0\) denote the elastic matrix made from the tabulated phases \(\delta_l\) and mixing angle \(\epsilon_J\). In the coupled case put \(D_\delta=\operatorname{diag}(e^{i\delta_{J-1}},e^{i\delta_{J+1}})\). With \(\sigma_x\) the first Pauli matrix and \(I\) the unit matrix,
\begin{align}
 S_0&=D_\delta\,[I\cos(2\epsilon_J)+i\sigma_x\sin(2\epsilon_J)]D_\delta,\nonumber\\
 K&=-i(S_0-I)(S_0+I)^{-1}+i vv^t,\qquad v_l=\tan\rho_l,\nonumber\\
 S&=(I+iK)(I-iK)^{-1}.
\end{align}
Here \(\rho_l\) parametrizes absorption. For one wave \(K=\tan\delta_l+i\tan^2\rho_l\). Angles are interpolated linearly. The calculation is repeated with shape-preserving cubics, and the mass integral is split at the tabulated energies. The two checks on the resulting elastic block are \(S=S^t\) and \(I-SS^\dagger\succeq0\). Electromagnetic and charge-dependent differences between the two strong scattering problems are neglected.

On-shell phases fix the asymptotic wave. To specify its continuation to the source, define \(P_i,N_i\) as column vectors of radial projections of vertex \(i=1,2\) in orbital space. The spin labels are suppressed. Their respective kernels, with \(z=pr\) and radial coordinate \(r\), are
\begin{equation}
 \sqrt{2/\pi}\,z j_l(z),\qquad
 \sqrt{2/\pi}\,z n_l(z)\,[1-\exp(-r^2/b^2)]^{l+1/2}.
\end{equation}
The functions \(j_l,n_l\) are spherical Bessel and Neumann functions. The second kernel starts as \(r^{l+1}\), just as the first does. The length \(b=0.8,1.1,1.4\) fm tests the unknown interior at fixed asymptotic scattering. There is no weight suppressing large \(W\). Each projection includes \(i^l\) and its own \(Q_i^2\), spin rotation and flux factor. With the outgoing radial solution \(j+(j+in)(S-I)/2\), the conjugate wave in a production matrix element gives
\begin{equation}
 X_i=(P_i+iN_i)/2,\qquad Y_i=(P_i-iN_i)/2,\qquad V_i=X_i+S^\dagger Y_i .
\end{equation}
Suppose first that the photon creates only an \(NN\) source. Let \(R\) be the row block of a flux-normalized unitary scattering matrix connecting all other channels to \(NN\). Their production vertices are \(R^\dagger Y_i\). Using \(SS^\dagger+RR^\dagger=I\) before the lepton integration gives
\begin{align}
 {\cal W}_{21}&=V_2^\dagger V_1+Y_2^\dagger(I-SS^\dagger)Y_1 \nonumber\\
 &=X_2^\dagger X_1+Y_2^\dagger Y_1+
 X_2^\dagger S^\dagger Y_1+Y_2^\dagger S X_1 .
 \label{eq:closure}
\end{align}
The spin rotation between the two axes is implicit. This identity preserves the relative phases even for unequal photon virtualities. The second term in the first line is positive for identical vertices before spin projection. Its off-forward spin trace can have either sign. It restores exactly the flux generated by this source within the assumed radial representation. A photon that produces a pion directly adds a new amplitude and its interference with the rescattered wave. Neither follows from \(S\).

\subsection{Partial-wave contributions to the spin correlation}
Outside the measured phase interval real scattering solutions serve as a reference. The reconstructed Moscow problem is solved where the channel is specified. Peripheral waves are extended with the regulated one-pion tail alone. The comparison solution replaces the final \({}^1S_0\) and \({}^3S_1\)--\({}^3D_1\) waves by DBS waves at fixed initial state. In total the changes cover \(T=1\) through \(J=8\), and for \(T=0\) the triplet just specified, \({}^1P_1,{}^3D_2,{}^3D_3\)--\({}^3G_3\). The real continuations do not describe absorption outside the empirical interval.

An independent low-energy check uses the \(T=1\) neutron--proton phases of CD-Bonn\cite{bonn} at 250, 300 and 350 MeV laboratory energy for the six blocks through \({}^3F_3\) and the \({}^1G_4\) wave. The interpolation in \(E_{np}\) extends up to the first \(pp\) point. The absorptive \(K\) matrix rises linearly to that point from zero at the last neutron point or at the momentum equivalent to \(T_p=425\) MeV. These two interpolations expose the gap in the input. Neither interpolation represents an independent measurement of the inelasticity in that interval. The \(J=4\) triplet solution is kept unchanged in this check.

\begin{table}[htbp]\centering\small
\caption{Contributions to \(C^L_{22}\) in percentage points at \(b=1.1\) fm. The first four rows refer to \(T=1\) and \(J\leq8\). The last row overlaps the others and covers only the empirical \(J\leq4\) blocks. The last column is already included in the preceding one.}
\begin{tabular}{lrrr}\toprule
\(E_{np}\) (MeV)&Free&With scattering&Induced exits\\\midrule
130--270&$-0.004006$&$-0.163988$&$-0.011520$\\
270--320&$-0.055018$&$-0.006952$&$-0.021585$\\
320--380&$-0.053540$&$-0.015517$&$-0.018592$\\
380--482.61&$-0.075912$&$-0.031758$&$-0.013529$\\\midrule
235.11--482.61&$-0.203179$&$-0.048514$&$-0.065226$\\
\bottomrule\end{tabular}
\end{table}

For \(320<E_{np}<380\) MeV, the \(J=0\) contribution changes from \(-0.04013\) to \(+0.00372\) percentage points. The \({}^1S_0\) change alone is \(+0.04531\). The \(J=2\) term moves the other way, from \(-0.02764\) to \(-0.03802\). At 130--270 MeV, \(J=4\) and 6 give \(+0.79086\) and \(-0.50172\), close to the free values \(+0.79319\) and \(-0.50155\). Their large cancellation survives. Most of the change in this interval comes from \(J=0\), with a shift of \(-0.17495\).

In the empirical blocks the \(np\) exit alone gives \(+0.016712\) percentage points. The induced exits contribute \(-0.065226\), of which \(-0.044947\) comes from \({}^1D_2\). The relative residual on projecting the spin matrix onto six elastic covariants is \(6.36\times10^{-3}\) for the \(np\) exit alone and vanishes for the sum, as time-reversal invariance requires of a complete set of exits. This property does not validate the interior continuation of the scattering wave.

\subsection{Constraints on exclusive pion channels}
For a single incident partial wave the coherent exit can be separated by replacing \(1-|S|^2\) in the second term of Eq.~\eqref{eq:closure} with \(P_{\pi d}=\sum_L |T_{NN\to\pi d,L}|^2\). Here \(L\) labels the exit orbitals, and the amplitudes use the unit-flux normalization of the D-1 solution of Hiroshige, Watari and Yonezawa.\cite{hwy} Their real and imaginary parts are interpolated separately. In the isospin limit the reduced strength is the same for \(pp\to\pi^+d\) and \(np(T=1)\to\pi^0d\). The overall production phase cancels only in this single-source product.

Over the common range \(500\leq T_p\leq800\) MeV the condition is \(0\leq P_{\pi d}\leq1-|S|^2\). The \({}^3P_1,{}^1D_2,{}^3F_3\) waves pass this test and give \(-0.005729\) percentage points together in the coherent channel. The independent \({}^1S_0\) inputs violate the inequality near 530 MeV. The inclusive result is retained there and no exclusive assignment is made. For \({}^3P_0\), a spin-one deuteron and a spinless pion need \(L=1\) to give \(J=0\). Their parity is then positive, excluding this exit from the negative-parity initial wave.

Below the two-pion threshold, neglecting radiative channels, the remaining strong loss in these four waves feeds \(\pi NN\). The restricted interval in the table avoids assumptions about the onset of multipion production. Beyond it an inclusive loss cannot in general be assigned to a single final state.

\begin{table}[htbp]\centering\small
\caption{Rescattering from an \(NN\) source, \(235.11<E_{np}<260\) MeV. Entries are in \(10^{-3}\) percentage points for \(b=1.1\) fm.}
\begin{tabular}{lrrr}\toprule
Incident wave & \(\pi d\) & \(\pi NN\) & Sum\\\midrule
\({}^3P_0\)&0&$-1.121$&$-1.121$\\
\({}^3P_1\)&$+0.014$&$+0.260$&$+0.274$\\
\({}^1D_2\)&$-1.513$&$-4.909$&$-6.423$\\
\({}^3F_3\)&$+0.0005$&$+0.0035$&$+0.0040$\\\midrule
Four waves&$-1.499$&$-5.767$&$-7.266$\\
\bottomrule\end{tabular}
\end{table}

Varying the radius and the interpolation gives \([-1.523,-1.343]\) and \([-5.780,-5.253]\) in the same units. The partial-wave analyses have different data and no common covariance. These ranges do not include that systematic uncertainty. A direct calculation can start from the complex MAID multipoles and a deuteron embedding of the kind used by Tammam, Fix and Arenh\"ovel.\cite{maid,tfa} It needs coherent and breakup amplitudes in the same phase convention at both virtualities. Cross sections alone leave their off-forward product undetermined. A dressed production amplitude must replace the corresponding rescattering term wherever the two contain the same pion or \(\Delta\) propagation. No separate on-shell \(\Delta\) cut has been added.

\subsection{High-mass uncertainty and separation of the current models}
This test uses the truncated Moscow continuation, \(b=1.1\) fm and linear interpolation. With the joined \(f_m\) vertex its contribution above 130 MeV is \(-0.246571\) percentage points. The result for the two currents is \((-0.12102,-0.81010)\%\). The DBS continuation gives \((-0.09961,-0.78868)\%\). Inserting the lower CD-Bonn phases with the earlier onset gives \((-0.07261,-0.76169)\%\) for the Moscow continuation. The common upper contribution cancels in the difference. A measurement determines one correlation, so the absolute intervals matter.

Both continuations, both interpolations, the three radii and the lower-phase prescription are varied. For each of the 36 choices the extrema are taken in \((c_M,\lambda)\) over the split-calibration interval and the isobar kinetic interpolation, and in \(-1\leq\xi\leq1\) for both isoscalar profiles. Each dependence is quadratic. In addition to \(f_m\), the inputs are \(f_{mQ}\), magnetic curvature with radius 0.5 fm, \(H_{00}\) curvature with radius 0.3 fm, and \(H_{1,-1}\) curvature at zero radius. Each enters the external and both internal elastic vertices. For \(f_m\) the mixed singlet variation spans 0.22471 percentage points and the upper continuum spans 0.12099. The two isoscalar profiles and path variation together span 0.00243. These are ranges of specified models.

A stronger assumption above 482.609 MeV can also be removed. Allow any symmetric contractive \(S\) independently in every \(T=1,\ J\leq4\) block at each mass. For fixed radial kernels define \(F_{AB}\) by applying the real linear spin trace to the integral with the outgoing-leg projection \(A\) and the incident-leg projection \(B\), retaining their orbital indices. Here \(A,B\) denote \(P,N\). The second line of Eq.~\eqref{eq:closure} implies
\begin{align}
 c_*&=\tfrac12\operatorname{Tr}(F_{PP}+F_{NN}),\quad
 G=\tfrac12[F_{PP}-F_{NN}+i(F_{PN}+F_{NP})],\nonumber\\
 c(S)&=c_*+\operatorname{Re}\operatorname{Tr}(G^t S),\qquad
 |c(S)-c_*|\leq\left\|\tfrac12(G+G^t)\right\|_* .
\end{align}
Here \(c(S)\) is the contribution of one mass node and angular block in percentage points. The star on the norm denotes the sum of singular values. Only the symmetric part contributes. The bound follows by duality to the largest singular value of \(S\). Summing the half-widths over mass and angular momentum bounds this part of the spin projection without a high-mass form factor. For \(f_m\) and \(b=1.1\) fm the change from the free pair is \(+0.00777\pm0.08060\) percentage points. The \({}^1S_0\) and \({}^3P_2\)--\({}^3F_2\) blocks account for 0.04489 and 0.02147 of the half-width. The final row below allows the three high-mass radii independently of the lower interval.

\begin{table}[htbp]\centering\small
\caption{Conditional intervals for \(C^L_{22}\) in percent. The gap is the lowest conventional value minus the highest mixed value, in percentage points.}
\begin{tabular}{lrrr}\toprule
Inputs & Conventional & Mixed & Gap\\\midrule
\(f_m\)&$[-0.16503,-0.04159]$&$[-0.96224,-0.61412]$&0.44908\\
Five forms&$[-0.20312,-0.04113]$&$[-1.18466,-0.60715]$&0.40403\\
Free \(S\) above 482.61&$[-0.41076,+0.02019]$&$[-1.39230,-0.55024]$&0.13947\\
\bottomrule\end{tabular}
\end{table}

\begin{figure}[htbp]\centering
\includegraphics[width=.93\linewidth]{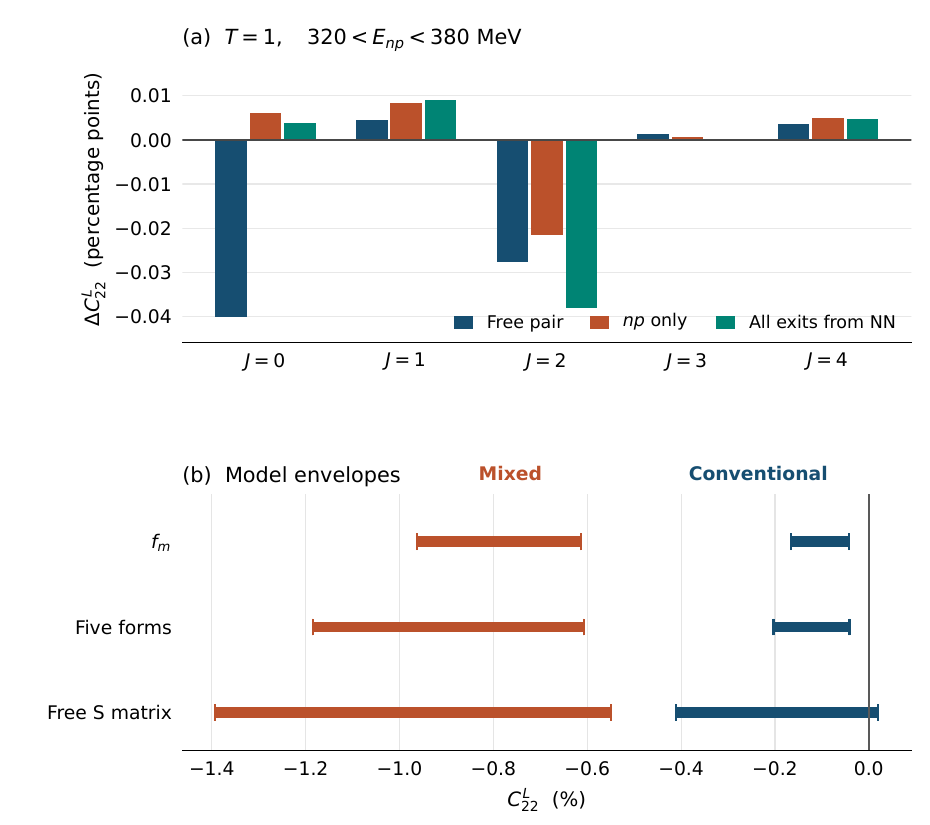}
\caption{Upper panel, the \(np\) projection and the sum including induced channels in the sign-sensitive mass interval. Lower panel, marginal intervals for the two currents. In the bottom row only the high-mass \(T=1,\ J\leq4\) scattering block is unrestricted apart from symmetry and flux conservation. Direct pion production is absent throughout.}
\end{figure}

A sufficient condition for separation in the widest of these tests is that the two additional absolute errors sum to less than 0.13947 percentage points. A conservative equal allowance is 0.0697 percentage points per hypothesis. By the spin norm inequality this corresponds to \(\|\Delta A\|_F/\|B\|_F<4.02\times10^{-4}\) for an extra absorptive matrix \(\Delta A\). If \(L_i\) is a retained production map and \(D_i\) a missing direct source into the same states, the change includes \(D_2^\dagger L_1+L_2^\dagger D_1+D_2^\dagger D_1\). A bound on the last term alone is insufficient. No bound of the required size is known for these amplitudes, high-mass mixed currents or independent transverse exchange currents. Even within the radial representation, dropping all phase information at 130--235.11 MeV gives a half-width of 1.85 percentage points for \(f_m\) at 1.1 fm. The intervals are conditional on the lower continuum dynamics and cannot establish model-independent discrimination.

In this calculation the scattered wave minus the free solution is projected, and the on-shell free vertex is restored separately. The integration error of the upper term is below \(10^{-4}\) percentage points (Appendix~\ref{app:numacc}).

\FloatBarrier
\subsection{An elastic contribution to the charge comparison}
Removing the entire absorptive term parallel to \(B\) leaves the spin test unchanged. For a cross section this would also discard a finite contribution. Instead the common endpoint numerator is subtracted and the remainder is dispersed. Let \(s\) be the squared total energy, \(p_e=(s-M_d^2)/(2\sqrt{s})\) the electron momentum in the center of mass and \(x_i=Q_i^2\). In the elastic cut write \(\mathcal N\) for the lepton and hadron numerator with the couplings removed. At either soft endpoint the unit deuteron charge and the Dirac equation give \(\mathcal N_0=2(s-M_d^2)(4E_B E_d^B)B\). Thus the finite discontinuity is
\begin{equation}
 A_{\rm el}^{\rm fin}=
 \frac{e^2p_e Q^2}{32\pi^2\sqrt{s}\,(4E_B E_d^B)}
 \int d\Omega\,\frac{{\cal N}-{\cal N}_0}{x_1 x_2}.
\end{equation}
The solid angle refers to the intermediate electron. With photon mass \(\mu_\gamma\), the scalar integral multiplying \({\cal N}_0\) is
\begin{equation}
 4\pi\int_0^1\frac{du}{\mu_\gamma^2(4p_e^2+\mu_\gamma^2)+4p_e^2 Q^2 u(1-u)}
 \ \sim\ \frac{2\pi}{p_e^2Q^2}\ln\frac{Q^2}{\mu_\gamma^2}.
\end{equation}
Consequently the removed term is \(\alpha B\ln(Q^2/\mu_\gamma^2)\) in the soft limit. The regulator therefore drops out of the subtracted cut.

For the electron-minus-positron asymmetry, the real soft radiation from the interference of lepton and target emission has the opposite infrared logarithm to the virtual term.\cite{ka} With a common laboratory soft energy cut \(\Delta E\) and negligible electron mass, put \(a_Q=Q^2/(4M_d)\). The logarithmic terms are
\begin{align}
 L_\theta&=\frac{4\alpha}{\pi}\ln\frac{\nu+a_Q}{\nu-a_Q}
          =\frac{4\alpha}{\pi}\ln\frac{E}{E'},\nonumber\\
 {\cal A}_{\rm real}^{\log}&= L_\theta\ln(\Delta E/\mu_\gamma),\qquad
 {\cal A}_{\rm virt}^{\log}=-L_\theta\ln(Q/\mu_\gamma).
\end{align}
A finite change of the reference scale in either logarithm must be included in the matching term. For the angles \(150^\circ,130^\circ,100^\circ,70^\circ\), doubling the same soft cut shifts \(\mathcal A_4\) by \(-0.01656\) percentage points to logarithmic accuracy. This determines a cut dependence. An absolute ratio requires finite matching, hard emission, recoil and the actual acceptance.

\begin{table}[htbp]\centering\small
\caption{Dispersive contributions to \(\mathcal A_4\) in percent. The first column is the smallest angle in the spectral integral. Its upper angular end stays at \(179.9^\circ\). The last two columns add only the subtracted elastic and magnetic singlet cuts.}
\begin{tabular}{rrrrrr}\toprule
& &\multicolumn{2}{c}{Singlet}&\multicolumn{2}{c}{Partial sum}\\
\(\theta_{\min}\)&Elastic&Conv.&Mixed&Conv.&Mixed\\\midrule
\(40^\circ\)&0.293091&0.002467&$-0.165849$&0.295557&0.127241\\
\(55^\circ\)&0.281479&0.002156&$-0.157252$&0.283635&0.124227\\
\(67^\circ\)&0.188133&$-0.000941$&$-0.089042$&0.187192&0.099091\\
\bottomrule\end{tabular}
\end{table}

The five Born choices give elastic entries of \(0.29216\) to \(0.29820\) in the first row, and the weights change by less than 0.0017. The elastic piece exceeds either singlet term in magnitude. The result is limited by the truncation of the spectral range. The high-mass waves are known at a single angle only, so they do not enter this integral.

For each crossing-even invariant a sufficient condition at high energy is
\[
 \int^{\infty}\frac{|\operatorname{Im}\mathcal S_a(z)|}{z^3}\,dz<\infty .
\]
One must also check the vanishing of the subtracted contour at infinity and continue the cuts correctly. The finite spectrum does not prove these conditions. The four weights give \(w^tD=0\), whereas in \(w^t\operatorname{diag}(\nu_i^2)D\) one column, the fourth, survives in this basis. A second subtraction would therefore leave one unknown combination.

Adding \(90^\circ\) removes this ambiguity. With five angles the same product formula for the weights annihilates every polynomial of degree at most three in \(\nu^2\) after the common Born factor is removed. For \(150^\circ,130^\circ,100^\circ,90^\circ,70^\circ\) the weights are
\[
 (0.042741,\ -0.191851,\ 0.432871,\ -0.309422,\ 0.023116).
\]
The corresponding partial sums are \(0.07131\%\) and \(0.03379\%\). The smaller separation is the price of eliminating the extra polynomial. Neither angular combination removes omitted discontinuities.

\subsection{Residual elastic current}
Let \(\bar G_i\) be the charge-normalized boosted nucleon result for DBS and \(P_N=0.959605\) its nucleon probability. For multipoles \(i=C,M,Q\), define
\begin{equation}
 d_i(x)=G_i^{\rm fit}(x)-P_N\bar G_i(x),\quad
 r_i(x)=\frac{d_i(x)}{G_i(0)-P_N\bar G_i(0)},\quad
 \Delta H=\mathsf P(x)^{-1}d(x).
\end{equation}
The matrix \(\mathsf P\) maps helicity amplitudes to form factors in Eq.~\eqref{eq:forms}. The phase is kept fixed by the low-energy join. At \(x=1.61\,\gev^2\), \(f_m\) gives \(d=(-0.000887,0.001365,0.011275)\). The three normalized residuals are \((-0.02196,0.01214,0.00988)\). The charge residual has the opposite sign to the magnetic and quadrupole residuals for all five forms. No single function multiplying the three static deficits can meet this requirement, even if it has a node.

\begin{table}[htbp]\centering\small
\caption{Residual helicity amplitudes in units of \(10^{-3}\) for \(f_m\). The final row varies all five elastic forms at \(1.61\,\gev^2\).}
\begin{tabular}{lrrr}\toprule
\(x\) (\(\gev^2\))&\(\Delta H_{00}\)&\(\Delta H_{10}\)&\(\Delta H_{1,-1}\)\\\midrule
1.61&$-1.373$&$-0.456$&$-1.477$\\
2&$-0.990$&$-0.283$&$-0.984$\\
4&$-0.254$&$-0.040$&$-0.148$\\
6&$-0.101$&$-0.009$&$-0.023$\\\midrule
Five forms&$[-1.397,-1.344]$&$[-0.522,-0.386]$&$[-1.500,-1.387]$\\
\bottomrule\end{tabular}
\end{table}

Near the spin test the double-flip deficit is comparable to the nonflip deficit. A compact transition would have to reproduce both while retaining the absolute breakup strength. The residuals are targets for independent charge, magnetic and quadrupole matrix elements of a current derived with the same interaction. They measure differences from an impulse model. Inferring quark probabilities would require more information. Conventional exchange currents can also contribute. The present data do not separate compact valence correlations, sea quarks or gluons. A fusion mechanism would require its own transition operator and an independent comparison.
\FloatBarrier

\subsection{Direct pion production in the \(J^P=2^+\) channel}\label{sec:direct}
The photon can produce a pion before the nucleons rescatter. The two paths then lead to the same final state. In the first 25 MeV of the test the interference changes the spin correlation about nine times as much as the square of the new amplitude. A measurement of the pion yield alone cannot fix the sign of this correction.

The reference for the nucleon source must include the short-range part of the interaction. In the preceding subsections the \({}^1S_0\) wave and the \({}^3F_4\) wave of the coupled \(F,H\) block were continued above the empirical interval by the pion tail alone. Here the short-range projectors are included. The Moscow interaction\cite{moscow} is used with the singlet radius \(0.3943\) fm and infinite projector strength, and \(0.6221\) fm and \(5.447\) MeV for the \(F\) wave. At \(E_{np}=130.22\) MeV the singlet phase changes from \(-23.67^\circ\) to \(-0.39^\circ\), compared with \(1.92^\circ\) for DBS. Inside the empirical interval nothing changes. The two corrections to \(C^L_{22}\) are \(-0.025978\) and \(+0.001522\) percentage points. Before direct pion production the two correlations are thus \((-0.14548,-0.83455)\%\).

Consider the coherent \(\pi^0 d\) source coupled to the isovector \(NN\) wave \({}^1D_2\). For a photon of virtuality \(x=Q_i^2\) the resonant magnetic term of MAID2007\cite{maid} is taken with the Breit--Wigner phase. The nonresonant background and the additional fitted phase are omitted. Let \(w\) denote the invariant mass of the pion and the active nucleon, \(m=(m_p+m_n)/2\), \(p_\pi\) the neutral pion momentum in this pair, and \(k\) the photon momentum in the same frame. All quantities in the following formulas are in GeV. A subscript \(R\) means \(w=M_R=1.232\), \(X_R=0.570\) is the width parameter, and \(k_0=k(w,0)\). With \(G_D(x)=(1+x/0.71)^{-2}\) the elementary amplitude is
\begin{align}
 k^2&=x+\left(\frac{w^2-m^2-x}{2w}\right)^2,\qquad
 \Gamma=0.130\,\frac{M_R}{w}\left(\frac{p_\pi}{p_{\pi R}}\right)^3
 \frac{X_R^2+p_{\pi R}^2}{X_R^2+p_\pi^2},\nonumber\\
 {\cal V}&=0.300\,\frac{k}{k_0}(1+0.01x)e^{-0.23x}G_D(x)
 \left(\frac{k_0}{k_{0R}}\right)^2\frac{X_R^2+k_{0R}^2}{X_R^2+k_0^2},\nonumber\\
 M(w,x)&\equiv M_{1+}^{3/2}={\cal V}
 \sqrt{\frac{3 k_0 m\Gamma}{8\pi p_\pi M_R}}\,
 \frac{M_R}{M_R^2-w^2-iM_R\Gamma}.
\end{align}
The coefficient \(0.300\) has units \(\mathrm{GeV}^{-1/2}\). Below threshold \(M=0\). The four transverse Chew--Goldberger--Low--Nambu amplitudes are \(M(3\cos\vartheta,2,-3,0)\), where \(\vartheta\) is the pion angle in the pair frame. The neutral magnetic amplitude for each nucleon is \(2M/3\). The corresponding proton transverse differential cross section is
\[
 \frac{d\sigma_T^{M1}}{d\Omega_\pi}=\frac{p_\pi}{k_0}
 \left|\frac{2M}{3}\right|^2\left(1+\frac32\sin^2\vartheta\right).
\]
At \(x=0.127\,\mathrm{GeV}^2\), \(w=1.232\) GeV and \(129^\circ\) the result is \(25.89\,\mu\mathrm b/\mathrm{sr}\). The Bates experiment\cite{bates} gives \(26.39\pm0.47\) for the sum of the transverse and polarization-weighted longitudinal responses. At \(1.170\) GeV and \(119^\circ\) the same comparison gives \(8.04\) against \(17.31\pm0.90\). The peak checks the scale. The lower point shows why one cannot use this pole alone to bound the full amplitude.

In the hadron rest frame let \(\mathbf k_d,\mathbf p_d^\pi\) denote the photon and pion momenta and put \(\mathbf h=\mathbf k_d-\mathbf p_d^\pi\). In the factorized impulse approximation\cite{ktb} the initial and final nucleon momenta are \(\mathbf l_i=-\mathbf k_d/2-\mathbf h/4\) and \(\mathbf l_f=\mathbf l_i+\mathbf h\). With on-shell nucleon energies \(E_i,E_f\) and pion energy \(E_\pi\), the invariant is \(w^2=(E_\pi+E_f)^2-|\mathbf k_d+\mathbf l_i|^2\). The calculation boosts into this pair frame, rotates the canonical nucleon spins and boosts the transverse four-current back. The induced time component is retained. The condition \(q_i\cdot J_i=0\) is checked at each vertex. This construction supplies no independent longitudinal multipole.

The spin operator is folded with the unit-normalized DBS \(S,D\) density and with the additional factor \(\exp(i\mathbf h\cdot\mathbf r/2)\), where \(\mathbf r\) is the relative coordinate. The multiplier is \((4/3)P_N(w/W)\sqrt{E_{di}E_{df}/(E_i E_f)}\), with deuteron energies \(E_{di},E_{df}\). For a real photon of laboratory energy 300 MeV the resulting impulse cross section is \(146.04\,\mu\mathrm b\), of which \(107.26\) and \(0.18\,\mu\mathrm b\) come from the \(J=2\) \(P\) and \(F\) waves. This provides a scale for the coherent source before nuclear rescattering.

\subsection{Interference between direct and induced production}
The reduced channel space contains \(NN,\pi d(P),\pi d(F)\) and a single state representing the remaining loss. Write \(s=S_{NN}\) for the elastic element in this block, \(\rho=\sqrt{1-|s|^2}\) for the transition norm, \(v\) for a unit column in the exit space and \(E\) for an orthonormal basis of its Hermitian complement. Here \(\rho\) differs from the absorption angle \(\rho_l\). For any symmetric unitary two by two matrix \(H\), the full matrix
\begin{equation}
 U=\begin{pmatrix}s&\rho v^t\\ \rho v&-s^*vv^t+EHE^t\end{pmatrix}
 \qquad (E^\dagger v=0,\quad EE^\dagger=I-vv^\dagger)
\end{equation}
is symmetric and unitary. Multiplying out the blocks gives \(UU^\dagger=I\) because the two off-diagonal terms cancel. The D-1 amplitudes \(t=(t_P,t_F)^t\) determine the first two components of \(\rho v\) up to their overall production phase. Set \(u=t/\|t\|\), \(b_\pi=\|t\|/\rho\), \(a_\pi=\sqrt{1-b_\pi^2}\) and \(\delta_\Delta=\arg M(W-m,0)\). The parametrization is
\begin{align}
 v&=i e^{i(\arg s/2+\delta_\Delta+\chi)}
 (b_\pi u_P,b_\pi u_F,a_\pi)^t,\qquad H=e^{2i\delta_\Delta+i\phi}I,\nonumber\\
 E&=\begin{pmatrix}a_\pi u_P&-u_F^*\\a_\pi u_F&u_P^*\\-b_\pi&0\end{pmatrix}.
\end{align}
The reference choice \(\chi=\phi=0\) fixes a model for the relative phases. A consistent change of channel basis would rotate the source as well and leave the observable unchanged. Here the source is held fixed and the strong amplitude is varied relative to it.

Let \(f_{iL}\) denote the projection of the folded amplitude at vertex \(i\) on the normalized spin spherical harmonic \([Y_L\otimes 1]_{2M_J}\), with total spin projection \(M_J\). With \(p_d^\pi=|\mathbf p_d^\pi|\) and positive elementary charge \(e\), the flux normalization and the conjugate-wave convention give
\begin{align}
 d_{iL}&=\frac{2\sqrt{Wp_d^\pi}}{e}(-i f_{iL})^*,\qquad
 x_i=\tfrac12(P_i+iN_i,d_{iP},d_{iF},0)^t,\nonumber\\
 A_i&=x_i+U^\dagger x_i^*,\qquad U^\dagger A_i^*=A_i,\nonumber\\
 A_2^\dagger A_1&=2\,\operatorname{Re}\left(x_2^\dagger x_1+x_2^t U x_1\right).
\end{align}
The last identity applies to reduced spin components before the external rotations and lepton contraction. Each \(x_i\) is evaluated at its own \(Q_i^2\). The identical expression with \(d_{iL}=0\) is subtracted once. The remaining terms quadratic and linear in \(d\) define the direct contribution \(D\) and the interference \(I_\pi\). Both include all four exits. The elementary width remains in the production kernel. No extra nuclear \(\Delta\) pole is added to this wave. The earlier virtual isobar in the low-mass singlet belongs to another partial wave. This prescription enforces unitarity of the reduced model. It cannot resolve the microscopic overlap of a dressed production kernel with explicit three-body rescattering.

\begin{table}[htbp]\centering\small
\caption{Change in \(C^L_{22}\) in percentage points from the coherent magnetic source. The reference uses \(f_m\), \(b=1.1\) fm and linear interpolation. The last column varies the exit phases and the complementary scattering block.}
\begin{tabular}{lrrrc}\toprule
\(E_{np}\) (MeV)&\(D\)&\(I_\pi\)&\(D+I_\pi\)&Conditional range\\\midrule
235.11--260&$-0.000953$&$-0.008576$&$-0.009529$&$[-0.01444,+0.01357]$\\
260--270&$-0.000735$&$-0.005700$&$-0.006435$&$[-0.00728,+0.00649]$\\
270--320&$-0.008482$&$-0.025943$&$-0.034425$&$[-0.03638,+0.02616]$\\
320--364.37&$-0.013750$&$-0.010133$&$-0.023883$&$[-0.02501,+0.00980]$\\
\midrule
235.11--364.37&$-0.023920$&$-0.050351$&$-0.074272$&$[-0.08310,+0.05602]$\\
364.37--380&---&---&---&$[-0.01569,+0.00728]$\\
380--450&---&---&---&$[-0.05411,+0.01476]$\\
450--482.61&---&---&---&$[-0.01914,+0.00249]$\\
\bottomrule\end{tabular}
\end{table}
In the first row of the pion table the \(\pi d\) exit alone gives \((-0.000934,-0.008242)\) for \((D,I_\pi)\). Between 320 and 364.37 MeV it gives \((-0.013594,-0.009331)\). D-1 ends at \(T_p=800\) MeV. Therefore no central value is given above 364.37 MeV. Over 320--380 MeV the conditional range is \([-0.04070,+0.01708]\) percentage points. The reference correction through 364.37 MeV shifts both currents equally, giving \((-0.21975,-0.90883)\%\). Their difference remains \(-0.68908\) percentage points, mixed minus conventional, as long as the added source is common to both.

\subsection{Dependence on relative production phases}
If \(\chi\) and \(\phi\) are constant across the measured interval, the integrated change has only three harmonics,
\[
 \Delta C=c_0+\operatorname{Re}\left(c_1 e^{i\chi}+c_2 e^{2i\chi}+c_3 e^{i\phi}\right).
\]
For the reference source from 235.11 to 364.37 MeV, the four coefficients in \(10^{-3}\) percentage points are
\[
 (-13.110,\ -50.351+20.387i,\ -0.886-0.641i,\ -9.924-6.443i).
\]
The \(c_1\) term is the interference. A shift \(\chi\to\chi+\pi\) reverses it while leaving the quadratic term and the exclusive strong intensities unchanged. Constraining a common production phase would therefore remove a significant ambiguity even before a full partial-wave analysis.

To allow for mass-dependent phases consider the real symmetric part \(F\) of the spin functional on the basis of real radial projections and real and imaginary pion amplitudes at fixed mass. Write \(X\) for the map from this basis to \(x_i\), \(X_\pi\) for its exit rows, and define
\[
 XFX^t=\begin{pmatrix}G_{00}&g^t\\g&B_\pi\end{pmatrix},
 \qquad m_0=2\,\operatorname{Tr}(X_\pi F X_\pi^\dagger).
\]
The change in the weighted spin projection at that mass is
\begin{align}
 \Delta C_W={}&m_0+4\rho\operatorname{Re}(v^t g)
 -2\operatorname{Re}(s^*v^t B_\pi v)\nonumber\\
 &+2\operatorname{Re}\operatorname{Tr}(H E^t B_\pi E).
\end{align}
At fixed \(v\) the last term reaches either sign of twice the sum of the singular values of \(E^t B_\pi E\), by the Takagi factorization. This treats the linear and quadratic terms with the same scattering matrix. For known \(t\) its common phase is varied. For a harmonic \(\operatorname{Re}(a e^{i\chi}+b'e^{2i\chi})\), a phase grid of spacing \(h=2\pi/256\) misses the extremum by at most \(h^2(|a|+4|b'|)/8\).

Beyond D-1 any unit \(v\) is allowed. With \(z=v_P\), the \(P\)-only contribution relative to \(m_0\) is bounded by the extrema over \(|z|\leq1\) of
\[
 4\rho\operatorname{Re}(zg_P)-2\operatorname{Re}(s^*B_{PP}z^2)
 \ \pm 2(1-|z|^2)|B_{PP}|.
\]
At fixed angle this is a quadratic in \(|z|\). A remainder \(4\rho|g_F|+2\|B_\pi-B_{PP}e_P e_P^t\|_*\) is added, where \(e_P\) selects the \(P\) exit and the star denotes the sum of singular values. The direct triangle bound \(4\rho\|g\|+2\|B_\pi\|_*\) is also used, and the tighter result is kept. For a check from inside, matrices with \(v=(z,0,\sqrt{1-|z|^2})^t\) are constructed and the full spin trace is evaluated. These are bounds for a specified source on the integration grid. Independently chosen matrices at successive masses need not obey analyticity.

\subsection{Separation of the conventional and mixed-current models}
Let \(g_C\) be the lower edge for the conventional current minus the upper edge for the mixed current. Positive \(g_C\) means separation. The intervals include the five Born forms and the variations of the transition and isoscalar currents. Further tests use an on-shell spectator energy in \(w\), omission of the nucleon spin rotations in the elementary operator and a factor \(e^{-0.21x}\) in place of \((1+0.01x)e^{-0.23x}\), one change at a time. They test sensitivity to the embedding. No parameter is adjusted to \(C^L_{22}\).

\begin{table}[htbp]\centering\small
\caption{Conditional ranges of \(C^L_{22}\) in percent, with \(g_C\) in percentage points. The first five rows allow the general upper scattering block above 482.61 MeV. Energies specify the upper limit of the direct source starting at 235.11 MeV. The final row retains the two real continuations above 482.61 MeV.}
\setlength{\tabcolsep}{4pt}
\begin{tabular}{lccc}\toprule
Source (MeV)&Conventional&Mixed&\(g_C\)\\\midrule
\(NN\) only
&$[-0.41344,+0.02190]$&$[-1.39498,-0.54886]$&$+0.13542$\\
260&$[-0.43094,+0.03852]$&$[-1.41248,-0.53551]$&$+0.10457$\\
364.37, $\chi=\phi=0$&$[-0.50493,-0.04020]$&$[-1.48647,-0.60622]$&$+0.10129$\\
364.37&$[-0.51636,+0.08538]$&$[-1.49790,-0.49787]$&$-0.01850$\\
482.61&$[-0.65533,+0.09988]$&$[-1.63687,-0.48617]$&$-0.16916$\\
\midrule
482.61&$[-0.46102,+0.00150]$&$[-1.44256,-0.56509]$&$+0.10406$\\
\bottomrule\end{tabular}
\end{table}

Explicit choices of the reduced scattering matrices and of the upper elastic blocks bring the two inner edges to \(-0.64511\%\) and \(-0.49089\%\). With \(f_m\) alone the corresponding overlap is \(0.02767\) percentage points. Each edge allows its own nuisance parameters. This matters when comparing one measurement with two hypotheses. It differs from varying a common source in a paired theoretical difference.

\begin{figure}[htbp]\centering
\includegraphics[width=.97\linewidth]{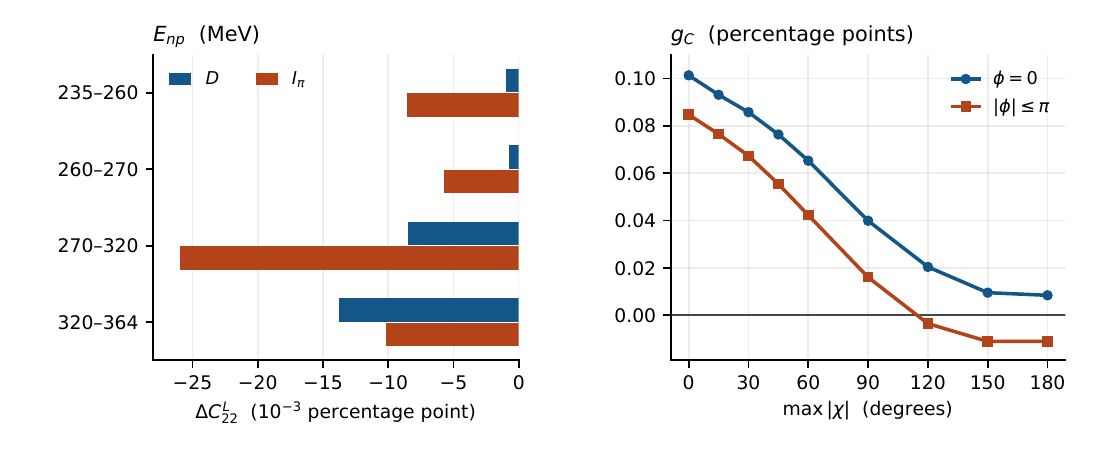}
\caption{Left, the two terms of the spin projection for the reference phases. Right, the gap when a single offset \(\chi\) applies over 235.11--364.37 MeV. The second curve also allows a constant offset \(\phi\) in the complementary channels. Both use the general upper scattering block.}
\end{figure}

If only one common \(\chi\) is unknown through 364.37 MeV and \(\phi=0\), \(g_C=+0.00842\) percentage points. Allowing both offsets to be constant but unknown gives \(-0.01108\) percentage points. Thus the phase issue persists without independent variations at every energy. Above 482.61 MeV, replacing the general scattering block by the two real continuations one wave at a time identifies the largest sensitivities. With the pion test through 482.61 MeV, restricting \({}^1S_0\) alone changes \(g_C\) from \(-0.16916\) to \(-0.07154\). Restricting also \({}^3P_2\)--\({}^3F_2\) gives \(-0.00703\), and adding \({}^1D_2\) gives \(+0.03388\). The most useful first energy interval is 482.61--610 MeV. These replacements rank the missing information. Real continuations omit physical inelasticity.

\subsection{Consistency of the channels and the elastic current}
The singlet inconsistency can be tested in the original \(pp\) variables, with no isospin conversion. For \(K=\tan\delta+i\tan^2\rho_l\) the inelastic probability is \(4\tan^2\rho_l/[(1+\tan^2\rho_l)^2+\tan^2\delta]\). At \(T_p=530\) MeV it is \(0.0002385\), whereas D-1 requires \(0.03400\) for \(\pi^+d\) alone. At fixed \(\delta\) one would need \(\rho_l\geq5.88^\circ\) instead of \(0.49^\circ\pm0.31^\circ\). At 580 MeV the ratio of exclusive probability to total loss is still 134. The change between matching \(p\) and matching \(W\) is about 2.6 MeV in \(T_p\). Both pion channels are already open, with neutral thresholds of 132.75 and 134.98 MeV in \(E_{np}\) for \(\pi^0d\) and \(\pi^0np\). No threshold adjustment accounts for the discrepancy.

For the coupled \({}^3P_2,{}^3F_2\) waves the assumed absorptive \(K\) matrix has rank one in its imaginary part. The loss \(L=I-SS^\dagger\) then has rank one too. A column \(t'\) for the exclusive \(D\)-wave pion exit must satisfy \(L-t't'^\dagger\succeq0\). Even optimizing its phases, the squared norm outside the range of \(L\) is at least
\[
 \frac{\left(|t'_P|\sqrt{L_{FF}}-|t'_F|\sqrt{L_{PP}}\right)^2}
 {\operatorname{Tr}L}=0.00629\qquad (T_p=580\,\mathrm{MeV}).
\]
The inclusive loss is therefore retained in these blocks without assigning an incompatible exclusive amplitude.

For the seven lower blocks through \({}^1G_4\), changing \(S\) to \(e^{\pm 2i(\pi/180)}S\) at 130--235.11 MeV and summing the larger absolute response at each mass gives \(0.02916\) percentage points at \(b=1.1\) fm. Varying the tabulated singlet \(S,D\) phase and absorption angles one at a time by their quoted errors gives a sum of maximal absolute changes of \(0.00136\) percentage points in the reference calculation. These finite differences quantify sensitivity. The analyses lack a joint covariance, and the lower phase errors need independent determination.

In the restricted case with \(g_C=0.10406\), an experimental half-width \(\epsilon\) and additional theory half-widths \(u_c,u_m\), all in percentage points, must satisfy \(2\epsilon+u_c+u_m<0.10406\) for guaranteed separation of the enlarged intervals. In the widest test the facing edges would first have to move apart by more than \(0.16916\) percentage points in total. Direct \(\pi NN\) production, other multipoles, pion production outside the tested window, independent transverse currents and high-energy mixed transitions still lack bounds. A physical separation of the two currents is therefore not established.

Finally, which ordinary multipoles could account for the helicity residual? Let \(V\) contain selected charge, magnetic and quadrupole columns of \(\mathsf P^{-1}\), and let \(V^+\) be its pseudoinverse. The fraction \(\|(I-VV^+)\Delta H\|_2/\|\Delta H\|_2\) tests the spin structure with unrestricted coefficients at one transfer. For \(f_m\) it is \(0.9975\) for magnetic strength alone, \(0.3460\) for the quadrupole alone, \(0.6295\) for charge and magnetic, \(0.3182\) for magnetic and quadrupole, and \(0.1892\) for charge and quadrupole. All three span the residual. An isoscalar two-body charge with a tensor part and a separate transverse magnetic current could therefore have the required spin structure. Their strengths must follow from the interaction and be checked in breakup. This projection cannot attribute the residual to a compact component.
\FloatBarrier

\subsection{High-mass constraints from scattering data}\label{sec:hi}
The singlet illustrates why the upper limit matters. At \(Q^2=1.61\,\mathrm{GeV}^2\) and \(175.15^\circ\), the contribution of the \({}^1S_0\) pair source is \(-0.01957\) percentage points between 482.61 and 610 MeV and \(+0.01930\) above 610 MeV. The two contributions nearly cancel. In the same two intervals the coupled \({}^3P_2,{}^3F_2\) waves contribute \(-0.01810\) and \(-0.00461\). These are projections for \(f_m\) with the central radial prescription and the SM16 solution.

The SAID \(pp\) solutions SM16 and SP07 serve as isospin-one input at equal relative momentum \(p\). Charge dependence is neglected.\cite{sm,sp} The equivalent proton laboratory energy is \(T_p=2p^2/m_p\). The interval \(235.11<E_{np}<736.98\) MeV maps to \(500<T_p<1764.42\) MeV. These solutions determine all eight blocks: the three leading ones and \({}^3P_0,{}^3P_1,{}^3F_3,{}^1G_4\) and \({}^3F_4,{}^3H_4\). SP07 is used to vary the three leading blocks. The low-energy alternatives and the Born fits are those used above.

Let \(S_0\) be the elastic matrix of the real bar phases and mixing angle. With the tabulated absorption angles \(\rho_i\) and the mixing entry \(\rho_E\) one reconstructs
\[
 K=-i(S_0-I)(S_0+I)^{-1}+iB,\quad B_{ii}=\tan^2\rho_i,\quad
 B_{12}=B_{21}=\tan\rho_1\tan\rho_2\cos\rho_E .
\]
With \(S=(I+iK)(I-iK)^{-1}\), the loss \(L=I-SS^\dagger\) is positive semidefinite. The diagonal elastic, mixing and reaction terms \(c_J|1-S_{ii}|^2,c_J|S_{12}|^2,c_J L_{ii}\), respectively, were checked with \(c_J=\pi(2J+1)/(2p^2)\). The largest discrepancy in the tabulated partial cross sections checked, including totals, is 0.0064 mb. This checks the reconstruction at the quoted precision. The small eigenvalue of a nearly rank-one loss is much less certain.

To isolate this replacement, the earlier pion calculation is first held fixed. Let \(g_C\) be the lower conventional endpoint minus the upper mixed endpoint, in percentage points (p.p.). The columns below give the cumulative replacement of the singlet (\(S\)), the coupled \(J=2\) block (\(PF\)), the \({}^1D_2\) wave (\(D\)), and all eight blocks starting at 482.61 MeV. The initial value is \(-0.16916\).
\begin{center}\small
\begin{tabular}{rrrrr}\toprule
Upper limit (MeV)&\(S\)&\(S+PF\)&\(S+PF+D\)&All eight\\\midrule
610&$-0.12686$&$-0.08073$&$-0.04406$&$+0.00206$\\
736.98&$-0.07152$&$-0.00809$&$+0.03480$&$+0.08886$\\\bottomrule
\end{tabular}
\end{center}

\subsection{Exclusive pion production and the loss matrix}
The next input is the C500 solution for \(\pi^+d\to pp\).\cite{oh} For pion laboratory kinetic energy \(T_\pi\), pion mass \(m_\pi\) and center-of-mass momentum \(k_\pi\), the SAID amplitude \(A_J\) and unit-flux transition \(t_J\) obey
\begin{align*}
 2M_dT_\pi&=4m_p^2+2m_pT_p-(M_d+m_\pi)^2,\\
 \sigma_J(\pi^+d\to pp)&=\frac{2\pi(2J+1)}{3k_\pi^2}|A_J|^2,\qquad
 t_J=i\sqrt{2}\,A_J .
\end{align*}
The factor three averages the deuteron spin. No further charge multiplicity occurs. The partial cross sections agree with the tables within 0.0012 mb. At \(T_p=530\) MeV the SM16 singlet loss is 0.017079 and C500 assigns 0.000239 to \(\pi^+d\). Thus this exit accounts for 1.40\% of the loss. The violation of the inequality found above for the independent \({}^1S_0\) inputs thus reflects the combination of two incompatible partial-wave analyses. It does not show which of them is in error.

A scalar check can miss an inconsistency. For the two coupled waves write \(t=(t_P,t_F)^t\) for transitions to the same \(\pi d\) state and \(a_i=L_{ii}-|t_i|^2\). Maximizing the smaller eigenvalue of \(L-tt^\dagger\) over the relative phase gives
\[
 \lambda_{\rm best}=\tfrac12\left[a_1+a_2-
 \sqrt{(a_1-a_2)^2+4\big(|L_{12}|-|t_1t_2|\big)^2}\right].
\]
At 580 MeV, \({\rm Tr}\,L=0.108161\) and \(\|t\|^2=0.018928\), yet \(\lambda_{\rm best}=-0.000196\). A phase rotation cannot repair the central matrices. The inclusive loss is kept in this block. A joint solution with uncertainties on the second absorptive eigenchannel is needed. SM16 and C500 come from different fits.

In \({}^1D_2\) the two fitted exit waves use at most 61\% of the SM16 loss. The C500 phase is restored from its unrephased \(P\) wave, and \(v\) defined above is used with the common phase replaced by \(\arg A_P+\chi\) inside the exponential. The prefactor \(i\) is kept, \(u\) is taken from the pair rephased to real positive \(A_P\), and the reference \(H\) is unchanged. A common offset \(\chi\) changes the phase relative to the electromagnetic source. C500 ends at \(T_\pi=500\) MeV, or \(E_{np}=559.67\) MeV in the equal-momentum prescription. The effective remaining channel can carry induced multipion strength. Its independent electromagnetic source is unknown.

\subsection{The coherent pion source beyond the magnetic pole}
In the \(P_{33}\) pion--nucleon wave the pole is replaced by the complex MAID2007 multipoles \(M=M_{1+},\,E_\pi'=E_{1+},\,S_\pi=S_{1+}\) from SAID (M07I).\cite{maid,cg} These include background in this partial wave. Put \(z=\hat{\mathbf k}\cdot\hat{\mathbf p}_\pi\) in the pion--nucleon frame. For photon energy \(\omega^*\), momentum magnitude \(k^*\) and Pauli matrices \(\boldsymbol\sigma\), the transverse amplitudes, charge and longitudinal current are
\begin{align*}
 (F_1,F_2,F_3,F_4)&=(3z(M+E_\pi'),\,2M,\,3(E_\pi'-M),\,0),\\
 J^0&=iS_\pi\,\boldsymbol\sigma\cdot(6z\hat{\mathbf k}-2\hat{\mathbf p}_\pi),
 \qquad J_\parallel=\omega^* J^0/k^* .
\end{align*}
All four components are boosted separately at \(Q_1^2\) and \(Q_2^2\). The isospin factors remain \(2/3\) for the neutral proton channel and \(4/3\) for the coherent sum. This replacement adds no second pole. The matching of a dressed elementary amplitude to the nuclear rescattering model remains approximate.

The calculation can be compared with the measured proton response, \(\sigma_0=\sigma_T+\varepsilon\sigma_L\), where \(\varepsilon\) is the transverse photon polarization. With a spin average and the flux used above, \(\sigma_L\) contains \(Q_i^2|J^0|^2/(k^*)^2\). At the two Bates settings in order of increasing energy, \(\varepsilon=0.7601,0.6767\). The result is \(18.00,25.03\) against \(17.31\pm0.90,26.39\pm0.47\) in \(\mu\mathrm b/\mathrm{sr}\).\cite{bates} The difference at the peak, $1.36\,\mu\mathrm b/\mathrm{sr}$, is appreciable compared with the quoted experimental uncertainty. These comparisons test the normalization of the elementary proton response without adjustment to the data. They are not a validation of the coherent deuteron-production amplitude or its relative phase.

For \(f_m\) and the reference phases, the direct term \(D\) and its interference \(I_\pi\) with the induced source give the following changes in percentage points. The last line includes the preceding intervals and the regions between them.
\begin{center}\small
\begin{tabular}{lrrr}\toprule
\(E_{np}\) (MeV)&\(D\)&\(I_\pi\)&\(D+I_\pi\)\\\midrule
235.11--260&$-0.001685$&$-0.015267$&$-0.016952$\\
320--380&$-0.013183$&$-0.016351$&$-0.029535$\\
482.61--559.67&$-0.005661$&$-0.000260$&$-0.005921$\\\midrule
235.11--559.67&$-0.046063$&$-0.084796$&$-0.130858$\\\bottomrule
\end{tabular}
\end{center}
Through 482.61 MeV the total changes from \(-0.13109\) with \(M\) alone to \(-0.12637\) with \(M,E_\pi'\), then to \(-0.12494\) with all three. With the direct source up to the C500 limit, the pair-source values \((-0.17167,-0.86075)\%\) become \((-0.30253,-0.99161)\%\). Both values include pair propagation to the kinematic endpoint. The upper limit of the C500 input restricts only the explicitly included direct-production contribution.

\subsection{Bounds on the high-mass source and unitarity}
Above the C500 limit only the elastic element \(s\) is specified in the \({}^1D_2\) block. The mass-dependent spin functional defined earlier is \(m_0+\operatorname{Re}{\rm Tr}(NU)\) with
\[
 N=2\begin{pmatrix}0&g^t\\g&B_\pi\end{pmatrix},
 \qquad P_0={\rm diag}(1,0,0,0).
\]
For either sign \(\xi=\pm1\) and any complex number \(\lambda\), unitarity implies
\[
 \xi\operatorname{Re}{\rm Tr}(NU)
 \leq \|\xi N+\lambda P_0\|_*-\operatorname{Re}(\lambda s).
\]
Indeed \({\rm Tr}(P_0 U)=s\), and each diagonal element of a unitary matrix in the singular-vector bases has modulus at most one. The star denotes the sum of singular values. Minimizing over \(\lambda\) tightens the bound. Symmetric unitary matrices with the prescribed \(s\) are also constructed by choosing the exit direction and maximizing over \(H\). This gives an independent inner check. Both statements concern the discretized spin functional for a specified source.

The primary test uses \(P_{33}\) from 235.11 to 610 MeV. The elementary mass reaches 1.64 GeV in the central prescription. Beyond 610 MeV a part of the remaining domain would exceed the 1.70 GeV table. The magnetic pole is used there solely to test sensitivity. The radial prescription is varied independently above and below 482.61 MeV. The five Born forms, the lower-current variations and the alternative boosts are retained. The phase offset may vary with mass through 559.67 MeV, with the complementary matrix \(H\) unrestricted. Above this energy the preceding bound applies. The penultimate row allows the switch to the pole at either 482.61 or 610 MeV. The last row also allows the pole throughout. All source limits are in MeV. The endpoint is 736.98 MeV.
\begin{center}\small
\begin{tabular}{lrrr}\toprule
Direct source to & Conventional (\%)& Mixed (\%)&\(g_C\) (p.p.)\\\midrule
559.67&$[-0.43368,-0.00725]$&$[-1.41522,-0.57327]$&$+0.13960$\\
610&$[-0.43773,-0.00575]$&$[-1.41927,-0.57178]$&$+0.13405$\\
736.98&$[-0.46040,+0.01108]$&$[-1.44194,-0.55747]$&$+0.09707$\\
Both switch energies&$[-0.52306,+0.01289]$&$[-1.50460,-0.55600]$&$+0.03295$\\
All source tests&$[-0.56965,+0.01401]$&$[-1.55119,-0.55510]$&$-0.01455$\\\bottomrule
\end{tabular}
\end{center}
The explicit matrices give \(+0.09709\) and \(-0.01453\) for the primary endpoint and the widest comparison, respectively. Thus tightening the unitarity bound alone cannot remove the overlap. In the last row a single unknown offset \(\chi\) across the C500 range gives \(g_C=-0.00165\). Restricting this common offset to \(|\chi|\leq90^\circ\) gives \(+0.04093\), and fixing \(\chi=0\) gives \(+0.15919\). No strong cross section supplies this electromagnetic phase constraint.

The primary endpoint gap becomes 0.18966 with \(f_m\) alone, or 0.21536 with the lower-current variations fixed. Linear interpolation of the electromagnetic tables changes the primary gap by 0.00727. These variations use common input and are correlated; they cannot be combined in quadrature as independent uncertainties.

If the primary gap survived, an experimental half-width \(\epsilon=0.020\) percentage points would leave less than 0.05707 for the sum of further theory half-widths. With the wider source set and the \(90^\circ\) assumption only 0.00093 would remain. Direct \(\pi NN\) production, additional multipoles, the interval below 235.11 MeV for direct pions, high-energy mixed transitions and transverse interaction currents lack such bounds. A common shift cancels in the difference at fixed inputs and still broadens each prediction. Thus a positive gap for a restricted model set does not establish a nonzero separation when all physically relevant uncertainties are included.

\subsection{Contribution of the isoscalar pion exchange charge}
A finite-transfer test is possible without fitting an elastic shape. The spin and momentum operator is that of the leading pion exchange charge.\cite{ph} The coupling and regulator are those of the reconstructed DBS pion interaction. In natural units put \(Q=\sqrt{x}\), \(\mu=0.13804\) GeV, \(\Lambda=5.054\mu\), \(r=|\mathbf r|\), \(\mathbf n=\mathbf r/r\) and \(z=n_z\), with \(\mathbf q\) along the third axis. The regulated radial function and triplet charge in units of \(e\) are
\begin{align*}
 4\pi Y(r)&=\frac{e^{-\mu r}-e^{-\Lambda r}}{r}
    -\frac{\Lambda^2-\mu^2}{2\Lambda}e^{-\Lambda r},\\
 \rho_\pi&=\frac{3(4\pi\,0.075)}{M_N\mu^2}G_E^{(s)}(x)
 QY'(r)\sin(Qrz/2)\,T_{3n},\\
 T_{3n}&=\{S_3,\mathbf S\cdot\mathbf n\}-z I
     =\frac{zI}{3}+\left(\{S_3,\mathbf S\cdot\mathbf n\}-\frac{4zI}{3}\right).
\end{align*}
Here \(M_N\) is the mean nucleon mass, \(G_E^{(s)}=G_E^p+G_E^n\), \(\mathbf S\) is the spin-one operator and braces denote the anticommutator. The sign follows from the isosinglet factor \(-3\) and the difference of the two Fourier phases multiplying \(iY'\). The last line separates the spin trace and the traceless tensor. With the normalized radial functions \(u,w\) put \(\mathcal D=uI+w[6(\mathbf S\cdot\mathbf n)^2-4I]/\sqrt8\). Integrate \(P_N\mathcal D^\dagger\rho_\pi\mathcal D\) with \(dr\,d\Omega/(4\pi)\). With its diagonal elements for magnetic projections 1 and 0 denoted by \(a\) and \(b\), respectively, the form factors are
\[
 \delta G_C=(2a+b)/3,\qquad \delta G_Q=(b-a)/(2\eta).
\]
The exchange charge vanishes at the origin in momentum space and leaves the compact charge normalization intact. Taking the sine limit before integration gives \(\delta G_Q(0)=0.07343+0.72738=0.80081\), compared with the deficit 1.14155. Thus \(G_Q(0)\) rises to 25.4893 against 25.83. At \(1.61\,\mathrm{GeV}^2\), \(10^3(\delta G_C,\delta G_Q)=(-0.423,2.542)\). The scalar and tensor contributions now have opposite signs in \(G_Q\).
\begin{center}\small
\begin{tabular}{lrrr}\toprule
Amplitude in \(10^{-3}\)&\(00\)&\(10\)&\(1,-1\)\\\midrule
Required for \(f_m\)&$-1.373$&$-0.456$&$-1.477$\\
Spin scalar&$-0.089$&$-0.098$&$+0.069$\\
Spin tensor&$-0.461$&$-0.042$&$-0.393$\\
Remainder after both&$-0.823$&$-0.316$&$-1.153$\\\bottomrule
\end{tabular}
\end{center}
The Euclidean norm of the remainder is 70.2\% of the original one for \(f_m\) and 69.3--70.2\% across all five forms. The double-flip component remains the largest residual amplitude. The norm ratio is a measure of the discrepancy in the chosen helicity basis. It is neither a probability nor a measure of the weight of a six-quark configuration.

A transverse magnetization is independent of this charge.\cite{mag} As a separate test the symmetrized product of the DBS separable \(S\)-wave projector and \(\cos(\mathbf q\cdot\mathbf r/2)\) is projected onto orbital \(S\) waves. With \(b_s=0.41356\) fm and \(g_s=r[1-2r^2/(3b_s^2)]e^{-r^2/(2b_s^2)}\), the resulting matrix element is
\[
 \delta\mathbf J_T=\frac{i\mathbf S\times\mathbf q}{2M_d}\delta G_M,\qquad
 \delta G_M=d_M(0)\frac{\int dr\,g_s u\,j_0(Qr/2)}{\int dr\,g_s u}.
\]
Matching only \(d_M(0)=0.11245\) restores \(G_M(0)=1.714\). At the test momentum the ratio of integrals is 0.13729, giving 0.01544 against the required 0.001365. The momentum dependence of this particular operator gives a magnetic correction much larger than the required finite-transfer correction. It is therefore excluded from the reference spin prediction and retained only as a model variation. In the Breit frame \(\omega=0\) and the added current obeys \(\mathbf q\cdot\delta\mathbf J=0\). Away from the elastic diagonal the intrinsic longitudinal part would require \(\mathbf q[H_{\rm nuc},\rho_\pi]/|\mathbf q|^2\) for the nuclear Hamiltonian \(H_{\rm nuc}\). The present check does not gauge the energy-dependent interaction or its boosts. The static pion operator is applied at a momentum transfer for which the error of the nonrelativistic expansion is not controlled. A consistent relativistic exchange current remains necessary before interpreting the remainder as evidence for compact valence correlations.
\FloatBarrier

\subsection{Excitation-energy dependence of phase sensitivity}
A measurement need not constrain all masses equally well. Consider the widest source set above. In one interval of \(E_{np}\) a single phase offset \(\chi\) is varied about the C500 reference. Outside it the mass-dependent freedom of the last row of the preceding spin test is retained. The complementary matrix \(H\) is kept free everywhere. At each fixed set of other inputs the two complex coefficients of \(e^{i\chi}\) and \(e^{2i\chi}\) are summed within the interval before the extrema are taken. The end points for the two current hypotheses are then taken separately.

The first harmonic comes from interference. In the reference \(f_m\) calculation the part between 270 and 380 MeV is \(-0.05487+0.01504i\) in percentage points. Its real part accounts for \(64.7\%\) of the interference through 559.67 MeV. The table gives \(g_C\) in percentage points when \(|\chi|\leq\alpha\) only in the indicated interval. With no phase restriction anywhere the gap is \(-0.01455\).
\begin{center}\small
\begin{tabular}{lrrr}\toprule
Interval (MeV)&\(\alpha=0^\circ\)&\(63^\circ\)&\(90^\circ\)\\\midrule
270--320&$+0.05969$&$+0.02842$&$+0.01042$\\
320--380&$+0.01185$&$-0.00010$&$-0.00659$\\
270--380&$+0.08519$&$+0.04214$&$+0.01765$\\
\bottomrule\end{tabular}
\end{center}
The gain comes mainly from 270--320 MeV. The earlier tolerance of about \(63^\circ\) used a common offset throughout the C500 range. Applied only between 270 and 380 MeV it leaves \(0.04214-2(0.020)=0.00214\) percentage points for all further theory errors. This is smaller than the change from interpolating the multipoles differently. If the sum of additional theory half-widths were 0.040 percentage points, a common offset in this window alone would have to be confined to about \(\pm11.90^\circ\) around the reference. These numbers specify what information would suffice in the model. They do not determine the phase.

\subsection{A constraint on physical production amplitudes}
At one mass and one photon virtuality, let \(A_0,A_d,A_R\) denote a reduced electromagnetic amplitude in the \(NN\) channel, the two \(\pi d\) waves and all remaining exits. Let \(t\) be the two strong \(\pi d\) transitions in the first row of \(U\), and \(u_R\) the other inelastic entries. In the same time-reversal convention \(A^*=UA\). The first row and the Cauchy--Schwarz inequality give
\begin{align*}
 Z&=A_0^*-s A_0,\qquad P_d=t^t A_d,\qquad
 \rho_R^2=\|u_R\|^2=1-|s|^2-\|t\|^2,\\
 |Z-P_d|&=|u_R^t A_R|\leq\rho_R\|A_R\|.
\end{align*}
The norm includes the phase-space integral for a continuum in unit-flux normalization. For nonzero \(P_d\), define \(A_\parallel=|P_d|/\|t\|\). A disk of radius \(\rho_R\|A_R\|\) about \(P_d\) confines \(Z\) to within \(63^\circ\) of \(P_d\) if
\[
 \frac{\|A_R\|}{A_\parallel}<\frac{\|t\|}{\rho_R}\sin63^\circ .
\]
The right-hand side is 0.776, 0.489 and 0.284 at 270, 320 and 380 MeV for SM16 and C500. This condition concerns the relative orientation of two physical combinations. Converting it to a bound on the source offset \(\chi\) would also require the phase of \(A_0\) and a matching of sources to outgoing states. Exclusive cross sections into orthogonal \(\pi d\) and \(\pi NN\) final states contain no mutual interference. A partial-wave analysis of the polarized responses at both photon virtualities, with a common treatment of rescattering, is needed.\cite{tfa} The total strong loss supplies no upper limit on the electromagnetic norm.

The data problem can also be seen at the source level. For any column \(h\), replacing \(x_i\) by \(x_i+h-U^\dagger h^*\) leaves \(A_i\) unchanged since \(U\) is symmetric and unitary. Thus a split into direct and induced sources needs a specified dynamical prescription even if all physical amplitudes are known.

\subsection{Sensitivity to the missing source in the spin projection}
The response can be quantified in the two profiles already available. Let \(Y\) consist of the \(P,F\) rows of \(X\), \(X_0\) its \(NN\) row and \(F\) the real symmetric spin functional at a mass node. Add rows \(D_R Y\) for the unresolved channels, where \(D_R\) is a complex coefficient matrix with Frobenius norm at most \(r_*\). This tests only the part with the same virtuality and spin profiles. With \(g=YFX_0^t,\ B=YFY^t,\ M=Y^*FY^t\), the change satisfies
\[
 |\delta C_W|\leq
 4r_*\big(\rho_R\|g\|_2+\|B\|_F\big)
 +2r_*^2\big(\|M\|_2+\|B\|_2\big).
\]
Each subblock of \(U\) has operator norm at most one. The linear terms follow by contracting once with the \(NN\) row and once with the pion rows. Two insertions give the last term. Here \(\|\cdot\|_2\) denotes the Euclidean or induced operator norm and \(\|\cdot\|_F\) the Frobenius norm. Summing from 270 to 380 MeV gives conservative coefficients 0.17270 and 0.03817 in percentage points for the widest set. Using each model's own coefficients before forming the endpoints, the limiting \(r_*\) is 0.00769 for the \(63^\circ\) window test and 0.1571 for zero offset, at \(\epsilon=0.020\) percentage points with no other errors. These are sufficient tolerances in a specified basis. They place no bound on physical strength outside that basis.

\subsection{Kinematic boost corrections to the pion exchange charge}
Two kinematic effects of boosting the wave functions are separated, with the regulated DBS operator and its normalization fixed. The low-velocity transformation is that of Eq.~(42) of Ref.~\refcite{boost}. Its application to a two-body charge estimates the kinematic part of the relativistic correction. This procedure does not generate all operators of the same order, including interaction-dependent boosts and independent transverse currents. For a rest state \(\Psi\), define
\begin{align*}
 {\cal L}\Psi&=\left(\tfrac14+\tfrac12 r_3\partial_3\right)\Psi,\qquad
 {\cal W}\Psi=[(\boldsymbol\sigma_1-\boldsymbol\sigma_2)\times\nabla]_3\Psi,\\
 \Psi_\pm&\simeq\Psi+v^2{\cal L}\Psi\mp\frac{v}{4M_N}{\cal W}\Psi,
 \qquad v=\frac{Q}{2M_d}.
\end{align*}
The signs refer to final and initial motion along the third axis. The constant \(1/4\) preserves the norm through the retained dilation order. Since \({\cal W}\) connects the triplet to a singlet, projecting the operator on the triplet too early removes a term. Write \(T_\pm=[\sigma_{13}(\boldsymbol\sigma_2\cdot\mathbf n)\pm\sigma_{23}(\boldsymbol\sigma_1\cdot\mathbf n)]/2\), where \(\sigma_{a3}\) is the third Pauli matrix of nucleon \(a\). Before projection the spin and phase factor multiplying \(QY'(r)\) is
\[
 T_+\sin(Qr_3/2)-iT_-\cos(Qr_3/2).
\]
The sine comes from the difference of the two Fourier phases and the cosine from their sum. One insertion of either generator is kept. As \(Q\to0\), both the original charge and the rotation term vanish as \(Q^2\), so the total charge is unchanged. The static exchange contribution to \(G_Q(0)\) is 0.80081. The spin term adds 0.00143, giving 0.80224 against the required 1.14155. The orbital change starts at \(Q^4\) in the charge matrix element.

At \(1.61\,\mathrm{GeV}^2\) the change in \(10^3H_{1,-1}\) from the static pion operator is \(-0.3243\). The dilation adds \(-0.0549\) and spin rotation \(-0.0075\). Together the three terms give \(10^3(\delta G_C,\delta G_Q)=(-0.5502,2.9878)\). The table gives the remaining helicity amplitudes for \(f_m\), in \(10^{-3}\), and their norm relative to the original impulse deficit.
\begin{center}\small
\begin{tabular}{rrrrr}\toprule
\(Q^2\) (\(\mathrm{GeV}^2\))&\(00\)&\(10\)&\(1,-1\)&Norm ratio\\\midrule
1.20&$-0.247$&$-0.409$&$-1.206$&0.4292\\
1.49&$-0.609$&$-0.299$&$-1.155$&0.5775\\
1.61&$-0.684$&$-0.268$&$-1.090$&0.6361\\
2.00&$-0.756$&$-0.200$&$-0.862$&0.8172\\
\bottomrule\end{tabular}
\end{center}
As a check the longitudinal argument of the entire coordinate-space operator is also contracted, \(r_3\to r_3/\sqrt{1+\eta}\), including the radial derivative and the unit vector, with \(v/\sqrt{1+\eta}\) in the spin term. At the test point the norm ratio changes from 0.6361 to 0.6343. The five Born forms give 0.624--0.637 in the expansion. Agreement of two kinematic prescriptions cannot bound the omitted dynamical terms at \(Q/(2M_N)=0.676\).

The breakup matrix element was also evaluated at \(E_{np}=2.13\) MeV and the same external \(Q^2\). For final mass \(W=m_p+m_n+E_{np}\) the opposite momenta are \(\pm q_B/2\), where
\[
 \omega_B=\frac{W^2-M_d^2}{\sqrt{2(W^2+M_d^2)+Q^2}},
 \qquad q_B=\sqrt{Q^2+\omega_B^2}.
\]
The spatial operator contains \(q_B\), and the nucleon form factors depend on \(Q^2\). The two boost parameters are \(q_B/(2M_d)\) and \(q_B/(2W)\). Let \(R_{cm}\) be the diagonal spin matrix element of the pion charge for spin projection \(m\) and asymptotic DBS channel \(c=S,D\), with continuum normalization \(\delta(k-k')\) in inverse fm. The tensor combination \(\big[\sum_c|R_{c0}-R_{c1}|^2\big]^{1/2}\) changes from \(0.5100\) to \(0.5999\) in units of \(10^{-3}\sqrt{\mathrm{fm}}\). Taking \(J^3=\omega_B J^0/q_B\) enforces on-shell continuity by construction. It gives neither a transverse operator nor a breakup cross section. This isoscalar matrix element cannot replace the isovector threshold magnetic transition. It has not been added to the spin intervals.
\FloatBarrier

\subsection{Interference in the longitudinal breakup response}\label{sec:longsd}
The norm of the transition charge alone does not determine the sign of its interference with the impulse charge. To determine the sign the boosted one-body charge \(X_{cm}\) is evaluated at the same \(Q^2=1.61\,\gev^2\) and \(E_{np}=2.13\,\mev\) as \(R_{cm}\). The nucleon probability of the bound DBS state is retained, and the same two complex scattering solutions are used in both matrix elements. The spin axis is along the photon momentum. The directions of the outgoing pair are integrated over, and the calculation keeps the coupled \({}^3S_1\)--\({}^3D_1\) channel. The two asymptotic channels add incoherently. The impulse and exchange charges interfere within each channel.

For relative momentum \(p\) in MeV, with \(i=p,n\) denoting the two nucleons, the change of continuum variable follows from

\[
 W=E_p+E_n,\qquad p=\hbar c_{\rm light}\, k,\qquad E_i=\sqrt{m_i^2+p^2},
 \qquad \frac{dk}{dE_{np}}=\frac{E_pE_n}{(\hbar c_{\rm light})\,pW}.
\]
Here \(dk/dE_{np}=0.053245\,\mathrm{fm}^{-1}\mev^{-1}\). The quoted quantity is the internal response per MeV for a unit longitudinal photon in the frame specified above. With metric \(+---\), polarization \(\epsilon_L^\mu=(q_B,0,0,\omega_B)/\sqrt{Q^2}\) and the on-shell longitudinal current one obtains

\[
 \epsilon_L\cdot J=\frac{\sqrt{Q^2}}{q_B}J^0,\qquad
 K_L=\frac{Q^2}{q_B^2}\frac{dk}{dE_{np}},\qquad
 {\cal R}^{SD}_{L,m}=K_L\sum_{c=S,D}|X_{cm}+R_{cm}|^2 .
\]
The charge is in proton charge units. External state factors used to convert the vertex to laboratory kinematics and the electron flux are excluded. For either charge matrix \(A\), define

\[
 s_c(A)=\tfrac13(2A_{c1}+A_{c0}),\qquad d_c(A)=A_{c0}-A_{c1}.
\]
Since \(A_{c,-1}=A_{c1}\), the spin average separates into the strengths of the scalar and rank-two amplitudes,

\[
 {\cal R}^{SD}_L=\frac13\sum_{m=0,\pm1}{\cal R}^{SD}_{L,m}
 =K_L\sum_c\left[|s_c(X+R)|^2+\frac{2}{9}|d_c(X+R)|^2\right].
\]
The first two rows below give fixed-spin responses, with the same value for each of the states \(m=+1\) and \(m=-1\). The last three rows resolve the average. In units of \(10^{-7}\,\mev^{-1}\) the middle term is the signed interference, obtained from \(2\operatorname{Re}(X^*R)\) before summing. The pion term includes the kinematic corrections to the pion charge. This square is retained as part of the model response without assuming a complete expansion to this order.
\begin{center}\small
\begin{tabular}{lrrrr}\toprule
Projection & \(|X|^2\) & Interference & \(|R|^2\) & Sum\\\midrule
\(m=\pm1\)&2.5871&$+1.5919$&0.2449&4.4239\\
\(m=0\)&0.5507&$-0.0847$&0.0033&0.4692\\
\midrule
Rank 0&0.6805&$+0.5757$&0.1218&1.3780\\
Rank 2&1.2278&$+0.4573$&0.0426&1.7277\\
Average&1.9083&$+1.0330$&0.1644&3.1057\\
\bottomrule\end{tabular}
\end{center}

The interference is constructive for \(m=\pm1\) and destructive for \(m=0\). The rank-two strength rises by \(40.72\%\), of which \(91.48\%\) comes from interference. With the static pion operator alone the increase is \(34.2\%\). An additional spin-independent charge such as \(Z_Q F\) cancels in \(d_c\). It can still change both fixed-spin responses and their difference. The rank-two strength is therefore distinct from a tensor asymmetry measured with a polarized target.

Missing interaction charges, other partial waves and dynamical boost corrections remain outside this estimate. The result is a partial longitudinal response. It gives no transverse cross section and does not change \(C^L_{22}\).

\subsection{Longitudinal tensor analyzing power}\label{sec:PLsd}
A polarized target weights the three initial spin states differently. Write \(r_m={\cal R}^{SD}_{L,m}\), \(r_{-1}=r_1\) and \(\bar r=(2r_1+r_0)/3\). For populations \(n_m\) along \(\boldsymbol q\), with \(\sum_m n_m=1\), the target tensor polarization is \(P_{zz}=n_1+n_{-1}-2n_0\). An average over beam helicity defines the coefficient \(P_{\rm ch}\). The Cartesian and spherical conventions are given for the same separated response.\cite{b1,clas}

\[
 P_{\rm ch}=\frac{r_1-r_0}{2r_1+r_0},\qquad
 \frac{\sum_m n_m r_m}{\bar r}
 =1+P_{zz}P_{\rm ch}
 =1+\frac{P_{zz}}{2}A_{zz}^{{\rm ch},SD}
 =1+\frac{P_{zz}}{\sqrt2}T_{20}^{{\rm ch},SD}.
\]
Thus \(A_{zz}^{{\rm ch},SD}=2P_{\rm ch}\) and \(T_{20}^{{\rm ch},SD}=\sqrt2 P_{\rm ch}\). The spherical normalization follows directly by taking the trace of the initial-state response with \(\tau_{20}\) of Eq.~\eqref{eq:tensorops}. The superscript ``ch'' denotes the charge (longitudinal virtual-photon) response, and $SD$ the coupled triplet continuum; the superscript $L$ in $C^L_{22}$ denotes longitudinal lepton polarization. The elastic recoil tensor moment $t_{20}$ is a different observable. Neither the rank-two strength nor the separated analyzing power can be identified with the elastic two-photon correlation.

The distinction between a tensor strength and a tensor analyzing power can be seen at the amplitude level. For \(A=X\) or \(X+R\), \(A_{c1}=s_c-d_c/3\) and \(A_{c0}=s_c+2d_c/3\). Substitution gives

\[
 P_{\rm ch}=-\frac{2K_L}{3\bar r}\operatorname{Re}\sum_c s_c^*d_c
      -\frac{f_2}{2},\qquad
 f_2=\frac{2K_L}{9\bar r}\sum_c |d_c|^2 .
\]
Here \(f_2\) is the fraction of the spin average carried by rank two. The interference column below gives the first term, including its sign.
\begin{center}\small
\begin{tabular}{lrrrrr}\toprule
Charge & \(f_2\)& \(s,d\) interference & \(P_{\rm ch}\)& \(A_{zz}^{{\rm ch},SD}\)& \(T_{20}^{{\rm ch},SD}\)\\\midrule
\(X\)&0.64340&0.67740&0.35570&0.71140&0.50304\\
\(X+R\)&0.55631&0.70261&0.42445&0.84891&0.60027\\
\bottomrule\end{tabular}
\end{center}

The pion charge increases \(r_1\) by \(71.0\%\) and decreases \(r_0\) by \(14.8\%\). Although the absolute rank-two strength increases by \(40.72\%\), its fraction falls because the scalar strength grows faster. The change in \(P_{\rm ch}\) is \(+0.068754\) (\(19.33\%\)). Of this change, \(0.025207\) comes from the normalized scalar--tensor interference and \(0.043546\) from the decrease in \(f_2\). The decomposition of the analyzing power into scalar--tensor interference and a tensor square is distinct from the impulse--exchange interference in the preceding table. A spin-independent extra charge cancels in \(d_c\) but can change \(P_{\rm ch}\) through both \(s_c\) and \(\bar r\).

\paragraph{Laboratory normalization.}
For a deuteron at rest let \(\omega_\ell\) and \(q_\ell\) be the energy and three-momentum transfer, and \(\gamma_\ell\) the Lorentz factor of the outgoing pair,

\[
 \omega_\ell=\frac{W^2-M_d^2+Q^2}{2M_d},\qquad
 q_\ell=\sqrt{Q^2+\omega_\ell^2},\qquad
 \gamma_\ell=\frac{M_d+\omega_\ell}{W}.
\]
At fixed \(q_\ell\), \(dW/d\omega_\ell=\gamma_\ell\). In the external-state convention used here the squared normalization factor is \(\gamma_i\gamma_f/\gamma_\ell\), with \(\gamma_i=\sqrt{1+q_B^2/(4M_d^2)}\) and \(\gamma_f=\sqrt{1+q_B^2/(4W^2)}\). For a conserved current the collinear boost multiplies the charge by \(q_\ell/q_B\) before this normalization. The responses per unit laboratory energy loss for a unit longitudinal photon and for the charge density, respectively, obey

\[
 R^{\rm lab}_{\epsilon,m}=\gamma_i\gamma_f r_m,\qquad
 R^{\rm lab}_{00,m}=\frac{q_\ell^2}{Q^2} R^{\rm lab}_{\epsilon,m},\qquad
 v_L R^{\rm lab}_{00,m}=\frac{Q^2}{q_\ell^2}R^{\rm lab}_{\epsilon,m}.
\]
The last equality uses the electron weight \(v_L=(Q^2/q_\ell^2)^2\) in the charge convention. At this point \((\omega_\ell,q_\ell)=(433.553,1340.883)\,\mev\). The two conversion factors from \(r_m\) are 1.11415 and 1.24423. They cancel in \(P_{\rm ch}\) at fixed kinematics. The cancellation provides a check of the laboratory kinematic conversion within the adopted boost prescription, not an independent proof of covariance of the nuclear current.

To extract a longitudinal coefficient one would separate the longitudinal and transverse responses for each target alignment at fixed \(Q^2,W\), with the spin axis along \(\boldsymbol q\). A target aligned with the beam generally requires a rotation. The inclusive cross section also contains transverse currents and other final states. The table refers only to the two charges in the coupled triplet channel. Even a separated measurement sums over the accessible channels unless the triplet contribution is isolated.

\subsection{Transverse background in tensor-polarized electrodisintegration}\label{sec:targetbreak}
The longitudinal coefficient of the coupled triplet alone does not determine the inclusive breakup asymmetry. The preceding charge matrix elements are therefore combined with the transverse Dirac--Pauli current in the same kinematics, $Q^2=1.61\,\gev^2$ and $E_{np}=2.13\,\mev$. The physical nucleon projection of the DBS bound state, the boost, the spin rotations and the continuum normalization are the same as above. The $^1S_0$ and coupled $^3S_1$--$^3D_1$ impulse projections include final-state interactions; in the remaining partial waves the free impulse response is retained after subtraction of these two free projections. The pion charge is retained only in the coupled triplet. Here the transverse pion and $N\Delta$ terms act only in the singlet; the higher-wave extension is introduced in Sec.~\ref{sec:pionhigher}. This construction tests the relative size of the two responses without repeating the elastic two-photon calculation.

For a target spin axis along the momentum transfer and an unpolarized beam, integration over the outgoing hadronic angles removes the interference between distinct photon helicities. Write $S_m$ for the response weighted by the electron coefficients, and $P$ for its normalized tensor coefficient (the inclusive analogue of $P_{\rm ch}$),
\begin{align}
 S_m&=v_L R^{\rm lab}_{00,m}+v_T R^{\rm lab}_{T,m},\quad
 v_T=\frac{Q^2}{2q_\ell^2}+\tan^2\frac{\theta}{2},\nonumber\\
 P&=\frac{S_1-S_0}{2S_1+S_0},\qquad S_{-1}=S_1.\label{eq:target}
\end{align}
Here $v_L=(Q^2/q_\ell^2)^2$ as in Sec.~\ref{sec:PLsd}; the common electron prefactor cancels in $P$. The angle $\theta$ is the laboratory scattering angle of the electron in electrodisintegration, not the angle of the outgoing nucleon or the elastic setting. At fixed $Q^2,W$ the incident energy is $E=(\omega_\ell+\sqrt{\omega_\ell^2+Q^2/\sin^2(\theta/2)})/2$.

\begin{table}[htbp]\centering\small
\caption{Spin-averaged laboratory responses in units of $10^{-7}\,\mev^{-1}$ at the breakup setting. The remainder is the plane-wave (PW) impulse strength after subtracting the retained free partial-wave projections.}\label{tab:responses}
\begin{tabular}{lr}\toprule
Contribution & Response\\\midrule
$R_{00}$, coupled triplet, impulse &2.37435\\
$R_{00}$, coupled triplet, with pion charge &3.86419\\
$R_{00}$, other PW &0.00479\\
$R_T$, singlet, impulse &20.10891\\
$R_T$, singlet, conventional ($\mathrm{IA}+\pi+\Delta$) &12.81596\\
$R_T$, coupled triplet, impulse &0.01816\\
$R_T$, other PW &0.05337\\\bottomrule
\end{tabular}\end{table}

With the impulse transverse background the charge changes $P$ by 0.00508, 0.00165 and 0.00015 at $30^\circ$, $90^\circ$ and $150^\circ$, respectively, instead of 0.06875 in the separated triplet response. With the conventional pion and resonance transverse terms the corresponding changes are 0.00831, 0.00274 and 0.00024. For fixed background and changes $\Delta S_m$ from the pion charge, direct subtraction gives
\begin{equation}
 \Delta P=\frac{3(S_0\Delta S_1-S_1\Delta S_0)}{(2S_1+S_0)[2(S_1+\Delta S_1)+S_0+\Delta S_0]} .\label{eq:deltaP41}
\end{equation}
The computed changes satisfy $\Delta S_1>0$ and $\Delta S_0<0$ at finite angle. Thus the sign of $\Delta P$ is positive for a fixed nonnegative background with physical, nonzero denominators. This statement does not constrain the sign of corrections from other, unknown currents.

\subsection{Mixed magnetic transitions and incomplete target polarization}\label{sec:mixedbreak}
Both magnetic terms of Eq.~\eqref{eq:mixfull} are evaluated directly at this breakup point, with $b=0.467\,\mathrm{fm}$ and the strengths fixed by thermal capture, $g_1=9.938595$, $g_2=10.420648$. The singlet wave in the transverse and charge conventions is related to the outgoing wave in the radial integrals of Eq.~\eqref{eq:mixfull} by complex conjugation. The mixed reduced radial matrix elements are therefore conjugated and multiplied by $q_B/(2M_N)$, just as for the pion and resonance magnetic terms. With the same convention for the impulse contribution, let $a$ be the conventional singlet amplitude including this factor, and $a_1,a_2$ the two capture-normalized mixed amplitudes. In units of $\sqrt{\mathrm{fm}}$ they are
\begin{align}
 a &= -0.00254936+0.00508984i,\nonumber\\
 a_1&= 0.00451369-0.00901165i,\nonumber\\
 a_2&= 0.00554841-0.01107748i.
\end{align}
The mixed amplitude is $a(c_M)=a+c_M a_1+(1-c_M)a_2$. Its contribution to the spin-averaged transverse response is $2K|a(c_M)|^2/3$, where $K=(dk/dW)\gamma_i\gamma_f$ is the radial phase-space and laboratory normalization factor used above. Here $k$ is the relative momentum in $\mathrm{fm}^{-1}$, and numerically $K=0.05932268\,\mathrm{fm}^{-1}\mev^{-1}$ (equivalently, the laboratory Jacobian $dk/d\omega_\ell$ times $\gamma_i\gamma_f/\gamma_\ell$). By Watson's theorem all these amplitudes carry the phase of elastic singlet scattering, $S_{np}a=a^*$, where $S_{np}$ is the elastic singlet scattering matrix in this convention. They therefore interfere with real relative signs, and the mixed terms can cancel the conventional one almost completely. The constructive thermal normalization gives 334.2 mb for all three choices of $c_M$. The calibration itself refers to the bin averages; the values below refer to one excitation energy.

\begin{table}[htbp]\centering\small
\caption{Transverse singlet response and weighted breakup tensor coefficient at $90^\circ$. The response is in units of $10^{-7}\,\mev^{-1}$; $f_L$ is the longitudinal fraction before adding the pion charge. The lower and upper four-bin coefficients are used at their quoted precision.}\label{tab:mixedbreak}
\begin{tabular}{lrrrrr}\toprule
Current & $\overline R_T(^1S_0)$ & $100f_L$ & $P$ (IA charge) & $P$ (full charge) & $\Delta P$\\\midrule
Impulse &20.1089&6.13&0.48949&0.49114&0.00165\\
Conventional &12.8160&9.28&0.48410&0.48684&0.00274\\
Mixed, all bins &0.25388&80.20&0.36251&0.41985&0.05734\\
Mixed, lower bins &2.31692&35.55&0.43904&0.45634&0.01730\\
Mixed, upper bins &0.15211&85.49&0.35343&0.41640&0.06297\\\bottomrule
\end{tabular}\end{table}

The large cancellation in the singlet makes its point response particularly sensitive to the relative strength of the mixed terms. In the continuous interval $2.630\leq c_M\leq3.946$, the quadratic $|a(c_M)|^2$ has a nearly vanishing minimum at $c_M=2.8984$. The upper value of the response in this interval is 2.31692 in the units of Table~\ref{tab:mixedbreak}. The near-zero minimum should not be read as a physical prediction of a zero: the uncalculated transverse operators and uncertainties in the vertex enter precisely where the cancellation is strongest.

A second test avoids this cancellation altogether. For a transverse photon with angular momentum projection $\lambda_\gamma=\pm1$, the singlet final state has $M_J=0$ and requires $m+\lambda_\gamma=0$. Thus a pure $m=0$ target does not undergo the transverse transition to $^1S_0$ when the spin axis is along $\boldsymbol q$. This applies to the impulse, exchange and the two mixed magnetic terms with this final state. For a diagonal spin ensemble let $n_0$ be the population of $m=0$. With equal $m=\pm1$ responses, the inclusive weighted response is
\begin{equation}
 S(n_0)=(1-n_0)S_1+n_0S_0,\quad P_{zz}=1-3n_0.
\label{eq:population}
\end{equation}
For the computed change in the charge, its sign changes at
\begin{equation}
 n_0^*=\frac{\Delta S_1}{\Delta S_1-\Delta S_0}=0.95752,
 \qquad P_{zz}^*=-1.87257.
\end{equation}
This threshold is independent of the fixed transverse background and angle for this point, since both changes are proportional to $v_L$. At $90^\circ$ (incident energy $1.13981\,\gev$), the pure $m=0$ state has a longitudinal fraction of $84.12\%$ before adding the pion charge, and the charge reduces its weighted response by $12.43\%$ in all five cases. The corresponding changes for unpolarized targets are strongly model dependent. At $30^\circ$ the pure-state decrease is $13.84\%$, at $150^\circ$ it is $5.14\%$.

\begin{figure}[htbp]\centering
\includegraphics[width=.98\linewidth]{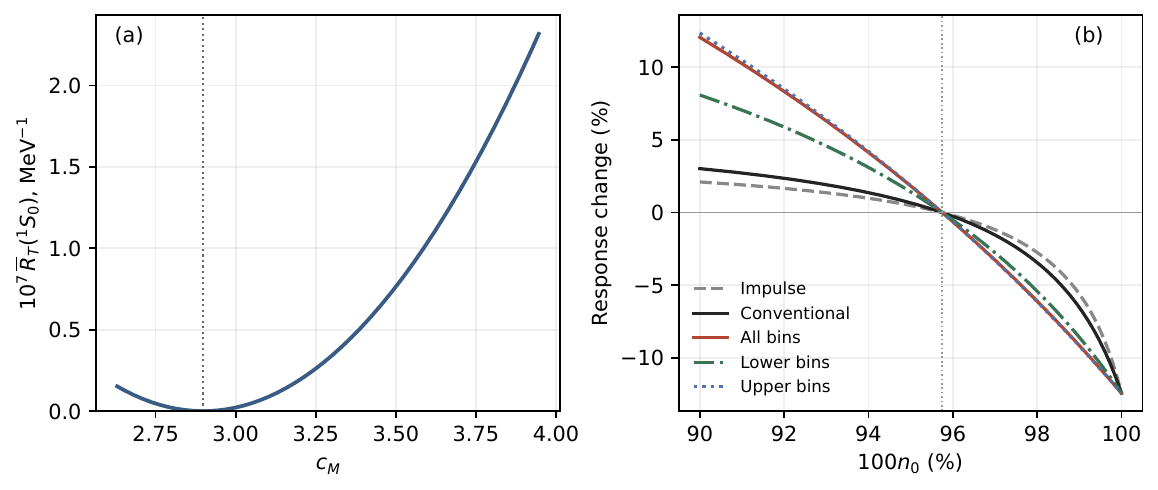}
\caption{(a) The mixed singlet response across the calibrated interval of $c_M$. (b) Relative change of the summed response from the pion charge at $90^\circ$ as the population $n_0$ increases. The uncalculated transverse currents in the other final states are not included.}\label{fig:target}
\end{figure}

For the conventional current, $n_0\geq0.98574$ ($P_{zz}\leq-1.95722$) is required for at least a $5\%$ decrease at $90^\circ$; for the entire mixed calibration interval the corresponding worst-case population is 0.97857. For a $10\%$ decrease the populations are 0.99676 and 0.99394, respectively. These numbers assume unchanged transverse currents when adding the charge, no axis misalignment, and azimuthally integrated breakup. In a measurement at two known values of $P_{zz}$, Eq.~\eqref{eq:population} also permits a linear extrapolation to the pure-state response; its uncertainty depends on the polarization and count-rate errors. A further unchanged positive transverse contribution to $m=0$ could reduce the effect. In this calculation a contribution larger than $1.10\times10^{-8}\,\mev^{-1}$ would reduce the pure-state decrease below $10\%$ at $90^\circ$. This is a tolerance, not a bound on that missing contribution. It underlines the need to check the independent transverse triplet and higher-wave operators after suppressing the singlet.

The mixed magnetic transitions tested here are isovector and do not determine the isoscalar elastic double-flip residual or any charge matrix element. Thus the two target alignments give complementary tests of the magnetic transition and the tensor charge. They are not a demonstration of a unique compact quark configuration.

\subsection{Higher-wave contributions and extraction of the longitudinal spin response}\label{sec:higherbreak}
The vanishing singlet transition for $m=0$ does not eliminate transverse transitions to final states with $J>0$. The plane-wave projections of $^3P_0$, $^3P_1$, $^3P_2$--$^3F_2$, $^1P_1$, $^1D_2$, $^3D_2$ and $^3D_3$--$^3G_3$ in the preceding breakup calculation are therefore replaced by interacting states. The same boosted DBS bound state and one-body current are used, with the reconstructed Moscow interaction for these seven continuum blocks, as in the earlier higher-wave calculation. This calculation therefore combines a DBS bound state with reconstructed Moscow continuum dynamics for the seven added blocks. It is a hybrid model rather than a solution of a single DBS Hamiltonian in every partial wave. The singlet, the coupled SD channel, the mixed amplitudes and the pion charge are left unchanged. The remaining plane-wave contributions are retained after subtracting precisely the seven projections which are replaced.

Let $B^\lambda_{L m M}(p)$ denote the spin-angular projection of the impulse source, with its radial normalization and $i^L$ phase included, for photon helicity $\lambda$, initial spin $m$ and final projection $M$. For a given continuum block the corrected amplitude in outgoing component $c$ is
\begin{equation}
 B^{\lambda,\mathrm{FSI}}_{c m M}=B^\lambda_{c m M}(k)+\sum_L\int dp\,D^*_{Lc}(p,k)B^\lambda_{L m M}(p),
\end{equation}
where $D_{Lc}$ is the Bessel transform of the difference between the radial scattering solution and the free solution. The response correction is the difference of the interacting and free squared amplitudes, summed over final components and projections (and over the two transverse helicities for $R_T$). The charge projection is replaced by the same procedure. Both projections use the normalizations of Sec.~\ref{sec:targetbreak}. The plane-wave strength of the replaced blocks is thus not counted twice.

\begin{table}[htbp]\centering\small
\caption{Higher-wave transverse response for $m=0$ at $Q^2=1.61\,\gev^2$, $E_{np}=2.13\,\mev$. Units: $10^{-9}\,\mev^{-1}$. The two principal SD and singlet blocks are not changed.}\label{tab:highbreak}
\begin{tabular}{lrrr}\toprule
Final block & Free & Interacting & Difference\\\midrule
$^3P_0$ &0&0&0\\
$^3P_1$ &0.08938&0.00485&$-0.08452$\\
$^3P_2$--$^3F_2$ &4.47555&12.07535&7.59980\\
$^1P_1$ &0.03829&0.00156&$-0.03672$\\
$^1D_2$ &0.03791&0.05131&0.01340\\
$^3D_2$ &0.00162&0.00537&0.00375\\
$^3D_3$--$^3G_3$ &0.00269&0.00102&$-0.00166$\\\midrule
Total &4.64543&12.13948&7.49405\\\bottomrule
\end{tabular}
\end{table}
The coupled $^3P_2$--$^3F_2$ channel accounts for almost the entire change in the transverse response of the seven blocks (Table~\ref{tab:highbreak}). The $^3P_2$ interaction is attractive, which enhances the pair wave function at the short distances probed by the current at this transfer. The remaining plane-wave response is positive for all three spin projections. At the fixed breakup energy, the transverse background for $m=0$ is $1.46684\times10^{-8}\,\mev^{-1}$, instead of $7.17434\times10^{-9}\,\mev^{-1}$, and the electron-weighted charge background increases by $6.821\times10^{-11}\,\mev^{-1}$. At the electron angle $90^\circ$ the longitudinal fraction is $72.18\%$, and the pion charge decreases the response by $10.65\%$, compared with $12.43\%$ for free higher waves. At $30^\circ$ the decrease is $12.96\%$, at $120^\circ$ it is $7.69\%$. The singlet selection rule still holds. The population threshold for a negative charge correction is the same, whereas for a $5\%$ ($10\%$) decrease at $90^\circ$ the conventional model requires $n_0\geq0.98733$ ($0.99899$).

This replacement changes the continuum waves in the impulse matrix elements; it does not determine additional transverse exchange operators in the triplet or higher channels. To retain a pure-state decrease of $10\%$ ($5\%$), a common additional positive transverse background must be smaller than $3.43\times10^{-9}$ ($5.96\times10^{-8}$) $\mev^{-1}$ at $90^\circ$. Interference can be important: if a missing transverse amplitude has response norm $d=\sqrt{K\sum|\delta B|^2}$ and the existing transverse response is $R$, the triangle inequality gives $R_{\rm new}\leq(\sqrt R+d)^2$. For an allowed increment $b$, the sufficient worst-case condition is $d\leq\sqrt{R+b}-\sqrt R$. Retaining a decrease of ten percent would require $d/\sqrt R\leq0.111$ for a common additional amplitude, without changing the charge. No independent physical bound of that size is available. Likewise, a hypothetical extra singlet amplitude of modulus $0.1|a|$ can vary the all-bin mixed singlet response between $0.0213$ and $0.7428$ in units of $10^{-7}\,\mev^{-1}$, by the triangle inequality applied to $a(c_M)$. The near-zero minimum remains especially fragile; the amplitude radius is an illustration, not a derived uncertainty.

\paragraph{Extraction from incomplete polarization.} Equation~\eqref{eq:population} implies that two normalized yields $y_i=S(n_i)$, measured at identical electron kinematics and corrected to a common luminosity and acceptance, give
\begin{equation}
 S_0=w_a y_a+w_b y_b,\qquad w_a=-\frac{1-n_b}{n_b-n_a},\quad w_b=\frac{1-n_a}{n_b-n_a}.
\end{equation}
Writing $D=S_0-S_1$, its differential is $d S_0=\sum_i w_i(dy_i-D\,dn_i)$. With covariance matrices $C_y,C_n,C_{yn}$ of the two yields, populations and their cross-covariance, the linearized variance is
\begin{equation}
 \operatorname{Var}(S_0)=w^t[C_y+D^2 C_n-D(C_{yn}+C_{yn}^t)]w .
\end{equation}
A common fractional normalization uncertainty $s_N$ gives $s_N^2 S_0^2$, not a separate uncorrelated error on each yield. A common absolute population offset $s_n$ gives $D^2 s_n^2$. For more than two points with fixed populations, a generalized least-squares fit uses the rows $(1-n_i,n_i)$ of the design matrix and the full covariance; the covariance of the two fitted responses is $(X^t C^{-1}X)^{-1}$. Population uncertainties can be propagated with the same differential or included in the fit.

\begin{table}[htbp]\centering\small
\caption{Illustrative single-source precision requirements for a three-standard-deviation separation of the two fixed charge predictions at $90^\circ$. The first population is $n_a=1/3$. The yield errors have equal fractional standard deviations and the population errors equal absolute standard deviations, independently between settings. The theoretical error is set to zero here.}\label{tab:extract}
\begin{tabular}{lrrr}\toprule
Current & $n_b$ & Yield error (\%) & Population error\\\midrule
Conventional &0.80&0.207&0.000609\\
Conventional &0.90&0.474&0.000764\\
Conventional &0.95&0.916&0.000838\\
Mixed, all bins &0.80&1.288&0.007121\\
Mixed, all bins &0.90&2.126&0.008927\\
Mixed, all bins &0.95&2.755&0.009796\\\bottomrule
\end{tabular}
\end{table}
At $90^\circ$, $S_0$ changes from $7.6330\times10^{-8}$ to $6.8200\times10^{-8}\,\mev^{-1}$. The two fixed predictions differ by $8.130\times10^{-9}\,\mev^{-1}$. Table~\ref{tab:extract} allocates this difference divided by three entirely to one source of error at a time; it is not a simultaneous error budget or a statement about available targets. For example, the conventional current and $n_b=0.90$ allow independent yield errors of $0.474\%$ if the populations are exactly known, or independent population errors of 0.000764 if the yields are exact. The requirements are more severe for the conventional current because the residual admixture of $m=\pm1$ has a large singlet response. Additional experimental and theoretical errors must share the budget.

\paragraph{Direction and electron kinematics.} For a diagonal ensemble whose symmetry axis is tilted by $\beta$ relative to $\boldsymbol q$, averaging over the target azimuth about $\boldsymbol q$ gives $n_0^{\rm eff}=n_0\cos^2\beta+(1-n_0)\sin^2\beta/2$. The pure $m=0$ preparation then has $n_0^{\rm eff}=\cos^2\beta$. At $90^\circ$ the conventional model retains a decrease of at least $5\%$ ($10\%$) up to $6.46^\circ$ ($1.83^\circ$), respectively, under this averaging. A fixed noncollinear axis can also introduce off-diagonal photon-density contributions; these limits do not apply without that average or an explicit calculation of the interference responses. A separated measurement can instead determine $R_{00,0}$ as the intercept in $S_0/v_L=R_{00,0}+(v_T/v_L)R_{T,0}$ at fixed $Q^2,W$. For example, the $30^\circ$ and $120^\circ$ pair yields an illustrative equal fractional error limit of $3.56\%$ on the two reconstructed $S_0$ values for a three-standard-deviation separation of the fixed charge predictions, if all other errors are absent. This provides a way to remove an unchanged transverse background without assuming its magnitude. The uncalculated independent exchange operators are not included in this estimate.

\subsection{Pion exchange currents in higher partial waves}\label{sec:pionhigher}
The large contribution of the coupled $^3P_2$--$^3F_2$ block in Sec.~\ref{sec:higherbreak} motivates an explicit calculation of the pion exchange currents in the higher isovector partial waves. The spin-angular projection of the static pion operator used for the singlet is generalized, with its rational regulator retained. The impulse amplitude is not rescaled. Let $\boldsymbol k_1+\boldsymbol k_2=\boldsymbol q_B$, $z_i=\boldsymbol k_i^2$, and define
\begin{equation}
 D_i=D_\Lambda(z_i),\qquad D_\Lambda(z)=\frac{1}{z+m_\pi^2}-\frac{1}{z+\Lambda^2}-\frac{\Lambda^2-m_\pi^2}{(z+\Lambda^2)^2},\qquad
 G_{12}=\frac{D_2-D_1}{z_1-z_2}.
\end{equation}
At equal arguments the last expression is $-D_\Lambda'(z_1)$. The spin-space kernel, with the common isovector factor $\mathcal C_\pi$ extracted, is
\begin{align}
 \boldsymbol J_\pi/\mathcal C_\pi={}&\boldsymbol\sigma_1(\boldsymbol\sigma_2\cdot\boldsymbol k_2)D_2
 -\boldsymbol\sigma_2(\boldsymbol\sigma_1\cdot\boldsymbol k_1)D_1\nonumber\\
 &-(\boldsymbol k_1-\boldsymbol k_2)(\boldsymbol\sigma_1\cdot\boldsymbol k_1)
 (\boldsymbol\sigma_2\cdot\boldsymbol k_2)G_{12}.\label{eq:pionhigher}
\end{align}
The first line is the pion contact (seagull) term and the second is the regulated pion-in-flight term. Here $\boldsymbol\sigma_i$ are Pauli spin matrices, $m_\pi$ is the pion mass, and $\Lambda$ the regulator mass. The magnitude of the projected factor is $2f^2 F_1^v/m_\pi^2$, with $f^2/(4\pi)=0.075$ and $F_1^v=F_{1p}-F_{1n}$; its sign in the adopted phase convention is fixed by reproducing the singlet projection of the original operator. No additional parameter is adjusted to the higher-wave responses. Contracting Eq.~\eqref{eq:pionhigher} with $\boldsymbol q_B$ gives
\begin{equation}
 \boldsymbol q_B\cdot\boldsymbol J_\pi/\mathcal C_\pi=
 (\boldsymbol\sigma_1\cdot\boldsymbol k_2)(\boldsymbol\sigma_2\cdot\boldsymbol k_2)D_2-
 (\boldsymbol\sigma_1\cdot\boldsymbol k_1)(\boldsymbol\sigma_2\cdot\boldsymbol k_1)D_1 .
\end{equation}
This identity checks the contraction of the static regulated pion kernel. Current conservation for the full hybrid Hamiltonian would additionally require the consistent interaction charge, the current associated with the short-range interaction and the dynamical boost terms.

The current is Fourier transformed in the relative coordinate with $\boldsymbol k_{1,2}=\boldsymbol q_B/2\pm\boldsymbol p$. The finite difference $G_{12}$ is evaluated by a Feynman-parameter integral; factors of the shifted loop momentum become derivatives of radial functions. The spatial mapping of the boosted pair is the same spin-independent coordinate mapping used for the singlet pion operator. The initial DBS state, the scattering solutions of Sec.~\ref{sec:higherbreak}, the continuum normalization and the impulse amplitudes are unchanged. No spin rotations of the two-body operator or dynamical retardation are included. The operator is isovector; from $T=0$ it connects only to $T=1$, with $(-1)^{L+S+T}=-1$. Among the seven higher blocks this permits $^3P_0$, $^3P_1$, $^3P_2$--$^3F_2$ and $^1D_2$. The singlet pion amplitude is already contained in the conventional current and only fixes the normalization and phase here. The $T=0$ blocks and the charge amplitudes are not affected.

\begin{table}[htbp]\centering\small
\caption{Transverse laboratory response for $m=0$ in the higher $T=1$ blocks at $Q^2=1.61\,\gev^2$, $E_{np}=2.13\,\mev$ and $\Lambda/m_\pi=5.054$. Units are $10^{-9}\,\mev^{-1}$. The exchange square includes contact--in-flight interference.}\label{tab:pionhigher}
\begin{tabular}{lrrrr}\toprule
Final block & Impulse & Exchange square & Impulse--exchange & Total\\\midrule
$^3P_0$ &0&0&0&0\\
$^3P_1$ &0.00485&0.08338&0.04023&0.12846\\
$^3P_2$--$^3F_2$ &12.07535&0.02843&$-1.17174$&10.93204\\
$^1D_2$ &0.05131&0.00426&$-0.02956$&0.02601\\\bottomrule
\end{tabular}
\end{table}
In the dominant coupled channel the separate seagull and in-flight squares are 0.42030 and 0.23012 in these units, with interference $-0.62198$. Their coherent sum is therefore much smaller than either term alone. In the full $m=0$ transverse response the correction is $-1.0450\times10^{-9}\,\mev^{-1}$, including the other permitted blocks. The norm of the added amplitude in the direct sum of final channels is 0.0890 of the transverse norm without exchange currents. The magnitude of this cancellation depends on the exchange-current operator and the scattering wave. The two exchange-current matrix elements must be summed coherently, including their interference with the impulse matrix element.

\begin{table}[htbp]\centering\small
\caption{Magnitude of the decrease of $S_0$ due to the pion charge, in percent. The columns with exchange currents use the pion regulators $\Lambda/m_\pi=5.054$ and 4.316 and the same charge amplitudes. The last column gives the largest norm of an extra transverse amplitude that certainly preserves a decrease of at least $10\%$, relative to the transverse norm at $\Lambda/m_\pi=5.054$.}\label{tab:pionangles}
\begin{tabular}{rrrrr}\toprule
$\theta$ & Before exchange & $5.054$ & $4.316$ & Norm tolerance\\\midrule
$30^\circ$ &12.963&13.076&13.056&0.9241\\
$60^\circ$ &12.216&12.368&12.340&0.5693\\
$90^\circ$ &10.651&10.866&10.827&0.1526\\\bottomrule
\end{tabular}
\end{table}
The $m=0$ transverse background is $1.36234\times10^{-8}\,\mev^{-1}$. At $90^\circ$ the two weighted responses are $7.48170\times10^{-8}$ and $6.66872\times10^{-8}\,\mev^{-1}$, respectively. The longitudinal fraction before adding the charge is $73.64\%$. The singlet is still absent by the exact spin selection rule.

For the conventional singlet calibration at $90^\circ$, a decrease of at least $5\%$ ($10\%$) requires $n_0\geq0.98710$ ($0.99867$). The sign threshold remains 0.95752 because the charge difference is unchanged. For $n_a=1/3$, $n_b=0.9$, the individual three-standard-deviation error limits in the two-yield extraction are $0.476\%$ for the yields or 0.000765 for the populations under the assumptions of Sec.~\ref{sec:higherbreak}. Separating the longitudinal response remains preferable to interpreting the combined response as a pure charge measurement.

In this hybrid model the charge-induced decrease persists when the higher-wave static pion exchange currents are included, with a larger effect at forward angles. The transverse current is not complete, however. The $N\Delta$ operator for the coupled $P,F$ channel, independent isoscalar transverse currents, dynamical boosts and retardation have not been determined. The calculated tolerances specify how large such additional amplitudes could be under the stated assumptions; whether the omitted amplitudes are that small is not known.

\FloatBarrier

\section{Interpretation of the Microscopic Current Tests}\label{app:interpretation}

The elastic comparison, the threshold cross sections and the spin correlation constrain different parts of the current. This appendix collects what they imply for its possible microscopic origin.

The deuteron has isospin zero, so its elastic Born current is isoscalar in the isospin-symmetric limit, whereas the leading pion-exchange and \(N\Delta\) terms in threshold \(M1\) are isovector. They reach the elastic amplitude only in pairs, through \(T=1\) intermediate states of two-photon exchange. An isoscalar interaction current must be calculated separately and matched to the nuclear interaction. The covariant spectator current and \(\rho\pi\gamma\) exchange are examples.\cite{gross_isoscalar,gross_elastic,ito_gross} The bounds in Table~\ref{tab:magbound} show that its charge and quadrupole parts are as important as the magnetic one.

\subsection{Constraints on the microscopic degrees of freedom}

Three forms of the elastic amplitude respond differently to short-distance dynamics. The form \(f_m\) describes the measured shape, \(f_{mQ}\) isolates a purely magnetic curvature, and \(f_{00}\) changes the helicity-conserving amplitude and with it all three form factors, according to Eq.~\eqref{eq:h00direction}. A shape that an interaction current and a compact configuration can produce equally well remains ambiguous until the nuclear current is constrained.

Compact valence correlations are the most direct quark hypothesis in this calculation. In the dressed-bag realization such correlations can affect the elastic helicity-conserving amplitude and the two mixed magnetic transitions. The thermal and SLAC tests quantify how much freedom those transitions still have. Hard gluon exchange participates in the valence hard-scattering kernel. A separate gluon distribution or a tensor-polarized sea-quark contribution is a different observable question. Tensor-polarized deep-inelastic measurements and processes sensitive to gluon transversity can supply that information.\cite{b1,gluon} The present elastic and threshold measurements alone leave the relative sea, valence, and explicit gluon contributions undetermined.

Schematically, \(H_i=H_i^{NN}+H_i^{\rm int}+H_i^{6q}\), with the relativistic one-body current, the interaction current of the same nuclear dynamics and a compact term. The split depends on the degrees of freedom used in matching the currents. A short-distance effect already included by eliminating a compact sector in the interaction cannot be counted again as a separate current. The covariant-spectator calculation of Gross illustrates this point. He compares two interaction currents, \(V^{(1)}\) and \(V^{(2)}\), for the same WJC2 kernel.\cite{gross_elastic} Current conservation constrains their construction but leaves purely transverse parts free, and the full result also uses off-shell nucleon form factors constrained by elastic data. That calculation cannot be compared directly with the boosted \(S,D\) projections used here, which contain neither ingredient.

The coefficient \(\kappa_v\) of the compact term in \(f_m^{\,v}\) is a curvature in the isoscalar elastic amplitude, whereas the weights of the mixed DBS transitions belong to an isovector one. Relating the two requires an electromagnetic current constructed consistently in the same compact-sector model.

The leading magnetic transition to the threshold singlet is isovector. The longitudinal triplet matrix elements in Sec.~\ref{sec:longsd} and the elastic Born residual are both isoscalar. They involve different radial overlaps, so the enhancement in breakup cannot be applied as a scale factor to \(H_{1,-1}\). A common compact configuration can affect both, but a constraint on the threshold transition does not directly fix the elastic residual. The inclusive tensor structure function \(b_1\) constrains combinations of tensor-polarized quarks and antiquarks.\cite{b1,seaq} Such observables are needed to connect the composition of the deuteron with the exclusive reactions considered here.

\subsection{Missing matrix elements}

In the elastic comparison the type-II contribution has the largest fraction that can be reproduced by an adjustment of the Born amplitudes among the three entries in Table~\ref{tab:proj}. The resonance contribution in the diagram calculation and the transition through a virtual \(N\Delta\) pair in the singlet current enter different tests. Adding the two amplitudes without an overlap subtraction would count some intermediate configurations twice. The small triplet effect in the 10-MeV comparison in Table~\ref{tab:spin_off} does not justify dropping the coupled channel at higher masses.

The matched static moments in Eq.~\eqref{eq:statictrial} severely
overestimate the elastic response when all three residual multipoles
have the same shape. A microscopic elastic current therefore requires
independent electric, magnetic and quadrupole matrix elements of the
interaction and transition currents. Their static limits, current
conservation and the absolute breakup response must be tested together.

For the absorptive comparison the most consequential missing input is
the off-forward product of two electroproduction amplitudes in the
isospin-one continuum. The free-pair sign change occurs as the integration
passes 320--380 MeV. The pion phase has its largest effect in the lower interval, 270--320 MeV. The inclusive sum in Eq.~\eqref{eq:closure} accounts for the exits
generated by an \(NN\) source. Direct electroproduction into the
\(np,\pi d,\pi NN\) system must be matched with the same phases at
the two virtualities. The virtual isobar already present in
the singlet must be matched to the production amplitude to avoid
counting its contribution twice.

Thermal capture fixes one combination of the mixed currents. Additional
absolute electrodisintegration measurements with different weights of
the two transitions can constrain the orthogonal combination. The same
parameters must then enter both vertices of the cut. At fixed transfer,
the interior quartet of Table~\ref{tab:weights4} supplies a separate test
of the real part. A complete prediction for it also requires a common treatment of
infrared subtraction, real radiation and the experimental photon cuts.

\FloatBarrier

\section{Impulse Currents and Helicity-Amplitude Tests}\label{app:impulse}

The \(u(r),w(r)\) in this appendix denote the deuteron radial wave functions \(u_d,w_d\) of Eq.~\eqref{eq:birth}. The radial \(w(r)\) is distinct from the fit variable \(w(x)\). The Sachs electric and magnetic nucleon form factors are \(G_E^{p,n},G_M^{p,n}\), with \(G_{E,M}^{(s)}=G_{E,M}^{p}+G_{E,M}^{n}\). The dimensionless \(C_0,C_2\) are the charge and quadrupole integrals, while \(C_S,C_L\) are the spin and orbital integrals in the magnetic current.

For the static impulse calculation let \(u,w\) be the radial \(S,D\) components, \(M_N=(m_p+m_n)/2\), and \(j_\ell=j_\ell(Qr/2)\). The superscript \((s)\) denotes the sum of proton and neutron nucleon form factors. With radial integrals from zero to infinity, the current gives
\begin{align}
 G_C&=G_E^{(s)}C_0,& G_Q&=\frac{3G_E^{(s)}}{\sqrt{2}\eta}C_2,\nonumber\\
 G_M&=\frac{M_d}{M_N}\left(G_M^{(s)}C_S+\frac34 G_E^{(s)}C_L\right),\nonumber\\
 C_0&=\int dr\,(u^2+w^2)j_0,& C_2&=\int dr\,(uw-w^2/\sqrt{8})j_2,\nonumber\\
 C_S&=\int dr\,[(u^2-w^2/2)j_0+(uw/\sqrt{2}+w^2/2)j_2],\nonumber\\
 C_L&=\int dr\,w^2(j_0+j_2).
 \label{eq:staticfull}
\end{align}
Equation~\eqref{eq:forms} gives the three helicity amplitudes in the same phase convention as the fitted current. The static and boosted comparisons use the same radial inputs and nucleon form factors.\cite{bonn,paris,moscow,wjc,dbs,amt,kelly}

For the boosted elastic current put \(\boldsymbol q=Q\hat{\boldsymbol z}\), \(\boldsymbol p_\pm=\boldsymbol p\pm\boldsymbol q/2\), and use on-shell energies \(e_\pm,e_s\) for the active and spectator nucleons. At fixed total pair momentum the quantities in the initial and final wave functions are
\begin{align}
 v_\pm &= \frac{\pm Q/2}{e_\pm+e_s}, & \gamma_\pm&=(1-v_\pm^2)^{-1/2},\nonumber\\
 \boldsymbol k_{\pm\perp}&=\boldsymbol p_\perp,& k_{\pm z}&=(p_z\pm Q/4)/\gamma_\pm,\nonumber\\
 \mathcal J_\pm&=\frac{\gamma_\pm e_{k_\pm}^2}{e_\pm e_s},& e_k&=\sqrt{M_N^2+\boldsymbol k^2} .
 \label{eq:boostfull}
\end{align}
The Jacobian \(\mathcal J_\pm\) is for the free pair at fixed total momentum. For a nucleon of rest-frame momentum \(k\) the canonical rotation is \(L^{-1}(p)B(v_\pm)L(k)\). Here \(L(k)\) is the rotationless boost from the nucleon rest frame, and \(B(v_\pm)\) is the free pair boost. Their two-nucleon spin product is \(\mathcal U_\pm\). The momentum wave function is \(\Phi_m=[u_k-w_k S_{12}/\sqrt 8]|1m\rangle/\sqrt{4\pi}\), with \(S_{12}=3(\boldsymbol\sigma_1\cdot\hat{\boldsymbol k})(\boldsymbol\sigma_2\cdot\hat{\boldsymbol k})-\boldsymbol\sigma_1\cdot\boldsymbol\sigma_2\). The minus sign is the Fourier phase of the \(D\) wave.

The indices \(\pm\) label the final and initial pair, respectively, and \(\perp,z\) are directions transverse and parallel to \(\boldsymbol q\). The \(v_\pm\) are the signed velocities of the pair along the transfer, \(\gamma_\pm\) their Lorentz factors, and \(\boldsymbol k_\pm\) the relative momenta in the pair rest frames. In the momentum-space spin wave function, \(u_k,w_k\) are the radial components, \(|1m\rangle\) is the two-nucleon spin triplet with projection \(m\) and \(\boldsymbol\sigma_j\) are the Pauli matrices acting on nucleon \(j\). The tensor \(S_{12}\) depends on the direction \(\hat{\boldsymbol k}\) of the relative momentum. The component label \(a\) below takes values \(0,x,y\), with the transverse axes as in Eq.~\eqref{eq:tensorops}.

With \(u^\dagger u=1\) for a nucleon spinor, the reduced deuteron current \(\bar J^a=J^a/(2E_d)\), with \(E_d=\sqrt{M_d^2+Q^2/4}\), is obtained from
\begin{align}
 \bar J^a_{m'm}&=\int d^3p\,\sqrt{\mathcal J_+\mathcal J_-}\,
 \Phi_{m'}^\dagger(\boldsymbol k_+)\mathcal U_+^\dagger
 (j^a\otimes\mathbf 1)\mathcal U_-\Phi_m(\boldsymbol k_-),\nonumber\\
 j^a&=\bar u(p_+)\left[F_1^{(s)}\gamma^a+
            \frac{iF_2^{(s)}}{2M_N}\sigma^{a\nu}q_\nu\right]u(p_-).
 \label{eq:boostfullvertex}
\end{align}
Here \(F_{1,2}^{(s)}=F_{1,2}^{p}+F_{1,2}^{n}\) are the isoscalar sums of the Dirac and Pauli form factors. With \(\tau_N=Q^2/(4M_N^2)\), they obey \(F_1^{(s)}=(G_E^{(s)}+\tau_N G_M^{(s)})/(1+\tau_N)\) and \(F_2^{(s)}=(G_M^{(s)}-G_E^{(s)})/(1+\tau_N)\). In Eq.~\eqref{eq:boostfullvertex} \(p_\pm=(e_\pm,\boldsymbol p_\pm)\), \(\sigma^{a\nu}=(i/2)[\gamma^a,\gamma^\nu]\), and the identity acts on the spectator spin.

The current uses the external nuclear \(q=(0,0,0,Q)\) in the Pauli term. The charge projections are \(\bar J_{11}^0=G_C-2\eta G_Q/3\) and \(\bar J_{00}^0=G_C+4\eta G_Q/3\), and the transverse projection is \((\bar J^x+i\bar J^y)_{10}=QG_M/(\sqrt2 M_d)\). At \(Q=0\) the integrated charge recovers the input norms within \(9\times10^{-7}\), including the nucleon-sector norm 0.95962 for DBS. In a covariant calculation both the interaction boost and the interaction current have to be matched to the nuclear kernel.\cite{gross_isoscalar,gross_elastic}

\begin{table}[htbp]
\tbl{Static and boosted one-body tests without an elastic refit. The last two columns use the same seven cross sections above $4\,\gev^2$ as Table~\ref{tab:born_scores}. The DBS rows here retain their original nucleon norm.\label{tab:fullimpulse}}{\begin{tabular}{lrrrrr}\toprule
Input & Static (60) & Boosted (60) & Boosted tensor & Static (7) & Boosted (7) \\\midrule
CD-Bonn & 2828 & 3339 & 479 & 92.4 & 88.7 \\
Paris & 1326 & 1734 & 121 & 98.3 & 76.4 \\
Moscow & 3334 & 2620 & 286 & 1337.2 & 57.3 \\
WJC-1 ($S,D$) & 1151 & 868 & 306 & 86.7 & 40.1 \\
WJC-2 ($S,D$) & 706 & 1117 & 226 & 91.1 & 61.6 \\
DBS ($NN$) & 3245 & 3264 & 25 & 471.6 & 75.6 \\
\bottomrule\end{tabular}}
\end{table}

For Moscow and DBS, boosting only \(G_C,G_Q\) gives 882.4 and 239.7 on the high-transfer subset. The larger improvement when \(G_M\) is boosted points to a purely nuclear mechanism at the magnetic minimum. The analogous test for the WJC projections assigns more of their high-transfer improvement to the charge and quadrupole terms. 

The coefficients of \(f_m,f_{mQ},f_{00}\) are given in Table~\ref{tab:parameters_full} with the common sign chosen by matching to the elastic charge at small transfer. All pure Born solutions admit a simultaneous sign reversal without changing the residual sum. This ambiguity must be resolved before constructing the interference with a fixed microscopic amplitude. The statements about a fixed direction of the curvature refer to varying \(c\) at fixed \(a_i,b_i\); a refit also changes the slopes and values.

The flip ratios in the Ji--Brodsky prescription can be compared after removing the predicted powers,
\begin{align}
 R_1&=Q\frac{H_{10}}{H_{00}}(L/L_0)^{1/54},&
 R_2&=Q^2\frac{H_{1,-1}}{H_{00}}(L/L_0)^{1/27} .
 \label{eq:extendedratios}
\end{align}
In Eq.~\eqref{eq:envelope} they reduce to \(Q_0^i f_i/f_0\), with \(Q_0=\sqrt{x_0}\). Both still vary on \(1\le Q^2\le6\,\gev^2\), even for \(f_m\). Separating the small differences between the three powers would require more precise or higher-transfer helicity information.

\begin{figure}[htbp]
\centering\includegraphics[width=.94\textwidth]{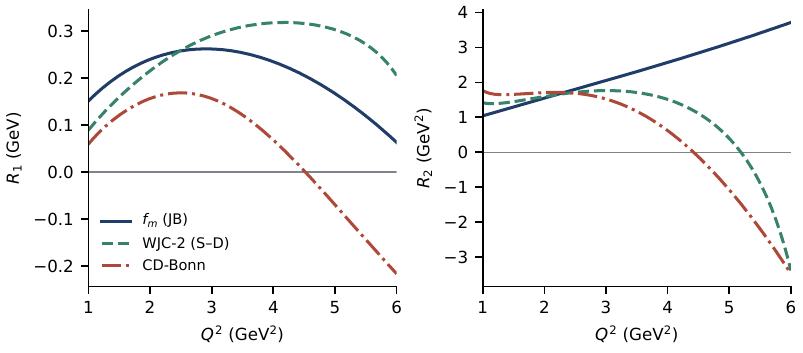}
\caption{The ratios of Eq.~\eqref{eq:extendedratios} for the fitted $f_m$ and two static impulse currents. The WJC-2 curve uses the $S,D$ projection.}
\label{fig:extendedratios}
\end{figure}

\begin{figure}[htbp]
\centering\includegraphics[width=.94\textwidth]{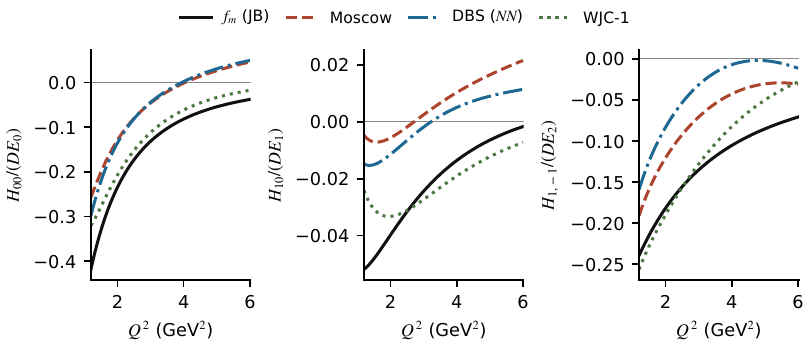}
\caption{Signed helicity amplitudes after division by $DE_i$ from Eq.~\eqref{eq:envelope}. Curves compare the boosted one-body results with $f_m$ in the sign convention of the joined elastic vertex.}
\label{fig:extendedhel}
\end{figure}

Figures~\ref{fig:extendedratios} and~\ref{fig:extendedhel} probe different aspects of the amplitudes. A zero of \(H_{00}\), such as the one near \(3.1\,\gev^2\) in the static Moscow and DBS results, makes the ratios unsuitable locally. The signed amplitudes can still be compared there. Their overall sign is fixed by continuation from the elastic charge normalization.

\FloatBarrier
\section{Directional Bounds for Recoil Ratios}\label{app:bounds}

The form-factor vector of the unmodified nuclear current is denoted by \(g_0\), the real coefficients of a correction by \(\xi\), and the matrix of their directions by \(U\). In the lower bound, \(\mathrm{dist}(y,I)\) means the shortest distance from \(y\) to a value in the closed interval \(I\), including zero when \(y\) belongs to the interval.

For a given measurement write \(g=(G_C,G_M,G_Q)^{\mathsf T}\) and \(g=g_0+U\xi\). Each column of \(U\) is an allowed direction in form-factor space. The one-photon spin matrix is linear in \(g\), so its unpolarized rate is proportional to \(g^{\mathsf T}Dg\) and the numerator of each recoil tensor is \(g^{\mathsf T}Ng\), with real symmetric \(D,N\). At the measured nonzero transfers and angles \(D\) is positive definite. For the cross section the minimum over \(\xi\) is found by completing the square,
\begin{equation}
 \min_\xi\,g^{\mathsf T}Dg=g_0^{\mathsf T}Dg_0
 -(U^{\mathsf T}Dg_0)^{\mathsf T}(U^{\mathsf T}DU)^{-1}(U^{\mathsf T}Dg_0).
 \label{eq:quad_bound}
\end{equation}
Its upper endpoint is unbounded. For a tensor observable take a basis \(S\) of the span of \((g_0,U)\). The infimum and supremum of the tensor ratio are the smallest and largest generalized eigenvalues of \((S^{\mathsf T}NS,S^{\mathsf T}DS)\). The reason is that the ratio is homogeneous of degree zero. Directions with nonzero \(g_0\) coordinate are represented by the affine current after rescaling. Directions with zero coordinate are obtained as limits. The interval uses its closure, so it also applies when the nearest endpoint is reached only at infinite \(\xi\).

If \(I_i\) is the allowed interval for measurement \(i\), the diagonal lower bound is
\[
 \chi^2_{\rm lb}=\sum_i \frac{\mathrm{dist}(O_i^{\rm exp},I_i)^2}{\delta O_i^2}.
\]
The calculation allows different \(\xi\)'s even for different observables at the same \(Q^2\). Requiring them to arise from a single current can only increase the minimum. If both \(G_C,G_M\) or both \(G_Q,G_M\) are released, the tensor ratio explores the full three-dimensional span whenever the held form factor is nonzero. The largest bounds over the four inputs for these two paired tests are 0.71 and 0.47, respectively. Such small bounds cannot distinguish which of the two electric form factors is needed in a smooth current. The single-direction results in Table~\ref{tab:born_directions} identify where to look for improvements rather than fixing the needed form factors.

\FloatBarrier
\section{Threshold Current and Mixed Transitions}\label{app:threshold}

For the singlet let \(p\) denote the relative momentum and \(E_{p,n}^*=\sqrt{m_{p,n}^2+p^2}\) the nucleon energies in the pair rest frame. With continuum normalization \(\delta(p-p')\), the kinematic scale of the transverse response is
\begin{align}
 R_T^{\,{}^1S_0}&=\frac23\left(\frac{q}{2M_N}\right)^2|\mathcal A|^2
                  \frac{(M_d+\omega)E_p^*E_n^*}{W^2p},\qquad W=E_p^*+E_n^* ,
 \label{eq:rtfull}\\
 W^2&=M_d^2+2M_d(E-E')-4EE'\sin^2(\theta/2).\nonumber
\end{align}
Here \(\mathcal A\) is the reduced magnetic amplitude in the laboratory response normalization, \(q=|\boldsymbol q|\) and \(\omega=E-E'\). The last factor in the response is \(dp/d\omega\) at fixed \(q\). With the singlet vertex this fixes the scale of the reduced magnetic matrix elements, including both photon virtualities in Eq.~\eqref{eq:singletcut}. In the static pion term the propagator is \((\Lambda_\pi^2-m_\pi^2)^2/[(k^2+m_\pi^2)(k^2+\Lambda_\pi^2)^2]\), where \(k\) is the exchanged spatial momentum. The CD-Bonn and Moscow comparisons use a common reconstructed Moscow singlet continuum, while DBS uses its own singlet. For the higher final channels the response replaces each calculated free part by the corresponding interacting one with identical normalization.

In the generalized Breit frame let \(q_B\) denote the magnitude of the photon three-momentum. The initial and final contractions have \(\gamma_i=\sqrt{1+q_B^2/(4M_d^2)}\) and \(\gamma_f=\sqrt{1+q_B^2/(4W^2)}\). For example the coordinate wave function transforms kinematically as \(\psi^B(\boldsymbol r)=\sqrt\gamma\,\psi(\boldsymbol r_\perp,\gamma r_z)\). The transverse one-body current also includes the canonical spin rotations. In the exchange matrix elements the initial and final contractions are inserted in the radial integrals. Exchange-operator spin rotations and the pion energy dependence lie beyond this prescription.

The \(N\Delta\) source is \(U_\Delta=-j_2(qr/2)u_d/\sqrt2+[j_0(qr/2)+j_2(qr/2)/2]w_d\) in the uncontracted limit. The radial \(L=2\) propagator is the inverse of
\begin{equation}
 W-M_N-m_\Delta+\frac{1}{2\mu_{N\Delta}}\left(\frac{d^2}{dr^2}-\frac{6}{r^2}\right),
 \qquad \mu_{N\Delta}=\frac{M_N m_\Delta}{M_N+m_\Delta} .
 \label{eq:delta_full}
\end{equation}
In this propagator \(m_\Delta\) is the resonance mass and \(\mu_{N\Delta}\) is the reduced mass of the pair. The \(6/r^2\) comes from the \(L(L+1)/r^2\) centrifugal term.

The source is contracted with the tensor pion kernel and multiplied by the MAID2007 magnetic shape.\cite{dbs,maid} To estimate the effect of nonrelativistic kinetic energies, the free denominator was replaced by \(\sqrt{M_N^2+k^2}+\sqrt{m_\Delta^2+k^2}-W\) in its momentum representation. Matching the original \(\Delta\) strength at the photon point changes the three conventional threshold sums to 299.62, 67.77 and 257.25, compared with the first column in Table~\ref{tab:thr_off}. The mixed DBS result changes from 26.92 to 27.06. The source, the pion kernel and the mixed coefficients were held fixed. The primary calculation uses Eq.~\eqref{eq:delta_full} consistently at both vertices.

\begin{figure}[htbp]
\centering\includegraphics[width=.96\textwidth]{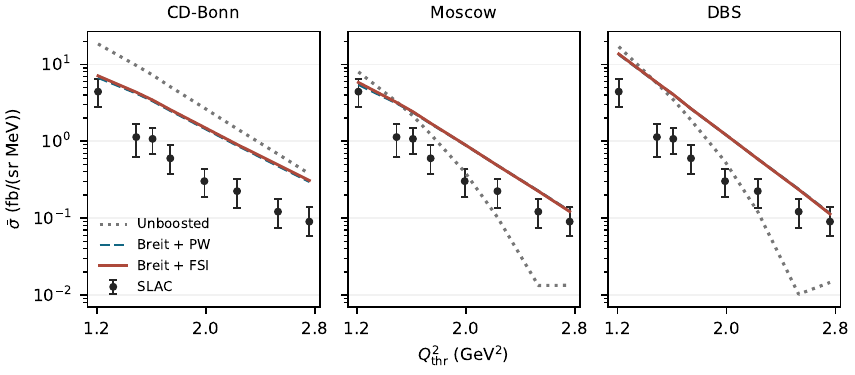}
\caption{Direct threshold-bin integrations. Dotted curves use the unboosted calculation, dashed curves use Breit kinematics with free higher waves, and solid curves include interacting higher waves. Points and bars are the digitized SLAC rates and errors.}
\label{fig:extended_fsi}
\end{figure}

To check the role of the higher final channels, write their response as \(R_>=R_>^{\rm PW}+\sum_j(R_j^{\rm FSI}-R_j^{\rm PW})\), where PW denotes the free projection and FSI includes the final-state interaction. The replacement is applied in the coupled triplet channel, the four \(P\) and the three \(D\) channels. This makes it possible to compare a direct bin integration with free higher waves and one with the interacting replacements. The unboosted calculation, the Breit-frame calculation with free higher waves and the one with interacting higher waves give the sums \(1390.99,289.79,312.91\) for CD-Bonn, \(44.45,70.32,72.49\) for Moscow and \(180.26,264.85,267.03\) for DBS. The changes in individual bins are shown in Fig.~\ref{fig:extended_fsi}. At the largest transfer the direct interacting Moscow and DBS rates, 0.1221 and 0.1133 fb/(sr MeV), lie within the digitized error of 0.0902. The three-way comparison uses different higher-channel approximations. To isolate the effect of the final-state interaction one compares the two Breit calculations. The sums differ slightly from those in Table~\ref{tab:thr_off}, where the singlet amplitude is interpolated in the same way as in the two-photon cut.

Let \(H_{AB}=A H_{\rm str}B\) and \(J^\mu_{AB}=A J^\mu B\) be the blocks of the strong Hamiltonian \(H_{\rm str}\) and the electromagnetic current, with \(A,B=P,Q\) labeling the nucleon and dibaryon projectors here. \(E_i,E_f\) below are the initial and final hadronic energies in this projected strong-state problem. The compact resolvent describes propagation with \(H_{QQ}\) between the vertices.

For the compact-sector test denote the nucleon and dibaryon projections by \(P,Q\) in this paragraph and write \(\mathcal G_Q(E)=(E-H_{QQ})^{-1}\). Eliminating the latter sector in the external states gives the current
\begin{align}
 J^\mu_{\rm eff}={}&J^\mu_{PP}+J^\mu_{PQ}\mathcal G_Q(E_i)H_{QP}
  +H_{PQ}\mathcal G_Q(E_f)J^\mu_{QP}\nonumber\\
 &+H_{PQ}\mathcal G_Q(E_f)J^\mu_{QQ}\mathcal G_Q(E_i)H_{QP}.
 \label{eq:channels_ext}
\end{align}
The strong residues fix the projected nuclear and compact components within this realization. The transverse electromagnetic couplings require separate information. Hermiticity relates the reverse of each transition to that transition, so it does not equate the two reduced matrix elements \(P_s\leftarrow Q_t\) and \(Q_s\leftarrow P_t\). The compact-sector norm about 0.0404 refers to the reconstructed model and depends on the choice of sector.

The operator \(\boldsymbol S\) in the magnetic vertex is the spin transition vector from the triplet to the singlet. The reduced electromagnetic strengths \(g_1,g_2\) multiply the two possible sector changes, and \(a_s,a_t\) are the nucleon-side overlaps. The compact factor \(F_b\) uses the oscillator length \(b=b_{\rm osc}\) introduced with the Born trial. With momenta in energy units and radii in fm, \(\hbar c_{\rm light}\simeq197.327\,\mev\,\mathrm{fm}\).

The tested mixed magnetic terms have the angular structure \(i\boldsymbol q\times\boldsymbol S\) and isovector spin transition to the singlet. Write \(b_s,b_t\) for the corresponding compact radial projections. The two terms are proportional to \(g_1 a_s b_t F_b\) and \(g_2 b_s a_t F_b\), where the finite-momentum factors are
\begin{align}
 a_s(p,q_B)&=\int dr\,U_s(r)v_s(p,r)j_0(q_Br/(2\gamma_f\hbar c_{\rm light})),\nonumber\\
 a_t(q_B)&=\int dr\,U_t^S(r)u_d(r)j_0(q_Br/(2\gamma_i\hbar c_{\rm light})),\nonumber\\
 F_b(q_B)&=\exp[-5b^2q_B^2/(24(\hbar c_{\rm light})^2)],\qquad b=0.467\,\mathrm{fm} .
 \label{eq:mixfull}
\end{align}
Here \(U_s,U_t^S\) are the normalized \(S\)-wave directions of the separable interaction and \(v_s\) is the outgoing singlet radial function. The \(j_0\) factor comes from the local phase on the nucleon side of the transition. The product with the compact Gaussian is an additional factorization assumption. Either normalized contribution on the constructive thermal branch increases the amplitude by \(\sqrt{334.2/301.08}-1\). After this common normalization the all-bin fit uses \(c_M=3.2452\) and \(1-c_M=-2.2452\). These weights multiply coherent amplitudes and have no probability interpretation. A test imposing the same sign and magnitude for the two reduced couplings before fitting SLAC gives \(c_M=0.51184\) and \(X=883.35\). The trial with opposite signs gives \(c_M=21.6172\) and \(X=1.277\times10^6\). In the fitted current the separate amplitudes can be much larger than their sum. At \(Q^2_{\rm el}=2.53\,\gev^2\) their norms, added and divided by the norm of their sum, give 152. In the other bins of Table~\ref{tab:extended_slac} the ratio is 8.9, 10.9, 12.1, 14.0, 20.0, 35.7 and 58.5 in the order of increasing transfer. This cancellation is a reason to determine the two couplings independently.

Table~\ref{tab:mixdecomp} gives the decomposition of Eq.~\eqref{eq:mixpm}. The norms contain the bin integration and follow from the rates and norms of the individual transitions. The cosine of the angle between \(M_1\) and \(M_2\) exceeds 0.9998 in every bin. The mixed sum vanishes when \(\|M_1\|/\|M_2\|=(c_M-1)/c_M=0.692\); the ratio decreases from 0.867 to 0.671 over the bins and equals 0.693 at \(2.53\,\gev^2\), which explains the factor 152. The sixth column refers to the fit of the width in \(F_b\) with equal reduced couplings. Its leave-one-out sum is 11.0. The lower four bins give \(b=0.593\) fm and predict the upper four with \(X=6.7\); the upper four give 0.553 fm and predict the lower four with 13.2. The largest contributions to \(X=8.44\) are 2.66 and 3.05, at 1.49 and \(1.61\,\gev^2\). The interval \(\Delta X=1\) is \(0.566<b<0.585\) fm. Fitting \(b\) and \(c_M\) together lowers \(X\) only to 8.32.

\begin{table}[htbp]
\tbl{Decomposition of the mixed current at \(b=0.467\) fm and rates for the fitted width. Norms and the projection \(M_{\rm conv}^{\parallel}\) of the conventional amplitude on \(M_+\) in \([\mathrm{fb}/(\mathrm{sr\,MeV})]^{1/2}\), rates in fb/(sr MeV). \label{tab:mixdecomp}}{\setlength{\tabcolsep}{5pt}\begin{tabular}{crrrrrr}\toprule
$Q^2_{\rm el}$ ($\gev^2$)&\(\|M_1\|/\|M_2\|\)&\(\|M_+\|\)&\(\|M_-\|\)&\(M_{\rm conv}^{\parallel}\)&\(b=0.575\) fm&SLAC\\\midrule
1.21&0.867&10.94&1.56&$-3.56$&3.97&4.417\\
1.49&0.831&5.27&0.97&$-2.34$&0.298&1.134\\
1.61&0.816&3.93&0.79&$-1.96$&0.386&1.075\\
1.74&0.798&2.77&0.62&$-1.58$&0.480&0.6001\\
1.99&0.764&1.47&0.39&$-1.08$&0.447&0.3029\\
2.23&0.731&0.79&0.25&$-0.74$&0.307&0.2246\\
2.53&0.693&0.37&0.13&$-0.46$&0.158&0.1215\\
2.76&0.671&0.20&0.08&$-0.32$&0.085&0.09018\\
\bottomrule\end{tabular}}
\end{table}

\begin{table}[htbp]
\tbl{Absolute SLAC rates and the DBS comparison in fb/(sr MeV). The fourth column fits all eight bins and the last predicts each bin using the other seven. Both use the thermal constraint.\label{tab:extended_slac}}{\begin{tabular}{lrrrr}\toprule
$Q^2_{\rm el}$ ($\gev^2$) & SLAC & Conventional & Mixed fit & Omitted bin \\\midrule
1.21 & 4.417 & 13.58 & 10.60 & 18.65 \\
1.49 & 1.134 & 5.726 & 0.3365 & 0.3251 \\
1.61 & 1.075 & 4.004 & 0.2180 & 0.2095 \\
1.74 & 0.6001 & 2.609 & 0.3780 & 0.3457 \\
1.99 & 0.3029 & 1.207 & 0.5168 & 0.6025 \\
2.23 & 0.2246 & 0.5698 & 0.4122 & 0.4482 \\
2.53 & 0.1215 & 0.2261 & 0.2246 & 0.2328 \\
2.76 & 0.09018 & 0.1073 & 0.1178 & 0.1183 \\
\bottomrule\end{tabular}}
\end{table}

The width \(b\) follows from the length \(r_0\) of the oscillator function in the strong vertex, \(b=\sqrt{3/2}\,r_0\). The value \(r_0=0.38113\) fm, listed in Ref.~\refcite{dbs06} with the parameters of the \({}^3S_1\)--\({}^3D_1\) fit, gives \(b=0.4668\) fm. The strong wave functions use the earlier parameter set\cite{dbs} with \(S\)-wave lengths 0.41356 fm (triplet) and 0.430 fm (singlet), which correspond to \(b=0.507\) and 0.527 fm. The compact factor is therefore not taken from the same parameter set as the wave functions. With equal reduced couplings and no other change these two widths give \(X=125.5\) and 43.8, and with an additional \(F_q\) at \(\Lambda_q=1\) GeV 13.9 and 22.2. In what follows \(b_{\rm osc}\) denotes the oscillator length of the strong model and \(b_{\rm tr}\) the width fitted in the transition current; the value 0.575 fm is a \(b_{\rm tr}\).

Table~\ref{tab:transshape} compares factors multiplying \(F_b\) at \(b=0.467\) fm. As for \(b_{\rm tr}\), the bin-integrated amplitudes are rescaled at an effective \(q_B^2\) for each bin; this approximation changes \(X\) by a few hundredths only. The first eight forms equal one at zero momentum and keep the thermal normalization. Four one-parameter suppressions are equivalent for these data. The scale \(\Lambda_q\) is degenerate with the width: at \(b=0.50\) and 0.55 fm the best values are 1.26 and 2.41 GeV with \(X=8.01\) and 8.34. With \(F_q\) at 1 GeV, \(X\) stays between 8.1 and 9.3 for \(0\leq c_M\leq1\), so the relative strength of the two transitions is then not determined. Without \(F_q\) the minima in \((c_M,b)\) form one valley, from \(c_M=3.25\) at 0.467 fm (26.92) through 1.50 at 0.55 fm (9.05) to \(-0.89\) at 0.60 fm (8.32). Adding a term \(\alpha z\) to the static one does not improve the description: at \(\Lambda_q=1\) GeV the fit gives \(\alpha=-0.01\) with \(\Delta X=1\) between \(-0.07\) and 0.05, and \(\alpha=1\) gives \(X=1634\).

\begin{table}[htbp]
\tbl{Factors multiplying \(F_b\) in the mixed current at \(b=0.467\) fm and \(c_M=0.512\). The second column gives the number of parameters fitted to the eight SLAC bins. All forms were chosen after comparison with these data.\label{tab:transshape}}{\begin{tabular}{lrrr}\toprule
Factor&Fitted&\(X\)&Leave-one-out\\\midrule
\(e^{-aq_B^2}\) (\(b=0.575\) fm)&1&8.44&11.0\\
\((1+aq_B^2)^{-1}\), \(\Lambda_q=0.98\) GeV&1&8.07&13.1\\
\((1+aq_B^2/2)^{-2}\)&1&7.98&11.8\\
\((1+aq_B^2/3)^{-3}\)&1&8.04&11.4\\
\(F_q\), \(\Lambda_q=1\) GeV&0&8.10&---\\
\(F_q\), \(\Lambda_q=1.159\) GeV&0&11.04&---\\
\(F_q(1+\alpha z)\), \(\Lambda_q=1\) GeV, \(\alpha=-0.01\)&1&8.05&12.1\\
\(F_q(1+\alpha z)\), \(\Lambda_q=1.12\) GeV, \(\alpha=-0.07\)&2&8.01&15.7\\
\(Az\), \(A=0.143\) (thermal normalization lost)&1&2.97&3.7\\
\bottomrule\end{tabular}}
\end{table}

The momentum dependence of a one-body quark current can be derived for the simplest compact state. Let the compact state be \(s^6\), six quarks in the lowest orbital of width \(b\), equal to that of the nucleons, with the center of mass removed. In the clusters \((123)(456)\) its orbital part is the product of two nucleon functions and \(\varphi_{0S}(r)\propto e^{-r^2/(2r_0^2)}\), \(r_0^2=2b^2/3\). For the current \(\sum_i F_q\,\hat e_i\boldsymbol\sigma_i e^{i\boldsymbol q\cdot(\boldsymbol r_i-\boldsymbol R)}\) the struck-quark coordinate splits into \(\pm\boldsymbol r/2\) and an internal nucleon coordinate, so for relative \(S\) waves
\begin{equation}
 \langle NN,\varphi;01|J|s^6;10\rangle=\frac{\sqrt{10}}{3}\,\mu_V G_N(q)\,
 \langle\varphi|j_0(qr/2)|\varphi_{0S}\rangle,\qquad G_N=F_q\,e^{-q^2b^2/6},
 \label{eq:sixq}
\end{equation}
in units where the two-nucleon matrix element is \(\mu_V G_N\langle\varphi|j_0(qr/2)|\varphi'\rangle\) and \(\mu_V=\mu_p-\mu_n\). The factor \(\sqrt{10}\) comes from antisymmetrization between the clusters and \(1/3\) is the amplitude of the \(NN\) component of \(s^6\), equal for \((S,T)=(1,0)\) and \((0,1)\). For \(\varphi=\varphi_{2S}\) the overlap is \(-\sqrt{2/3}\,y\,e^{-y}\) with \(y=q^2b^2/24=z/5\), and the product with \(G_N\) has the shape \(F_q\,z\,e^{-z}\). In this model the isovector transition thus has the same momentum dependence as the isoscalar one in Ref.~\refcite{dbs06}, with \(\boldsymbol\sigma_p-\boldsymbol\sigma_n\) and \(\mu_V\) in place of \(\boldsymbol\sigma_p+\boldsymbol\sigma_n\) and \(\mu_p+\mu_n\). A form factor common to all quark currents also multiplies the transition; the printed transition formula in Ref.~\refcite{dbs06} does not contain it, and the reason is not stated there. The matrix element vanishes at \(q=0\) because \(\varphi\) is orthogonal to \(\varphi_{0S}\). The orbital quark current gives no contribution, since all quarks of \(s^6\) are in \(S\) states. A static contribution does exist in the diagonal transition between the triplet and singlet compact states. A direct construction of the \([33]\) spin--isospin states gives \(\langle01|\sum_i\sigma_{iz}\tau_{iz}|10\rangle=10/3\), the two-nucleon value, so its factor is \(\mu_V F_q e^{-z}\).

The strong model has different widths in the two channels, \(b_t=0.507\) and \(b_s=0.527\) fm. The integrals remain elementary for a compact state of width \(b\), nucleons of width \(b_N\) and two compact states of widths \(b_t,b_s\):
\begin{align}
 \langle NN,\varphi|J|s^6(b)\rangle&=\frac{\sqrt{10}}{3}\,\mu_V F_q\left(\frac{2bb_N}{b^2+b_N^2}\right)^{6}
 e^{-q^2\bar b^2/6}\,\langle\varphi|j_0(qr/2)|\varphi_{0S}(b)\rangle,\nonumber\\
 \langle s^6(b_s)|J|s^6(b_t)\rangle&=\mu_V F_q\left(\frac{2b_sb_t}{b_s^2+b_t^2}\right)^{15/2}e^{-5q^2\bar b^2/24},
 \label{eq:twowidths}
\end{align}
where \(1/\bar b^2=(1/b_1^2+1/b_2^2)/2\) for the two widths of the respective matrix element; for the second line \(\bar b=0.516\) fm and the overlap factor is 0.994. An explicit antisymmetrization of the color, spin and isospin components confirms the \(NN\) amplitude \(1/3\) in both spin states and the ratio \(\sqrt{10}/3\). The static part of the first line vanishes only if \(\varphi\) is orthogonal to \(\varphi_{0S}(b)\), which holds when \(b\) belongs to the same channel as \(\varphi\).

For a numerical estimate the solution of the strong model is integrated over \(0<E_{np}<10\) MeV with the energy dependence of each radial function. The energy dependence of the interference with the conventional amplitude within a bin is unimportant: two different assumptions change \(X\) by less than 0.1\%. The deuteron \(D\) wave is included. The contact current of Ref.~\refcite{dbs06} is added, in which the photon couples in the strong vertex. The relative signs of the transitions between the sectors and of the contact term follow if the scalar interaction between the clusters is attractive; the sign of the diagonal term does not depend on this assumption. No number is fitted to the breakup data. Table~\ref{tab:onebody} gives the result.

\begin{table}[htbp]
\tbl{Residual sums \(X\) for the one-body compact currents, integrated over the eight SLAC bins. Transitions connect the nucleon and compact sectors, the diagonal term connects the two compact states. \(\Lambda_q=1\) GeV unless stated.\label{tab:onebody}}{\begin{tabular}{lrrrr}\toprule
Input&Transitions&Diagonal&Sum&Sum and contact\\\midrule
All widths 0.467 fm&2.54&19.4&7685&11326\\
\(b_t,b_s\), \(b_N=b_t\)&39.3&33.8&338&818\\
\(b_t,b_s\), \(b_N=b_s\)&38.8&33.8&245&638\\
\(b_t,b_s\), \(b_N=b_t\), \(\Lambda_q=1.159\) GeV&26.7&28.1&1434&2634\\
\(b_t,b_s\), empirical \(G_N\)&815&154&\(3.0\times10^4\)&\(3.7\times10^4\)\\
\bottomrule\end{tabular}}
\end{table}

The sum is very sensitive to the widths. The summed rates exceed the data in at least the seven lower bins in every row, and the smallest sum, 245, is comparable with the conventional value 255.75. The small values for single contributions, such as 2.54, have no significance, because both terms are present. Larger widths reduce the sum, but they also change the nucleon form factor contained in \(G_N\). At \(b=0.467\), 0.507 and 0.527 fm the factor \(F_qe^{-q^2b^2/6}\) is 0.46, 0.30 and 0.23 of the empirical isovector \(G_M\) in the highest bin. If one common width is varied in the electromagnetic Gaussians only (at \(E_{np}=1.5\) MeV), \(X\) falls from 5265 at 0.467 fm through 472 at 0.507 fm and 96 at 0.527 fm to a minimum of 6.46 at 0.652 fm. There the ratio is only 0.04, so this width is incompatible with the nucleon form factor. If the empirical nucleon factor is used, the sum is \(3\times10^4\). The failure is therefore not specific to one width, although its size is.

At the thermal point the diagonal term supplies 33\% of the amplitude needed to raise 301.08 to 334.2 mb and gives 311.9 mb. The transitions between the sectors contribute \(+2\%\) and \(-2\%\) and cancel. The contact term supplies 10--14\%, which gives 315--317 mb. The origin of the diagonal contribution is simple. The nucleon component of the DBS deuteron has the norm 0.9596, which lowers the capture amplitude by 2.0\%; the diagonal term restores 1.8\%, because the compact state has the same spin--isospin matrix element as two nucleons. The remaining amplitude is 2.7--3.0\%. The other potentials considered here give 314--323 mb with the same exchange currents and lack 1.7--3.2\%, so the remainder is of the size also found without a compact sector. It points to exchange currents omitted in all these calculations rather than to the dibaryon, and assigning it to the mixed transitions would count such currents twice once they are added.

Two ingredients are missing. The compact state of the strong model is dressed by a scalar field, and a one-body transition reaches only its bare six-quark part, whose share is not fixed by the scattering data. If this share and its sign are fitted in the second row of Table~\ref{tab:onebody}, \(X\) falls to 6.1, but at \(-0.47\), with the sign opposite to the derived one; one common factor 0.245 for all three terms gives 5.7. Both are fits made after comparison with the data and have no derivation. The diagonal term does not have this ambiguity at zero momentum but acquires an additional recoil form factor. Two-body quark currents are also absent. The estimate therefore fixes neither the magnitude nor the momentum dependence of the mixed current, and it is not used elsewhere in this paper.

The first bin remains a stringent test even with coherent mixing (Table~\ref{tab:extended_slac}). It contributes 47.02 to the leave-one-out sum of 70.20. At 1.49 and $1.61\,\gev^2$ the lower errors of the digitized cross sections are 0.51255 and $0.39455\,\mathrm{fb/(sr\,MeV)}$, giving contributions of 2.42 and 4.72 to the mixed-current sum. 

\FloatBarrier
\section{Two-Photon Kernels and Dispersion Checks}\label{app:twophoton}

The full spatial type-II kernel retains both distinct photon momenta throughout the three-dimensional integral. For comparison the numerator alone can be frozen at equal sharing. The frozen numerator increases the phase-independent norm substantially at some kinematics, which is visible even when the refitted sums are close.

\begin{table}[htbp]
\tbl{Elastic refits with $f_m$. For each withheld sample $f_m$ is fitted on its complement. The maximum $\rho$ is the phase-projected amplitude norm relative to the Born amplitude for the full-sample fit.\label{tab:extended_diag}}{\begin{tabular}{llrrrr}\toprule
Input & TPE & $\chi^2_{60}$ & NE4 & $Q^2>4$ & $\rho_{\rm max}$ \\\midrule
Born & -- & 83.92 & 23.45 & 6.86 & 0 \\
CD-Bonn & $I+II+\Delta$ & 83.59 & 23.26 & 7.46 & 0.263 \\
CD-Bonn & $I+II$ & 82.73 & 23.01 & 7.01 & 0.257 \\
Moscow & $I+II+\Delta$ & 84.67 & 17.64 & 13.48 & 0.342 \\
Moscow & $I+II$ & 83.29 & 22.34 & 8.35 & 0.241 \\
Moscow & $II$ & 82.66 & 23.95 & 7.28 & 0.187 \\
Moscow & $I+II_{\rm fr}+\Delta$ & 85.22 & 17.59 & 12.95 & 1.115 \\
DBS & $I+II+\Delta$ & 84.78 & 17.69 & 12.73 & 0.291 \\
DBS & $II$ & 82.65 & 24.40 & 7.18 & 0.165 \\
\bottomrule\end{tabular}}
\end{table}

\begin{figure}[htbp]
\centering\includegraphics[width=.96\textwidth]{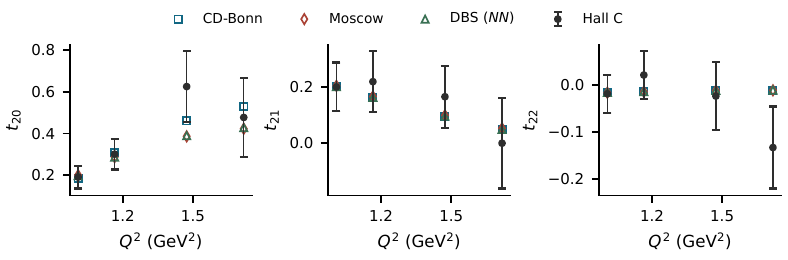}
\caption{Recoil tensor data and fitted elastic comparisons for CD-Bonn, Moscow and the DBS nucleon sector.}
\label{fig:extended_tensor}
\end{figure}

Figure~\ref{fig:extended_tensor} gives the tensor comparison in observable units, complementary to the fixed-Born error comparison in Fig.~\ref{fig:elastic_off}. In the refits in Table~\ref{tab:extended_diag}, the smallest full-sample residual sum of 82.65 differs little from the Born value 83.92. Both residual sums for the excluded subsets of that reduced diagram set increase. For Moscow, adding the resonance term improves the withheld NE4 residual sum and worsens the withheld high-transfer group. Type II alone therefore gives a convenient reference, but the terms it omits have to be kept in the estimate of the uncertainty.

In the table, \(\rho_{\rm max}\) is the maximum phase-projected ratio \(\rho\) over the elastic settings and \(II_{\rm fr}\) denotes the type-II calculation with the frozen numerator. For the elastic current below \(e_i^\mu,e_f^\mu\) are the initial and final deuteron polarization four-vectors at a vertex, with \(e_i\cdot p_d=e_f\cdot p_d'=0\). These symbols denote spin polarizations, while the scalar \(e\) is the elementary charge. The two combinations \(G_1,G_3\) are defined so that the same \(G_C,G_M,G_Q\) determine all components of the vertex.

For the elastic cut use the spin-one vertex with incoming and outgoing momenta \(p_d,p_d'\), \(P_\Sigma=p_d+p_d'\), \(a_i=e_i\cdot q\), \(a_f=e_f^*\cdot q\), \(q=p_d'-p_d\) at the vertex. In terms of the physical form factors it is
\begin{align}
 J_d^\mu={}&-P_\Sigma^\mu\left[G_1(e_f^*\cdot e_i)-G_3 a_fa_i/(2M_d^2)\right]
               +G_M(e_f^{*\mu}a_i-e_i^\mu a_f),\nonumber\\
 G_1={}&G_C-2\eta G_Q/3, \qquad G_3=(G_Q-G_1+G_M)/(1+\eta).
 \label{eq:elastic_extension}
\end{align}
At the two virtualities \(Q_i^2=-q_i^2\) the same form-factor prescription is used. The joined vertex uses the Abbott II limits \((G_C,G_M,G_Q)(0)=(1,1.714,25.83)\) at low transfer and the cubic switching weight \(3t^2-2t^3\) through the joining interval, with \(t=(Q_i^2-0.8\,\gev^2)/(0.4\,\gev^2)\). The common sign of the fitted form factors is fixed by continuity at the join. With \(N(\Omega_*)\) the cut numerator its Born-orthogonal part is
\begin{equation}
 N_\perp=N-B\frac{\operatorname{Re}\sum_h\Tr(B_h^\dagger N_h)}{\|B\|^2}.
 \label{eq:proj_extension}
\end{equation}
This removes the universal imaginary phase at the integrand level. A calculation of the charge-odd cross section also needs an explicit infrared prescription for virtual and real emission.\cite{ratio,chargeodd}

For a continuum channel of total angular momentum \(J\) the local Breit current is expanded in its circular polarization components. With \(V^{Jc}_{\lambda M' m'}\) the matrix element for radial channel \(c\), the two vertices are transformed to common intermediate spin axes by
\begin{equation}
 J_{i;Mm}^\mu=\sum_{\lambda,M',m'}e_{i\lambda}^\mu D^J_{MM'}(\mathcal R_i)
                     V^{Jc}_{\lambda M'm'}(W,Q_i^2)(U_i)_{m'm} .
 \label{eq:partial_extension}
\end{equation}
The labels \(\lambda=\pm1,0\) denote the two transverse photon polarizations and the longitudinal component, represented by vectors \(e_{i\lambda}^\mu\) at vertex \(i\). The indices \(M,m\) are intermediate and external spin projections on the common axes. Their primed versions are referred to the local photon axes. Here \(c\) as a superscript on \(V\) labels a partial channel when more than one has the same \(J\). The matrix \(D^J\) is the spin-\(J\) rotation matrix.

Here \(\mathcal R_i\) rotates the photon axis, and \(U_i\) transforms the external spin-one polarization to the local frame. Products are summed over the same intermediate channel at the two vertices. For an intermediate momentum \(X=p_d+q_i\), put \(n_B=(p_d+X)/\sqrt{(p_d+X)^2}\), \(\omega_B=q_i\cdot n_B\), \(q_B^2=Q_i^2+\omega_B^2\). A computed local charge \(J_B^0\) then gives the longitudinal completion
\begin{equation}
 J_L^\mu=J_B^0\left[n_B^\mu+\frac{\omega_B}{q_B^2}(q_i^\mu-\omega_B n_B^\mu)\right].
 \label{eq:long_extension}
\end{equation}
It is conserved. In a conserved lepton contraction it can be replaced by \(J_B^0 Q_i^2 n_B^\mu/q_B^2\). This expression is useful near a nearly real photon. The calculation preserves the transverse and longitudinal spin matrices until after the intermediate-state sum.

The unit timelike vector \(n_B\) defines the local frame, so \(\omega_B\) and \(q_B\) are the photon energy and three-momentum magnitude there. \(J_B^0\) is the time component in that frame. Equation~\eqref{eq:long_extension} obeys \(q_{i\mu}J_L^\mu=0\) because \(q_i^2-\omega_B^2=-q_B^2\). The longitudinal completion is therefore conserved.

The coherent upper-interval \(D\) contributions reach 4.81\% of the joined Born norm. They are thus not small, and near \(1.74\,\gev^2\), where the mixed-current correlation passes through zero, its sign cannot be determined (Appendix~\ref{app:numacc}). In the elastic cut test the portion with either internal virtuality above \(6\,\gev^2\) is at most 0.131\% of the Born norm on the sample.

\begin{figure}[htbp]
\centering\includegraphics[width=.95\textwidth]{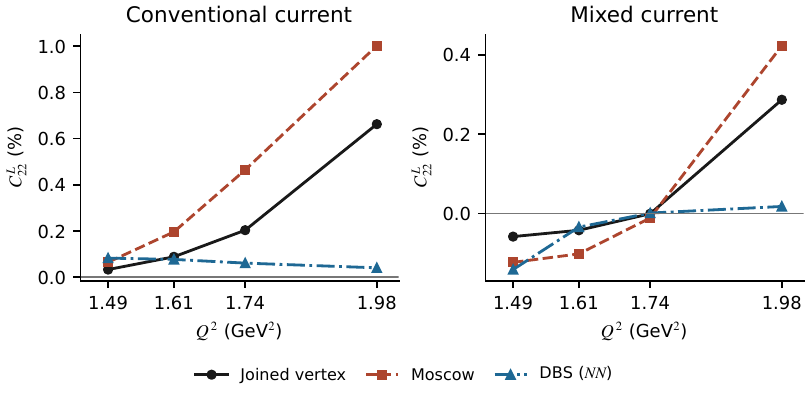}
\caption{Backward $C^L_{22}$ with the same $np$ currents and different external Born matrices and elastic cuts. The panels use conventional and mixed transition currents. Lines connect the tested kinematics.}
\label{fig:extended_cut}
\end{figure}

The crossed invariant is \(u=(k-p_d')^2\), and \(s=(k+p_d)^2\) as in the cut calculation. Their interchange takes the crossing energy \(\nu\) to \(-\nu\). In the following integral, \(a=1,\ldots,6\) labels an invariant coefficient, \(I\) is the computed physical interval at the chosen \(Q^2\), and \(\nu_0\) is the energy at the imposed subtraction angle. The symbol \(\operatorname{PV}\) denotes the Cauchy principal value at a pole of the kernel.

The real singlet calculation uses the crossing variable \(\nu=(s-u)/(4M_d)\) at fixed \(Q^2\). The six coefficient functions of \appref{app:sign} have odd crossing parity for the first four and even parity for the last two in the TPE convention. For an even function \(\mathcal S_a\), obtained by dividing the odd coefficients by \(\nu\), the contribution of the physical interval \(I\) to the subtraction difference is
\begin{equation}
 \Delta\mathcal S_a^I(\nu,\nu_0)=\frac{2}{\pi}\operatorname{PV}\int_I d\nu'\,\nu'\operatorname{Im}\mathcal S_a(\nu')
 \left(\frac{1}{\nu'^2-\nu^2}-\frac{1}{\nu'^2-\nu_0^2}\right).
 \label{eq:extended_dispersion}
\end{equation}
All six non-Born rows of Table~\ref{tab:extended_disp} retain only $np({}^1S_0)$, with $0\le E_{np}\le10\,\mev$ and $W=m_p+m_n+E_{np}$. Both vertices use the Breit-frame impulse, pion and $\Delta$ terms of Eq.~\eqref{eq:joint}. The mixed rows include the two thermally normalized transitions with the finite-momentum overlaps of Appendix~\ref{app:threshold} and the eight-bin value $c_M=3.2452$. The same two-body phase space and spin normalization enter the two prescriptions. Only the Born coefficients are refitted. The window uses 65 energies per transfer between the laboratory angles $178^\circ$ and $6^\circ$. The electron-pole prescription instead integrates the intermediate electron momentum in the center-of-mass frame up to four times its on-shell value at each $W$. This cutoff is independent of the upper limit in $E_{np}$.

At \(Q^2=2\,\gev^2\), the massless-electron physical boundary is 0.756 GeV while the \(np\) branch point is \(-0.264\,\gev\). The continuation between them can affect the difference. Taking the subtraction at \(90^\circ\) or \(70^\circ\) and refitting only the Born coefficients gives the conditional tests in Table~\ref{tab:extended_disp}. The ``electron pole'' rows instead use a direct finite-window off-shell continuation. A deformation of its integrand that vanishes at the on-shell pole leaves the spectral cut intact while changing the principal value. Both sets of rows are useful comparisons of sensitivity under the specified continuation. Their differences provide no estimate of the full real amplitude.

\begin{table}[htbp]
\tbl{Real-amplitude tests with the $np({}^1S_0)$ current alone for $0\leq E_{np}\leq10\,\mev$. Window labels are the imposed zero-subtraction angles. Residual sums for omitted data are evaluated after new Born refits on the complements.\label{tab:extended_disp}}{\begin{tabular}{lrrrr}\toprule
Current & $\chi^2_{60}$ & NE4 & $Q^2>4$ & $\rho_{\rm max}$ \\\midrule
Born & 83.92 & 23.45 & 6.86 & 0 \\
DBS, electron pole & 84.17 & 21.65 & 7.70 & 0.107 \\
Mixed, electron pole & 85.48 & 19.14 & 9.66 & 0.300 \\
DBS, window $90^\circ$ & 87.95 & 23.95 & 6.80 & 0.089 \\
DBS, window $70^\circ$ & 91.45 & 24.48 & 6.65 & 0.088 \\
Mixed, window $90^\circ$ & 121.11 & 20.43 & 14.36 & 0.287 \\
Mixed, window $70^\circ$ & 122.50 & 20.73 & 15.26 & 0.320 \\
\bottomrule\end{tabular}}
\end{table}

\FloatBarrier
\section{Simultaneous Perturbations of the Spin Numerator}\label{app:sign}

For elastic kinematics write \(K_\Sigma=k+k'\), \(P_\Sigma=p_d+p_d'\), \(S=e_f^*\cdot e_i\), and \(a_{i,f}=e_{i,f}^{(*)}\cdot q\), \(b_{i,f}=e_{i,f}^{(*)}\cdot K_\Sigma\), with conjugation on the final polarization. For the conserved lepton contraction the six hadronic covariants are\cite{ratio}
\begin{align}
 V_1^\mu&=-P_\Sigma^\mu S, & V_2^\mu&=e_i^\mu a_f-e_f^{*\mu}a_i,\nonumber\\
 V_3^\mu&=P_\Sigma^\mu(a_fa_i+Q^2S/2)/M_d^2, &
 V_4^\mu&=P_\Sigma^\mu b_fb_i/M_d^2,\nonumber\\
 V_5^\mu&=P_\Sigma^\mu(a_i b_f-b_i a_f)/M_d^2, &
 V_6^\mu&=e_i^\mu b_f+e_f^{*\mu}b_i .
 \label{eq:cov_ext}
\end{align}
The TPE invariant coefficients $\mathcal G_a$ multiply $(e^2/Q^2)j_\mu V_a^\mu$, with $j^\mu=\bar u(k')\gamma^\mu u(k)$. The contracted matrices can be taken real in the phase convention used for Table~\ref{tab:covsign}. Denote their real span by \(\mathcal R\). The common absorptive phase along \(B\) is removed as in Eq.~\eqref{eq:proj_extension}, which gives \(T=(B+iA)/\|B\|\). The sign is the sign of the real spin numerator \(N=\sum_h h\Tr(T_h^\dagger T_hY)\), provided the cross section is nonzero. Let \(g=\Pi_{\mathcal R}(2h T_hY)\) denote the projected complex pair of spin matrices, where the real projector is extended to both parts. For a normalized correction \(R+iX\) with \(R,X\in\mathcal R\),
\begin{align}
 \delta N={}&\langle R,\operatorname{Re}g\rangle+\langle X,\operatorname{Im}g\rangle
             +2\operatorname{Re}\sum_hh\Tr(R_h^{\mathsf T} i X_hY) .
 \label{eq:joint_spin}
\end{align}
Here \(\langle\,,\,\rangle\) is the real Frobenius inner product summed over helicity. The mixed quadratic term follows from $(R+iX)^\dagger(R+iX)=R^{\mathsf T}R+X^{\mathsf T}X+iR^{\mathsf T}X-iX^{\mathsf T}R$ for real matrices. It involves the real perturbation $R_h$, not the interference density $\mathcal I_h$ in Eq.~\eqref{eq:todd}. The two pure squares have zero contraction with the imaginary antisymmetric matrix $Y$.
Varying one part gives the exact distance \(|N|/\|\operatorname{Re}g\|\) or \(|N|/\|\operatorname{Im}g\|\) in this subspace. A sufficient condition for both perturbations together to preserve the sign is
\begin{equation}
 \|\operatorname{Re}g\|\|R\|+\|\operatorname{Im}g\|\|X\|
          +2\|Y\|_{\rm op}\|R\|\|X\|<|N| .
 \label{eq:joint_sign_bound}
\end{equation}
The mixed term contributes only when both parts vary. The tolerances in Tables~\ref{tab:jointtol} and~\ref{tab:range} and in Appendix~\ref{app:singlet_mass} satisfy this bound for their respective mass intervals.
For \(Y\) built from \(\tau_{22}\), \(2\|Y\|_{\rm op}=\sqrt3\). At the joined vertex and the all-bin coefficient, the mixed-current absorptive distances are 0.05807\% and 0.03919\% of the Born norm at 1.49 and \(1.61\,\gev^2\), respectively. The real distances are 0.858\% and 0.427\%. Taking both perturbations at 0.49 times their individual distances satisfies Eq.~\eqref{eq:joint_sign_bound} at both settings. The bound retains the squares arising within the truncated amplitude. An error estimate for the physical observable would also need the higher-photon amplitudes and the uncertainty of \(B\).

\FloatBarrier

\section{Minimization with a Common Born Correction}\label{app:shared_method}

Here \(z\) is a dimensionless real correction variable, \(v_d\) is the chosen form-factor direction and \(d\) labels which direction is allowed. The sums over \(j\in x\) use the measurements in the group at transfer \(x\). The symbols \(\sigma_j^{\rm exp},t_j^{\rm exp}\) are the measured cross section and recoil tensor, with errors \(\delta\sigma_j,\delta t_j\). Primes on polynomials below denote derivatives with respect to \(z\).

For one correction direction \(v_d\) and one group at \(x\), write \(G_j(z)=G_j^{\rm IA}+s_xzv_d\) for observation \(j\), with \(G=(G_C,G_M,G_Q)^{\mathsf T}\). The common factor \(s_x>0\) is a numerical scale chosen to make the size of the variation comparable to the impulse current in the unpolarized quadratic form. A denominator \(D_j(z)\) and tensor numerator \(N_j(z)\), obtained from the matrices of \appref{app:bounds}, are quadratic in \(z\). The groups are indexed by the tabulated momentum transfers. Measurements at nearly equal but distinct transfers form distinct groups. The cross sections use their experimental angles and the original recoil factors. For a cross-section group the objective is
\begin{equation}
 \chi_x^2(z)=\sum_{j\,\in\,x}
  \left[\frac{\mathcal K_jD_j(z)-\sigma_j^{\rm exp}}{\delta\sigma_j}\right]^2 ,
 \label{eq:shared_xs}
\end{equation}
where \(\mathcal K_j\) converts the unpolarized response to the measured cross section. This is a quartic, and its finite minimum is obtained by comparing the real roots of its derivative. For a tensor group all measurements are at the same scattering angle. The unpolarized quadratic denominator \(D(z)>0\) is common. With
\begin{equation}
 P(z)=\sum_{j\,\in\,x}\left[\frac{N_j(z)-t_j^{\rm exp}D(z)}{\delta t_j}\right]^2 ,
 \qquad \chi_x^2(z)=\frac{P(z)}{D(z)^2},
 \label{eq:shared_polar}
\end{equation}
the finite roots of \(P'D-2PD'\) and the limit at infinity are compared. The limit matters for a normalized spin observable, whose range can extend to an endpoint as the added amplitude grows without bound. The sum of these minima or infima is exact for the diagonal residual sum and the stated transfer groups. Applying the same procedure with groups of size one reproduces the independent-direction bounds.

For the smooth fit Eq.~\eqref{eq:smooth_helicity} is substituted in the same response matrices. The variations in \(G\) follow from the columns of Eq.~\eqref{eq:forms}, including their common factor \(2/(1+2\eta)\). The coefficients follow from a nonlinear least-squares fit started from many initial values. The full-sample fits use all 60 measurements. Each holdout is fitted separately on its complement. Withholding the nine NE4 measurements gives sums of 30.99, 934.36, 32.05 and 290.20 for the simultaneous six-coefficient additions to CD-Bonn, Moscow, WJC-2 and DBS, in that order. The same holdout gives 23.45 for the reference \(f_m\) in Table~\ref{tab:extended_diag}. The two-helicity linear fits with both \(H_{00}\) and \(H_{1,-1}\) but fixed \(H_{10}\) give 202.30, 222.70, 210.39 and 215.82 for the full sample. The preferred additional helicity can depend on the nuclear input. None of these tests determines an operator decomposition of the current.

\FloatBarrier

\section{Singlet Integration over Additional Mass Intervals}
\label{app:singlet_mass}

The integration variable in each interval is \(W=m_p+m_n+E_{np}\), with the same measure as in Eq.~\eqref{eq:singletcut}. The relative momentum used in the final-state equation is
\begin{equation}
 p(W)=\frac{\sqrt{\bigl[W^2-(m_p+m_n)^2\bigr]
                       \bigl[W^2-(m_p-m_n)^2\bigr]}}{2W} .
 \label{eq:p_mass}
\end{equation}
The Breit sources for the impulse, pion and \(N\Delta\) currents are interpolated between the mass endpoints of each interval. The \(N\Delta\) resolvent, the strong singlet wave and the finite-radius mixed overlaps vary faster with energy and are evaluated at each mass. The vertex is interpolated in the photon laboratory three-momentum for each \(W\) before evaluating both photons in Eq.~\eqref{eq:singletcut}.

In the 0--10 MeV interval two separate evaluations of the vertices give singlet matrices that agree to \(0.88\%\) in norm. This corresponds to at most \(2.1\times10^{-4}\) percentage points in \(C^L_{22}\). The integration error of the higher intervals is of the same size (Appendix~\ref{app:numacc}).

The singlet vertex is linear in \(c_M\), so the cut and the spin trace at interference order are quadratic polynomials in \(c_M\). The coefficients are summed over the mass intervals. For \(1.61\,\gev^2\), the 135-MeV interval and the joined vertex it is \(C^L_{22}=(-1.28103+0.22651\,c_M-0.00751\,c_M^2)\%\), compared with \(+0.0777\%\) for the conventional current. It is monotonic for \(c_M<15\). Interpolating the last mass panel linearly to 130 MeV gives a difference of \(-0.688\) percentage points between the two currents, in agreement with Sec.~\ref{sec:spinmain}. The values for \(c_M=1.79\) and 4.18 quoted there follow from the same polynomial with this interpolation. Its endpoints and interior stationary points give the exact interval for the two SLAC split calibrations. Retaining the square of the absorptive amplitude in the spin trace and in the unpolarized denominator does not change the signs at 135 MeV. At \(1.61\,\gev^2\) the joined vertex gives projected absorptive norms of 7.65\% and 4.10\% of the Born norm for the conventional and mixed currents, respectively.

With the triplet still restricted to its low transverse part, for the 135-MeV interval at \(1.61\,\gev^2\) Eq.~\eqref{eq:sign_uniform_rect} can be applied again. The smallest one-at-a-time distances in the six-covariant test are \(0.02475\%\) (absorptive) and \(0.56917\%\) (real) of the Born norm. A jointly sufficient pair is \(0.01236\%\) and \(0.2844\%\). Both include the full interval of \(c_M\) and all tested vertices. They refer to the truncated amplitude with the extended singlet cut. At \(1.49\,\gev^2\) both currents have the same sign at this mass, so there is no analogous margin for the opposite-sign test.

For the restricted triplet at 135 MeV and the joined vertex, \(T_{11}\) at the two transfers changes from \(-2.14\%, -3.38\%\) to \(-0.60\%, -1.29\%\) between conventional and mixed currents. For \(C^L_{21}\) the corresponding changes are from \(-3.83\%, -5.78\%\) to \(-2.32\%, -3.49\%\). In both comparisons the two currents separate in size at the joined vertex. Neither observable gives an opposite sign throughout the calibration interval across the full set of inputs. A measurement of more than one spin observable could constrain the current with complementary spin projections.

\FloatBarrier

\section{Coupled Waves, Isobar Propagator and Elastic Vertex}
\label{app:res}

\subsection{Coupled waves and charge}

Let \(P\) and \(Q\) denote the nucleon and compact sectors, and let \(H_{ab}\) be the Hamiltonian blocks. Eliminating \(Q\) gives \(V(E)=V_{PP}+H_{PQ}(E-H_{QQ})^{-1}H_{QP}\). The resolvent identity converts the divided difference in Eq.~\eqref{eq:charge} into
\begin{equation}
 Z_Q=\langle\psi_{P,E}|H_{PQ}(E-H_{QQ})^{-1}
       (E_d-H_{QQ})^{-1}H_{QP}|\psi_{P,d}\rangle .
\end{equation}
The sign is fixed by the product of the two resolvents. For \(E\to E_d\) the compact norm is the matrix element of \(-V'(E_d)\). The one-body charge at zero three-momentum and zero energy transfer gives the nucleonic overlap in the same normalization. This limit differs from a real photon with \(Q^2=0\) at finite \(W-M_d\).

At finite momentum the added charge is diagonal in the spin projections defined along the photon direction. It is rotated to a common intermediate-state basis before contraction. For \(X=P+q\) define the unit timelike vector \(n=(P+X)/\sqrt{(P+X)^2}\) and \(\omega_B=q\cdot n\). A conserved completion of a Breit charge \(\rho\) is
\begin{equation}
 J_L^\mu=\frac{Q^2 n^\mu+\omega_B q^\mu}{Q^2+\omega_B^2}\,\rho .
 \label{eq:long}
\end{equation}
It satisfies \(q\cdot J_L=0\) and \(n\cdot J_L=\rho\). The \(q^\mu\) term drops out against the on-shell lepton current. This construction fixes the longitudinal response for a given charge. Gauging the full interaction is still needed to fix the charge at finite momentum and the independent transverse terms.

The triplet panels have endpoints \(0,10,20,40,60,80,100,120,130\) MeV. Both coupled scattering solutions are integrated. The vertex satisfies the Ward identity exactly, but this does not constrain missing transverse operators.

\subsection{Two forms of the isobar Green function}

On the same \(L=2\) radial grid let \(z\) denote an eigenvalue of \(-d^2/dr^2+6/r^2\) in momentum-squared units. Put \(a=M_N\), \(b=m_\Delta\) in this subsection. The positive-gap inverse at \(W<a+b\) is
\begin{equation}
 g(z)=\frac{1}{\sqrt{z+a^2}+\sqrt{z+b^2}-W}.
\end{equation}
The sign used in the transition amplitude is the one in Eq.~\eqref{eq:delta_full}. For the masses in this integral the simple pole lies between \(-a^2\) and zero. Its position and residue follow by setting \(e_a=(W^2+a^2-b^2)/(2W)\), \(e_b=W-e_a\). Taking the discontinuity on the negative axis yields
\begin{align}
 g(z)&=\frac{2e_a e_b/W}{z+a^2-e_a^2}
       +\frac{1}{\pi}\int_{a^2}^{\infty}\!
        \frac{B(t)\,dt}{[A(t)^2+B(t)^2](t+z)},\\
 A(t)&=\sqrt{(b^2-t)_+}-W,\qquad
 B(t)=\sqrt{t-a^2}+\sqrt{(t-b^2)_+} .\nonumber
\end{align}
Here \(u_+=\max(u,0)\). For the first interval set \(t=a^2+(b^2-a^2)\sin^2 v\), and for the second set \(t=b^2/\cos^2 v\), \(0<v<\pi/2\). After discretization each term of the integral requires only the solution of a shifted tridiagonal system. Thermal matching multiplies the relativistic transition by \(0.986393\).

The energy denominator matters only through its variation above threshold, because the thermal point fixes the overall strength. The resulting changes of the central correlations in Table~\ref{tab:pair} stay below 0.0002 percentage points, although the integration error of the absolute values reaches 0.0043 percentage points (Table~\ref{tab:sd}); the difference is meaningful because it is formed at identical integration points.

\subsection{Sensitivity to the elastic vertex}

\begin{table}[htbp]
\tbl{Representative values of \(C^L_{22}\) in percent at the common 130-MeV endpoint and \(F_G\). The two columns at each transfer show the conventional current and the all-bin mixed current. The two-photon input of the last row enters only through its refitted Born parameters.\label{tab:forms}}{\begin{tabular}{lrrrr}\toprule
&\multicolumn{2}{c}{\(1.49\,\gev^2\)}&\multicolumn{2}{c}{\(1.61\,\gev^2\)}\\
\cmidrule(lr){2-3}\cmidrule(lr){4-5}
Elastic input & Conv. & Mixed & Conv. & Mixed\\\midrule
\(f_m\), JB & 0.01494 & $-0.43904$ & 0.09811 & $-0.59096$\\
\(f_m\), local & 0.01489 & $-0.43796$ & 0.09787 & $-0.58951$\\
\(f_{mQ}\), local & 0.01482 & $-0.43619$ & 0.09698 & $-0.58434$\\
\(f_\ell\), local & 0.01934 & $-0.55257$ & 0.13840 & $-0.82686$\\
\(f_5\), local & 0.01439 & $-0.42204$ & 0.09310 & $-0.56054$\\
\(f_m\), local, no NE4 & 0.01853 & $-0.53524$ & 0.11393 & $-0.68518$\\
\(f_m\), local, common \(F_M^2u\) & 0.01421 & $-0.41866$ & 0.09358 & $-0.56378$\\
\bottomrule\end{tabular}}
\end{table}

The elastic calculation uses the same deuteron mass \(1.87561294\,\gev\) for on-shell kinematics and polarizations. This is required for exact conservation of the elastic current. The charge, magnetic and quadrupole form factors at zero transfer are \(1,1.714,25.83\), respectively. A simultaneous sign change of the three fitted form factors leaves pure Born observables invariant. Their common sign in the matching interval is fixed relative to these low-transfer values.

The signs were also examined with fourteen further elastic inputs, including the static and boosted impulse currents. At 130 MeV the smallest conventional \(C^L_{22}\) is \(+0.0039\%\) at \(1.49\,\gev^2\) and \(+0.0284\%\) at \(1.61\,\gev^2\). The mixed results remain negative. Some of the impulse references have large corrections relative to the Born amplitude. These comparisons test sensitivity. The joint norm tolerances in Table~\ref{tab:range} are restricted to the eleven fitted inputs.

\section{Born Coefficients and a Worked Example}\label{app:coefficients}

Tables~\ref{tab:parameters_full}--\ref{tab:parameters_pole} give the signed coefficients for the three fit samples in Table~\ref{tab:born_scores}. A dash means the term is absent. The indices 0, 1, 2 follow the order \(H_{00},H_{10},H_{1,-1}\). The trial with extra compact curvature uses eight coefficients and was refitted for each sample. The coefficients are quoted to six decimals; the calculations use unrounded values.

As an example, at \(x=x_0=2\,\gev^2\) one has \(w=0\), \(E_i=1\), and \(D=0.01\). Thus the first row of Table~\ref{tab:parameters_full} gives
\[
 (H_{00},H_{10},H_{1,-1})
 \simeq(-2.34742,-0.39799,-1.81634)\times10^{-3}.
\]
Inserting these values into Eq.~\eqref{eq:forms} gives \(G_C\simeq-1.4204\times10^{-3}\), \(G_M\simeq4.99\times10^{-6}\) and \(G_Q\simeq1.2031\times10^{-2}\); the three terms in the magnetic row nearly cancel. The near-zero magnetic result is a cancellation between helicity amplitudes, not evidence that the individual helicity matrix elements are small in the same proportion. A small change in the relative amplitudes can therefore be important for a backward cross section even if their individual magnitudes change very little. To evaluate the same fit away from the pivot, compute \(w,D,E_i\) at the required \(x\), add the \(c\) term for each component, and use the same form-factor map.

\begin{table}[htbp]\centering
\caption{Fit to all 60 elastic observations.}\label{tab:parameters_full}
\footnotesize\setlength{\tabcolsep}{2pt}
\begin{tabular}{lrrrrrrrr}\toprule
Shape & $a_0$ & $a_1$ & $a_2$ & $b_0$ & $b_1$ & $b_2$ & $c$ & $\kappa_v$ \\\midrule
$f_m$ & $-0.234742$ & $-0.039799$ & $-0.181634$ & $0.371597$ & $0.028795$ & $0.052259$ & $-0.150723$ & \textemdash \\
$f_m$, Common & $-0.234781$ & $-0.039840$ & $-0.181614$ & $0.371505$ & $0.028751$ & $0.056284$ & $-0.149345$ & \textemdash \\
$f_m$, Local & $-0.234865$ & $-0.039951$ & $-0.181540$ & $0.371342$ & $0.028526$ & $0.064507$ & $-0.146393$ & \textemdash \\
$f_m$, $\Gamma_i=0$ & $-0.222630$ & $-0.073393$ & $-0.123343$ & $0.608331$ & $-0.036419$ & $0.371587$ & $-0.251689$ & \textemdash \\
$f_m$, Single log. & $-0.204477$ & $-0.010239$ & $-0.208696$ & $0.129777$ & $0.010790$ & $-0.313462$ & $0.237118$ & \textemdash \\
$f_\ell$, No logarithms & $-0.209855$ & $-0.018314$ & $-0.199330$ & $0.213916$ & $0.039724$ & $-0.182696$ & \textemdash & \textemdash \\
$f_C$, No logarithms & $-0.236356$ & $-0.033688$ & $-0.189378$ & $0.186486$ & $0.050345$ & $-0.140547$ & $0.407419$ & \textemdash \\
$f_m$, No logarithms & $-0.153137$ & $-0.098202$ & $-0.023819$ & $0.252124$ & $-0.008332$ & $0.073998$ & $-0.180526$ & \textemdash \\
$f_\ell$ & $-0.237109$ & $-0.040613$ & $-0.179245$ & $0.379936$ & $0.005554$ & $0.043328$ & \textemdash & \textemdash \\
$f_{mQ}$ & $-0.234888$ & $-0.039350$ & $-0.182626$ & $0.367808$ & $0.034488$ & $0.041982$ & $-0.159989$ & \textemdash \\
$f_{00}$ & $-0.235172$ & $-0.037370$ & $-0.182425$ & $0.378269$ & $0.017534$ & $0.032970$ & $-0.052189$ & \textemdash \\
$f_5$ & $-0.225786$ & $-0.023190$ & $-0.195431$ & $-0.284150$ & $-0.034588$ & $0.043956$ & \textemdash & \textemdash \\
$f_m^{\,v}$ & $-0.234953$ & $-0.039844$ & $-0.181752$ & $0.370956$ & $0.028914$ & $0.052253$ & $-0.154527$ & $0.006726$ \\
\bottomrule\end{tabular}
\end{table}
\begin{table}[htbp]\centering
\caption{Fit to the 53 observations left after omitting the seven cross sections at $Q^2>4\,\gev^2$.}\label{tab:parameters_high}
\footnotesize\setlength{\tabcolsep}{2pt}
\begin{tabular}{lrrrrrrrr}\toprule
Shape & $a_0$ & $a_1$ & $a_2$ & $b_0$ & $b_1$ & $b_2$ & $c$ & $\kappa_v$ \\\midrule
$f_m$ & $-0.234484$ & $-0.040140$ & $-0.180865$ & $0.374907$ & $0.028085$ & $0.054525$ & $-0.148454$ & \textemdash \\
$f_m$, Common & $-0.234517$ & $-0.040240$ & $-0.180753$ & $0.375038$ & $0.027841$ & $0.058812$ & $-0.146704$ & \textemdash \\
$f_m$, Local & $-0.234585$ & $-0.040458$ & $-0.180507$ & $0.375333$ & $0.027265$ & $0.067516$ & $-0.143005$ & \textemdash \\
$f_m$, $\Gamma_i=0$ & $-0.227792$ & $-0.068996$ & $-0.134439$ & $0.584157$ & $-0.027711$ & $0.333800$ & $-0.238892$ & \textemdash \\
$f_m$, Single log. & $-0.209730$ & $-0.014754$ & $-0.207750$ & $0.114793$ & $-0.009082$ & $-0.314700$ & $0.266328$ & \textemdash \\
$f_\ell$, No logarithms & $-0.216271$ & $-0.020176$ & $-0.197854$ & $0.176545$ & $0.035383$ & $-0.179444$ & \textemdash & \textemdash \\
$f_C$, No logarithms & $-0.236647$ & $-0.034228$ & $-0.188767$ & $0.190270$ & $0.051417$ & $-0.137851$ & $0.426630$ & \textemdash \\
$f_m$, No logarithms & $-0.212264$ & $-0.019710$ & $-0.203236$ & $0.227786$ & $0.005096$ & $-0.217986$ & $0.187338$ & \textemdash \\
$f_\ell$ & $-0.236880$ & $-0.039388$ & $-0.180225$ & $0.382951$ & $0.010670$ & $0.039840$ & \textemdash & \textemdash \\
$f_{mQ}$ & $-0.234519$ & $-0.039126$ & $-0.182455$ & $0.372389$ & $0.035907$ & $0.042227$ & $-0.157136$ & \textemdash \\
$f_{00}$ & $-0.226868$ & $-0.068893$ & $-0.149041$ & $0.519377$ & $-0.090859$ & $0.142239$ & $0.288402$ & \textemdash \\
$f_5$ & $-0.226099$ & $-0.023406$ & $-0.195380$ & $-0.282427$ & $-0.034104$ & $0.042448$ & \textemdash & \textemdash \\
$f_m^{\,v}$ & $-0.236104$ & $-0.045568$ & $-0.174762$ & $0.380981$ & $0.012855$ & $0.077187$ & $-0.171927$ & $0.071777$ \\
\bottomrule\end{tabular}
\end{table}
\begin{table}[htbp]\centering
\caption{Fit to the 51 observations left after omitting the nine NE4 cross sections.}\label{tab:parameters_ne4}
\footnotesize\setlength{\tabcolsep}{2pt}
\begin{tabular}{lrrrrrrrr}\toprule
Shape & $a_0$ & $a_1$ & $a_2$ & $b_0$ & $b_1$ & $b_2$ & $c$ & $\kappa_v$ \\\midrule
$f_m$ & $-0.232428$ & $-0.043694$ & $-0.182702$ & $0.423996$ & $-0.019747$ & $0.025578$ & $0.061704$ & \textemdash \\
$f_m$, Common & $-0.232508$ & $-0.043730$ & $-0.182541$ & $0.423855$ & $-0.019583$ & $0.030144$ & $0.062492$ & \textemdash \\
$f_m$, Local & $-0.232673$ & $-0.043810$ & $-0.182198$ & $0.423574$ & $-0.019301$ & $0.039413$ & $0.064188$ & \textemdash \\
$f_m$, $\Gamma_i=0$ & $-0.246583$ & $-0.047528$ & $-0.148207$ & $0.488962$ & $0.059617$ & $0.299138$ & $-0.333552$ & \textemdash \\
$f_m$, Single log. & $-0.195601$ & $-0.018406$ & $-0.211602$ & $0.144648$ & $-0.006220$ & $-0.315137$ & $0.156420$ & \textemdash \\
$f_\ell$, No logarithms & $-0.199210$ & $-0.027527$ & $-0.204960$ & $0.242281$ & $0.005275$ & $-0.202855$ & \textemdash & \textemdash \\
$f_C$, No logarithms & $-0.241463$ & $-0.031506$ & $-0.184457$ & $0.175115$ & $0.062910$ & $-0.123416$ & $0.426628$ & \textemdash \\
$f_m$, No logarithms & $-0.200391$ & $-0.026633$ & $-0.204633$ & $0.243523$ & $0.003890$ & $-0.204956$ & $0.030869$ & \textemdash \\
$f_\ell$ & $-0.230545$ & $-0.048318$ & $-0.178379$ & $0.420584$ & $-0.025874$ & $0.046951$ & \textemdash & \textemdash \\
$f_{mQ}$ & $-0.232489$ & $-0.043928$ & $-0.182074$ & $0.424842$ & $-0.022265$ & $0.030638$ & $0.064807$ & \textemdash \\
$f_{00}$ & $-0.230273$ & $-0.050389$ & $-0.176418$ & $0.427341$ & $-0.032827$ & $0.053357$ & $0.020758$ & \textemdash \\
$f_5$ & $-0.220547$ & $-0.031884$ & $-0.196165$ & $-0.292914$ & $0.003187$ & $0.011712$ & \textemdash & \textemdash \\
$f_m^{\,v}$ & $-0.232409$ & $-0.043568$ & $-0.182828$ & $0.423777$ & $-0.019363$ & $0.025131$ & $0.061993$ & $-0.001440$ \\
\bottomrule\end{tabular}
\end{table}
\begin{table}[htbp]\centering\small
\caption{Denominator coefficients of the pole form $f_5$ for the same fits.}\label{tab:parameters_pole}
\begin{tabular}{lrrr}\toprule
Fit sample & $r_0$ & $r_1$ & $r_2$ \\\midrule
All observations & $0.005000$ & $0.005000$ & $0.806778$ \\
Omit high $Q^2$ & $0.005000$ & $0.005000$ & $0.796310$ \\
Omit NE4 & $0.005000$ & $0.946583$ & $0.562821$ \\
\bottomrule\end{tabular}
\end{table}
\FloatBarrier

\clearpage
\section{Matching Elastic and Transition Currents}
\label{app:joint}

\subsection{What an elastic current must supply}

The three Born amplitudes of Sec.~\ref{sec:refborn} serve as constraints on the total current. In this way the quark counting powers, the hierarchy of helicity flips and the evolution of the six-quark operators enter before any separation into hadronic mechanisms. Let $x=Q^2$, $\eta=x/(4M_d^2)$ and $x_*=1.61\,\gev^2$. Write $A(x)$ for the matrix taking $\boldsymbol H$ into $\boldsymbol G$ in Eq.~\eqref{eq:forms}, including its prefactor, and $K=A^{-1}$. The residual $\boldsymbol R$ and the missing multipoles $\boldsymbol d$ are
\begin{equation}
 \boldsymbol R=\boldsymbol H^{\rm fit}-\boldsymbol H^{\rm IA}
                    -\boldsymbol H^{\pi},\qquad
 \boldsymbol d=A\boldsymbol R=(d_C,d_M,d_Q)^{\mathsf T}.
 \label{eq:match}
\end{equation}
Here IA includes the nucleon-sector probability and the momentum and spin transformations. The pion charge includes the leading dilation and Wigner rotation. The sign of the fitted helicity amplitudes is kept throughout. In the Breit frame the reduced on-shell current that supplies $\boldsymbol d$ has the following spin matrix elements, in order $m=+1,0,-1$ along $\dq$,
\begin{align}
 \delta J^0&=d_C\,\mathbf 1+\tfrac{2}{3}\eta\,d_Q\,\mathrm{diag}(-1,2,-1),\nonumber\\
 \delta\boldsymbol J&=i(\boldsymbol S\times\dq)\,d_M/(2M_d).
 \label{eq:current}
\end{align}
Here $\boldsymbol S$ is the spin-one generator. This current satisfies $q_\mu\delta J^\mu=0$ for elastic Breit kinematics. A dynamical current for breakup would also have to satisfy the continuity equation with the interaction. In particular, this elastic construction leaves the transverse transition matrix elements undetermined.

For $f_m$ the static input is $\boldsymbol d(0)=(0.040395,0.112447,0.339312)^{\mathsf T}$. The first entry restores the total charge to one, the second restores the static magnetic moment, and the third is the remaining quadrupole deficit after the pion correction $0.802238$. At $x_*$ the same comparison gives
\begin{align}
 10^3\boldsymbol R&=(-0.68432,-0.26835,-1.09040)^{\mathsf T},\nonumber\\
 10^3\boldsymbol d&=(-0.33677,1.36502,8.28681)^{\mathsf T}.
 \label{eq:vals}
\end{align}
The charge correction changes sign between zero and $x_*$, while the two other corrections remain positive at the sampled transfers. The last row of $K$ gives
\begin{equation}
 R_2=\frac{\eta}{1+\eta}\left[d_C-d_M-(1+2\eta/3)d_Q\right].
 \label{eq:quadr}
\end{equation}
In units of $10^{-3}$ the three terms are $-0.03458$, $-0.14014$ and $-0.91568$. The quadrupole term supplies $83.98\%$ of the signed residual. This fraction ranges from $81.34\%$ to $86.17\%$ over five elastic inputs and two prescriptions for the kinematic boost of the pion charge. The inputs are $f_m$, $f_{mQ}$ and the magnetic, $H_{00}$ and $H_{1,-1}$ curvature forms with radii $0.5$, $0.3$ and $0$ fm, respectively. The fraction refers to a linear identity in the chosen basis. It carries no probability interpretation.

The size of the missing rank-two term can be tested without assuming a magnetic form factor. Any remaining discrepancy $\boldsymbol r$ after arbitrary corrections to $G_C$ and $G_M$ alone satisfies $A_Q\boldsymbol r=d_Q$, where $A_Q$ is the last row of $A$. Orthogonal projection therefore gives
\[
 \min\|\boldsymbol r\|_2=|d_Q|/\|A_Q\|_2=0.95646\times10^{-3}
       =0.7273\,\|\boldsymbol R\|_2
\]
for $f_m$ at $x_*$. The fraction ranges from 0.669 to 0.767 for the same inputs. This Euclidean norm measures an amplitude mismatch. Experimental errors and their correlations would be needed for a statistical exclusion.

\subsection{Testing the momentum dependence away from the matching point}

Consider two common scalar functions multiplying two fixed vectors in multipole space. If they reproduce $\boldsymbol d(0)$ and $\boldsymbol d(x_*)$, all predicted vectors lie in the plane through these two vectors and the origin. At $x>0$ a unit normal in helicity space is
\[
 \boldsymbol n(x)=
 \frac{K(x)\boldsymbol d(0)\times K(x)\boldsymbol d(x_*)}
 {\|K(x)\boldsymbol d(0)\times K(x)\boldsymbol d(x_*)\|_2}.
\]
The irreducible relative discrepancy $|\boldsymbol n\cdot\boldsymbol R|/\|\boldsymbol R\|_2$ is $9.12\%$, $1.33\%$ and $1.78\%$ at $x=1.20$, 1.49 and $2.00\,\gev^2$, respectively. At the first point it is $4.89$--$13.17\%$ for the other inputs. The restriction is on the number of shared momentum dependences in this basis. A single microscopic operator can have several independent radial matrix elements.

For a concrete test take the triplet length $r_t=0.41356$ fm of the strong interaction\cite{dbs} and set $\beta_t=\sqrt{3/2}\,r_t$. The first two oscillator structures give the trial
\begin{equation}
 d_i^{\rm tr}(x)=F_q(x)e^{-z}\big[d_i(0)+a_i z L_i(x)\big],
 \qquad z=\frac{5\beta_t^2 x}{24(\hbar c_{\rm light})^2},\qquad i=C,M,Q .
 \label{eq:osc}
\end{equation}
Here $F_q(x)=(1+x/\Lambda_q^2)^{-1}$ with $\Lambda_q=1$ GeV. The constant and $z$ terms are motivated by the diagonal and transition oscillator matrix elements of Ref.~\refcite{dbs06}. Their shapes are tested as effective on-shell functions. The factors $a_i$ are independent isoscalar coefficients. For $L_i=1$, matching at $x_*$ gives $(-0.02190,-0.03619,-0.06433)$. The capture amplitude does not enter: it is isovector, whereas these coefficients are isoscalar.

To test the effect of the interaction range, let $g(r)=r[1-2r^2/(3r_t^2)]\exp[-r^2/(2r_t^2)]$ be the radial direction of the DBS triplet projector. For the reduced DBS waves $u_d,w_d$ put $y=r\sqrt{x/(1+\eta)}/(2\hbar c_{\rm light})$. A second trial includes the scalar and quadrupole projections of the Fourier phase,
\begin{align}
 L_C=L_M&=\frac{\int dr\,g u_d j_0(y)}{\int dr\,g u_d},\nonumber\\
 L_Q&=\frac{60(\hbar c_{\rm light})^2}{x}
       \frac{\int dr\,g w_d j_2(y)}{\int dr\,g w_d r^2}.
 \label{eq:rad}
\end{align}
Both tend to one since $j_2(y)=y^2/15+O(y^4)$. The three strengths are matched again at $x_*$ with the static moments fixed. The extra powers of momentum in Eq.~\eqref{eq:osc} describe finite-range corrections. This prescription does not derive the current by gauging the strong interaction.

\begin{table}[htbp]\centering
\caption{Elastic double flip in units of $10^{-3}$. The last two columns give the relative Euclidean error of the entire helicity vector. The matching row contains no prediction.}\label{tab:iso}
\small\begin{tabular}{crrrrr}\toprule
$x$ ($\gev^2$)&Required $R_2$&$L_i=1$&Eq.~\eqref{eq:rad}&$L_i=1$&Eq.~\eqref{eq:rad}\\\midrule
1.20&$-1.206$&$-2.030$&$-1.715$&63.7\%&149.3\%\\
1.49&$-1.155$&$-1.319$&$-1.245$&12.5\%&29.1\%\\
1.61&$-1.090$&$-1.090$&$-1.090$&---&---\\
2.00&$-0.862$&$-0.562$&$-0.708$&28.4\%&54.4\%\\\bottomrule
\end{tabular}
\end{table}
The overlap improves the double flip at all three comparison points, yet worsens the simultaneous description. In particular, at $1.20\,\gev^2$ the required $d_C$ is close to zero. Using the same overlap for charge and magnetization misses this cancellation. The three points check the momentum dependence against the same elastic fit. They share its uncertainties.
\FloatBarrier
\subsection{From thermal capture to the two-photon integral}

The isovector $M1$ operator changes isospin from zero to one. The conventional impulse, pion and $N\Delta$ amplitudes are retained, and only the two mixed terms in Eq.~\eqref{eq:joint} are replaced. The constructive capture calibration fixes their combined fractional addition to the conventional amplitude at $\sqrt{334.2/301.08024}-1=0.053567$. Thus the capture cross section is input. It leaves $c_M$ free. Equal reduced couplings give $c_+=g_2/(g_1+g_2)=0.511839$ with the strengths used in Eq.~\eqref{eq:mixfull}.

For each photon put $t=Q_i^2$, $q_B^2=t+\omega_B^2$, with
$\omega_B=(W^2-M_d^2)/\sqrt{2(W^2+M_d^2)+t}$.
Here $W$ is the intermediate pair mass and $q_\gamma$ denotes $q_B$ at $W=m_p+m_n$, $t=0$. For a compact width $\beta$ define the ratio to the original form with $b=0.467$ fm,
\begin{equation}
 U_\beta(W,t)=
 \exp\!\left[-\frac{5(\beta^2-b^2)(q_B^2-q_\gamma^2)}
 {24(\hbar c_{\rm light})^2}\right].
 \label{eq:width}
\end{equation}
The mixed amplitudes $M_1,M_2$ in Eq.~\eqref{eq:joint} already contain $F_b$. In trial $G$ each is multiplied by $U_\beta$ with $\beta=0.575$ fm. In trial $F$ each is multiplied by $F_q(t)$. A further trial, $TS$, uses $U_{\beta_t}$ on $P_s\leftarrow Q_t$ and $U_{\beta_s}$ on $Q_s\leftarrow P_t$, with $\beta_s=\sqrt{3/2}\,(0.430\,\mathrm{fm})$. This assigns the width of each strong vertex to its compact leg. Trial $TSF$ includes $F_q(t)$ on both terms. All four trials use $c_+$ and preserve the real-photon normalization. They test effective matrix elements. The separate one-body quark current in Appendix~\ref{app:threshold} is never added to them.

In each SLAC bin the factors multiply the amplitudes before taking the modulus squared and integrating over $E_{np}$. The higher partial waves are retained. For the absorptive part the two vertices have virtualities $t_1$ and $t_2$, and the second amplitude is conjugated. If $V$ denotes the conventional transition and $J$ its mixed addition, the change of the integrand contains
\[
 J(t_1)V(t_2)^*+V(t_1)J(t_2)^*+J(t_1)J(t_2)^* .
\]
The last term is quadratic in the transition current within the same absorptive amplitude. Equation~\eqref{eq:todd} still retains only its interference with the external Born amplitude.

\begin{table}[htbp]\centering
\caption{Same transition in capture, breakup and absorptive TPE. $X$ is the diagonal sum for the eight threshold bins. The rate is the average over $E_{np}<10$ MeV at $1.61\,\gev^2$ in $\mathrm{fb}/(\mathrm{sr}\,\mev)$; the measured value is $1.075\pm0.395$. The next three columns are shifts in percentage points relative to the conventional current. The last column adds the low singlet shift to the conventional $-0.30253\%$ at the reference phases.}\label{tab:joint}
\small\begin{tabular}{lrrrrrr}\toprule
Current&$X$&Rate&$\Delta T_{11}$&$\Delta C^L_{21}$&$\Delta C^L_{22}$&$C^L_{22}$ (\%)\\\midrule
Conventional&255.75&4.00&0&0&0&$-0.30253$\\
Original $c_M=3.24519$&26.92&0.22&2.04029&2.21669&$-0.68908$&$-0.99161$\\
$G$&8.44&0.39&1.67229&1.51532&$-0.64978$&$-0.95231$\\
$F$&8.10&0.37&1.48145&1.37769&$-0.56552$&$-0.86805$\\
$TS$&73.55&0.55&2.79819&3.09386&$-0.92824$&$-1.23077$\\
$TSF$&17.77&1.11&0.96719&0.69902&$-0.42611$&$-0.72864$\\\bottomrule
\end{tabular}
\end{table}

In $G$ the linear and quadratic shifts of $C^L_{22}$ are $-0.33897$ and $-0.31081$ percentage points. In $F$ they are $-0.30483$ and $-0.26068$. The difference between the two prescriptions grows from 0.01139 for $E_{np}<10$ MeV to 0.08426 percentage points for $E_{np}<130$ MeV. Thus $86.5\%$ of this difference comes from above the threshold bin. At the $1.61\,\gev^2$ bin the two predictions are 0.386 and 0.375 against $1.075^{+0.395}_{-0.395}$ in $\mathrm{fb}/(\mathrm{sr}\,\mev)$. Both underestimate that bin despite small total $X$.

Replacing the resonance propagator by its thermally matched relativistic alternative changes the shifts by less than 0.00015 percentage points. Using the squared three-momentum in the monopole, with the thermal normalization restored, gives $-0.86534\%$ in place of $-0.86805\%$.

\subsection{Which elastic combination enters the spin trace?}

Let $E_\perp$ denote the reduced charge for $m=\pm1$ in the Breit frame. By the angular condition and Eq.~\eqref{eq:forms},
\begin{equation}
 E_\perp=G_C-\tfrac23\eta G_Q
 =H_{11}+H_{1,-1}
 =\frac{H_{00}+2s_H H_{10}+2\eta H_{1,-1}}{1+2\eta}.
 \label{eq:perp}
\end{equation}
At $x_*$, $10^3E_\perp=-4.32263$ and $10^3\Delta E_\perp=-0.96886$. The three terms in the latter sum are $-0.55689$, $-0.20892$ and $-0.20305$. Hence the largest missing helicity amplitude contributes only $21.0\%$ of the missing diagonal charge. The two projections in Eqs.~\eqref{eq:quadr} and~\eqref{eq:perp} answer different questions.

In Eq.~\eqref{eq:todd}, $C^L_{22}$ selects the interference between the $+1$ and $-1$ columns of the scattering matrix. In either Born column the diagonal entry is proportional to $E_\perp$, the row with recoil spin zero is proportional to $G_M$, and the opposite extreme row vanishes. Linearity in $B_h$ at fixed change of the cut therefore gives
\begin{equation}
 \Delta C^L_{22}\ \text{(percentage points)}
       =\frac{k_E E_\perp+k_M G_M}{S}.
 \label{eq:bridge}
\end{equation}
Here $S$ is the reduced Born cross section in Sec.~2. The coefficients include the factor 100 and the kinematic ratio $S/D_B$. They follow by taking the diagonal and single-flip entries of $B_h$ separately in the numerator, keeping its full norm in the denominator. The pairs $(k_E,k_M)$ are $(0.00961949,0.000114639)$ for $G$ and $(0.00837257,0.000103022)$ for $F$. Keeping the cut fixed, the two coefficients in each pair reproduce all five Born projections. For $f_m$ the charge and magnetic terms give $-0.65109+0.00131$ in $G$ and $-0.56669+0.00117$ in $F$. The transition inside the cut is magnetic in both cases. Its interference is dominated by the elastic charge. The magnetic form factor still enters the denominator.

\begin{figure}[htbp]\centering
\includegraphics[width=\textwidth]{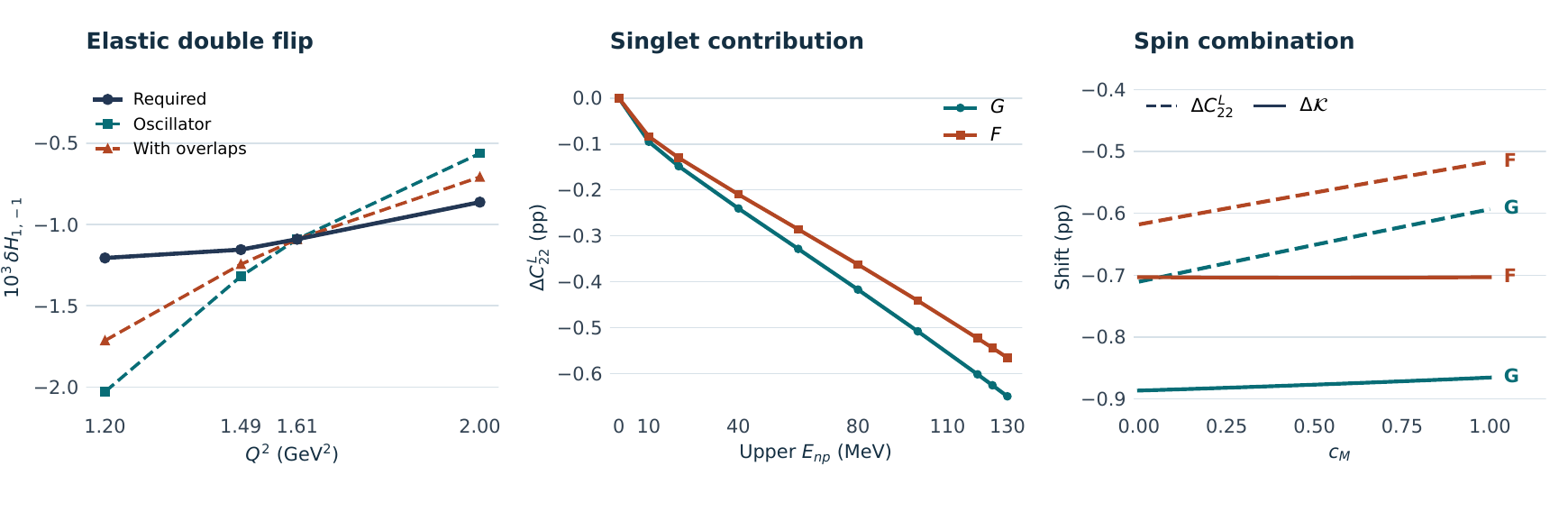}
\caption{Left, the required double flip and the two isoscalar trials matched at $1.61\,\gev^2$. Lines guide the eye. Center, cumulative singlet shifts for the two transition shapes. Right, the effect of sharing the thermal amplitude between the two magnetic transitions. The solid curves show the combination of Eq.~\eqref{eq:comb}. All spin shifts use $f_m$ and the same conventional reference.}
\label{fig:bridge}
\end{figure}

\subsection{Separating momentum dependence from transition strength}

With the thermal strength fixed, each singlet shift $p_m(c_M)=\Delta C^L_{2m}$ is quadratic in $c_M$. The two prescriptions overlap in $p_2$ for $0\le c_M\le1$, the same-sign range including its endpoints. To reduce the effect of this freedom, define
\begin{equation}
 \mathcal K=C^L_{21}+\lambda C^L_{22},\qquad
 \lambda=-\frac{p'_{1,F}(1/2)}{p'_{2,F}(1/2)}=3.68145 .
 \label{eq:comb}
\end{equation}
The coefficient is fixed once with $f_m$ and $F$. It cancels the first derivative of the shift at equal sharing. For $F$ the remaining change from the midpoint is $0.003871(c_M-1/2)^2$ percentage points. Taking the exact extrema of both quadratics gives
\[
\begin{array}{c|cc}
 &\Delta C^L_{22}&\Delta\mathcal K\\\hline
 G&[-0.71070,-0.59353]&[-0.88662,-0.86558]\\
 F&[-0.61807,-0.51694]&[-0.70424,-0.70327]
\end{array}
\]
in percentage points. At fixed $f_m$ the gap for $\Delta\mathcal K$ is 0.16134. For each of the five Born choices held common to both currents the gap is at least 0.12821. Allowing the Born choice to vary independently between the two hypotheses gives overlap. Moreover, the conventional reference is theoretical. The experiment would measure $\mathcal K$ itself. Equal independent experimental errors are amplified by $\sqrt{1+\lambda^2}=3.815$, reducing the nominal 0.16134 to an equivalent single-component gap of 0.04229. A full prediction requires the omitted contributions to both correlations and the experimental covariance.

\begin{table}[htbp]\centering
\caption{Separation $g_C$ in percentage points for conventional versus mixed $C^L_{22}$. Negative values give overlap. Each row uses the same high-mass sets as Sec.~\ref{sec:spinmain}. The original row varies $c_M$ between the split calibrations. The next three use $c_+$.}\label{tab:gaps}
\small\begin{tabular}{lrrr}\toprule
Low-mass input&Primary&Extended&Widest\\\midrule
Original split&$+0.09707$&$+0.03295$&$-0.01455$\\
$G$&$+0.17344$&$+0.10932$&$+0.06183$\\
$F$&$+0.09014$&$+0.02601$&$-0.02148$\\
$TSF$&$-0.04769$&$-0.11181$&$-0.15931$\\
$G$ or $F$, $0\le c_M\le1$&$+0.04212$&$-0.02201$&$-0.06950$\\\bottomrule
\end{tabular}
\end{table}

In Table~\ref{tab:gaps} the low-mass singlet is replaced for each Born input separately, including the variation of the resonance propagator. The common higher contributions for the same Born input are then added, and only afterwards is the outer envelope formed. For example, the primary conventional interval is $[-0.46040,0.01108]\%$ and the $TSF$ interval is $[-0.98522,-0.41271]\%$. The $TSF$ prescription has a larger threshold sum than $G$ or $F$, so its inclusion is a test of the assigned strong widths. The data used here provide no probability for these alternatives. A full theoretical uncertainty cannot be inferred from the table. The measurements most directly relevant to this comparison would constrain the singlet strength above 10 MeV and the independent isoscalar charge and quadrupole response near the magnetic minimum.

The external vertex can also be varied by itself. If only the Born vertex is replaced by the one fitted with the CD-Bonn TPE amplitudes, the shifts of \(C^L_{22}\) become \(-0.749\pm0.107\) for \(G\) and \(-0.652\pm0.093\) for \(F\). Their paired difference is \(0.097\pm0.014\) percentage points, because the errors are strongly correlated. This variation covers the elastic fit only. Conversely, the ordinary TPE amplitude hardly imitates a Born correction at this point: its projection on the three real form factors has the helicity norm \(0.031\times10^{-3}\) and changes the residual norm of DBS with the pion charge by 1\%, while 6--7\% of the norm of the TPE amplitude lies outside the space of real or complex Born vertices.

\FloatBarrier
\section{Elastic Current at High Transfer}
\label{app:high}

At \(1.61\,\gev^2\) the elastic residual depends on the nuclear potential (Appendix~\ref{app:magzero}). This appendix examines how this changes with momentum transfer, whether the sample measures the counting power, and from which transfer the tested nuclear currents fail for a common reason.

\subsection{Predictions from lower transfers}
Only the points below a cut \(Q^2_{\rm cut}\) are fitted, and the residual sum is computed on the points above it (Table~\ref{tab:hold}). Above \(2\,\gev^2\) these are cross sections only. The fits below the cut have several minima; the table refers to the lowest one. The form \(f_m\) with logarithms predicts all four groups within 1.0--1.6 standard deviations on average. For comparison the quark-based form was replaced by each of five nuclear currents with the pion charge and with smooth corrections to \(G_C,G_M,G_Q\) that have six or nine coefficients and a falloff \(Q^{-10}\), \(Q^{-12}\) or exponential in \(Q^2\). These corrected currents describe the full sample as well as the quark-based forms in most cases (83.6--94 for 28 of 30 combinations), but their predictions from lower transfers are not stable. The helicity hierarchy and the power falloff thus supply useful information beyond the number of parameters.

\begin{table}[htbp]
\tbl{Residual sums on the points above \(Q^2_{\rm cut}\) (in \(\gev^2\)) after a fit below it; in parentheses the number of points. The last rows give the range over five potentials. The unfitted currents include the pion charge and TPE.\label{tab:hold}}{\setlength{\tabcolsep}{4.5pt}\begin{tabular}{lrrrrr}\toprule
&All (60)&2.5 (14)&3.0 (11)&3.5 (8)&4.0 (7)\\\midrule
\(f_m\), logarithms&83.92&37.1&19.1&8.1&6.9\\
\(f_m\), none&128.57&462.8&314.5&26.5&21.9\\
\(f_C\), none&81.64&33.1&19.6&14.0&7.3\\
\(f_{00}\), none&88.87&65.7&24.7&16.2&13.3\\
\(G_Q\) curvature, none&86.72&70.5&69.0&6.8&6.6\\\midrule
Nuclear, 6 fitted coefficients&87--132&---&\(22\)--\(5\cdot10^4\)&9--730&---\\
Nuclear, 9 fitted coefficients&84--94&---&\(30\)--\(2\cdot10^5\)&13--164&---\\
Nuclear, unfitted&492--3315&171--603&167--509&121--153&59--94\\
\bottomrule\end{tabular}}
\end{table}

\subsection{Does the sample measure the counting power?}
All three amplitudes are multiplied by \([2x_0/(x+x_0)]^{(n-10)/2}\), so that \(H_i\sim Q^{-(n+i)}\) up to logarithms, and the seven coefficients are refitted at each \(n\). Table~\ref{tab:power} shows that the counting value \(n=10\) gives the lowest sum for \(f_m\) with logarithms between 6 and 12 and for \(f_C\) without them. Slower falloff also worsens the prediction of the eight points above \(3.5\,\gev^2\): for \(f_m\) the sums are 31, 39, 8.1, 7.5 and 7.4 at \(n=8\)--12. The upper side is open: \(f_m\) gives 84.84 at \(n=13\). The other forms prefer other values, and \(f_{00}\) with logarithms allows even \(n=7\). In \(f_m\) without logarithms the value \(n=10\) is a local maximum of the residual sum; \(n=13\) gives 86.89. A logarithm and a power are thus partly interchangeable over the measured interval, and the comparison of 83.92 with 128.57 holds for the fixed power.

\begin{table}[htbp]
\tbl{Residual sum on 60 points for a nominal power \(H_{00}\sim Q^{-n}\).\label{tab:power}}{\begin{tabular}{lrrrrrr}\toprule
Form&\(n=7\)&8&9&10&11&12\\\midrule
\(f_m\), logarithms&169.18&93.81&86.75&83.92&86.39&86.65\\
\(f_m\), none&96.77&101.62&114.64&128.57&111.71&99.31\\
\(f_C\), none&115.46&98.50&85.00&81.64&84.65&91.90\\
\(f_{00}\), logarithms&86.57&87.78&90.30&90.48&87.95&84.75\\
\(f_{00}\), none&110.56&112.95&104.89&88.87&90.58&83.80\\
\(G_Q\) curvature, none&114.77&92.01&85.10&86.72&91.98&91.52\\
\bottomrule\end{tabular}}
\end{table}

What the data do fix is the effective power \(p_{\rm eff}=-d\ln\sqrt A/d\ln Q\) of the forward structure function. It is 5.2--5.5 at 2, 6.9--7.2 at 3 and 7.9--8.6 at \(4\,\gev^2\) for 22 combinations of form and \(n\) with residual sums below 94, and 7.6--8.5 on average from 3 to \(6\,\gev^2\). It grows towards ten but has not reached it. The finite scales \(4d_D\) and \(x_0\) of the adopted form delay the asymptotic regime. Agreement with the counting rule at these transfers is therefore a statement about the complete form, not a measurement of the exponent.

\subsection{Common part of the residual}
\begin{figure}[htbp]
\centering\includegraphics[width=\textwidth]{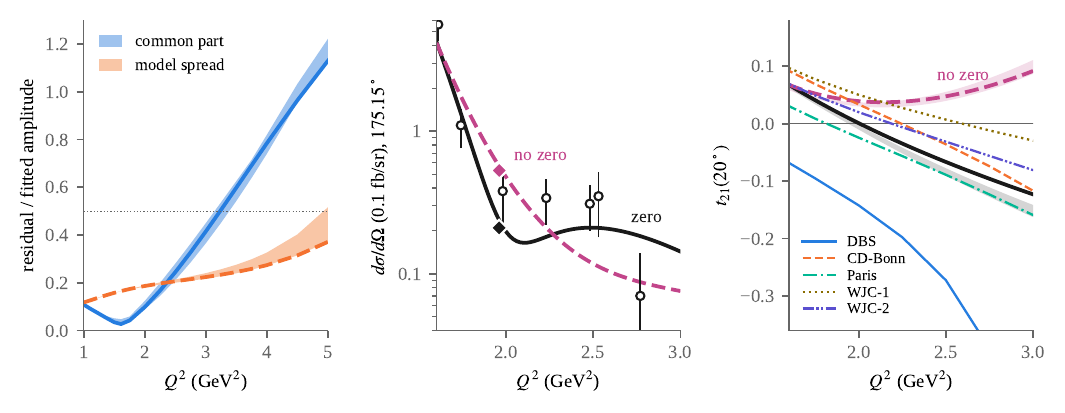}
\caption{Left: common part \(r_{\rm com}\) and spread \(r_{\rm spr}\) of the elastic residual for five nuclear currents with the pion charge; lines, \(f_m\); bands, four forms. Center: backward cross section for the two solutions of \(f_m\) without TPE (lines) and at \(1.98\,\gev^2\) with TPE (diamonds, shifted slightly to the left); circles, NE4. Right: \(t_{21}\) at \(20^\circ\) for the two solutions, with bands for six TPE inputs, and for five nuclear currents with the pion charge.}\label{fig:high}
\end{figure}

Let \(\boldsymbol R_k(x)=\boldsymbol H^{\rm fit}-\boldsymbol H^{\rm IA}_k-\boldsymbol H^{\pi}_k\) for the potential \(k\) (DBS, Paris, WJC-2, CD-Bonn, WJC-1), \(\bar{\boldsymbol R}\) the mean over the five and
\begin{equation}
 r_{\rm com}=\frac{\|\bar{\boldsymbol R}\|_2}{\|\boldsymbol H^{\rm fit}\|_2},\qquad
 r_{\rm spr}=\frac{1}{\|\boldsymbol H^{\rm fit}\|_2}\Big[\tfrac15\sum_k\|\boldsymbol R_k-\bar{\boldsymbol R}\|_2^2\Big]^{1/2}.
 \label{eq:common}
\end{equation}
Near \(1.6\,\gev^2\) \(r_{\rm com}\) is only 0.03--0.05 while \(r_{\rm spr}=0.16\)--0.17, and the residuals of different potentials can point in opposite directions. With growing transfer the common part rises almost linearly (left panel of Fig.~\ref{fig:high}). At \(3\,\gev^2\) all pairs of residual vectors have a cosine of at least 0.74. Table~\ref{tab:scale} gives the transfers at which the common part exceeds the spread, at which it reaches half of the amplitude, and at which every single potential misses more than half.

\begin{table}[htbp]
\tbl{Characteristic transfers in \(\gev^2\). The brackets give 95\% ranges from sampling the coefficients with errors scaled by \((\chi^2/\nu)^{1/2}\). The lower part gives ranges of the central values over the four forms under one change of the nuclear input.\label{tab:scale}}{\setlength{\tabcolsep}{5pt}\begin{tabular}{lccc}\toprule
&\(r_{\rm com}=r_{\rm spr}\)&\(r_{\rm com}=1/2\)&All \(\|\boldsymbol R_k\|>\frac12\|\boldsymbol H\|\)\\\midrule
\(f_m\), logarithms&2.36 [1.95, 2.55]&3.24 [3.00, 3.35]&4.22 [3.69, 4.40]\\
\(f_C\), none&2.23 [2.09, 2.33]&3.15 [3.07, 3.21]&4.06 [3.84, 4.21]\\
\(f_{00}\), none&2.30 [1.81, 2.49]&3.21 [2.94, 3.30]&3.85 [3.53, 3.94]\\
\(G_Q\) curvature, none&2.52 [1.96, 2.80]&3.39 [3.00, 3.52]&4.41 [3.58, 4.48]\\
\(f_m\) with TPE, both solutions&2.13--2.35&3.11--3.23&3.79--4.14\\\midrule
One potential omitted&1.90--2.62&3.04--3.74&3.38--4.41\\
Nucleon form factors of Ref.~\refcite{kelly}&2.22--2.48&3.12--3.35&3.84--4.38\\
Dipole nucleon form factors&2.60--3.15&3.43--3.74&4.17--4.92\\
No pion charge&below 1.6&3.48--4.17&4.45--5.77\\
\bottomrule\end{tabular}}
\end{table}

The kinematic corrections of the pion charge enter Table~\ref{tab:scale} as constant factors, calculated for DBS at \(1.61\,\gev^2\). If they are calculated at each transfer and for each potential, the three columns for the four forms become 2.28--2.72, 3.24--3.54 and 3.94--4.65 \(\gev^2\). With a pion cutoff of 0.85 or 1.0 GeV instead of 0.70 GeV the second column is 3.42--3.76 or 3.62--4.00 \(\gev^2\). The improved values are quoted in the main text.

With the soft cutoff the common residual has a definite tensor content. From \(2.5\,\gev^2\) on all five currents have a smaller \(G_Q\) than each of the four fits. At \(3\,\gev^2\) the missing fraction is 26--82\% for \(f_m\), 37--85\% for \(f_C\), 31--83\% for \(f_{00}\) and 6--77\% for the \(G_Q\) curvature. The sign of the missing \(G_C\) still depends on the potential. With a cutoff of 1.0 GeV the smallest of these fractions becomes negative for three of the four forms, so the deficit is not independent of the exchange current. This extends the result at \(1.61\,\gev^2\), where the quadrupole term dominates the DBS residual (Appendix~\ref{app:joint}) but changes sign for WJC-1 and WJC-2.

\subsection{What the scale means}
Reference~\refcite{helicity} joined a low-transfer parametrization to the asymptotic quark form at a fitted point \(Q^2_{\rm QCD}=3.50\,\gev^2\) (\(\chi^2=399\) for 200 data points). The present value 3.1--3.4~\(\gev^2\), or 3.2--3.5 with the improved pion factors, for \(r_{\rm com}=1/2\) is close to it. The two numbers rest partly on the same measurements and answer different questions, so their agreement does not amount to an independent confirmation.

The scale marks the failure of a specified set of nuclear currents. It is not yet the onset of explicit quark currents, for four reasons. (i) Without the pion charge the half-amplitude point moves to 3.5--4.2~\(\gev^2\). With a pion cutoff of 1.7 GeV it lies above 4.4~\(\gev^2\) or outside the interval, although for four of the five potentials the residual sum below \(2.5\,\gev^2\) then becomes 6 to 34 times larger. (ii) The one-body WJC-1 current with dipole nucleon form factors describes the eight cross sections above \(3.5\,\gev^2\) with a sum of 7.9, but gives 800 for the 46 points below \(2.5\,\gev^2\). A test must therefore use both regions. The lowest sum on all 60 points among the 45 unfitted combinations of potential, nucleon form factors and pion vertex is 343. (iii) A smooth switch from a nuclear current to \(f_m\) at a fitted transfer gives no boundary inside the sample: the optimum lies below \(1\,\gev^2\) for all five potentials, because \(f_m\) describes the whole interval and the nuclear currents do not. (iv) Above \(2.8\,\gev^2\) only forward cross sections exist, which constrain one combination of \(G_C\) and \(G_Q\).

The most complete published nucleon calculation of this type, the covariant spectator theory with interaction currents and adjusted off-shell nucleon form factors,\cite{gross_elastic} describes the data at lower transfer. For the three highest points of \(A\) measured in Hall A it reports \(\chi^2\) per point of 21.8, and above \(Q\simeq2.2\)--2.3 GeV no neutron charge form factor reproduces \(A\). Its off-shell functions may contain short-range dynamics that a quark model would describe explicitly. A demonstration that quark currents are needed would require a nuclear current consistent with its Hamiltonian that fails in several independent observables above \(3\,\gev^2\), first of all in \(t_{20}\) and \(t_{21}\).

\FloatBarrier

\section{Minimal Completion of the Nuclear Current}
\label{app:compl}

Appendix~\ref{app:high} measures what the tested nuclear currents lack. This appendix looks for the smallest addition that describes the 60 measurements. The argument has four steps.
\begin{enumerate}\itemsep0pt
\item The potentials are compared, and a lower bound on the missing amplitude is estimated without assuming its form.
\item Three contributions are added one at a time: two-photon exchange, a mixed nucleon--dibaryon current and a short-range term with the quark counting powers. For brevity it is called the quark term. The name refers to its assumed momentum dependence and does not identify its origin.
\item The contributions that would be counted twice are identified (Sec.~\ref{sec:single}), and the original wave functions are then compared with one added current (Sec.~\ref{sec:native}). This is the main result of the appendix.
\item The result is tested: cancellation at high transfer (Sec.~\ref{sec:canc}), predictions and breakup (Sec.~\ref{sec:pred}), and one current for 0.3--6 \(\gev^2\) (Sec.~\ref{sec:low}).
\end{enumerate}

\subsection{Comparison of the potentials}
There are four criteria: the description of nucleon--nucleon scattering, the static quadrupole moment, the unfitted elastic current, and the number of added coefficients that the elastic data then require (Table~\ref{tab:pot}). All entries use the same boost, nucleon form factors\cite{amt} and pion vertex with cutoff 0.70 GeV; TPE is included for each potential at first order in the amplitude.

\begin{table}[htbp]
\tbl{Criteria for the nuclear input. \(\chi^2_{NN}/N\) is the published value for \(np\) data. \(Q_d\) is in fm\(^2\) with the static pion charge (experiment: 0.286). The last five columns are residual sums on 60 points. IA: nucleons only; \(+\pi\): with the pion charge; \(n\) is the number of fitted coefficients in the best combination of the terms of Eqs.~\eqref{eq:mix} and \eqref{eq:quark}.\label{tab:pot}}{\setlength{\tabcolsep}{5pt}\begin{tabular}{lccrrrrr}\toprule
Potential&\(\chi^2_{NN}/N\)&\(Q_d\)&IA&\(+\pi\)&\(n=1\)&\(n=2\)&\(n=3\)\\\midrule
CD-Bonn&1.02\cite{bonn}&0.281&3338&559&206.5&107.0&91.8\\
Paris&3.8\cite{stoks}&0.289&1716&385&270.2&125.2&117.0\\
WJC-2 (\(S,D\))&1.12\cite{wjc_fit}&0.285&1118&524&270.3&158.1&123.2\\
WJC-1 (\(S,D\))&1.06\cite{wjc_fit}&0.279&995&2600&833.8&232.4&217.6\\
Moscow&---&0.283&2640&1055&523.8&142.9&102.4\\
DBS&---&0.284&3166&551.9&272.4&163.3&110.0\\
\bottomrule\end{tabular}}
\end{table}

In this unrestricted comparison CD-Bonn needs the fewest additions and is among the best in scattering. With three coefficients Moscow follows (102.4), then DBS, Paris and WJC-2. The ranking has limits. The value for Paris refers to 5--350 MeV and to a later data base than the one it was fitted to. WJC-1 and WJC-2 enter without their \(P\) waves and interaction currents, so their rows do not test the covariant theory. The DBS row includes the compact component of the model with its own probability; its mixed terms partly repeat the cross term of that component (Sec.~\ref{sec:single}). The Moscow wave function is solved from the published parameters.\cite{moscow} It reproduces the published binding energy, \(D\)-state probability of 5.65\%, matter radius of 1.967 fm and one-body quadrupole moment of 0.273 fm\(^2\). The same approximate pion operator is used for all potentials. If its strength is halved, Paris with three added coefficients gives 99.1 and CD-Bonn 155.7, so the order of the first two depends on the exchange current.

\subsection{Lower bound on the missing amplitude}
For an unpolarized cross section the triangle inequality gives a bound without any form of the missing current. With \(\sigma\propto\|T\|^2\),
\begin{equation}
 \frac{\|T_{\rm exp}-T_N\|}{\|T_{\rm exp}\|}\ge\left|1-\sqrt{\sigma_N/\sigma_{\rm exp}}\right| .
 \label{eq:bound}
\end{equation}
Table~\ref{tab:bound} gives weighted means. With the soft cutoff every potential misses at least 0.34 of the amplitude above \(4\,\gev^2\) on average. With a cutoff of 1 GeV the signed mean for WJC-1 is 0.01 there, but only because points of both signs cancel: the weighted mean of the modulus is 0.14. The other bounds between 2.5 and \(4\,\gev^2\) mostly fall below 0.2, except for DBS and Moscow. With the soft cutoff the means of the modulus exceed the moduli of the entries by at most 0.10. The inequality is exact for one-photon amplitudes and holds approximately when the TPE interference is included. The bound is not a six-quark probability.

\begin{table}[htbp]
\tbl{Weighted mean of \(1-\sqrt{\sigma_N/\sigma_{\rm exp}}\) for nucleons with the pion charge and TPE; the modulus is the lower bound of Eq.~\eqref{eq:bound}. The number of points is in parentheses. Experimental errors of the means are 0.01--0.05.\label{tab:bound}}{\setlength{\tabcolsep}{5pt}\begin{tabular}{lrrrrr@{\quad}rr}\toprule
&\multicolumn{5}{c}{cutoff 0.70 GeV}&\multicolumn{2}{c}{cutoff 1.0 GeV}\\
\(Q^2\) (\(\gev^2\))&1--1.6 (24)&1.6--2.5 (10)&2.5--3 (3)&3--4 (4)&4--6 (7)&3--4&4--6\\\midrule
CD-Bonn&0.06&0.19&0.33&0.32&0.58&\(-0.08\)&0.27\\
Paris&\(-0.01\)&0.09&0.21&0.38&0.54&0.19&0.45\\
WJC-2&\(-0.10\)&0.01&0.19&0.24&0.46&\(-0.03\)&0.22\\
Moscow&0.08&0.27&0.47&0.72&0.50&0.58&0.55\\
WJC-1&\(-0.24\)&\(-0.17\)&0.09&0.11&0.34&\(-0.17\)&0.01\\
DBS (\(NN\))&0.21&0.39&0.59&0.87&0.36&0.85&0.42\\
\bottomrule\end{tabular}}
\end{table}

\subsection{Added currents}
The mixed nucleon--dibaryon current is taken from the transition term of Eq.~\eqref{eq:osc},
\begin{equation}
 \Delta G_i^{\rm mix}(x)=\alpha_i\,\frac{z\,e^{-z}}{1+x/\Lambda_q^2},\qquad i=C,M,Q,
 \label{eq:mix}
\end{equation}
with \(\Lambda_q=1\) GeV and the width \(\beta_t=0.5065\) fm fixed beforehand by the strong vertex. It vanishes at \(x=0\) and leaves the charge and the static moments unchanged. The quark current uses the counting powers and logarithms of the Born functions \(K_i\) of Eq.~\eqref{eq:shapes},
\begin{equation}
 \Delta H_i^{\rm q}(x)=h_i\left(\frac{x}{x+x_0}\right)^2K_i(x),\qquad i=0,1,2,
 \label{eq:quark}
\end{equation}
where the bracket, with \(x_0=2\,\gev^2\), switches it off at small transfer. For Tables~\ref{tab:pot}--\ref{tab:pred-b} the term starts at \(0.25\,\gev^2\); for the DBS row and for Secs.~\ref{sec:single}--\ref{sec:pred} \(x\) is replaced by \(x+0.25\,\gev^2\) inside the logarithms, which makes it smooth for all transfers and changes the sums of the CD-Bonn completions by at most 1.3. Neither the strengths \(\alpha_i\) nor \(h_i\) follow from thermal capture: that normalization is isovector and does not apply to the isoscalar elastic current. The complete amplitude is the sum of the boosted nucleon current, the pion charge, both terms above and the linear TPE amplitude of the same potential. All 128 combinations of the six coefficients and a free pion cutoff between 0.70 and 1.72 GeV were compared for each potential.

\begin{table}[htbp]
\tbl{Completions of the CD-Bonn current. \(n\) counts fitted coefficients; BIC \(=\chi^2+n\ln60\). The next four columns give residual sums above the cut (in \(\gev^2\)) after a fit below it. The last column repeats the fit without TPE. The row \(f_m\) is the seven-parameter Born form with TPE; its predictions are those of Table~\ref{tab:hold}.\label{tab:comp}}{\setlength{\tabcolsep}{4pt}\begin{tabular}{lrrrrrrrr}\toprule
Fitted terms&\(n\)&\(\chi^2\)&BIC&2.5 (14)&3.0 (11)&3.5 (8)&4.0 (7)&no TPE\\\midrule
none&0&559.0&559.0&238&213&119&83&---\\
\(h_0\)&1&293.6&297.7&79.6&56.3&20.7&12.4&318.8\\
\(\alpha_C\)&1&206.5&210.5&117&107&82.3&63.3&195.0\\
\(\alpha_C,h_0\)&2&107.0&115.2&42.0&42.8&30.0&20.4&116.0\\
\(\alpha_C,h_0,h_1\)&3&96.4&108.6&35.5&44.8&23.1&12.1&98.1\\
\(\Lambda_\pi,h_1,h_2\)&3&91.8&104.1&27.4&23.2&9.7&7.8&92.4\\
\(\Lambda_\pi,\alpha_C,\alpha_M,\alpha_Q\)&4&104.2&120.6&109&101&25.6&16.5&103.6\\
\(f_m\)&7&83.6&112.3&37.1&19.1&8.1&6.9&83.9\\
\bottomrule\end{tabular}}
\end{table}

\begin{figure}[htbp]
\centering\includegraphics[width=\textwidth]{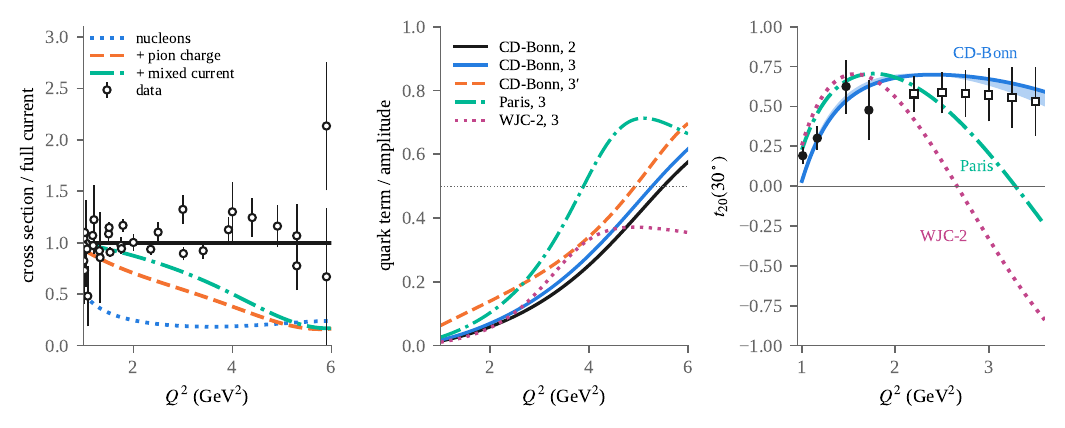}
\caption{Left: forward structure function of CD-Bonn with successive terms, divided by the complete current with \(\alpha_C,h_0,h_1\); circles, measured cross sections. Center: norm of the quark term divided by the norm of the complete helicity amplitude; the number of fitted coefficients is given, and \(3'\) denotes \((\Lambda_\pi,h_1,h_2)\). Right: \(t_{20}\) at \(30^\circ\) for CD-Bonn (band, three completions), Paris and WJC-2; squares, \(f_m\) with parametric errors; circles, data at their own angles.}\label{fig:compl}
\end{figure}

Two coefficients reduce the residual sum of CD-Bonn from 559 to 107.0, and three to 96.4 or 91.8 (Table~\ref{tab:comp}, left panel of Fig.~\ref{fig:compl}). The Born form reaches 83.6 with seven. These parametrizations are not nested, so the likelihood-ratio probability does not apply; by BIC the three-coefficient completions (104.1 and 108.6) are preferred to the Born form (112.3). The combination \((\Lambda_\pi,h_1,h_2)\) without \(h_0\) gives an equally good sum: the counting hierarchy constrains the complete amplitude at large transfer and not its remainder. Its pion cutoff of 0.88 GeV is, however, less successful in the restricted model below \(1\,\gev^2\) (Sec.~\ref{sec:native}). All sums remain above the number of degrees of freedom, as they do for the Born fits, because some of the measured cross sections disagree with each other. For \((\alpha_C,h_0,h_1)\) the fit gives
\[
 \alpha_C=-0.0054\pm0.0005,\qquad h_0=-0.079\pm0.006,\qquad h_1=-0.021\pm0.006 .
\]
The single-flip term is about a quarter of the helicity-conserving one. The sign of \(\alpha_C\) agrees with the value \(-0.0219\) matched in Appendix~\ref{app:joint} to the DBS residual, but the magnitude is four times smaller. If the width \(\beta_t\) is fitted with two coefficients, the minimum lies at 0.46 fm with a sum of 101.6; the fixed value gives 107.0, while 0.35 and 0.65 fm give about 150. The Kelly form factors\cite{kelly} give 114.1 and 98.3 for the same two and three coefficients. The result depends on the soft pion vertex: at a fixed cutoff of 0.80 or 1.0 GeV the fit with \(\alpha_C,h_0,h_1\) gives 125.8 or 268.3, and a free cutoff moves to the lower limit of 0.70 GeV.

The measurements below \(1\,\gev^2\) were not fitted, and the additions improve their description. For \((\alpha_C,h_0,h_1)\) the sum for 99 points at 0.3--1 \(\gev^2\) falls from 685 to 491, and the mean square charge radius changes by about 0.002 fm\(^2\). They are still far from a good description, as discussed in Sec.~\ref{sec:low}.

\subsection{What the completion shows}
\emph{Two-photon exchange} is not the missing term. It changes the sums by 0.6--9 for these completions, and the Born-like coefficients absorb part of it.

\emph{The mixed term} acts mainly at 1--3 \(\gev^2\), where it supplies 7--12\% of the amplitude. Its shape is not unique. A generic function \(x/(1+x)^5\) with one strength gives 93.1 instead of 107.0, and a harder pion vertex, \(\Lambda_\pi=0.876\pm0.010\) GeV, replaces it altogether. The elastic data therefore need a soft isoscalar charge correction but do not identify it as a dibaryon current.

\emph{The quark term} is what improves the points above \(3.5\,\gev^2\): their share of the sum falls from 80.6 with \(\alpha_C\) alone to 17.9 with \(h_0\) added. Without it, four soft coefficients are needed for 104.2, and the predictions from data below \(3\,\gev^2\) are two to four times worse. A falloff \(Q^{-8}\) fits equally well (106.5), \(Q^{-12}\) and an exponential do not (157 and 134). The two logarithms are not needed here: without them the two-coefficient fit gives 98.1. The onset scale is a choice; for \(x_0\) between 0.5 and \(10\,\gev^2\) the sum varies from 126.5 to 95.9. The data favor a hard component with a power falloff. It is not proof, because a free cutoff together with three mixed terms comes close.

\emph{The scale.} In the CD-Bonn completions the quark term contributes 7--14\% of the amplitude at 2, 13--22\% at 3 and 25--34\% at \(4\,\gev^2\). It reaches one half only near 5--5.5 \(\gev^2\). For Paris, where the mixed and quark terms partly cancel, this happens at \(3.9\,\gev^2\), and for WJC-2 it does not happen inside the sample. Because of interference the cross section changes more: without the quark term it would be 0.72--0.90 of its value at 3 and 0.50--0.73 at \(4\,\gev^2\). The half-amplitude point of Appendix~\ref{app:high}, 3.2--3.5 \(\gev^2\), is an average over five potentials without a mixed term. It should not be read as the transfer at which quark currents dominate.

\emph{The tensor content.} The deficit does not have to be quadrupole. In the completions the added terms are mainly helicity conserving, and \(G_Q\) of CD-Bonn at \(3.5\,\gev^2\) is \(0.5\)--\(0.7\cdot10^{-3}\), against \(1.07\cdot10^{-3}\) in \(f_m\). At this transfer the electric part \(G_C^2+\frac89\eta^2G_Q^2\) can be obtained with very different ratios: \(f_m\) has \(10^3G_C=-0.238\), \(10^3G_Q=1.073\), and \(10^3G_C=-0.347\) with \(G_Q=0\) gives the same cross section. In the four Born forms \(G_Q=0\) costs 17--41 in \(\chi^2\), but the nuclear CD-Bonn value costs only about 1--13. A nonzero \(G_Q\) is required within these forms; an excess over the nuclear value is not established.

\subsection{Predictions}
The completions agree with the data below \(1.7\,\gev^2\) and separate above it (Table~\ref{tab:pred-b}, right panel of Fig.~\ref{fig:compl}). At \(3\,\gev^2\) the values of \(t_{20}(30^\circ)\) are \(0.62\)--\(0.67\) for CD-Bonn, \(0.21\)--\(0.22\) for Paris and \(-0.52\) to \(-0.33\) for WJC-2. A measurement with an error of 0.1 would select the potential, which cross sections alone cannot do.

\begin{table}[htbp]
\tbl{Predictions with explicit TPE in the fits (one-photon values). For the nuclear inputs the ranges cover the completions with 2--4 coefficients for CD-Bonn and 2 and 3 for Paris, and two completions with 3 coefficients for WJC-2; their parametric errors are 0.003--0.06 for \(t_{20}\) in the first two and up to 0.07 in WJC-2, and at most 0.03 for \(t_{21}\). For \(f_m\) parametric errors are given.\label{tab:pred-b}}{\setlength{\tabcolsep}{4.5pt}\begin{tabular}{lrrrr}\toprule
\(Q^2\) (\(\gev^2\))&2.2&2.5&3.0&3.5\\\midrule
\multicolumn{5}{l}{\(t_{20}(30^\circ)\)}\\
CD-Bonn&0.69--0.71&0.69--0.70&0.62--0.67&0.53--0.62\\
Paris&0.63&0.51--0.52&0.21--0.22&\(-0.20\) to \(-0.17\)\\
WJC-2&0.32--0.42&0.02--0.16&\(-0.52\) to \(-0.33\)&\(-0.98\) to \(-0.77\)\\
\(f_m\)&\(0.58\pm0.11\)&\(0.59\pm0.13\)&\(0.57\pm0.17\)&\(0.53\pm0.22\)\\\midrule
\multicolumn{5}{l}{\(t_{21}(20^\circ)\)}\\
CD-Bonn&\(-0.042\) to \(-0.025\)&\(-0.081\) to \(-0.052\)&\(-0.143\) to \(-0.086\)&\(-0.208\) to \(-0.106\)\\
Paris&\(-0.021\) to \(-0.017\)&\(-0.037\) to \(-0.031\)&\(-0.029\) to \(-0.025\)&0.03\\
WJC-2&\(-0.014\) to \(-0.009\)&\(-0.011\) to \(-0.001\)&0.04--0.05&0.12--0.13\\
\(f_m\), zero of \(G_M\)&\(-0.039\pm0.008\)&\(-0.082\pm0.014\)&\(-0.146\pm0.028\)&\(-0.205\pm0.044\)\\
\(f_m\), no zero&\(0.030\pm0.008\)&\(0.040\pm0.013\)&\(0.087\pm0.030\)&\(0.163\pm0.057\)\\
\bottomrule\end{tabular}}
\end{table}

All 131 completions of CD-Bonn, Paris and WJC-2 with one to four coefficients and a sum within 40 of the lowest one for that potential have a zero of \(G_M\), at 1.8--2.2 \(\gev^2\). For CD-Bonn a solution without it appears only with five or more coefficients and is then 8--9 higher in \(\chi^2\); in the Born forms the corresponding difference is 0.8--4.6. A nuclear starting point thus strengthens the case for the zero without proving it. At \(1.55\,\gev^2\) and \(20^\circ\) the same completions give \(t_{21}=0.04\)--0.08. The positive sign of Appendix~\ref{app:recoilpred} is confirmed, with a wider range toward smaller values than the Born forms give.

\subsection{Which quark contributions would be counted twice}
\label{sec:single}
A wave function describes the state and a current describes its coupling to the photon. Quark degrees of freedom may enter both. Double counting arises only if the same matrix element, or the same eliminated component, is included in two places. To see where this can happen, let \(P\) project on the nucleon sector and \(\mathcal Q\) on the compact sector. Eliminating \(\mathcal Q\) from the stationary equation gives \(|\Psi_{\mathcal Q}\rangle=\Omega|\Psi_P\rangle\) with
\begin{equation}
 \Omega=(E-H_{\mathcal{QQ}})^{-1}H_{\mathcal QP},\qquad
 H_{\rm eff}=H_{PP}+H_{P\mathcal Q}\,\Omega ,\qquad
 \langle\Psi_P|1+\Omega^\dagger\Omega|\Psi_P\rangle=1 .
 \label{eq:fesh}
\end{equation}
For each normalizable state \(a=i,f\) use \(\Omega_a=\Omega(E_a)\). Inverses act in \(P\). The exact matrix element between normalized projected states is generated by
\[
 N_a=P+\Omega_a^\dagger\Omega_a,\qquad
 U_a=(P+\Omega_a)N_a^{-1/2},\qquad J^{fi}_{\rm eff}=U_f^\dagger J U_i .
\]
Since \(P\Omega_a=0\), \(U_a^\dagger U_a=P\). For a Hermitian current in coordinate space, \(J^{fi}_{\rm eff}(q)^\dagger=J^{if}_{\rm eff}(-q)\). If the charge is the identity in both sectors in units of the deuteron charge, the diagonal static limit is \(P\). In general \(\Omega_i\ne\Omega_f\). A continuum calculation requires scattering boundary conditions and the corresponding dual states. For a common map the expansion through second order is \(J_{PP}+\Delta J\), where
\begin{equation}
 \Delta J=J_{P\mathcal Q}\Omega+\Omega^\dagger J_{\mathcal QP}+\Omega^\dagger J_{\mathcal{QQ}}\Omega-\tfrac12\{\Omega^\dagger\Omega,J_{PP}\} .
 \label{eq:ind}
\end{equation}
The vanishing of the extra charge at zero transfer checks normalization. It does not exclude duplication at finite transfer. With the same projection and resolution one must add only \(\Delta J_{\rm match}=\Delta J-J_{\rm overlap}\), where the last operator reproduces the part already retained in the nuclear current. A unitary transformation can redistribute this strength.\cite{unit} A fit to scattering alone cannot specify the subtraction. The net residual is parametrized without adding a second copy of an explicit transition.

In the Moscow potential\cite{moscow} the symmetric six-quark state is projected out. Its coupling is represented by a local well. The \(h_i\) model a possible current associated with this elimination. In DBS\cite{dbs} the compact probability is explicitly \(4.04\%\). The diagonal \(J_{PP},J_{\mathcal{QQ}}\) and the two transition blocks must each enter once. The compact sector is unresolved in CD-Bonn, Paris and WJC-2. The published waves are retained. Equation~\eqref{eq:mix} and the helicity term are treated as possible parts of a single residual current.

The data show how far these parts can be separated. Let \(g\propto r\exp[-r^2/(2r_0^2)]\) be the \(0S\) six-quark-like function, with \(r_0=0.3737\) fm (0.4136 fm for DBS), and write
\begin{equation}
 u(r)=\frac{u_\perp(r)+\kappa\,g(r)}{\sqrt{N_\perp+\kappa^2}},\qquad \langle g|u_\perp\rangle=0,
 \label{eq:single}
\end{equation}
where \(N_\perp\) is the norm of the remaining \(S\) and \(D\) waves. In the space of the 60 measurements, 98--99\% of the direction given by a change of \(\kappa\) lies in the span of the directions of \(h_0\), \(h_1\) and \(Q_0^2\), and 92--93\% for \(\alpha_C\). The elastic data therefore cannot fix both a compact admixture and a quark current without further input. If both are fitted for Moscow, \(\kappa=0.004\pm0.009\), and the sum changes only from 94.7 to 94.5. For Moscow the separation adopted below, no \(0S\) admixture and one quark term, is thus supported by the data as well as by the construction of the potential.

\subsection{A short-range current with the original wave functions}
\label{sec:native}
The main calculation of this appendix uses the published wave function of each potential without change, the soft pion charge, the linear TPE and one quark term with three parameters, \(h_0\), \(h_1\) and the onset scale \(Q_0^2\), which replaces \(x_0\) in the bracket of Eq.~\eqref{eq:quark}. For DBS the wave function includes the compact component.

\emph{Pion cutoff.} The cutoff can be estimated from the 99 measurements at \(0.3\)--\(1\,\gev^2\). Three of them were taken at \(180^\circ\), where the Mott factor vanishes and \(\tan^2(\theta/2)\) diverges. Their product is finite. With \(s=\sin^2(\theta/2)\) and incident and scattered energies \(E,E'\) the cross section is \(\alpha^2 E'[(1-s)A+sB]/(4E^3s^2)\) in natural units, and at \(s=1\) only the magnetic term survives. The minimal sums for Moscow, CD-Bonn and Paris are 814.70, 675.76 and 568.64. They are reached at cutoffs of 0.644, 0.650 and 0.547 GeV. The pion charge leaves \(B\) unchanged. Error rescaling gives indicative ranges 0.593--0.699, 0.610--0.690 and 0.511--0.583 GeV. The poor absolute description precludes a statistical determination of the vertex. Changing the Moscow cutoff from 0.70 to 1.0 GeV changes the static quadrupole moment only from 0.2826 to 0.2840 fm\(^2\). Continuity alone cannot supply the missing operators.

\begin{table}[htbp]
\tbl{One quark term with \(h_0,h_1,Q_0^2\) added to the original wave functions. \(\Lambda_\pi\) and \(t_{20}\) as defined in the text; \(Q_0^2\) and \(Q^2_{1/2}\) in \(\gev^2\). The rows with \(\alpha_C\) have the mixed charge term and \(Q_0^2=2\,\gev^2\) instead of a free onset, so all rows have three fitted parameters. Second column: sum on 60 points without added terms. Columns 5 and 6: sum on the 12 tensor moments without added terms and predicted after a fit to the 48 cross sections only. \({>}3\): sum on the 11 points above \(3\,\gev^2\) after a fit below it. \(Q^2_{1/2}\): the quark term reaches half of the amplitude. Last column: \(t_{20}(30^\circ)\) at \(3.5\,\gev^2\).\label{tab:native}}{\setlength{\tabcolsep}{4.5pt}\begin{tabular}{lrrrrrrrr}\toprule
Potential, \(\Lambda_\pi\) (GeV)&none&\(\chi^2_{60}\)&\(Q_0^2\)&\(t_{2m}\), none&\(t_{2m}\), pred.&\({>}3\)&\(Q^2_{1/2}\)&\(t_{20}\)\\\midrule
Moscow, 0.70&1054.6&94.7&4.6&24.6&6.4&20.0&2.8&0.21\\
Moscow, 0.64&1193.1&99.5&3.2&32.7&6.5&44.0&2.8&0.19\\
CD-Bonn, 0.70&559.3&113.8&0.14&68.1&11.0&22.3&5.1&0.59\\
CD-Bonn, 0.64&802.1&138.3&0.05&84.8&6.2&16.2&4.7&0.55\\
CD-Bonn, 0.70, \(\alpha_C\)&559.3&96.2&2&68.1&11.1&43.9&5.3&0.61\\
CD-Bonn, 0.64, \(\alpha_C\)&802.1&92.7&2&84.8&6.6&48.3&5.3&0.58\\
Paris, 0.70&385.0&153.3&7.4&6.0&6.2&141&4.2&0.24\\
Paris, 0.59&528.6&101.3&1.9&9.1&6.5&266&4.0&0.22\\
DBS, 0.70&551.9&200.4&0.05&90.5&37.4&47.1&---&0.56\\
WJC-2, 0.70&524.7&414.2&---&10.0&9.5&261&4.2&0.48\\
\bottomrule\end{tabular}}
\end{table}

\emph{Fits.} For Moscow the coefficients are
\[
 h_0=-0.51\pm0.06,\qquad h_1=-0.42\pm0.05,\qquad Q_0^2=4.6\pm0.5\ \gev^2 .
\]
Their correlations are 0.93, \(-0.97\) and \(-0.98\). What the data determine is the strength near \(3\,\gev^2\), \(h_0[x/(x+Q_0^2)]^2=-0.078\) and \(-0.064\) for \(h_1\), while \(Q_0^2\) alone is not a physical transition scale. For WJC-2, for Paris with harder cutoffs and for Moscow at \(\Lambda_\pi=1\) GeV, \(Q_0^2\) runs to very large values and only \(h_i/Q_0^4\) is determined. For CD-Bonn it runs to small values, and the term then acts with essentially two parameters.

Moscow has the lowest sum when only this quark term is added. CD-Bonn reaches the same quality if the mixed term is included, and Paris comes close with its own cutoff. This quality depends on the soft pion vertex. At 0.84 and 1.0 GeV the sum for Moscow rises to 154.3 and 347, and already at 0.77 GeV the fit below \(3\,\gev^2\) no longer extrapolates (2367 on the 11 points above). By BIC the best rows (104.9--113.6) and the Born form (112.3) are not separated clearly. If common normalizations of 1.0\% for Hall A and 1.3\% for Hall C are included, the sums for Moscow, CD-Bonn and Paris at 0.70 GeV are 89.7, 109.3 and 145.1, and the parameters change within their errors.

\begin{figure}[htbp]
\centering\includegraphics[width=\textwidth]{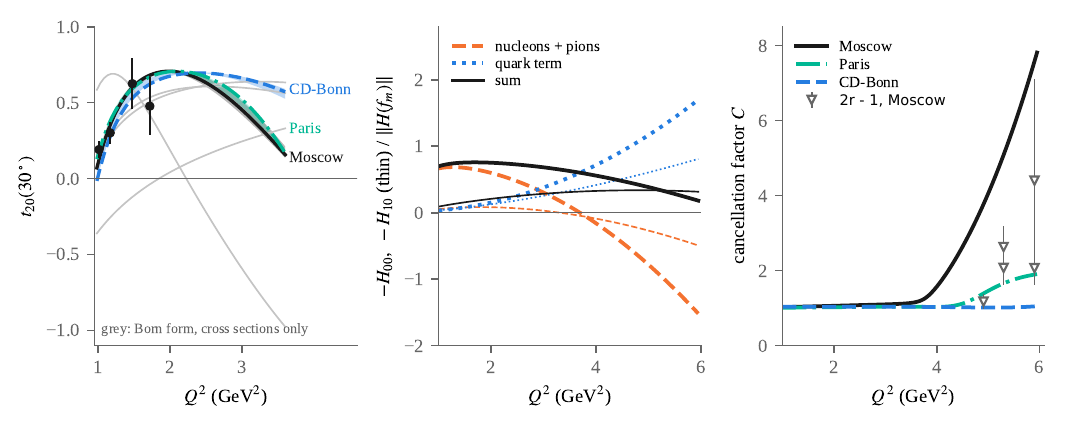}
\caption{The left panel shows the Born \(t_{20}\) at \(30^\circ\) after fitting cross sections alone. Bands cover Table~\ref{tab:native}. Four grey \(f_m\) solutions lie within four units of the minimum. Circles show withheld data at their own angles. The middle panel shows Moscow \(-H_{00}\) (thick) and \(-H_{10}\) (thin) relative to the reference norm after the full fit at 0.70 GeV. At right the curves give Eq.~\eqref{eq:canc}. Triangles give \(2r-1\) with \(r=\sqrt{\sigma_{N+\mathrm{TPE}}/\sigma_{\rm exp}}\) for Moscow, which refers to a different norm.}\label{fig:tensor}
\end{figure}

\emph{Prediction of the tensor moments.} The three parameters were then fitted to the 48 cross sections alone and the 12 tensor moments were calculated. For Moscow their sum is 6.4, against 24.6 without the quark term. The value stays between 6.0 and 6.9 when the pion cutoff is varied from 0.59 to 1.0 GeV, and no second solution lies within 15 of the minimum. CD-Bonn gives 11.0 (68.1 without the term), or 6.2 with its own cutoff. For Paris the moments are described before and after the addition. DBS is improved but not described. A seven-parameter Born form fitted to the same cross sections does not predict the moments: its solutions within 6 of the minimum give sums between 4.5 and 840 for \(f_m\) (Fig.~\ref{fig:tensor}, left). All measured moments lie at 1.0--1.72 \(\gev^2\), where the quark term for Moscow is 5--15\% of the amplitude. The test therefore concerns its interference with the nuclear amplitude and not the region above \(3\,\gev^2\). The nuclear amplitude supplies the relative signs and sizes that unpolarized data leave open.

The test distinguishes the helicity structure of the addition but not its asymptotic form. Without the logarithms, or with an extra factor \(Q^{\pm2}\), the prediction for Moscow is 6.1--6.4. If \(h_0,h_1\) are replaced by \(h_0,h_2\) or \(h_1,h_2\), it is 40 and 94, and with three mixed terms 91. For CD-Bonn the corresponding values are 70, 239 and 52, although the fit with \(h_0,h_2\) describes the cross sections equally well (104.7 against 104.2). For Paris \(h_1,h_2\) even lower the cross-section sum from 147 to 95, but the predicted tensor sum rises to 43. For these pairs at fixed soft cutoff, Moscow and CD-Bonn favor \(h_0,h_1\). Allowing \((\Lambda_\pi,h_1,h_2)\) in Table~\ref{tab:comp} gives 7.3 with a harder cutoff of 0.88 GeV.

\emph{Extrapolation.} The column \({>}3\) of Table~\ref{tab:native} uses the tensor data below the cut. A stricter test omits all tensor moments from the calibration. It remains retrospective, because the functional forms had been explored on the full sample. The coefficients of the full Moscow fit used here are \(h_0=-0.5048,\ h_1=-0.4160,\ Q_0^2=4.637\,\gev^2\); a finer integration of the different-nucleon diagram changes their sum only from 94.729 to 94.727.

For \(x=Q^2\) in \(\gev^2\), cross sections at \(x<b\) are fitted and predictions are made for the nested sets of 14, 11, 8 and 7 points for \(b=2.5,3,3.5,4\). For Moscow the sums in order of increasing \(b\) are \(29.76,21.17,25.24,13.62\) with logarithms and \(116.89,145.07,12.57,7.48\) without. Multiplying both kernels by \((x+2)/4\) gives \(76.57,83.30,8.76,6.80\), and using its inverse gives \(29.27,21.94,27.95,13.01\). A smooth charge and magnetic correction proportional to \((1+x/2.84)^{-4}\) with the same onset gives 7.74 for the tensor moments but 1285 for the 11 upper cross sections. For CD-Bonn the counting form gives \(40.97,24.53,13.08,8.49\). Multiplying just the single-flip kernel by \(\sqrt{(x+2)/4}\) removes the relative asymptotic power and gives \(35.66,17.49,9.80,7.55\). The data favor a hard contribution in the Moscow calculation. They do not single out all three counting powers or the logarithmic exponents.

\subsection{A test with waves without the six-quark-like component}
\label{sec:ortho}
Table~\ref{tab:single} repeats the comparison with \(\kappa=0\) for all potentials. This is a test and not an improved description. The squared overlap of the published waves with \(g\), 2.9, 1.6 and 1.5\% for CD-Bonn, Paris and WJC-2, is a property of a nucleon wave function and not a six-quark probability. After its removal the waves are no longer eigenfunctions of the original Hamiltonians. The matter radius rises by 0.7--1.4\%, \(Q_d\) by 1.4--2.8\% and the asymptotic normalization \(A_S\) by 0.8--1.5\%. The TPE matrices are still those of the original waves; exchanging the matrices of the six potentials changes the sum by at most 1.1 for Moscow and by up to 17 for CD-Bonn.

\begin{table}[htbp]
\tbl{Fits to 60 points for this test with the soft pion charge and linear TPE. Second column: squared overlap with \(g\), or \(P_Q\) for DBS. Columns 3 and 4: only \(\kappa\) fitted. Columns 5--9: \(\kappa=0\) and quark term with \(h_0,h_1\) and \(Q_0^2\) (in \(\gev^2\)); \({>}3\) is the residual sum of the 11 points above \(3\,\gev^2\) after a fit below it; the next column repeats the full fit with a pion cutoff of 0.84 GeV. Last column: \(t_{20}(30^\circ)\) at \(3\,\gev^2\).\label{tab:single}}{\setlength{\tabcolsep}{4.5pt}\begin{tabular}{lrrrrrrrrr}\toprule
Potential&\%&\(\kappa\)&\(\chi^2\)&\(\chi^2\)&\(Q_0^2\)&\({>}3\)&0.84 GeV&\(Q^2_{1/2}\)&\(t_{20}\)\\\midrule
Moscow&0&0.117&264.1&94.7&4.6&20.0&154.5&2.8&0.45\\
CD-Bonn&2.9&0.149&511.6&134.3&1.7&17.3&169.1&2.9&0.05\\
DBS&4.04&0.185&473.8&143.3&2.0&19.3&170.0&2.5&\(-0.09\)\\
Paris&1.6&0.130&383.7&200.2&4.0&4054&348.1&3.0&0.08\\
WJC-2&1.5&0.103&481.3&234.2&13&193&489.6&3.1&0.34\\
\bottomrule\end{tabular}}
\end{table}

In this test Moscow, CD-Bonn and DBS describe the 48 cross sections equally well (88.3, 88.1 and 88.8). The difference comes from the 12 tensor moments: 6.4, 46.2 and 54.5. The same happens when only cross sections are fitted (6.4, 47.5 and 55.6). It arises in \(t_{20}\): without the \(0S\) part \(G_C\) of CD-Bonn at 1.0--1.7 \(\gev^2\) is 28--55\% larger in magnitude than with it. Since the original CD-Bonn wave predicts the moments (11.0), the test does not show an advantage of the Moscow potential. It shows that the \(0S\) region of the CD-Bonn wave is needed and should not be replaced by a hard current. The solutions of Table~\ref{tab:comp} are retained. Elastic fits alone cannot establish that the microscopic overlap vanishes.

\emph{DBS.} With the compact component treated as two nucleon clusters, three transition strengths give 144.5--170, depending on whether the pion charge acts on the compact part. If instead every element of Eq.~\eqref{eq:ind} appears once, with the constituent form \(F_qe^{-z}\) for \(J_{\mathcal{QQ}}\), the three strengths give 329, and 284 with \(h_0\) and its onset added. The compact matrix element of this model is thus not determined well enough for a test.

\subsection{Cancellation and range of validity}
\label{sec:canc}
Let \(H_N\) be the nuclear amplitude including the pion charge and the mixed term, and \(H_q\) the quark term. The measure of cancellation is
\begin{equation}
 C=\frac{\|H_N\|+\|H_q\|}{\|H_N+H_q\|}.
 \label{eq:canc}
\end{equation}
For Moscow \(C\) is 1.06, 1.10, 1.57, 4.1 and 7.6 at 2, 3, 4, 5 and 5.9 \(\gev^2\). It stays below 1.1 for CD-Bonn, and is 1.9 for Paris at 5.9 \(\gev^2\) (Fig.~\ref{fig:tensor}, right). The interference changes from constructive to destructive because the nuclear amplitude changes sign, \(H_{00}\) at \(3.7\,\gev^2\) and \(H_{10}\) at \(3.3\,\gev^2\), while the quark term keeps its sign. A cross section measures a different norm. Write \(b\) and \(n\) for the full and nuclear Born spin matrices and use the real part of the spin-summed inner product. Let \(t\) be the orthogonal projection of the fixed TPE matrix onto the real Born subspace and \(w>0\) include the kinematic factor and spin average. Completing the square in the interference approximation and applying the triangle inequality gives
\[
 \sigma/w=\|b+t\|^2-\|t\|^2,\qquad R=\sqrt{\sigma/w+\|t\|^2},
 \qquad \|b-n\|\geq\big|\|n+t\|-R\big|,
\]
\[
 C_\sigma=\frac{\|n\|+\|b-n\|}{\|b\|}
 \ \geq\ \max\!\left(1,\frac{2\|n\|}{R+\|t\|}-1\right).
\]
The subtraction here is algebraic. No squared TPE term is retained. Only for \(t=0\) and a reproduced cross section does \(2\sqrt{\sigma_N/\sigma}-1\) directly bound \(C_\sigma\). At \(5.9\,\gev^2\) and \(40.47^\circ,45.74^\circ\), central data require at least 1.38 and 2.57 for an exact description in this approximation. The fitted values are 5.33 and 5.35. For the first point the fit gives only 0.33 of the central cross section. Neither bound applies directly to Eq.~\eqref{eq:canc}.

One may try to avoid this cancellation by a smooth matching, \(H=(1-w)H_N+w\sum_ib_iK_i\) with \(w=[x/(x+Q_0^2)]^m\) and three parameters. For Moscow \(m=1\) gives 97.7 with \(C=5.9\) at \(5.9\,\gev^2\), and \(m=2\) gives 171.9 with \(C=4.1\). A faster switching-off of the nuclear amplitude worsens the fit further, to 326--723. A matching that is both stable and as good as the sum was not found. If the points above 4 or \(4.5\,\gev^2\) are omitted, the fit gives \(Q_0^2=3.9\) and 4.3 \(\gev^2\), the tensor sum stays at 6.3--6.4, and the omitted 7 and 5 points contribute 13.8 and 7.5. Hence the division of the Moscow amplitude into a nuclear and a quark part is meaningful up to about \(4\,\gev^2\); above it only the sum is constrained.

The complete amplitude does not reach its asymptotic form in the sample. Its local power \(-d\ln\|H\|/d\ln Q\) rises from 5.9 at 2 to 11.1 at \(5.8\,\gev^2\) for Moscow, from 5.6 to 9.0 for CD-Bonn, and from 5.4 to 9.1 for \(f_m\). The counting powers are built into the quark term; the data do not test them for the sum, and it is not extrapolated beyond \(6\,\gev^2\).

For the four power and logarithm variants fitted to all data, the Moscow slope of the sum spans 8.78--8.81 at \(3.5\,\gev^2\) and 9.71--11.12 at \(5.8\,\gev^2\). The added term alone spans only 4.55--5.00 at the latter point. Interference and the onset factor both matter. These are model ranges.

\emph{Scales.} Four quantities must be kept apart. The common part of the nuclear residual exceeds the model spread at 2.3--2.7 \(\gev^2\) and reaches half of the amplitude at 3.2--3.5 \(\gev^2\) (Appendix~\ref{app:high}). The matching point of Ref.~\refcite{helicity} is \(3.50\,\gev^2\). The quark term reaches half of the amplitude at 2.8--3.0 \(\gev^2\) for Moscow, 4.0--4.2 for Paris and WJC-2 and 4.7--5.3 for CD-Bonn. The first shows where nucleons and pions become insufficient. It is stable, and additional short-range strength is needed from about 2.5--3.5 \(\gev^2\). The last depends on the wave function and does not define a universal transition to quark dominance.

\subsection{Predictions and the link with breakup}
\label{sec:pred}
The central Born predictions differ substantially at 3.5 \(\gev^2\). At \(30^\circ\) and \(3\,\gev^2\), \(t_{20}\) is 0.40--0.51 for Moscow, 0.47--0.52 for Paris and 0.64--0.67 for CD-Bonn. At \(3.5\,\gev^2\) the values are 0.18--0.27, 0.22--0.24 and 0.55--0.61. The ranges include the pion cutoffs of Table~\ref{tab:native}, for Moscow also 0.59 and 0.77 GeV and the Kelly form factors, and fits with and without the tensor data. The ranges for Paris do not include the completions of Table~\ref{tab:pred-b} with other helicity combinations, which give 0.21--0.22 and \(-0.20\) to \(-0.17\). A measurement therefore tests the wave function together with the added current. The parametric errors, 0.005--0.013, are much smaller and do not represent the uncertainty. Between \(20^\circ\) and \(45^\circ\) \(t_{20}\) changes by less than 0.03. The accompanying \(t_{21}\) at \(3.5\,\gev^2\) is \(-0.03\) to \(-0.04\) for Moscow and \(-0.17\) to \(-0.20\) for CD-Bonn. The cross sections at \(30^\circ\) are \((2.0\)--\(2.4)\times10^{-38}\) and \((5.0\)--\(6.6)\times10^{-39}\) cm\(^2\)/sr at 3 and \(3.5\,\gev^2\).

Two-photon exchange must be included at the level of accuracy required here. At the two nearest measured kinematics it shifts \(t_{20}\) of Moscow for electrons by \(-0.025\) at \(3.01\,\gev^2\), \(28^\circ\), and by \(-0.044\) at \(3.41\,\gev^2\), \(33^\circ\) (\(-0.037\) to \(-0.054\) with the matrices of the six potentials). For CD-Bonn the shift is below 0.01, and for \(t_{21}\) it is at most 0.017. The interference has the opposite sign for positrons and cancels in the average over the lepton charge. The terms I, II and \(\Delta\) are calculated directly at \(3.5\,\gev^2\), \(30^\circ\). For Moscow the three shifts of \(t_{20}^-\) are \(+0.0019,-0.0606,+0.0103\). The entries below refer to the full fits with cutoffs 0.70, 0.70 and 0.59 GeV. Superscripts \(B,-,+\) denote Born, electron and positron observables. The electron differential cross section is in fb/sr. The charge average equals the Born result at this order within this calculation.
\begin{center}\small
\begin{tabular}{lrrrrrrr}\toprule
 & \(t_{20}^{B}\)&\(t_{21}^{B}\)&\(t_{20}^{-}\)&\(t_{21}^{-}\)&\(t_{20}^{+}\)&\(t_{21}^{+}\)&\(\sigma^-\)\\\midrule
Moscow & 0.209&$-0.035$&0.161&$-0.030$&0.258&$-0.039$&6.32\\
CD-Bonn & 0.591&$-0.203$&0.587&$-0.186$&0.596&$-0.220$&5.77\\
Paris & 0.219&$-0.057$&0.171&$-0.048$&0.266&$-0.067$&5.70\\
\bottomrule\end{tabular}\end{center}
The fitted standard errors of the two electron moments for Moscow are 0.011 and 0.004 with correlation \(-0.95\). Other current choices matter more. For example, two alternative Paris currents give \(t_{20}^-=-0.257,-0.218\). The \(f_m\) solutions with and without a magnetic zero give \(t_{20}^-=0.577,0.586\) and \(t_{21}^-=-0.192\pm0.045,+0.184\pm0.063\), respectively. This tests current families.

How realistic is such a measurement? An error of 0.12 on \(t_{21}\) would separate the two signs by three standard deviations, and 0.05 would measure the value itself. The Hall C experiment reached 0.16 at \(1.72\,\gev^2\) and \(20^\circ\).\cite{tensor} The cross section at the new point is about 460 times smaller. If the published error is treated as statistical, the exposure would have to be about 800 times larger for an error of 0.12 and 5000 times larger for 0.05. By contrast, the two solutions for \(G_M\) predict 0.021 and 0.053 fb/sr for the backward cross section at \(1.98\,\gev^2\) (Table~\ref{tab:sign}). At a luminosity of \(10^{38}\,\mathrm{cm}^{-2}\mathrm{s}^{-1}\) and a solid angle of 10 msr this gives about two and five events a day before losses. The backward measurement is the realistic first step, and \(t_{21}\) at \(3.5\,\gev^2\) is a long-term goal. The parameter errors omit current and radiative uncertainties. Charge-odd bremsstrahlung must be included with the same infrared prescription in a comparison with data.

To check the magnetic ambiguity, each \(f_m\) branch is refitted with the same I, II and \(\Delta\) matrices used for each nuclear current. The preceding \(f_m\) numbers refer to CD-Bonn. For Moscow the two \(t_{21}^-\) values are \(-0.194,+0.206\), and for Paris \(-0.210,+0.185\). With \(t_{21}^-=0\) imposed, the best local solutions found from the two starting points raise the sum by 9.12, 9.42 and 9.69 relative to the lower free minimum for Moscow, CD-Bonn and Paris. A constrained solution may change branch. These increases test the specified form, with no conversion to a significance.

At \(1.61\,\gev^2\), subtracting the boosted nucleon and pion amplitude from each of these six Born solutions gives \(10^3\Delta H_{1,-1}\) from \(-0.546\) to \(-0.237\), whereas \(10^3\Delta H_{10}\) ranges from \(-0.198\) to \(+0.023\). The three-parameter term has \(h_2=0\). Its good description of the measured combinations therefore leaves a double-flip difference relative to \(f_m\). Neither reference branch is a direct measurement of all three helicity amplitudes.

The same currents enter the breakup correlation through Eq.~\eqref{eq:bridge}. At \(1.61\,\gev^2\) they give \(10^3E_\perp=-4.31\) to \(-4.56\), against \(-4.32\) for \(f_m\). With the transition vertices unchanged, \(\Delta C^L_{22}\) is \(-0.57\) to \(-0.96\) percentage points for \(G\) and \(-0.50\) to \(-0.84\) for \(F\), against \(-0.65\) and \(-0.57\). The sign and the size of the effect are thus retained when \(f_m\) is replaced by a nuclear current with a quark term. This first comparison changes only the external Born vertex.

Next, both vertices of the elastic deuteron cut are replaced, and the inelastic matrices are contracted with the new external current. For each intermediate state let \(J_{Ni}\) denote the reference vertex on leg \(i\), and \(j_i\) the addition in that channel. In the cut convention,
\[
 \Delta(J_2^\dagger J_1)=J_{N2}^\dagger j_1+j_2^\dagger J_{N1}+j_2^\dagger j_1,
 \qquad j_i=j(Q_i^2).
\]
At \(1.61\,\gev^2,175.15^\circ\), the reference \(f_m\) gives \(C_{22}^L=-0.30253\%\) without the mixed transition. In the singlet channel the first two terms together and the last term give \(-0.33897,-0.31081\) percentage points for \(G\) and \(-0.30483,-0.26068\) for \(F\). With the elastic vertices replaced, the results without a mixed transition, with \(G\) and with \(F\), in percent, are respectively \((-0.322,-1.014,-0.924)\) for Moscow, \((-0.368,-1.160,-1.057)\) for CD-Bonn and \((-0.346,-1.091,-0.994)\) for Paris. The continuum is common to these comparisons.

For Moscow the internal elastic linear correction is \(+0.000437\) percentage points. The quadratic term is only \(3.0\times10^{-10}\) in these units. In the center of mass let \(t_{\max}=4k_*^2\), where \(k_*\) is the electron momentum neglecting its mass. Bisecting the two reversed electron directions gives \(\max\min_i Q_i^2=t_{\max}(1+\sqrt{1-x/t_{\max}})/2\simeq0.830\,\gev^2\). The added current is switched on between 0.8 and \(1.2\,\gev^2\). Continuing it instead down to zero raises the quadratic term to \(2.8\times10^{-6}\). Its smallness depends on matching. The absorptive cuts are never added to the overlapping diagrams in the cross-section fits.

An independent link is available in DBS. Let \(\lambda\) multiply the same pion charge in both channels for a sensitivity test. For the \(S,D\) transitions at \(E_{np}=2.13\,\mev\), \(P_{\rm ch}=(R_{L,1}-R_{L,0})/(2R_{L,1}+R_{L,0})\) rises from 0.35570 to 0.42445. At \(\lambda=1\), \(dP_{\rm ch}/d\lambda=0.04571\) and \(dH_{1,-1}/d\lambda=-0.38663\times10^{-3}\). These derivatives concern the pion operator and the partial longitudinal response. The elastic residual \( -1.0904\times10^{-3}\) cannot fix a new transition.

\subsection{One current for 0.3--6 \(\gev^2\)}
\label{sec:low}
The three parameters were fitted above \(1\,\gev^2\). A current of the deuteron must also work at smaller transfers, where the cross sections are larger and the data more numerous. The same data compilation contains 99 measurements at 0.3--1 \(\gev^2\). With the coefficients of Table~\ref{tab:native} and no new fit their Born sum falls from 823 to 676 for Moscow, from 685 to 408 for CD-Bonn and from 576 to 475 for Paris. The sign of the added term is thus right, but the description is poor. The data are not the main reason: six smooth factors in \(G_C,G_M,G_Q\) lower the sums to 153--177. All points were retained. Free normalizations change these numbers by at most 3. The two-photon amplitude was then calculated at these 99 kinematics as well. It lowers the joint sums by 2--5\% and does not change the picture.

\begin{figure}[htbp]
\centering\includegraphics[width=.92\textwidth]{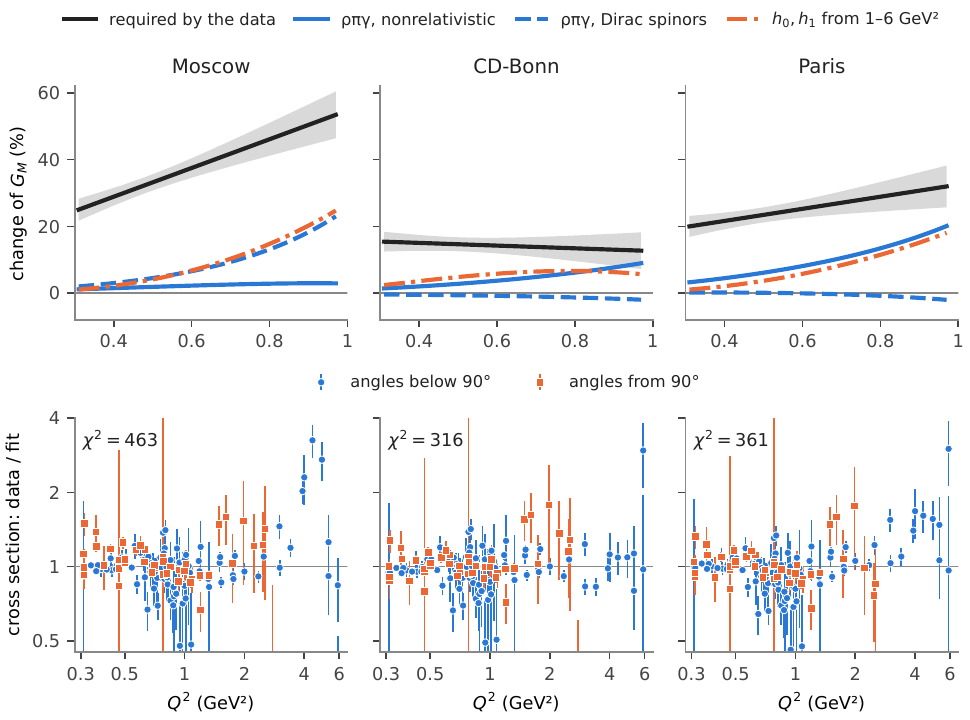}
\caption{Top, relative change of \(G_M\) with respect to nucleons: the change required by the data at 0.3--1 \(\gev^2\) (band, two standard deviations of a linear factor), the \(\rho\pi\gamma\) current without a fit, and the short-range term with coefficients from 1--6 \(\gev^2\). Bottom, measured cross sections divided by the best five-parameter joint fit of each potential. Points outside the frame have large errors.}\label{fig:joint}
\end{figure}

\emph{What is missing.} At \(0.65\,\gev^2\) \(G_M\) must grow by 40, 14 and 26\% for Moscow, CD-Bonn and Paris (Fig.~\ref{fig:joint}, top). The pion charge does not change \(B\) and cannot supply this. A known candidate is the isoscalar \(\rho\pi\gamma\) current.\cite{sp-b} It was evaluated with the published coupling \(g_{\rho\pi\gamma}=0.56\), a \(\rho\) cutoff of 1.31 GeV and a pion cutoff of 0.70 GeV, before any fit. The nonrelativistic form gives \(+2.4,+4.3\) and \(+9.3\%\). Its sign is right and its size is too small. The form with Dirac spinors gives \(+7.9,-0.9\) and \(-0.2\%\), so the correction is not under control even below \(1\,\gev^2\). The magnetic part of the pion pair current adds 0.1--4\% for pseudovector and pseudoscalar coupling.

\begin{table}[htbp]
\tbl{Joint fits of 159 measurements at 0.3--6 \(\gev^2\) with linear TPE in the whole range. Each entry gives the total and, in parentheses, the shares of the 99 points below and the 60 points above \(1\,\gev^2\); \(n\) is the number of fitted parameters. \(\Lambda_\pi\) is varied between 0.50 and 0.84 GeV, the pion cutoff of \(\rho\pi\gamma\) between 0.4 and 3 GeV. The last two rows fit each interval separately.\label{tab:low}}{\setlength{\tabcolsep}{5pt}\begin{tabular}{lrrrr}\toprule
Current&\(n\)&Moscow&CD-Bonn&Paris\\\midrule
\(\Lambda_\pi,h_0,h_1,Q_0^2\)&4&529 (293, 236)&403 (264, 139)&366 (200, 166)\\
\(+\,\rho\pi\gamma\), nonrelativistic&5&535 (305, 230)&316 (209, 107)&361 (207, 154)\\
\(+\,\rho\pi\gamma\), Dirac spinors&5&463 (267, 195)&410 (268, 142)&374 (199, 175)\\
\(\rho\pi\gamma\) without \(h_0,h_1\)&2&1525 (805, 720)&1010 (706, 304)&914 (471, 443)\\
\(+\,bx/(1+x)^5\) in \(G_M\)&5&526 (294, 232)&337 (225, 112)&366 (203, 163)\\
\(+\,bx/(1+x/r)^5\) in \(G_M\)&6&464 (264, 200)&307 (202, 105)&357 (206, 150)\\\midrule
First row, only 0.3--1 \(\gev^2\)&4&182&183&200\\
First row, only 1--6 \(\gev^2\)&4&95&111&101\\
\bottomrule\end{tabular}}
\end{table}

\emph{Joint fits.} Before the fits, a common current was defined as successful if the sum did not exceed 280 for at least two potentials. No potential reaches even 300 (Table~\ref{tab:low}). The coupling of \(\rho\pi\gamma\) is fixed, so its addition can also raise a sum, as it does for Moscow. The best physical current, CD-Bonn with nonrelativistic \(\rho\pi\gamma\), gives 316, with both \(Q_0^2=0.05\,\gev^2\) and the exchange cutoff of 3 GeV at their respective lower and upper bounds. For Moscow and Paris \(\Lambda_\pi\) runs to its lower bound. An arbitrary smooth magnetic term with one more parameter gives 307. Taken separately, each interval is described by the same four parameters, with sums that add up to 277, 294 and 301. The coefficients therefore do not carry over from one interval to the other. The missing piece is the dependence on \(Q^2\) and not a single strength. For CD-Bonn the exchange current does better than an arbitrary magnetic term with the same number of parameters, so the elastic data give no reason to call the addition a quark term by origin.

\emph{Withheld data.} The best five-parameter currents were refitted without a group of data. The 12 tensor moments above \(1\,\gev^2\) then give 31, 8 and 16 for Moscow, CD-Bonn and Paris, and the 11 cross sections above \(3\,\gev^2\) give 208, 28 and 59. Without the 43 backward cross sections the prediction for them fails (1174--1729): forward cross sections and tensor moments do not fix \(G_M\). These are retrospective tests.

\emph{Breakup and the correlation \(C^L_{22}\).} At this order \(\rho\pi\gamma\) has no charge component. It leaves the longitudinal triplet transition and \(P_{\rm ch}\) unchanged, and the elastic data say nothing about the isovector magnetic transition. With the jointly fitted currents in all elastic vertices, \(C^L_{22}\) at \(1.61\,\gev^2\) and \(175.15^\circ\) lies between \(-0.28\) and \(-0.43\%\) without the mixed transition, between \(-0.89\) and \(-1.36\%\) with \(G\), and between \(-0.81\) and \(-1.24\%\) with \(F\). The separation of the conventional and mixed currents thus remains. The uncertainty from the pion-production phases is separate and is not reduced here.

Adding further empirical terms would not clarify the physics. The three-parameter current is adequate at 1--6 \(\gev^2\) in the sense of Table~\ref{tab:native}, but it is not a current for the whole measured range.

\subsection{What elastic matching determines about the triplet charge}
\label{sec:pole}

An elastic fit gives diagonal matrix elements. What does it imply for the transition to an outgoing pair? The two pole components of the dressed-bag model (DBS) make it possible to answer this question for a restricted class of operators. The singlet magnetic transition is kept separate.

\paragraph{A consequence of the strong Hamiltonian.}
Let \(P,Q\) project on the nucleon and compact spaces. For a state \(a\) write \(\psi_a=P|a\rangle\) and \(b_a=Q|a\rangle\). In the pole realization of the separable interaction, \(H_{QQ}=E_0 I\), \(H_{PQ}=U[-E_0(1-a_0)L_0]^{1/2}\) with the notation of the projected interaction above. The energy-independent part of the interaction belongs to \(H_{PP}\). Thus
\begin{equation}
 b_a=\frac{H_{QP}\psi_a}{E_a-E_0},\qquad
 P_Q=b_d^\dagger b_d,\qquad Z_Q=b_E^\dagger b_d .
 \label{eq:pole}
\end{equation}
Here \(E_d\) and \(E\) are the internal radial energies. The scattering bra in \(Z_Q\) is conjugated. Equation~\eqref{eq:charge} gives the same overlap. With \(e_d=b_d/\sqrt{P_Q}\), put \(g_d=H_{PQ}e_d\) and define two Hermitian operators, each with unit expectation in the deuteron.
\begin{align}
 O_D&=Q/P_Q,\nonumber\\
 O_X&=\frac{|g_d\rangle\langle e_d|+|e_d\rangle\langle g_d|}
                 {2(E_d-E_0)P_Q}.
 \label{eq:two}
\end{align}
Since \(\langle\psi_E|g_d\rangle=(E-E_0)Z_Q/\sqrt{P_Q}\), their transition matrix elements satisfy
\begin{equation}
 \langle E|O_D|d\rangle=\frac{Z_Q}{P_Q},\qquad
 \langle E|O_X|d\rangle=(1+\kappa_E)\frac{Z_Q}{P_Q},\qquad
 \kappa_E=\frac{E-E_d}{2(E_d-E_0)} .
 \label{eq:ratio}
\end{equation}
The same relation follows by taking the adjoint for the inverse reaction. At \(E_{np}=2.13\,\mev\) the radial equation gives \(E=2.13121\,\mev\), \(E_d=-2.21170\,\mev\), and \(\kappa_E=-0.00312344\). The physical reason is the position of the compact level. It lies 695 MeV above the deuteron, whereas the energy of the pair changes by only 4.3 MeV between the bound state and the chosen final state. Over such a small interval the compact admixture follows the nucleon wave function almost rigidly. A photon absorbed inside the compact component and a photon absorbed in the transition between the two components then probe practically the same overlap. Once both operators have the same elastic normalization, they predict nearly the same breakup.

The suppression applies to the difference of these two normalized operators. It does not apply to an arbitrary transition. For example, replacing \(g_d\) in the numerator by a short-range vector perpendicular to \(\psi_d\) leaves the elastic expectation of that numerator zero and can change the breakup amplitude.

\paragraph{Elastic input and a prediction at threshold.}
For either photon let \(t=-q^2\), \(q_B^2=t+\omega_B^2\), and \(z_B=5\beta_t^2 q_B^2/[24(\hbar c_{\rm light})^2]\). Use the scalar and quadrupole terms of Eq.~\eqref{eq:osc} with \(L_i=1\). In the spin basis along the photon momentum the trial charge is
\begin{align}
 D_i&=F_q(t)e^{-z_B}\,[d_i(0)O_D+a_i z_B O],\qquad i=C,Q,\nonumber\\
 \delta\rho&=D_C I+\frac{q_B^2}{6M_d^2}\,D_Q\,\mathrm{diag}(-1,2,-1).
 \label{eq:rho}
\end{align}
The two choices \(O=O_D,O_X\) will be called \(QQ\) and \(PQ\), respectively. Only the finite-range term changes sector. The constant scalar term gives \(Z_Q\) at zero three-momentum and restores the charge sum with the nucleon sector. The quadrupole moment receives \(0.339312\) after the pion contribution \(0.802238\). Keeping just the static coefficients gives \(d_Q=0.014262\) at \(x_*=1.61\,\gev^2\), well above \(0.008287\) in Eq.~\eqref{eq:vals}. The norm of the remaining helicity vector increases by \(15.5\%\).

For the finite-range terms the elastic values at \(x_*\) fix \(a_C,a_Q\) as in Eq.~\eqref{eq:osc}. Their charge contribution to \(10^3 H_{1,-1}\) is \(-0.95026\) of the required \(-1.09040\). The remainder \(-0.14014\) is magnetic in this basis. These numbers are a decomposition at the matching point. Away from it, the residual norm divided by its value before adding the two charge terms is \(0.873,0.409,0.301\) at \(1.20,1.49,2.00\,\gev^2\), respectively, with the magnetic term left out. The ratios of the calculated quadrupole term to the required correction at the same three transfers are 1.756, 1.150 and 0.645. In particular, at \(1.20\,\gev^2\) the term is 0.02043 where 0.01163 is needed. The smaller norm of the full residual can conceal a sizable error in an individual form factor. The finite-transfer matching is local.

For comparison, in a spatial \(S\) state of equal-mass constituent quarks the isoscalar charge per quark is \(1/6\) in proton units. At spin projection one the sum of the Pauli spin projections is two. Taking \(m_q=m_N/3\), with \(m_N\) the mean nucleon mass, gives the separate magnetic trial
\[
 \delta G_M=P_Q\,\frac{M_d}{3m_q}\,F_q(t)e^{-z_B}.
\]
The values at \(t=0,0.30,0.65,1.00\,\gev^2\) are \(0.08069,0.04112,0.02004,0.01023\). This supplies \(71.8\%\) of the static deficit, yet gives \(0.003392\) at \(x_*\) where \(0.001365\) is needed. This transverse trial is omitted from the predictions. Its normalization is specific to DBS.

\paragraph{A separated response.}
At the reference elastic input \(f_m\), the impulse and pion charges in the coupled triplet give \(P_{\rm ch}=0.42445\). Adding Eq.~\eqref{eq:rho} coherently gives \(0.35249\) for \(QQ\) and \(0.35098\) for \(PQ\), without a breakup fit. The spin average increases. The ratio falls because the \(m=0\) strength grows faster. A direct experimental test concerns \(\mathcal L_0=v_L R^{\rm lab}_{00,0}\), including the higher-wave charge background. At fixed \(x_*,W\), Eq.~\eqref{eq:target} gives
\begin{equation}
 \mathcal L_0=1.55971\,S_0(30^\circ)-0.55971\,S_0(90^\circ).
 \label{eq:test}
\end{equation}
The coefficients cancel a common transverse response at one-photon order. Each yield must first be reduced by its own electron factor and Jacobian, with the target axis along the momentum transfer. The beam energies are 2.678 and 1.140 GeV. The two realizations give \(10^7 \mathcal L_0=1.600,1.614\) in \(\mev^{-1}\). The five elastic inputs give 1.207--1.884, compared with 0.470 for the impulse and pion charge alone. These are conditional central values. At the smaller gap a three-standard-deviation comparison of fixed predictions requires a combined error below \(2.46\times10^{-8}\,\mev^{-1}\). With the transverse background of Sec.~\ref{sec:pionhigher}, the \(QQ\) cross sections for \(m=0\) are 21.13 and 0.894 \(\mathrm{fb}/(\mathrm{sr}\,\mev)\). The small second rate and the extraction of a pure spin yield from partially polarized data limit this test. For \(10^{36}\,\mathrm{cm}^{-2}\mathrm{s}^{-1}\), 10 msr and a bin of 1 MeV the second rate gives 0.77 events per day at unit efficiency. In contrast, the backward spin measurement at the accuracy assumed earlier would take about \(3.5\times10^4\) years even at the higher luminosity used in Sec.~\ref{sec:spinmain}. The comparisons below refer to theory sensitivity.

\paragraph{Redistributing the charge at fixed elastic input.}
The DBS wave functions are held fixed while the cutoff in the pion charge is varied from 0.6 to 1.2 GeV in steps of 0.1 GeV. At each step the static quadrupole deficit and the two electric residuals at \(x_*\) are matched again. The same pion operator is used in the elastic and triplet matrix elements. This variation tests the division of the charge at fixed strong interaction. It is not a family of refitted Hamiltonians.

Let \(\Delta H_{00}^{(E)}\) denote the helicity component obtained from the required corrections to \(G_C,G_Q\) with the magnetic correction set to zero in the inverse transformation. For \(f_m\), \(10^3\Delta H_{00}^{(E)}\) changes from \(-1.143\) to \(-0.293\) between the two cutoffs. Its magnitude falls by a factor of 3.90, whereas the norm of the three helicity residuals before matching falls by a factor of 2.47. Over the same scan \(P_{\rm ch}\) spans 0.35246--0.35261 for \(QQ\) and 0.35077--0.35143 for \(PQ\). The small change is a consequence of compensation between the two parts of the charge within this prescription. A breakup measurement at this point would have little power to separate them.

The dependence on the elastic input is larger. The five inputs and both operators give 0.32360--0.38861 at the reference cutoff and 0.32338--0.38872 including the cutoff scan. These ranges describe the tested models. They do not bound transition operators whose elastic matrix element vanishes. \(P_{\rm ch}\) is a normalized response of the coupled triplet. It differs from the laboratory response in Eq.~\eqref{eq:test} and from the tensor asymmetry of the complete cross section.

\paragraph{Inserting the same matrix elements at both vertices.}
In the coupled triplet cut below 130 MeV the scalar compact charge of Sec.~\ref{sec:sd} is replaced by Eq.~\eqref{eq:rho}, and the pion charge with the leading boost terms is added. The transverse path current is the same as before. At each vertex the longitudinal current is chosen to conserve the on-shell current. This prescription leaves additional transverse operators and two-photon contact terms undetermined.

Let \(J\) denote the original current and \(D\) its change. At \(x_*\) and \(175.15^\circ\), the \(QQ\) terms \(J_2^\dagger D_1\), \(D_2^\dagger J_1\) and \(D_2^\dagger D_1\) give the following shift in \(C^L_{22}\), in percentage points, with the two photon virtualities kept distinct.
\[
 -0.000294-0.000075-0.003399=-0.003768 .
\]
The last term contains \(-0.001300\) from interference between the pion charge and the change in compact charge. All three products enter the interference of the cut with the Born amplitude. The triplet contribution changes from \(0.011517\) to \(0.007749\) for \(QQ\) and \(0.007836\) for \(PQ\). With this charge the correlation is \(-0.30630,-0.95608,-0.87182\%\) for the conventional, \(G\) and \(F\) currents with the reference \(f_m\) and reference pion phases. The quadratic term is 90.2\% of the shift. First-order perturbation theory in the change of the charge would therefore be misleading. The product of the two changes in the compact charge alone contributes \(-0.002059\) percentage points. The full shift is 5.31 times smaller than the assumed half-width of 0.020 percentage points.

The elastic cut was also evaluated with the reference and both magnetic branches for each of three nuclear TPE inputs. The parametrization Abbott II is kept below \(0.30\,\gev^2\). An alternative joins it over \(0.30\)--\(0.45\,\gev^2\) to each of the three exchange-current fits in Sec.~\ref{sec:low}. The high-transfer vertex is joined over \(0.80\)--\(1.20\) or \(1.00\)--\(1.25\,\gev^2\). With the external amplitude fixed, the largest spread is 0.001285 percentage points, including up to 0.000223 from changing the matching interval at a fixed low vertex. The common region below 0.30 remains untested by this variation.

The model intervals are formed again for the five Born inputs with this triplet charge. With the original singlet calibration range the widest overlap changes from 0.01455 to 0.01346 percentage points. If both the scalar and the matched triplet charges are admitted, the gaps are \(+0.09452,+0.03040,-0.01710\) in the three source sets of Table~\ref{tab:gaps}. In the widest set the gap is \(+0.05928\) for fixed \(G\) and \(-0.02403\) for fixed \(F\). With a required gap of 0.080, the last allowed common phase offset in 270--380 MeV is \(11.90^\circ\) for the scalar charges, \(14.25^\circ\) for the matched charges and \(5.80^\circ\) for their union with the original singlet range. These are precision requirements within the tested sets. They give no measurement of a phase or bound on a missing direct \(\pi NN\) amplitude.

\begingroup\emergencystretch=3em

\paragraph{How much of the separation survives?}
The capture rate fixes the sum of two magnetic amplitudes. Let \(c_M\) and \(1-c_M\) be their shares at the photon point. Consider the widest set with both triplet prescriptions retained. Define \(g_C\) as the lower conventional endpoint minus the upper mixed endpoint, in percentage points. For each Born input the singlet trace is quadratic in \(c_M\) and the interpolation parameter of the resonance propagator. Its derivative with respect to \(c_M\) is positive at all four corners and hence throughout the unit square. The upper mixed endpoint therefore rises with \(c_M\). For an experimental half-width of 0.020 percentage points and no further errors, \(g_C>0.040\) requires \(c_M<0.67931\) for \(G\). For \(F\) even \(c_M=0\) gives only 0.02793.

For the eight bins in Table~\ref{tab:joint}, \(X=8.44\) for \(G\) and \(8.10\) for \(F\) at \(c_+\). In \(G\) the diagonal sum increases by only 0.181 from its minimum at \(c_M=0.48607\) to the limiting share. The bin average at \(1.61\,\gev^2\) then reaches \(R=0.43518\), while the reported value is \(1.07497^{+0.39495}_{-0.39455}\), in \(\mathrm{fb}/(\mathrm{sr}\,\mev)\). The difference is 1.62 lower error bars. Thus the bin has limited weight as evidence against the model.

The size of the correction required to reach the lower edge \(R_*=0.68041\) depends on the amplitude being varied. In the bin normalization let \(R=\|u\|^2=\|u_s\|^2+R_b\), where \(u_s\) is the full singlet magnetic amplitude and \(R_b=0.17205\) contains the remaining orthogonal channels. The weighted norm includes the integration over the bin. The reverse triangle inequality gives
\begin{align}
 \|\delta u\|/\|u\| &\geq \sqrt{R_*/R}-1=0.2504,\nonumber\\
 \|\delta u_s\|/\|u_s\| &\geq
 \sqrt{(R_*-R_b)/(R-R_b)}-1=0.3899 .
 \label{eq:bin}
\end{align}
The second line holds for fixed \(R_b\). Its denominator is the entire singlet amplitude, including the conventional current. Neither number estimates the strength of a particular missing mechanism. The spin-zero response at one excitation energy cannot replace the bin integral. A new transition would also change the two-photon cut.

\paragraph{An unresolved pion amplitude.}
For the phase test, distinguish a known common offset \(\chi\) from an allowed band \(|\chi|\leq\alpha\). Let \(l(\chi)\) be the lowest conventional value at this offset and \(u(\chi)\) the highest mixed one, keeping the other variations. A known offset gives \(l(\chi)-u(\chi)\). With only a band known, the gap between the two absolute intervals is
\begin{equation}
 g_C(\alpha)=\min_{|\chi|\leq\alpha}l(\chi)
             -\max_{|\chi|\leq\alpha}u(\chi).
 \label{eq:phase}
\end{equation}
The two extrema need not occur at the same offset. For the original singlet range, requiring \(g_C>0.080\) percentage points gives \(5.80^\circ\) for a common offset throughout 270--380 MeV and \(5.75^\circ\) if the offsets below and above 320 MeV vary separately. For \(G\) at \(c_+\) the respective tolerances are \(104.50^\circ\) and \(104.25^\circ\). For \(F\) at \(c_+\) even \(g_C(0)=0.07571\) falls short. Thus no band centered on zero passes this test for \(F\). A known nonzero phase is a different question. For example, imposing \(\chi=60^\circ\) gives 0.08795 for \(F\). This example carries no preference for that phase. The shape of the magnetic transition must be specified before assigning a phase tolerance.

\paragraph{If the central phase is unknown.}
The preceding tolerances assume an interval centered on the reference phase. Before its center is known, an experiment would need a precision that works for any center. Consider one common offset in 270--380 MeV. Write \(d_{\rm circ}\) for the shorter angular distance on a circle. Two offsets belong to some band of half-width \(\alpha\) if and only if their distance is at most \(2\alpha\). The smallest gap over all possible centers is therefore
\begin{equation}
 g_{\min}(\alpha)=
 \min_{d_{\rm circ}(\chi_1,\chi_2)\leq 2\alpha}
 \bigl[l(\chi_1)-u(\chi_2)\bigr].
 \label{eq:any}
\end{equation}
This is an interval comparison. At a known phase both currents use the same offset. Each contribution to the envelopes changes by \(\operatorname{Re}[A(e^{i\chi}-1)+B(e^{2i\chi}-1)]\), where \(A,B\) are its complex first and second harmonics. For a mesh \(h\) in radians with \(2\alpha/h\) integral, the error in the gap is at most \(h^2\max(|A|+4|B|)/4\) over the contributions. Linear interpolation bounds the error at each endpoint by half this amount. Within a grid cell the difference of the interpolated lower and upper envelopes is concave, and the boundaries of the allowed strip pass through grid vertices.

At a step of \(0.01^\circ\), the sufficient half-widths for \(g_{\min}>0.080\) percentage points are \(2.990^\circ\) for the original singlet range and \(50.240^\circ\) for \(G\). Increasing either by \(0.005^\circ\) already admits a center that fails the test. For \(F\) even zero uncertainty cannot guarantee this gap for every center. With the weaker requirement \(g_{\min}>0.040\), the respective limits are \(26.420^\circ\) and the full circle, and \(22.615^\circ\) suffices for \(F\). These results use a single coherent phase shift and the retained amplitudes only. They give no bound on a new production channel.

\begin{figure}[htbp]\centering
\includegraphics[width=.98\linewidth]{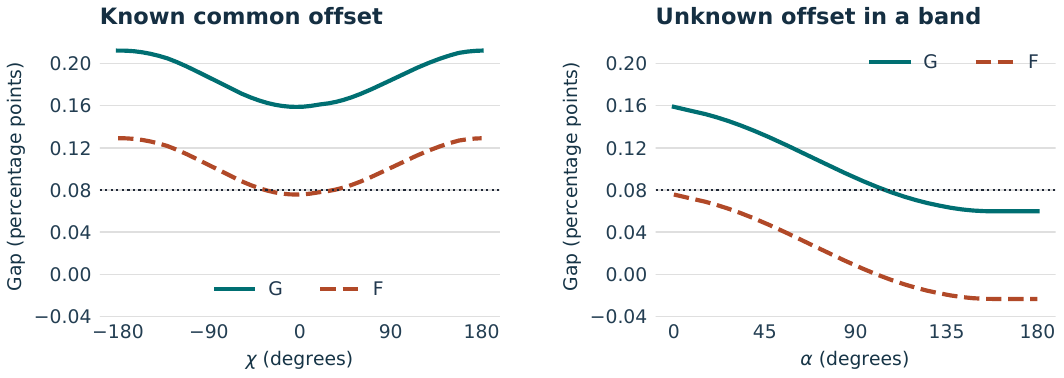}
\caption{Lower conventional endpoint minus upper mixed endpoint for \(G\) and \(F\). Left, the same known offset \(\chi\) in both currents. Right, the extremes over \(-\alpha\le\chi\le\alpha\) about zero. The dotted line marks 0.080 percentage points. Allowing the center itself to vary gives the stronger requirement in Eq.~\eqref{eq:any}.}\label{fig:phase}
\end{figure}

For a different test, consider a single extra source term \(h_P Y_P+h_F Y_F\) in the two pion profiles defined earlier. Hold the complex coefficients constant over 270--380 MeV. At the reference phases and with \(f_m\), the projected shift is linear plus quadratic in the four real components of \(h=(h_P,h_F)\). Maximizing its magnitude at fixed norm gives minimum norms \(0.20685\) and \(0.22214\) for shifts of \(-0.020\) and \(+0.020\) percentage points, respectively. The linear sensitivity per unit norm is 0.05567 in 270--320 MeV and 0.03774 in 320--380 MeV. These numbers specify the response to a source in the chosen basis. Determining its physical strength requires complex electroproduction amplitudes.

\endgroup
\subsection{Extent of the completion}
Within the stated nuclear and diagrammatic approximations the three-parameter term provides an economical description of the elastic data at 1--6 \(\gev^2\). Its separation from the nuclear amplitude is meaningful up to about \(4\,\gev^2\). The singlet, triplet and elastic cuts test its connection with breakup and spin observables. It is not extended below \(1\,\gev^2\) (Sec.~\ref{sec:low}). The full calculation still requires a magnetic current from the Hamiltonian of the wave function, independent tests of the transition and diagonal compact currents in DBS, complex pion-production amplitudes, and the dispersive continuation of the transition currents. The fits do not establish a unique compact component. The pole construction relates the elastic and transition charges of one electric sector under the stated assumptions. It neither supplies a complete magnetic current nor fixes the direct inelastic amplitudes.

\FloatBarrier

\section{Numerical Accuracy}\label{app:numacc}
Table~\ref{tab:numacc} lists the largest changes of the results when the integrals are evaluated with finer nodes, larger cutoffs or, where possible, an equivalent formula. All of them are small compared with the spread between physical models. The least accurate quantity is the low-energy triplet cut, whose absolute value is stable to 0.004 percentage points. This is one fifth of the experimental half-width of 0.020 percentage points assumed in Sec.~\ref{sec:cutmain}; differences between currents are more accurate, because the integration errors largely cancel.

Current conservation, the Ward identity and two-channel unitarity hold numerically to better than $10^{-10}$. These identities say nothing about the accuracy of the physical approximations, which is discussed in the main text.

\begin{table}[htbp]
\tbl{Changes of the results when the numerical integration is refined.\label{tab:numacc}}{\footnotesize\begin{tabular}{@{}p{.52\textwidth}p{.42\textwidth}@{}}\toprule Calculation and refinement&Change of the result\\\midrule
Two-photon integral of the elastic amplitude: nodes $(24,48,12)\to(40,80,16)$&2.0--4.4\% of its matrix elements at the six most sensitive points; $\chi^2$ of Moscow $84.6719\to84.6728$\\[2pt]
Photon-mass regulator, nodes up to $(64,128,20)$&less than $10^{-6}$ of the experimental errors\\[2pt]
Elastic dispersive cut: 40 $\to$ 60 nodes; soft subtraction&$4\times10^{-6}$ percentage points; relative $3.3\times10^{-6}$\\[2pt]
Singlet cut: 8 $\to$ 12 mass and 61 $\to$ 101 virtuality nodes, radial step $0.008\to0.004$ fm&$\le2.3\times10^{-4}$ (conventional) and $4.2\times10^{-4}$ (mixed) percentage points\\[2pt]
Triplet cut below 130 MeV: 6 $\to$ 8 mass and 65 $\to$ 81 virtuality nodes, step $0.010\to0.00625$ fm&up to 0.0043 percentage points\\[2pt]
$D$ waves above 80 MeV: two integration meshes&up to 0.234\% of the Born norm; 0.0015\% and 0.0051\% at the backward settings 1.49 and $1.61\,\gev^2$, 0.0035\% at $1.74\,\gev^2$\\[2pt]
Higher partial waves: 72 $\to$ 112 nodes; free pair (Table~\ref{tab:pwconv})&$6.0\times10^{-8}$; less than $4\times10^{-5}$ percentage points\\[2pt]
High-mass rescattering: 8 $\to$ 11 mass nodes, 18 $\to$ 24 momentum nodes, radius $41\to50$ fm, cutoff $17\to19~\mathrm{fm}^{-1}$&$4.9\times10^{-5}$ percentage points; $5.4\times10^{-4}$ from the coarsest set\\[2pt]
Direct pion source: integral and overlap width&$1.2\times10^{-4}$ and $1.8\times10^{-4}$ percentage points\\[2pt]
Separation of the primary intervals, three sets of nodes&0.11200, 0.11188, 0.11170 percentage points\\[2pt]
$^1S_0$ longitudinal target coefficient at $4\,\gev^2$: spline and Cauchy interpolation&$-0.16587$ and $-0.16585\%$; the two formulas agree to $3\times10^{-10}$\\[2pt]
Shifts of $C^L_{22}$ for $G$ and $F$: 7 $\to$ 9 panels&0.00040 and 0.00037 percentage points\\[2pt]
Compact charge in the triplet cut: angular order 20 $\to$ 28&less than $2\times10^{-7}$ percentage points\\[2pt]
Longitudinal breakup: 112 $\to$ 160 nodes, cutoff $32\to36~\mathrm{fm}^{-1}$&less than $10^{-6}$ (relative)\\[2pt]
Mixed singlet channel: steps 0.008, 0.00625, 0.004 fm&0.5\% of the transition element\\[2pt]
Boosted elastic form factors&at most 0.15 of an experimental error\\[2pt]
\bottomrule\end{tabular}}
\end{table}

\end{document}